\documentclass[sigconf]{acmart}

\setcopyright{none}
\acmConference[ICS '27]{The 41st ACM International Conference on Supercomputing}{June 5--8, 2027}{Atlanta, Georgia, USA}
\acmYear{2027}
\acmISBN{}
\acmDOI{}
\acmSubmissionID{122}

\usepackage{amsmath,amsfonts}
\usepackage{algorithmic}
\usepackage{textcomp}
\usepackage{tabularx}
\usepackage{array}
\usepackage{booktabs}
\usepackage{soul}
\usepackage{enumitem}
\usepackage[most]{tcolorbox}
\usepackage{multirow}
\usepackage{stfloats}
\usepackage{colortbl}
\usepackage{pifont}
\usepackage{balance}

\definecolor{mygray}{gray}{.92}
\newcolumntype{Z}[1]{>{\hsize=#1\hsize\centering\arraybackslash}X}

\newtcolorbox{takeaway}[1]{
  colback=gray!10,
  colframe=gray!50,
  width=\columnwidth,
  arc=1mm,
  boxrule=0.5pt,
  left=2pt,right=2pt,top=2pt,bottom=2pt,
  fonttitle=\bfseries,
  title={#1},
  enhanced
}

\definecolor{pred}{rgb}{0.7843,0.0039,0.3137}

\newif\ifrevisionmarkup
\revisionmarkupfalse
\definecolor{revblue}{RGB}{0,72,186}
\definecolor{revgray}{RGB}{128,128,128}
\definecolor{revgreen}{RGB}{0,118,70}
\definecolor{revpurple}{RGB}{110,20,160}
\definecolor{revorange}{RGB}{190,85,0}
\definecolor{blackeditmagenta}{RGB}{156,0,92}
\IfFileExists{ulem.sty}{\usepackage[normalem]{ulem}}{}

\newcommand{\rev}[1]{\ifrevisionmarkup{\color{revblue}#1}\else{#1}\fi}

\newcommand{\revc}[1]{\ifrevisionmarkup{\color{revpurple}#1}\else{#1}\fi}
\newcommand{\revd}[1]{\ifrevisionmarkup{\color{revorange}#1}\else{#1}\fi}

\begin{document}

\title{DYNAMO: An Elastic Architecture\\for Acceleration of Emerging AI Workloads}

%% Author list (non-anonymous arXiv version). The superscript after each name
%% is the index of the author's affiliation(s), listed on the last line.
\newcommand{\dynamoauthor}[2]{\mbox{#1\textsuperscript{#2}}}
\newcommand{\dynamoauthorlist}{%
  \dynamoauthor{Zhiheng Yue}{1}\quad
  \dynamoauthor{Umut Baser}{1}\quad
  \dynamoauthor{Yonggon Park}{1,2}\quad
  \dynamoauthor{Tianlang Zhao}{3}\\
  \dynamoauthor{Nika Mansouri Ghiasi}{1}\quad
  \dynamoauthor{Harshita Gupta}{1}\quad
  \dynamoauthor{Jikun Wang}{1}\quad
  \dynamoauthor{Nisa Bostanci}{1}\\
  \dynamoauthor{Ismail Emir Y\"uksel}{1}\quad
  \dynamoauthor{Andreas Kosmas Kakolyris}{1}\quad
  \dynamoauthor{Mayank Kabra}{1}\\
  \dynamoauthor{Geraldo F. Oliveira}{4}\quad
  \dynamoauthor{Mohammad Sadrosadati}{4}\quad
  \dynamoauthor{Onur Mutlu}{1,5}\\[4pt]
  {\large \textsuperscript{1}ETH Zurich\quad \textsuperscript{2}POSTECH\quad
   \textsuperscript{3}Shanghai Jiao Tong University\quad \textsuperscript{4}Huawei Switzerland\quad
   \textsuperscript{5}New York University}%
}
%% The same names as plain text, for the PDF metadata.
\newcommand{\dynamoauthormeta}{Zhiheng Yue, Umut Baser, Yonggon Park, Tianlang Zhao, Nika Mansouri Ghiasi, Harshita Gupta, Jikun Wang, Nisa Bostanci, Ismail Emir Y\"uksel, Andreas Kosmas Kakolyris, Mayank Kabra, Geraldo F. Oliveira, Mohammad Sadrosadati, Onur Mutlu}
\author{\texorpdfstring{\dynamoauthorlist}{\dynamoauthormeta}}
\renewcommand{\shortauthors}{Yue et al.}

\begin{abstract}
\sloppy Emerging AI workloads exhibit highly dynamic operational intensities, with alternating compute- and memory-bound phases. Prior heterogeneous architectures, such as systems combining GPUs with processing-in-memory (PIM) units, attempt to accommodate this phase variability. However, this heterogeneity induces excessive data movement between different hardware units and provides limited adaptability to varying operational intensities, causing severe resource underutilization.

To address the above challenges, we introduce a new paradigm: \emph{elastic compute-bandwidth architecture} (ECBA), which can dynamically convert
memory bandwidth into compute capability within a unified architecture, thereby minimizing data movement between heterogeneous components. We observe that a lookup table (LUT) can transform computation into memory accesses. However, LUT alone is insufficient to realize an efficient ECBA, as its performance is limited by available bandwidth and the ability to scale parallelism. Realizing ECBA therefore requires hardware that provides high bandwidth and parallelism. 

To this end, we propose \textbf{DYNAMO}, an ECBA realized on 3D DRAM, which leverages dense hybrid-bonding interconnects and massive bank parallelism. 
DYNAMO dynamically switches thousands of DRAM banks between storage and compute roles based on varying workload characteristics.
To efficiently convert this bandwidth into compute throughput, we propose two optimizations. 
First, we introduce data-aware LUT compression and a recurring pattern elimination mechanism to reduce storage overhead and redundant LUT lookups. 
Second, we propose a hybrid-bonding-aware systolic dataflow that aligns computation with the 3D organization and coordinates the data movement between ECBUs.

We evaluate diverse AI workloads to demonstrate DYNAMO's efficiency and analyze DYNAMO's practicality under thermal, mechanical, and electrical constraints. DYNAMO achieves average throughput improvements of 4.3$\times$ over PIM, 4.5$\times$ over GPU, 3.1$\times$ over GPU--PIM, and 1.9--2.3$\times$ over hybrid-bonding accelerators. Moreover, it improves energy efficiency by 5.4$\times$, 6.4$\times$, 3.5$\times$, and 1.4--1.8$\times$, respectively. The elasticity benefit delivers 1.3$\times$ higher throughput at a reconfiguration cost \textless 0.01\% of the bank accesses.
\end{abstract}

\maketitle

 \section{Introduction}

The rapid advancement of emerging AI models has revolutionized a wide range of applications, from generative modeling to autonomous systems~\cite{vaswani2017attention, gu2024mamba, 2021Ansim, ho2020denoising, song2020denoising, neurips-gpt3, clip-icml21, dlrm, gcn-iclr2017, bevformer-eccv2022, grattafiori2024llama3herdmodels,DBLP:journals/corr/abs-2205-01068,DBLP:journals/corr/abs-2211-05100,tschannen2025siglip2multilingualvisionlanguage,peebles2023scalablediffusionmodelstransformers,rombach2022high,yu2022vectorquantizedimagemodelingimproved,muennighoff2025olmoeopenmixtureofexpertslanguage,li2025slimmoestructuredcompressionlarge}. 
A key characteristic of these workloads is their highly variable compute-memory behavior across models and execution stages, imposing increasingly diverse demands on hardware architectures. For example, large language models (LLMs) exhibit compute-bound prefill phases, followed by memory-bound decode phases~\cite{10609649, grattafiori2024llama3herdmodels}. Similarly, diffusion models involve iterative denoising steps that are compute-bound, interleaved with memory-bound synchronization phases~\cite{song2020denoising, peebles2023scalablediffusionmodelstransformers,rombach2022high}. 

To adapt to diverse workload demands, prior works have explored heterogeneous architectures that integrate different hardware components specialized to compute- or memory-bound phases of workloads. For example, CPUs/GPUs are optimized for compute-intensive tasks, while PIMs are optimized for memory-bound phases. However, such approaches face two key limitations in supporting workloads with varying demands. \textbf{Limitation~1:} These specialized components provide fixed compute throughput and bandwidth. Consequently, systems optimized for one specific workload often suffer from resource underutilization under workloads with opposite characteristics. \textbf{Limitation~2:} Frequent inter-component communication incurs significant latency and energy overhead. 

In this work, we observe that supporting AI models requires not only heterogeneous specialization, but also \emph{elasticity} in the allocation of compute and memory resources. To this end, we introduce the \textbf{elastic compute-bandwidth architecture} (ECBA) paradigm, which dynamically reconfigures hardware resources between memory and compute functionalities. This allows the system to continuously match the operational intensity of different phases and workloads within a unified hardware, avoiding data movement between heterogeneous components. 

In this work, we show that the lookup table (LUT) can support this paradigm by mapping computation to memory accesses. 
However, to realize efficient ECBA, the hardware must provide abundant memory resources and high bandwidth. A hybrid bonding-based 3D integration, which tightly couples logic die and DRAM through dense interconnects, can provide both ultra-high internal bandwidth and a large number of independent memory banks. 
Building on this capability, we propose \textbf{DYNAMO} (\textbf{DYN}amic hybrid bonding-enabled \textbf{A}rchitecture for \textbf{M}emory-compute \textbf{O}rchestration), an ECBA realized on hybrid bonding-based integration. In DYNAMO, the logic die integrates conventional compute logic, but each DRAM bank functions as an \emph{elastic compute-bandwidth unit} (ECBU), a bank-level resource that can be dynamically configured for memory or LUT computation. DYNAMO dynamically switches thousands of ECBUs between compute and storage roles to continuously match the compute-to-bandwidth ratio of the workload. 

% Realizing DYNAMO \yg{with} a hybrid bonding-enabled ECBA faces challenges both within each ECBU and across ECBUs. \emph{Within each ECBU}, limited capacity makes naïve LUT designs impractical, as their storage grows exponentially with input dimensionality and quickly exhausts available space. In addition, each LUT access serves only a single input, limiting per-access throughput. \emph{Across ECBUs}, scaling to thousands of distributed units heavily complicates coordination over a highly parallel and distributed hardware.

% To address these challenges, we propose two sets of optimizations to achieve a \emph{practical} and \emph{scalable} DYNAMO. 
To make DYNAMO \emph{practical} and \emph{scalable}, we propose two sets of optimizations. 
First, we introduce a data-aware LUT compression scheme that exploits activation sparsity to reduce storage requirements. 
Second, we design a 3D-aware dataflow that exploits the physical organization of DYNAMO to efficiently scale execution across thousands of ECBUs.

We conduct a comprehensive reliability analysis of 3D integration, covering thermal, electrical, and mechanical constraints. Next, we compare DYNAMO against state-of-the-art GPU~\cite{choquette2023nvidia}, PIM~\cite{9731711}, GPU-PIM system~\cite{10.1145/3620665.3640422}, and 3D designs~\cite{10.1145/3695053.3731008, yue20253d} across various AI workloads. The results show that DYNAMO achieves an average of 4.5$\times$ higher throughput than GPU, 4.3$\times$ over PIM, 3.1$\times$ over GPU-PIM, and 1.9--2.3$\times$ over hybrid bonding designs, while improving energy efficiency by 6.4$\times$, 5.4$\times$, 3.5$\times$, and 1.4--1.8$\times$, respectively.

This work makes the following contributions:
\begin{itemize}[leftmargin=*, noitemsep, topsep=0pt]
\item We introduce \textbf{Elastic Compute-Bandwidth Architecture}\linebreak (ECBA), a new paradigm that uses workload operational intensity to flexibly
allocate resources between memory and computation. ECBA preserves bandwidth when memory demand is high and converts underutilized bandwidth into additional throughput during compute-intensive phases. 

\item We present \textbf{DYNAMO}, the first ECBA that utilizes hybrid bonding to integrate logic die with 3D DRAM, composing thousands of DRAM banks as elastic compute-bandwidth units (ECBUs), each supporting reconfigurable storage and computation.

\item We design two sets of optimizations for efficient realization of ECBA. First, we propose data-aware compression and a recurring pattern elimination mechanism to enhance compute throughput. Second, we introduce a 3D dataflow to scale execution across thousands of ECBUs.

\item We provide a comprehensive evaluation demonstrating the practicality of ECBA enabled by hybrid bonding. The performance of DYNAMO is compared to prior GPU, PIM, GPU-PIM, and 3D designs. We further evaluate the overheads of elasticity.
\end{itemize}
\section{Background}

\subsection{Heterogeneous Accelerators}
Emerging AI models shift their execution between compute- and memory-bound phases. This variability has motivated the emergence of heterogeneous architectures that integrate hardware components specialized for distinct computational characteristics~\cite{10.1145/3620665.3640422,10.1145/3620666.3651324,10.1145/3620666.3651380,10.1145/3695053.3731008,10946299,10764531,10946712,10.1145/3676641.3716009,heat-micro25,orches-micro25,facil-hpca25,stratum-micro25,longsight-micro25,saddle-hpca26,aqpim-hpca26,repa-asplos26,10.1145/3620666.3651352,chen2025p3llmintegratednpupimaccelerator,ralm_accel-micro25,heterrag-isca25,ReCXL-isca24,transpim-hpca22,newton-micro20,pimgpt-npj24,librapim-pact25,pimphony-hpca26,neurocube-isca16,floatpim-isca19,tensordimm-micro19,lcm-ics24,trim-micro21,cxlpnm-hpca24,leviathan-micro24}. Typically, workloads are categorized based on their operational intensity (OI)~\cite{williams2009roofline}: a compute-bound phase requiring high throughput is processed by highly parallel compute engines, such as GPUs or NPUs~\cite{norrie2021design,10.1145/3579371.3589350,choquette2023nvidia,smith202411,fact-isca23,dota-asplos22,bitfusion-isca18,jbsa-ics25,rana-isca18,sofa-micro24,gobo-micro20,mokey-isca22,llmcompass-isca24,rocket-ics25}, whereas a memory-bound phase, dominated by data movement, is offloaded to processing-in-memory (PIM) units~\cite{tian2024ndpbridge,xie2025unindp,lee2024pim,li2024stream,hyun2024pathfinding,chen2025asyncdimm,zhao2024pim,zhang2025aim,liu2025optipim,yu2025compass,9138955,9407163,10664793,9731711,DBLP:conf/hpca/KimPKCLRLCL21,liu2026ouroboroswaferscalesramcim,heteropanacea-micro26,dops-micro26,dualview-micro26,nova-micro26,nelssa-micro26,dynaplasia-jssc24,prime-isca16,lattice-dac20,aurora-ics26,proteus-ics25,mimdram-hpca24,gsdram-micro15,ambit-micro17,clutch-ics26,autoprune-ics21,inproceedingsHBM}. 

\subsection{Hybrid Bonding Integration}
\begin{figure}[t]
  \centering
  \includegraphics[width=\linewidth]{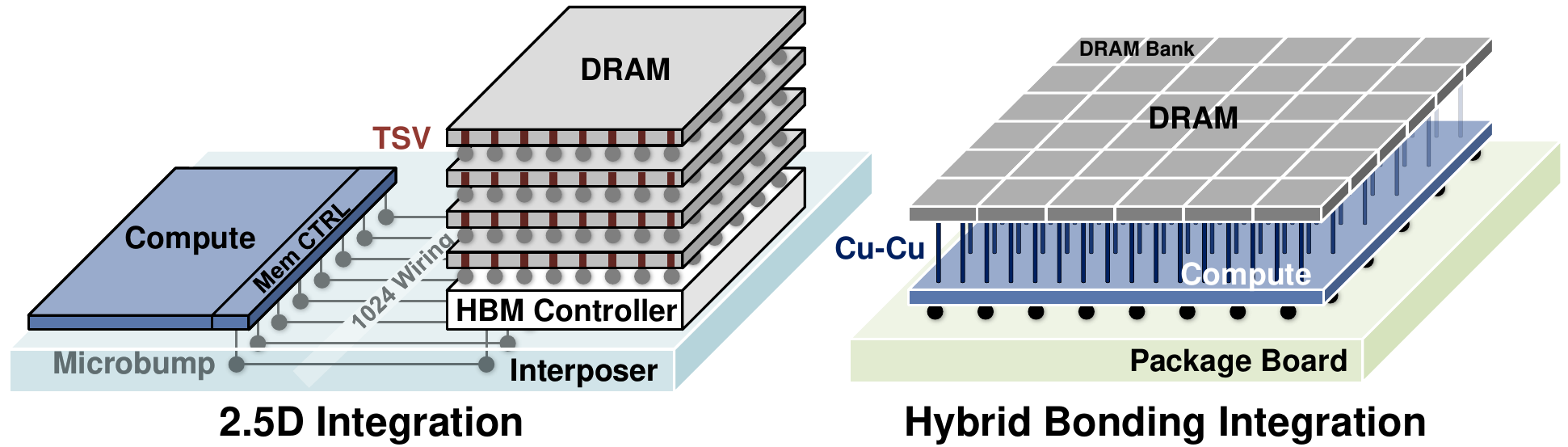}
  \caption{2.5D and hybrid-bonding integration schemes.}
    \label{fig:comparison}
\end{figure}

Fig.~\ref{fig:comparison} compares the integration of 2.5D HBM and hybrid bonding. HBM relies on through-silicon vias (TSVs) to vertically connect stacked DRAM layers~\cite{7056040,10.1145/3037697.3037702,9138985,10.1145/3470496.3527402,10946299,9499894,10.5555/3195638.3195699,9731673}. TSVs require keep-out zones (KOZ)~\cite{10.1109/ICCAD.2017.8203838}, which restrict I/O parallelism (e.g., only 16 channels in HBM). Furthermore, DRAM and logic are integrated through an interposer~\cite{10.1109/MICRO.2014.61}, which caps the number of I/O channels at 1,024 due to the limited interface.

Hybrid bonding has emerged as a promising technique to overcome the memory wall~\cite{article3D,9372039, 9731694, 10609595, 10.1145/3695053.3731008, 9731565}. This approach stacks the DRAM die on top of the logic die and connects the two layers using fine-pitch copper pillars. By reducing the pitch below 3~$\mu$m, hybrid bonding achieves ultra-high interconnect density ($\ge$110,000 pillars/mm$^2$). Each pillar can serve as a data I/O between the two dies, enabling extremely high bandwidth ($\ge$16~TB/s). Moreover, the short interconnect minimizes parasitic capacitance and resistance, thus lowering the interface energy to 0.3~pJ/b. 

\looseness=-1 Previous works have explored hybrid bonding to accelerate computing~\cite{atlas-micro26, 10.1145/3695053.3731008, helios-micro26,voxel-micro26,deepstack-micro26,symphony-micro26,tasa2025,tessa-micro26,crossspec-micro26,onechiplet-micro26,lamosys35d,amma-micro26,raptor-isca26,compair-isca26,h2eal-iccad25}. For example, H$^2$-LLM employs hybrid bonding to accelerate memory-bound decode execution~\cite{10.1145/3695053.3731008}. 3D-PATH uses hierarchical LUT and CAM as computing units in a 3D architecture. However, its computing organization is provisioned at design time and cannot dynamically change the allocation of physical resources~\cite{yue20253d}. Although these designs show the benefits of 3D integration, they are fundamentally \emph{fixed hardware units}. As a result, they lack the flexibility to adapt to dynamically varying compute-memory demands.

\section{Motivation} \label{sec:mot}
\subsection{Analysis of Emerging AI Models}\label{sec:model}
\begin{figure}[t]
  \centering
  \includegraphics[width=\linewidth]{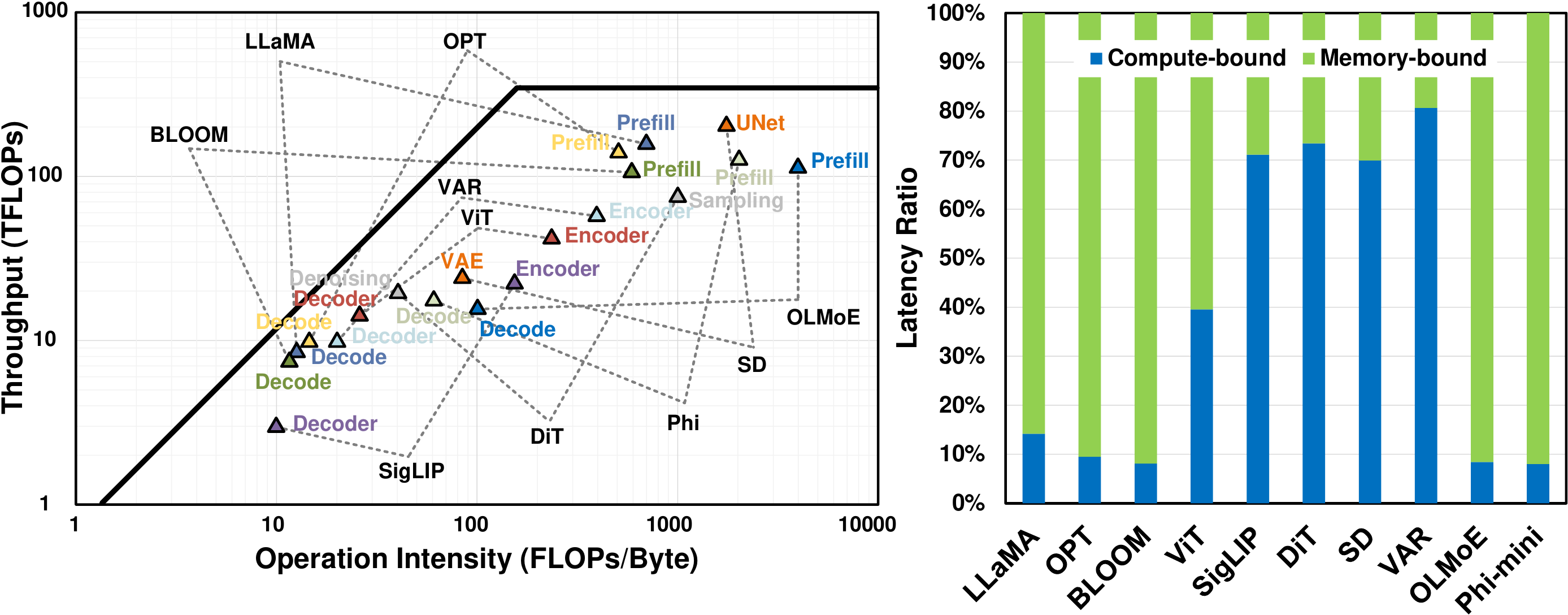}
  \caption{Operational intensity of different AI models.}
    \label{fig:oi}
\end{figure}

\sloppy To characterize the diversity of computational demands across emerging AI workloads, we evaluate representative models from multiple domains: large language models (LLaMA-3.2-1B~\cite{grattafiori2024llama3herdmodels}, OPT-1.3B~\cite{DBLP:journals/corr/abs-2205-01068}, BLOOM-1.7B~\cite{DBLP:journals/corr/abs-2211-05100}); vision-language models (ViT~\cite{2021Ansim}, SigLIP~\cite{tschannen2025siglip2multilingualvisionlanguage}); generative diffusion models (DiT~\cite{peebles2023scalablediffusionmodelstransformers}, Stable Diffusion (SD)~\cite{rombach2022high}, VAR~\cite{tian2024var}); and mixture-of-experts (MoE) / compound-AI systems (OLMoE-1B-7B~\cite{muennighoff2025olmoeopenmixtureofexpertslanguage}, 
Phi-tiny-MoE~\cite{li2025slimmoestructuredcompressionlarge}). We use the GPU configuration detailed in Sec.~\ref{sec:method}. As shown in Fig.~\ref{fig:oi}, prefill stages of LLMs and diffusion models exhibit high operational intensity ($\sim$500--1,000~FLOPs/B) and are compute-bound, while decode stages drop to 10--60~FLOPs/B, rendering them memory-bound. MoE presents an extreme disparity. Specifically, the operational intensity of the prefill phase exceeds 1,500--2,000~FLOPs/B, whereas the decode phase has an operational intensity below 100~FLOPs/B. 

Moreover, the OI is not fixed even within a single phase. Roofline analyses show that decode OI decreases as the KV-cache grows with context length, whereas prefill OI increases with sequence length~\cite{pope2022efficientlyscalingtransformerinference, yuan2024llminferenceunveiledsurvey,sukhbaatar2019adaptiveattentionspantransformers,tiwari2025quantspecselfspeculativedecodinghierarchical}. Batching
shifts this balance further: it raises FC-layer OI by amortizing weight reads across requests, but leaves attention memory-bound, since KV-cache traffic scales with batch size~\cite{zhao2024atomlowbitquantizationefficient,
agrawal2023sarathiefficientllminference}. Consequently, the compute-to-bandwidth ratio drifts at runtime with context length and batch size.

%\revb{Design-space studies of 3D-DRAM accelerators reach the same conclusion from the hardware side: with the compute-to-bandwidth ratio fixed at design time, the optimal number of connected DRAM layers is about nine for small-batch decode but two for large-batch prefill, and batch size divides the design space more sharply than the prefill/decode split itself~\cite{deepstack-micro26}; prefill throughput is insensitive to DRAM bandwidth while decode is dominated by it~\cite{voxel-micro26}.}

\begin{takeaway}{Observation 1}
AI workloads exhibit operational intensities spanning roughly two orders of magnitude across phases, and OIs drift further at runtime with context length and batch size. 
\end{takeaway}

As Fig.~\ref{fig:oi} (right) shows, the balance between the compute- and memory-bound phases varies widely across models. LLMs spend 85.8--91.9\% of runtime in the memory-bound stage, dominated by KV-cache reads, whereas diffusion models remain largely compute-bound, with 73.4\% of latency in dense arithmetic such as denoising. Moreover, models oscillate between phases within a single execution, e.g., diffusion repeats compute-bound denoising and memory-bound synchronization across sampling steps.

\begin{takeaway}{Observation 2}
The proportion of memory- and compute-bound phases differs widely across models and oscillates within execution.
\end{takeaway}

\begin{figure}[t]
  \centering
  \includegraphics[width=0.9\linewidth]{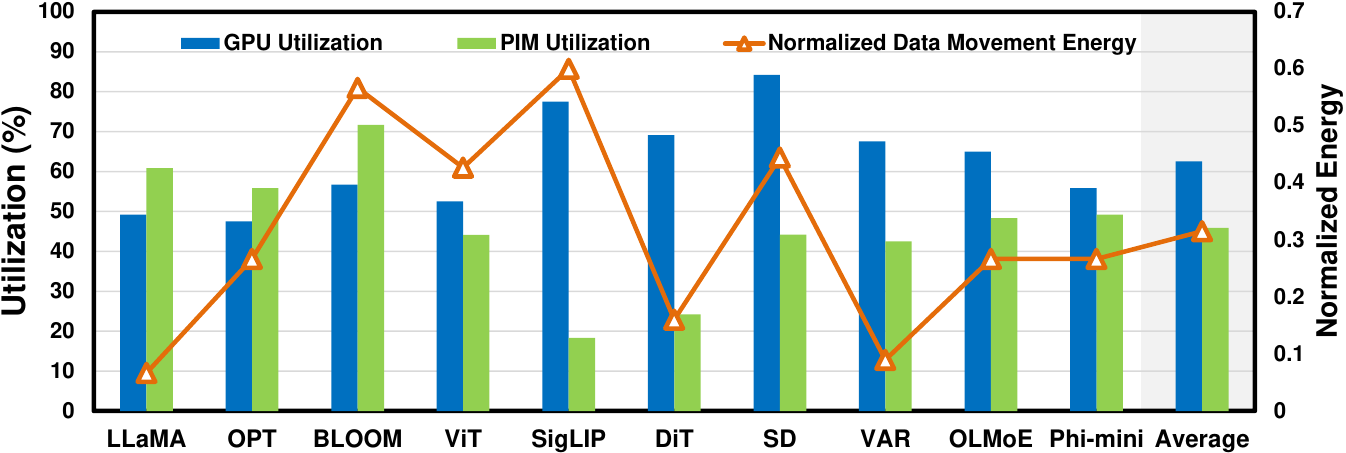}
  \caption{Utilization and energy performance. The energy is normalized to the energy consumed per token generation.}
    \label{fig:utilization}
\end{figure}

\subsection{Challenges of Heterogeneous Architectures}
We evaluate AttAcc to analyze the limitations of heterogeneous design~\cite{10.1145/3620665.3640422}. Fig.~\ref{fig:utilization} reveals two limitations. First, heterogeneous architectures lack adaptability to variations in OI across workloads. These systems rely on fixed components (e.g., compute-centric GPUs and memory-centric PIM). However, real workloads differ in their dominant bottleneck phases, leading to a resource mismatch. For memory-bound workloads such as BLOOM, GPU utilization drops to 48.2\%. In contrast, compute-dominated workloads such as ViT and SigLIP achieve high GPU utilization (77.5--84.2\%) but leave PIM largely idle (18.3--24.2\%). Second, inter-device data movement incurs high energy. Each token generation in LLaMA consumes 128~mJ solely for data movement. In diffusion models, iterative execution and large activations increase data-movement energy to 600~mJ per denoising step, accounting for 44.4\% of total energy.

\section{Elastic Compute-Bandwidth Architecture}\label{sec:ecba}
To overcome the challenges in Sec.~\ref{sec:mot}, we envision a new paradigm: \textbf{Elastic Compute-Bandwidth Architecture} (ECBA). The key idea is to enable the hardware to be flexibly reconfigured between memory and throughput. Specifically, the fraction of the memory array that serves lookups instead of storage, and hence the compute-to-bandwidth ratio of the device, is re-partitioned at runtime. For a low-OI phase, bank accesses primarily supply conventional data, preserving the high memory bandwidth. For a high-OI phase, conventional traffic does not consume all available bandwidth resources. ECBA converts underutilized memory-access capability into additional compute throughput.

\subsection{Compute-Bandwidth Conversion via LUT}
An efficient mechanism to convert memory bandwidth into compute capability is a fundamental requirement for ECBA. LUT can potentially provide this mechanism~\cite{21124, 53588, 145565, 1393259, 4387592, 9355306, 8310262, 10.1145/3695053.3731057, DBLP:conf/micro/Ferreira0GA0SKO22, DBLP:conf/hpca/ImY24, 10946729, DBLP:conf/micro/RamanathanKSCPO20, DBLP:conf/dac/DengZZY19, 10454323, yue20253d, 11408523, ppim_cal, draf_isca16,tmac-eurosys25,lut-dla_hpca25,pim-dl_asplos24,3dlpim-tetc24,redlut-iccad22,reapproxpim-tcad24}. A LUT transforms arithmetic operations into memory accesses, enabling dynamic conversion between storage and compute.

However, LUT alone is insufficient to realize ECBA for three reasons. First, LUT-based computing incurs exponential storage overhead as the table must store all possible input combinations. Second, LUT throughput is fundamentally limited, as each access typically performs only one operation. Third, LUT-based execution lacks efficient support for fine-grained and low-overhead reconfiguration between storage and compute roles. These limitations indicate that LUT-based execution must be supported by hardware that can provide high capacity, scalable parallelism, high bandwidth, and fine-grained integration between compute and memory.

\subsection{Enabling ECBA via Hybrid Bonding}
Hybrid-bonding-based 3D integration can help realize a practical LUT-based ECBA. First, hybrid bonding vertically integrates DRAM layers with a logic die through fine-pitch interconnects, providing high capacity and bandwidth. Second, this integration enables a large number of independent memory banks. These banks provide massive parallelism for distributed execution. Moreover, this organization enables fine-grained elasticity, where different banks can be dynamically configured to serve as LUT or storage resources.

\section{DYNAMO Overview: Instantiating ECBA}\label{sec:overview}
\subsection{Architectural Overview}
\begin{figure*}[t]
  \centering
  \includegraphics[width=0.95\linewidth]{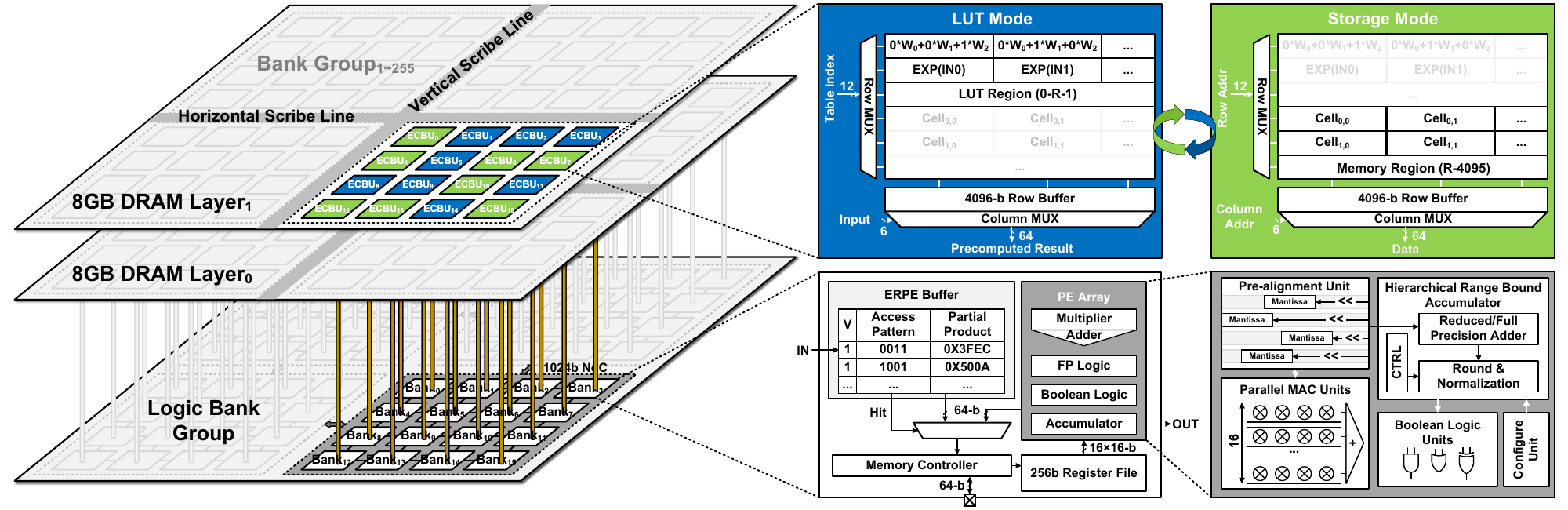}
  \caption{DYNAMO architecture, DRAM-bank organization, and logic-bank and PE-array organization.}
    \label{fig:overall}
\end{figure*}

Building upon the ECBA paradigm, we propose DYNAMO, a hybrid bonding-enabled architecture that realizes scalable and efficient compute-bandwidth conversion through tightly integrated memory and logic. As illustrated in Fig.~\ref{fig:overall}, DYNAMO adopts a 3D-stacked organization, where DRAM layers are vertically integrated atop a logic die using hybrid bonding. DYNAMO uses two DRAM layers to balance performance and robustness. This organization provides up to 16~TB/s of bandwidth and 8,192 independent banks, forming the foundation for distributed compute-bandwidth conversion.

The core of DYNAMO is a large number of independent DRAM banks, each serving as an \emph{elastic compute-bandwidth unit} (ECBU). With explicit address space partitioning, each ECBU can be configured either for storage or as a compute unit that performs lookups at runtime. The logic bank provides fine-grained control through a paired controller. The logic bank also integrates processing elements (PEs) to support computations that are not efficiently mapped to an ECBU. (1) The \emph{MAC array} (16 INT8/FP16/BF16 MAC units per logic bank) executes GEMM/GEMV tiles whose weights are streamed from storage-role banks. (2) The \emph{CGRA tensor} executes the non-GEMM operators (softmax, normalization, activation functions, RoPE, exponentials). (3) The \emph{LUT path} executes GEMM/GEMV tiles of compute-role banks by table lookups into the paired ECBU. 

\subsection{DRAM Die Compute Operation}
In DYNAMO, each ECBU reserves distinct regions for LUT and conventional data (detailed in Sec.~\ref{sec:switch}), thereby avoiding switching overhead. Within the LUT region, precomputed results are organized as row entries, while input operands are encoded as column addresses. During execution, a LUT row is activated, and subsequent accesses retrieve results directly from the row buffer via column reads. The hybrid bonding integration enables massive parallelism, allowing compute throughput to scale with the number of ECBUs configured for computing.

\subsection{Logic Die Compute Operation}
The logic die orchestrates distributed computation across memory banks, enabling scalable ECBA execution. Its controller provides fine-grained control by managing the configuration of banks between compute and storage modes, orchestrating execution across workload phases, and coordinating data movement between ECBUs. In addition, the logic die includes parallel MAC units and also handles operations not efficiently mapped to a single ECBU, including accumulations, control-dependent execution, and non-linear operations. Exponential and other transcendentals are supported by the coarse-grained reconfigurable architecture (CGRA). The latency of non-linear operations ranges from 8.5\% in ViT to 27.8\% in SD. These operations can overlap with ECBU execution.

\section{Making DYNAMO Practical}\label{sec:practical}
While LUT-based execution potentially enables compute-bandwidth conversion, naïvely adopting LUTs introduces several challenges. First, the table size grows rapidly with input dimensionality, leading to substantial storage overhead. Second, each LUT access typically processes a single operation, limiting effective throughput. Third, many workloads exhibit redundant access patterns, resulting in inefficient bandwidth utilization. To address these challenges, we introduce a set of data-aware optimizations that improve the efficiency of DYNAMO.

\subsection{Sparsity-aware LUT Compression (SLC)}
\subsubsection{Bit-level Sparsity}
In bit-serial execution, only a small number of input bits are active per cycle, and SLC exploits this bit-level sparsity to compress the LUT. The sparsity arises from the magnitude distribution of operands rather than from zero-valued elements: because values concentrate within a small range, the exponent pre-alignment right-shifts smaller-magnitude mantissas, leaving most aligned bit positions zero. The bit-level sparsity is therefore 10.1$\times$ higher than the value-level sparsity in AI workloads~\cite{10.1109/MICRO61859.2024.00048,10.1145/3725843.3756037,guo2025transitivearrayefficientgemm,10.1145/3466752.3480123}.

\begin{figure}[t]
  \centering
  \includegraphics[width=\linewidth]{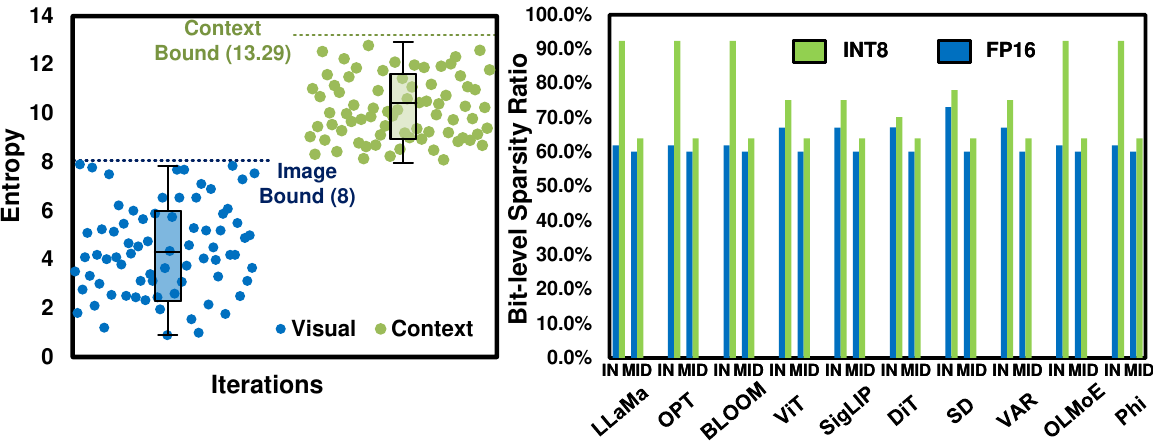}
  \caption{Dataset entropy and bit-level sparsity across layers.}
    \label{fig:compress}
\end{figure}

We analyze the sparsity characteristics of real workloads. As shown in Fig.~\ref{fig:compress} (left), the theoretical Shannon entropy upper bound is $\log_2(256)=8$ for image data and $\log_2(10000)\approx 13.29$ for language data. In practice, visual inputs exhibit an average entropy of 4.21, while language inputs reach 11.24, both significantly below their theoretical limits. This redundancy translates into bit-level sparsity. Fig.~\ref{fig:compress} (right) measures the bit-level sparsity of input activations (IN) and intermediate data (MID), such as the KV cache. The results show that bit-level sparsity is substantial and consistent across workloads. Under exponent-aligned FP16, 62.0–73.1\% of post-alignment bit positions are zero. Under INT8 with sign-magnitude encoding, bit-level sparsity rises to 70.1–92.4\%, because per-tensor scaling concentrates most values into a few low-order bits; activations in particular reach 92.4\% sparsity with 80.0\% of input groups containing no active bits.

\subsubsection{SLC Mechanism}
\begin{figure}[t]
  \centering
  \includegraphics[width=0.9\linewidth]{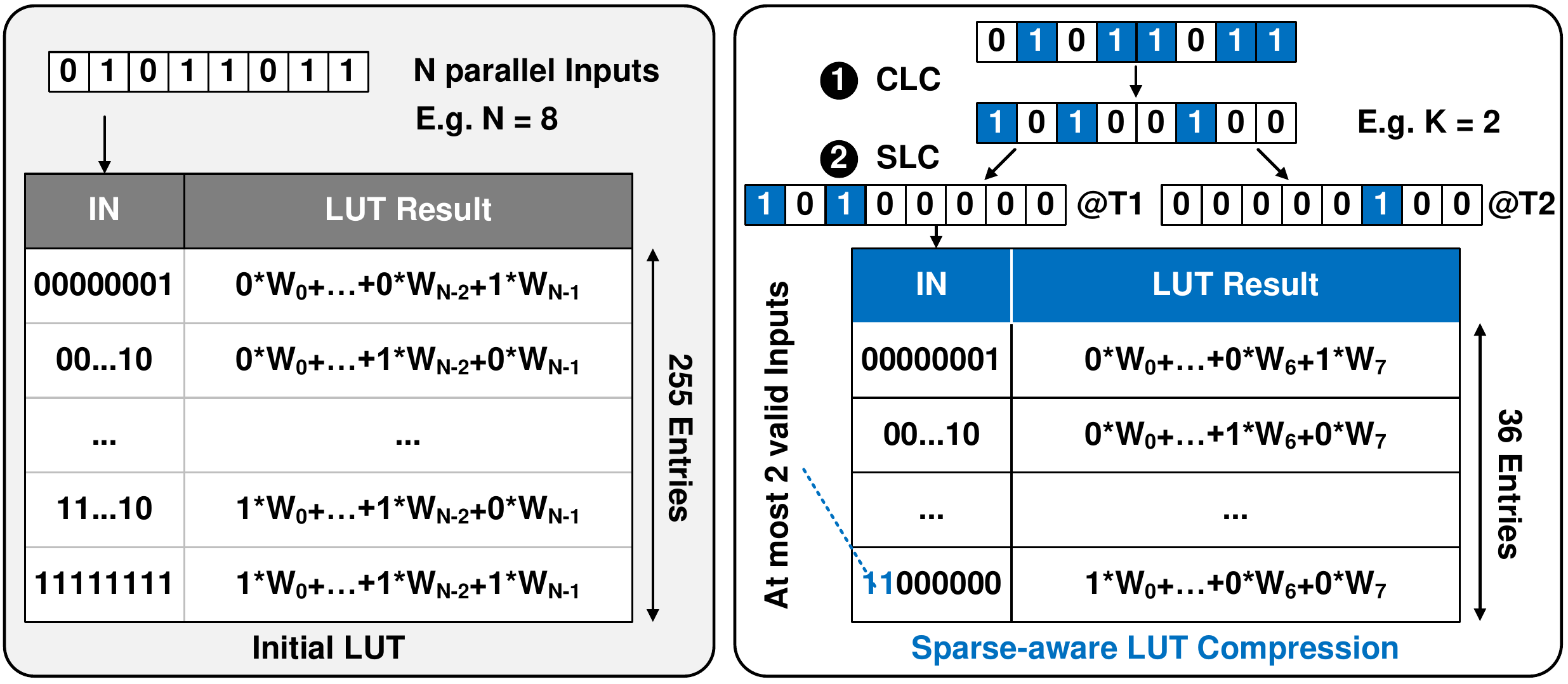}
  \caption{Mechanism of sparsity-aware LUT compression.}
    \label{fig:vertical}
\end{figure}

Based on this observation, we propose SLC to compress the LUT by exploiting bit-level sparsity. SLC restricts the LUT size by storing results corresponding to up to $K$ active inputs, where $K<N$, as shown in Fig.~\ref{fig:vertical}. When the actual number of active inputs $k\leq K$, the computation completes in a single LUT access. For the rare cases where the active-input count exceeds $K$, the operation is decomposed into $\lceil k/K\rceil$ LUT accesses, whose partial results are accumulated to form the final output.

SLC introduces a trade-off between parallelism and the number of LUT accesses. Increasing $N$ improves the throughput $\mathcal{T}_{\text{avg}}$ by processing more inputs, but also increases the probability that $k$ exceeds $K$ (Eq.~\ref{equ:memory}). To quantify this trade-off, we model the throughput using a probability function $P(k)$ governed by the bit-level sparsity. When $k \leq K$, the number of cycles per operation is 1 ($\text{CPO} = 1$). Otherwise, the operation incurs a multi-cycle penalty of $\lceil k/K \rceil$. The optimal configuration $(N,K)$ is obtained by maximizing $\mathcal{T}_{\text{avg}}$.

\begin{equation}
\label{equ:memory}
M_{N, K} = \sum_{k=1}^{K} \binom{N}{k} \leq M_{\text{max}} \quad 
\end{equation}

\begin{equation}
\label{equ:throughput}
\mathcal{T}_{\text{avg}} = \frac{N}{\text{Average CPO}} = \frac{N}{\sum_{k=0}^{N} P(k) \cdot \left\lceil \frac{k}{K} \right\rceil} \quad 
\end{equation}

\subsection{Complementary LUT Compression (CLC)}
To further improve the throughput, we introduce Complementary LUT Compression, which targets input patterns with lower sparsity. Specifically, we precompute the sum of all inputs, denoted $\text{ASUM} = \sum_{i=1}^{N} W_i$. If the number of active inputs satisfies $k \leq \lfloor N/2 \rfloor$, the result, $\text{Sum}$, is retrieved directly from the LUT. If the number of active inputs is greater than $\lfloor N/2 \rfloor$, the complement set of inactive inputs is used to retrieve the partial sum ($S^C$). Then the final output is computed as $\text{ASUM} - S^C$. All-0 and all-1 cases can be skipped. 

\begin{figure}[t]
  \centering
  \includegraphics[width=0.95\linewidth]{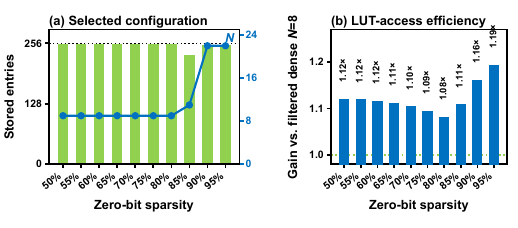}
  \caption{Parallelism and $\mathcal{T}_{\text{avg}}$ under different sparsity ratios.}
    \label{fig:sparsity}
\end{figure}

The SLC and CLC provide a substantial throughput improvement to varying input sparsity. We sweep the configuration to find the optimal $(N,K)$ at each sparsity level, as shown in Fig.~\ref{fig:sparsity}.  For moderate bit-level sparsity ($\leq 60\%$), the optimal configuration remains close to the baseline ($N$=8, $K$=8), achieving an average $\text{CPO}$ of 1.13. As the sparsity increases to 75\%, the performance gain is dominated primarily by SLC. The optimum shifts toward greater parallelism ($N$=9, $K$=4), yielding a $\mathcal{T}_{\text{avg}}$ of 9.24~ops/cycle. The highly sparse regime ($\geq 90\%$) allows the optimal parallelism to scale up to $N=22$. This configuration achieves a throughput of $16.32$~ops/cycle, and the peak $\mathcal{T}_{\text{avg}}$ reaches 28.37~ops/cycle at 95\% sparsity. As fewer valid entries are needed, SLC/CLC also reduces LUT construction.

\subsection{ECBU Recurring Pattern Elimination}
\begin{figure}[t]
  \centering
  \includegraphics[width=0.85\linewidth]{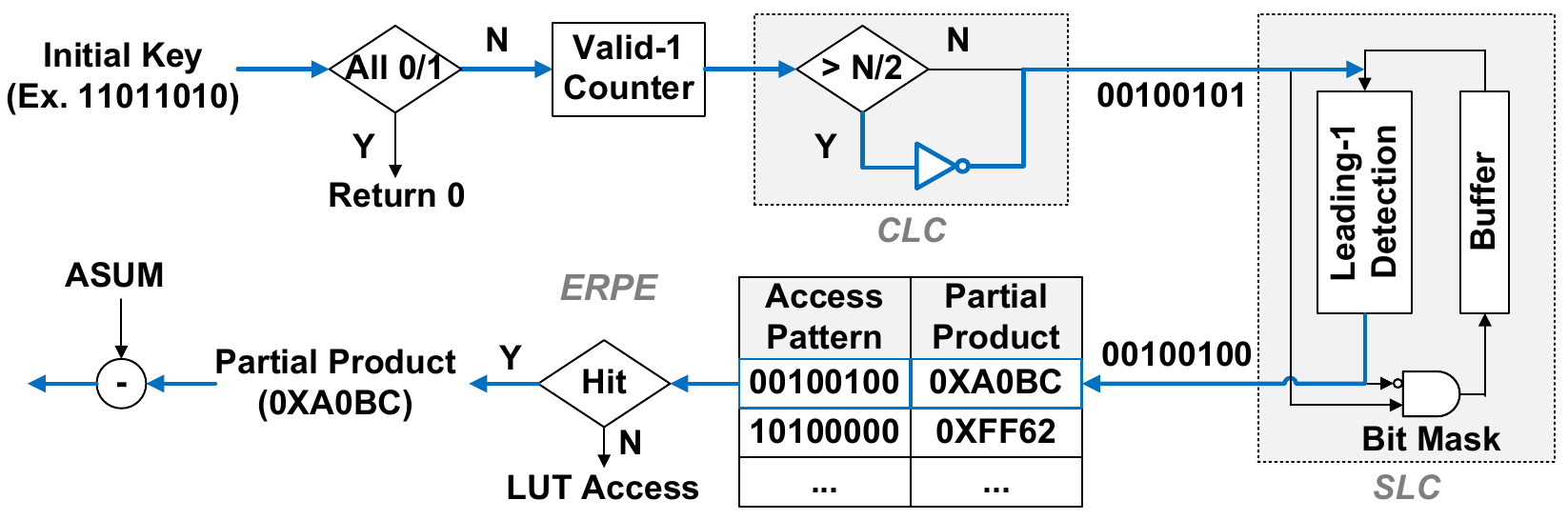}
  \caption{Mechanism of ERPE and the hardware design.}
    \label{fig:scheduler}
\end{figure}

Within each ECBU, LUT access patterns exhibit temporal locality under bit-serial execution, where identical input combinations frequently occur. Therefore, we introduce the ECBU recurring-pattern elimination (ERPE) mechanism, as detailed in Fig.~\ref{fig:scheduler}. ERPE stores recently accessed input patterns along with corresponding LUT results. Before issuing a LUT access, the current pattern is compared with the buffered entries. On a match, the LUT access is skipped and the previous result is directly forwarded. For workloads with $N=9$ and $K=4$, the ERPE improves $\mathcal{T}_{\text{avg}}$ by 16.2\%. For $N=11$ and $K=3$, the improvement in $\mathcal{T}_{\text{avg}}$ reaches 17.8\%.

\section{Making DYNAMO Scalable}\label{sec:scalable}
3D integration distributes memory and compute resources across thousands of DRAM banks, where each bank communicates through a network-on-chip (NoC). However, physical routing between banks is highly constrained. Given the bank pitch, the available wiring width for NoC is limited to 178.5 $\mu$m.

\subsection{3D Systolic Dataflow for Elastic Execution}
To address this challenge, we propose a 3D systolic dataflow that is co-designed with the 3D architecture and LUT-based execution model. Inspired by data streaming architectures~\cite{kung1982systolic,jouppi2017datacenter,chen2016eyeriss}, our design extends to the 3D vertical dimension. Specifically, (1) the planar vertical direction distributes inputs, (2) the planar horizontal direction propagates and accumulates partial sums, and (3) the inter-layer connections enable communication between the DRAM and logic layers. By functionally decoupling these traffic patterns, the architecture significantly reduces NoC pressure.

\begin{figure}[t]
  \centering
  \includegraphics[width=0.95\linewidth]{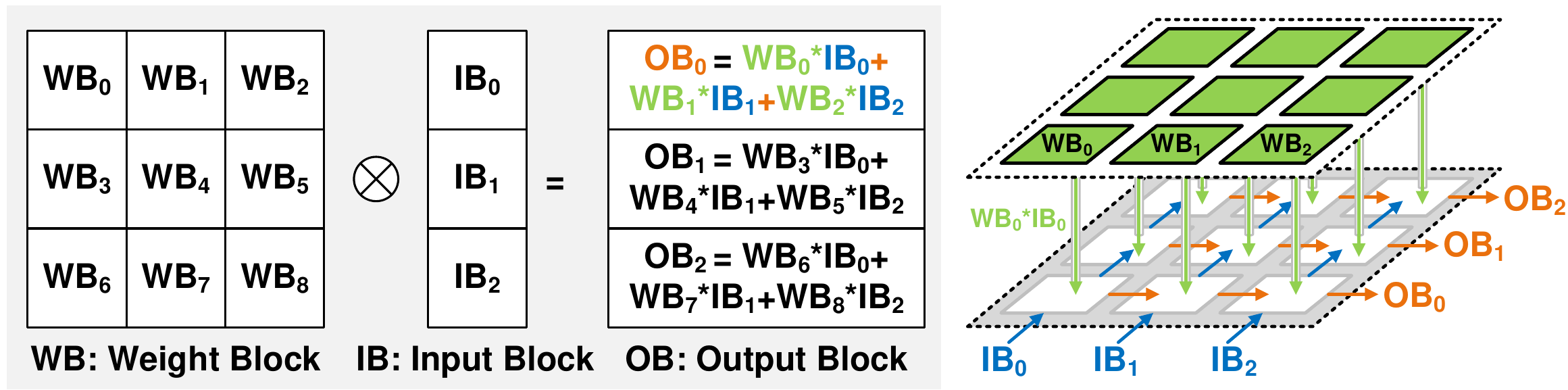}
  \caption{3D systolic dataflow and a case study of GEMV.}
    \label{fig:dataflow}
\end{figure}

Fig.~\ref{fig:dataflow} illustrates the proposed dataflow for generalized matrix-vector multiplication, which accounts for 86.53\% of operations and 82.27\% of latency in emerging models~\cite{inproceedingsHBM}. The large matrix is spatially distributed into weight blocks for multiple logic banks, and each bank processes a sub-matrix. The logic bank locally computes partial results using its PEs or accesses an ECBU. Input activations are broadcast along vertical channels (e.g., 64-bit planar links) to neighboring banks. These partial products are then propagated horizontally in a systolic manner, where intermediate results are accumulated progressively to produce the final output.

\subsection{Dataflow-aware Optimizations}
\subsubsection{Hierarchical Range-Bound Accumulation}
The horizontal datapath accumulates partial sums. A naïve implementation would require full-precision accumulation at every stage. However, early-stage partial sums occupy only a limited numerical range.

\begin{figure}[t]
  \centering
  \includegraphics[width=0.95\linewidth]{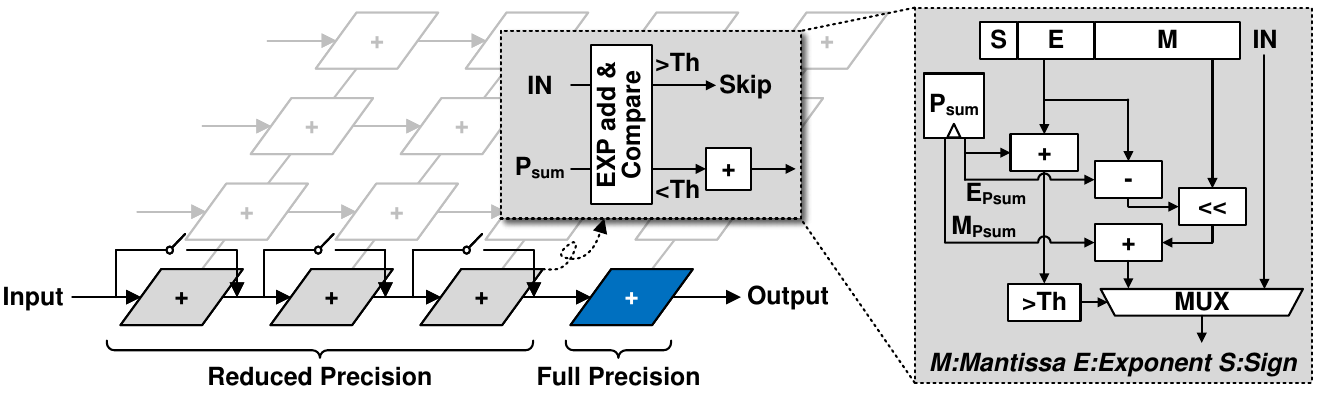}
  \caption{Mechanism of HRBA and the adder design.}
    \label{fig:adder}
\end{figure}

To address this inefficiency, we propose a Hierarchical Range-Bound Accumulation (HRBA) mechanism (Fig.~\ref{fig:adder}), which decomposes global accumulation into a hierarchy of range-limited operations. Specifically, each logic bank is equipped with a local accumulator that operates within a reduced bit-width range. To avoid accuracy degradation, partial products are first accumulated locally, and the system triggers a propagation to the neighboring bank along the horizontal path when the accumulated value exceeds the threshold range.
This design pushes high-magnitude accumulation toward later stages in the systolic chain, where a full-precision accumulator is deployed only at the rightmost bank. As a result, the majority of banks ($N-1$) can use reduced-width adders, achieving an area reduction of 8.63\% with negligible accuracy loss ($<$0.3\%). 

\subsubsection{Precision Extension of ECBA}\label{sec:fp}
We support floating-point operations by transforming computation into an equivalent fixed-point representation. Specifically, before computation, a pre-alignment unit performs an exponent comparison across $N$ parallel inputs, as presented in Fig.~\ref{fig:overall}. The maximum exponent ($E_{\text{max}}$) is identified, and each input mantissa is shifted by the corresponding offset ($E_{\text{max}} - E_i$). Once aligned, the computation proceeds identically to the integer case. The partial sums are shifted and accumulated in the 28-bit HRBA adders and re-normalized once per output. BF16 uses the same path with 8-bit mantissas.

\subsection{Elastic Bank-Role Partitioning}\label{sec:switch}
Rather than physically switching entire memory banks between compute and storage modes, DYNAMO adopts an address-space-partitioned design in which computation and storage coexist within each DRAM bank. Specifically, each ECBU exposes a boundary register in the memory controller, which dynamically designates $R\in\{64,128,256,512\}$ rows as the LUT region. DYNAMO uses two table types. For \emph{static-weight} operations (QKV/projections, FFNs, and MoE FFNs), each row stores MAC results. Since weights are static, these tables are precomputed, and the update cost is amortized over
reuse (Fig.~\ref{fig:lutsize}). For
\emph{dynamic-operand} operations (QK$^\top$ and PV), a value-independent
$1$-$8\text{b}$ table is adopted, which is identical across layers, so phase transitions incur no refresh. 

DYNAMO allocates resources at two granularities: \emph{inter-bank} elasticity assigns bank roles ($K$), while \emph{intra-bank} elasticity decides the LUT region size ($R$) within each compute bank via the boundary register. For phase $i$, $K_i$ banks serve LUT requests with $R_i \in \{64, 128, 256, 512\}$ rows each; the remaining $M_i = N_{\mathrm{total}} - K_i$ are storage-role banks. The allocation is driven by a phase profile $(T_i, B_i, S_i)$, where $T_i$ is the number of LUT operations, $B_i$ is the number of bytes accessed from the storage region, and $S_i$ is the live data footprint of the phase, including weights, activations, and the KV-cache. A compute-role bank provides $(4096 - R)$ rows of data capacity, so an allocation $(K, R)$ is feasible only if
\begin{equation}
\label{equ:capacity}
[K\,(4096-R)+ (N_{\mathrm{total}}-K)4096]\times512\,\mathrm{B}
\ge S_i.
\end{equation}
The capacity reserved for tables is thus $K R \times 512$~B. 
Meanwhile, $U_i(R)$ denotes the non-overlapped LUT construction latency. A larger $R$ reduces the refresh overhead $U_i(R)$ (Fig.~\ref{fig:lutsize}); we model the sustained throughput as $P_i^{\mathrm{bank}}(R) = P_{\mathrm{DRAM}}^{\mathrm{peak}}\bigl(1 - U_i(R)\bigr)+P_{\mathrm{logic}}$, where $P_{\mathrm{logic}}$ is the PE throughput
of the paired logic bank. With $W_i^{\mathrm{bank}}$ denoting the bandwidth, the predicted phase latency is

\begin{equation}
\label{equ:latency}
\widehat{L}_i(K, R) =
\max\!\left(
\frac{T_i}{K\, P_i^{\mathrm{bank}}(R)},\;
\frac{B_i}{(N_{\mathrm{total}} - K)\, W_i^{\mathrm{bank}}}
\right)
\end{equation}
and DYNAMO selects the feasible allocation
\begin{equation}
\label{equ:allocation}
(K_i^{*}, R_i^{*}) =
\arg\min \widehat{L}_i(K, R),
\qquad
M_i^{*} = N_{\mathrm{total}} - K_i^{*}.
\end{equation}

Allocations are applied at phase transitions: banks promoted to the compute role construct the static-weight tables, while dynamic-operand tables are never rebuilt. Because the OI also drifts within a phase, a lightweight controller then trims $K$. Every bank group maintains two 16-bit counters that measure the compute-stall ratio $\rho_c$ and the memory-stall ratio $\rho_m$. Each epoch reassigns up to $\Delta K = 64$ banks toward the measured bottleneck when $|\rho_c - \rho_m| > \epsilon$, with $\epsilon$ providing hysteresis. The counters are reduced through the existing mesh every 4,096 logic cycles ($4.1~\mu$s at 1~GHz).

\subsection{Execution Model}\label{sec:execmodel}
For every GEMM/GEMV operator (QKV/output projections, FFN and expert FFNs, QK$^\top$, PV), the weight matrix is tiled over logic banks as in the 3D systolic dataflow (Sec.~\ref{sec:scalable}); a tile is executed by the LUT path if its bank is in compute role and by the MAC array otherwise, with identical dataflow and accumulation. Non-GEMM operators run on the CGRA tensors and overlap with GEMM execution. The host runtime is involved only at phase boundaries: it submits the phase profile $(T_i, B_i, S_i)$, and DYNAMO's global controller selects $(K_i^*, R_i^*)$ with Eq.~(\ref{equ:allocation}) and programs the role mask. In prefill, all four projections and the FFN use static-weight tables and QK$^\top$/PV use the dynamic-operand tables, with $K^*$=8,192 banks in compute role at $R^*$=512 rows; the allocator hands 45--54\% of the phase's operations to lookups and the rest to the MAC array, and both engines run at 96--100\% utilization while 99--100\% of the bank access slots are busy with lookups plus weight/KV traffic. In decode, the same operators are executed by the MAC array from streamed weights, $K^*$=0, and all 8,192 banks serve storage traffic at 94\% bandwidth utilization, with the MAC array at 39--90\% utilization, set by the operational intensity of the phase as on any accelerator. Averaged over a 2K-prompt/256-token run, lookups execute 40--48\% of all operations. Moving operations to the LUT path does not idle the fixed compute: the MAC array is sized at the ridge point of the memory-bound phase, runs at full utilization in every compute-bound phase, and in decode is limited only by the phase's operational intensity.

\section{Methodology}\label{sec:method}
We evaluate the performance of DYNAMO using Ramulator 2~\cite{ramulator2-cal24} with trace generation. Memory traces are generated from each model's architecture, which are then
mapped onto DYNAMO's banks following the allocation policy in Sec.~\ref{sec:switch}. The DRAM subsystem is modeled in Ramulator 2 using a vendor-provided behavioral model of the 3D DRAM, including bank organization, timing constraints, and RC characteristics of the copper pillar interface. Cell-array timings (e.g., tRCD~16~ns, tRAS~34~ns, tRP~12~ns, and tRFC~46~ns) remain unchanged relative to conventional DRAM. Data-path and interface parameters reflect the hybrid bonding integration, yielding 1.7~ns tCL and 0.3~pJ/b interface energy. For the logic die, the PE array, on-chip buffer, LUT datapaths, and NoC are implemented in Verilog and synthesized in 22~nm ULV 1P10M CMOS technology to extract timing, area, and power consumption. To ensure synchronized interaction between the two dies, the logic die issues
memory requests that the interface forwards to Ramulator~2, which returns latency and energy. 
\begin{table}[t]
  \centering
  \scriptsize
  \setlength{\tabcolsep}{2pt} % 稍微调小列间距
  \caption{Workloads (parameters in billions).}
  \label{tab:workloads}
  \revc{\begin{tabular}{llccccc}
    \hline
    \rowcolor{gray!15} Model & Type & L / $d$ & Heads (KV) & Exp. (act.) & Params (act.) & KV \\
    \hline
    LLaMA-3.2-1B & dense LLM & 16 / 2048 & 32 (8) & -- & 1.24 & 32\,KB \\
    OPT-1.3B & dense LLM & 24 / 2048 & 32 (32) & -- & 1.3 & 192\,KB \\
    BLOOM-1.7B & dense LLM & 24 / 2048 & 16 (16) & -- & 1.7 & 192\,KB \\
    OLMoE-1B-7B & MoE LLM & 16 / 2048 & 16 (16) & 64 (8) & 6.9 (1.3) & 128\,KB \\
    Phi-tiny-MoE & MoE LLM & 32 / 2560 & 20 (4) & 16 (2) & 3.8 (1.1) & 64\,KB \\
    ViT-B/16, SigLIP-B/16 & vision enc. & 12 / 768 & 12 & -- & 0.09 & -- \\
    DiT-XL/2 & diffusion & 28 / 1152 & 16 & -- & 0.68 & -- \\
    SD v1.5 (U-Net) & diffusion & -- & -- & -- & 0.86 & -- \\
    VAR & AR image & -- & -- & -- & 2.3 & -- \\
    \hline
    \multicolumn{7}{p{0.96\columnwidth}}{\scriptsize\textbf{Settings:} FP16 unless noted; LLMs 2K--16K context, batch 1--16, 256/1,024 output tokens; ViT/SigLIP 224$^2$; DiT/SD/VAR 512$^2$, 50 steps; datasets Wikitext-2, ImageNet-1K, Flowers-102.} \\
  \end{tabular}}
\end{table}

\textbf{DRAM Die Organization:}
DYNAMO includes two DRAM dies. Each DRAM die is 8~GB and is divided into 4,096 memory banks. Each bank has 2~MB capacity and is organized
as a 4,096$\times$4,096 array. Each bank has a private 64-bit data interface for access.

\textbf{Logic Die Organization:}
The logic bank integrates parallel PE arrays and the coarse-grained reconfigurable architecture (CGRA). The PE array supports INT8/FP16/BF16. The area budget accommodates 16 parallel multiply-and-accumulate units. The PE density reaches 0.86~TOPS/mm$^2$ for INT8 and 0.19~TFLOPS/mm$^2$ for FP16. Sixteen logic banks form one bank group and are interconnected by 64-bit hardwired links. The DRAM die is partitioned into multiple chips by scribe lines (width = 560~$\mu$m), and the corresponding regions on the logic die are reserved for NoC between bank groups. This interconnection utilizes a 1024-bit mesh link per direction. 

\textbf{Baseline Implementation:} We compare DYNAMO against a set of representative baselines. For the digital baseline, we
deploy an NVIDIA H100 GPU paired with an Intel Xeon Platinum
CPU~\cite{choquette2023nvidia}. For the PIM baseline, we implement an AiM-style design using Ramulator 2~\cite{9731711}. Each AiM chip provides 1~GB of memory capacity and 8~TB/s of internal bandwidth. To ensure a fair comparison, we scale the system to 16 AiM chips, matching the overall memory capacity of DYNAMO. For the heterogeneous baseline, we adopt AttAcc~\cite{10.1145/3620665.3640422}. The design is configured with a 16~GB~HBM3 stack (5.2~Gbps/pin) and an 8~GB PIM module providing 1.5125~TB/s internal bandwidth. Finally, we include two 3D accelerators for comparison. H$^2$-LLM employs coarse-grained DRAM partitioning with 256~MB per bank~\cite{10.1145/3695053.3731008}, while 3D-PATH adopts a finer granularity of 2~MB per bank~\cite{yue20253d}. \rev{One baseline is added to isolate the source of DYNAMO's gains. \emph{3D-Dense} is a conventional accelerator on exactly the same hybrid-bonded DRAM and logic-die budget: it removes the LUT-specific logic and spends that area on additional MAC units at the same density (1.36$\times$ the MAC count).}

\textbf{DYNAMO Ablation:} To quantify the contribution of each proposed optimization, we perform a series of ablation experiments. \emph{DYNAMO-Init} serves as the baseline hybrid bonding integration design, where the 3D-stacked DRAM operates purely in storage mode without LUT-based computation. \emph{DYNAMO-fLUT} uses a fixed 256-row LUT region. \emph{DYNAMO-eLUT} supports an elastic LUT region. \emph{DYNAMO-LUTOpt} further incorporates data-centric optimizations, including SLC, CLC, and ERPE. Finally, \emph{DYNAMO-ALL} additionally integrates 3D dataflow-aware optimizations, including HRBA. \rev{To separate the three LUT optimizations we also evaluate SLC alone and SLC+CLC (Sec.~\ref{sec:ablation}).}

\textbf{Benchmarks and Datasets:} 
We evaluate diverse datasets, as detailed in Table~\ref{tab:workloads}. To characterize the workloads
(Fig.~\ref{fig:oi}), models are implemented in PyTorch with the HuggingFace Transformers/Diffusers libraries~\cite{Paszke2017AutomaticDI,jain2022hugging}, and per-operator FLOPs and DRAM traffic are profiled on the H100 using Nsight Compute. For language workloads, we use Wikitext-2 with sequence lengths of 2K--16K and batch sizes of 1--16~\cite{merity2016pointer}, and for visual workloads, we use ImageNet-1K~\cite{5206848} and Oxford Flowers-102~\cite{Nilsback08} at 224$\times$224 resolution for
ViT/SigLIP, while DiT, SD, and VAR generate 512$\times$512 images with 50 denoising/sampling steps at default configurations. 

\section{Evaluation}

\subsection{Overall Performance}
\subsubsection{Throughput}
\begin{figure*}[t]
  \centering
  \includegraphics[width=\linewidth]{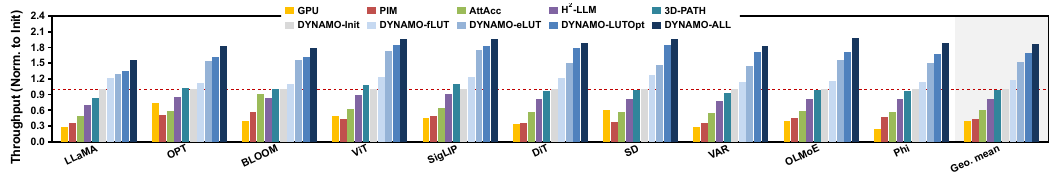}
  \caption{Throughput of different designs across the evaluated benchmarks, normalized to DYNAMO-Init.}
    \label{fig:throughput}
\end{figure*}

Fig.~\ref{fig:throughput} presents the throughput performance. DYNAMO-Init delivers substantial gains over prior systems: 1.53--4.61$\times$ over the GPU, 1.94--3.44$\times$ over AiM PIM, and 1.87--2.48$\times$ over AttAcc, owing to the high bandwidth provided by hybrid bonding. Relative to H$^2$-LLM and 3D-PATH, DYNAMO-fLUT improves throughput by an average of 1.43$\times$ and 1.19$\times$, respectively. The improvement stems from two reasons. First, the fine-grained 2~MB bank exposes 128$\times$ more compute-bandwidth units than the 256~MB banks of H$^2$-LLM. Second, our address-space-partitioned ECBU design avoids 3D-PATH's rigid compute hierarchy. DYNAMO-eLUT incorporates elastic LUT-based execution. This results in a 1.06--1.42$\times$ improvement over DYNAMO-fLUT, with particularly strong gains on compute-intensive workloads such as VAR. DYNAMO-LUTOpt further improves effective throughput by reducing redundant accesses and increasing bit-level parallelism. This yields a 1.03--1.26$\times$ gain over DYNAMO-eLUT, with larger gains on sparse or structured workloads, such as DiT and SD. Finally, DYNAMO-ALL combines all optimizations and improves throughput by 1.28--1.69$\times$ over DYNAMO-fLUT. On the GPU and on AttAcc, decode is 73--90\% and 68--86\% of an LLM/MoE request; DYNAMO-Init removes most of it with bandwidth and is then left with a prefill that is longer than the GPU's (0.14--0.37 vs.\ 0.10--0.27); the LUT path cuts that prefill by 2.0--2.4$\times$, which is the ECBA gain. 

\subsubsection{Energy Efficiency} 
\begin{figure*}[t]
  \centering
  \includegraphics[width=\linewidth]{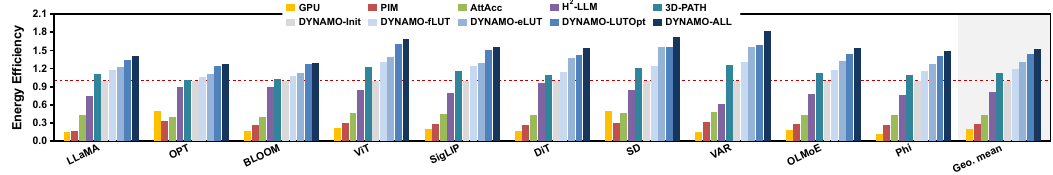}
  \caption{Energy efficiency of different designs across the evaluated benchmarks, normalized to DYNAMO-Init.}
    \label{fig:energy}
\end{figure*}

Fig.~\ref{fig:energy} presents the energy efficiency. DYNAMO-Init provides energy benefits over conventional architectures due to the lower energy cost of memory access, enabled by short Cu-pillar interconnects and the elimination of complex high-speed PHY. Specifically, hybrid bonding achieves 0.3\,pJ/b, compared to 1.5\,pJ/b in HBM-based TSV interfaces. As a result, DYNAMO-Init improves energy efficiency by $4.41\times$, $3.71\times$, and $2.30\times$ over GPU, DDR-based PIM, and HBM-based heterogeneous designs, respectively. DYNAMO-LUTOpt further improves energy efficiency by reducing redundant LUT accesses. ViT and SigLIP achieve energy efficiency improvements of 13.8\% and 17.0\%, respectively. Compute-intensive workloads benefit more from the LUT compression and increased bit-level parallelism. DYNAMO-LUTOpt achieves up to 27.1\% and 25.0\% improvements on DiT and SD, respectively, compared with DYNAMO-fLUT. Overall, DYNAMO-ALL delivers a 1.28$\times$ improvement over DYNAMO-fLUT, 1.35--1.84$\times$ over prior 3D designs, 3.48$\times$ over AttAcc, and 5.40$\times$ over PIM. 

\subsubsection{Sensitivity to Batch Size and Context Length}
We evaluate the elastic benefits as the workload's operational intensity drifts at runtime, sweeping batch size (1--16) and context length (2K--16K) or input resolution (256--1024). The throughput improvement of DYNAMO-ALL over DYNAMO-Init isolates the benefit of ECBA from 3D integration. The gain grows with batch size, from $1.58\times$ (batch 1) to $1.69\times$ (batch 16) on average: batching amortizes LUT accesses of static-weight tables. The gain decreases at longer context lengths ($1.53\times$, $1.50\times$, and $1.49\times$ at 4K, 8K, and 16K, respectively): as the KV-cache grows, attention becomes bandwidth-dominated and more banks retain the storage role. 

%\subsubsection{Power Breakdown}

%Fig.~\ref{fig:breakdown2} shows the power breakdown of the logic die, in which the PE array consumes 50.5\% of total power. Within the PE array, the MAC units contribute 45.2\% of the power, while HRBA and the controller account for 28.3\%. The remaining power is attributed to the CGRA (14.7\%) and the register file (9.8\%).

\subsubsection{Bank and Bandwidth Utilization}
\begin{figure}[t]
  \centering
  \includegraphics[width=\linewidth]{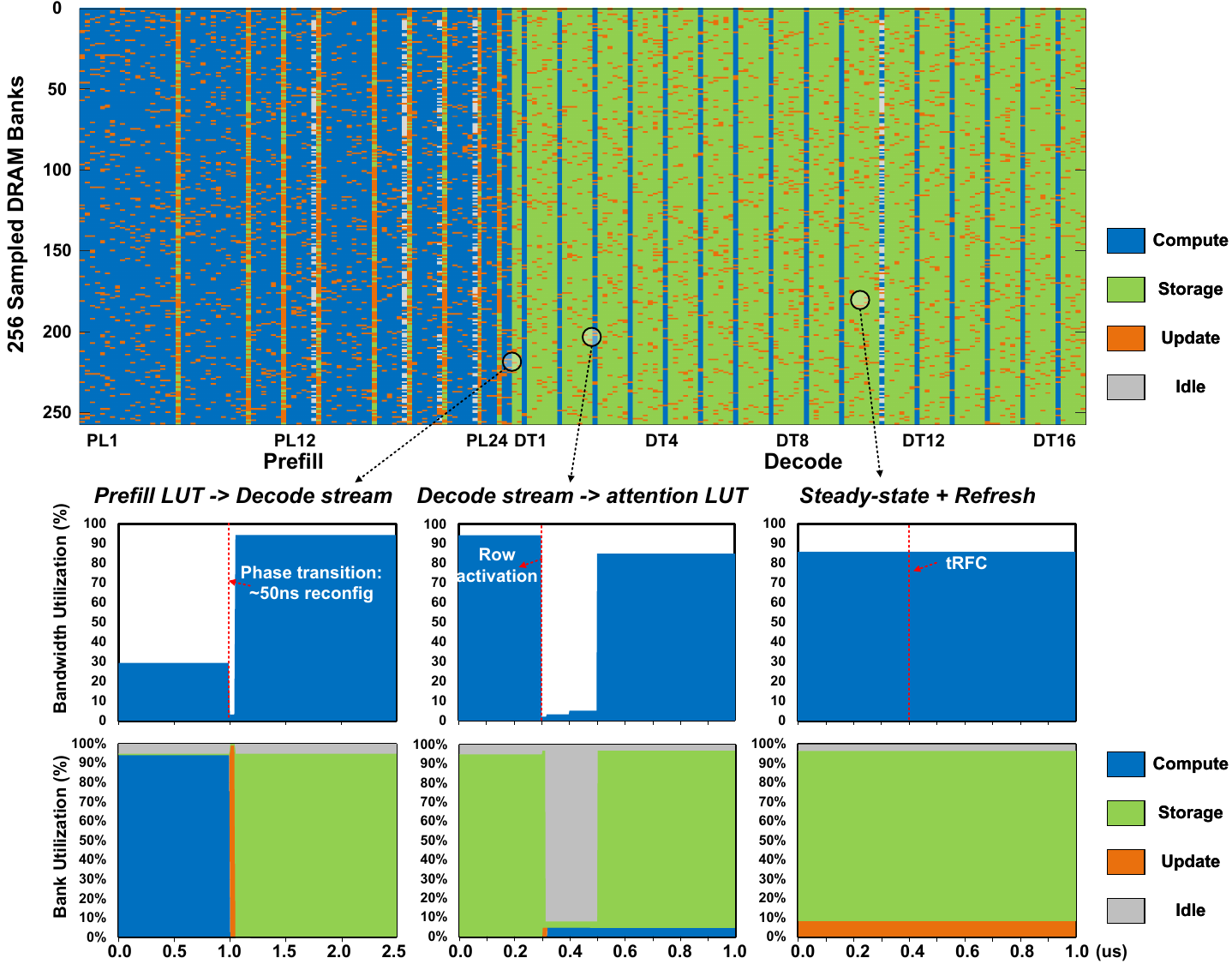}
  \caption{DRAM bank roles and bandwidth utilization.}
    \label{fig:distribution}
\end{figure}

Fig.~\ref{fig:distribution} visualizes DYNAMO's elastic execution across an OPT-1.3B run. The top panel tracks the operating roles of 256 sampled banks, and the transition from compute-dominated prefill to storage-dominated decode shows the same physical banks being repurposed across phases. The update and idle cells reflect LUT construction. The lower windows present representative intervals. At the \emph{prefill$\rightarrow$decode transition}, bandwidth utilization increases from 28.7\% to 94.1\% (streaming) across a $\sim$50~ns reconfiguration. At the \emph{decode stream$\rightarrow$attention LUT} boundary, a single row activation precedes a LUT-attention phase, amortizing the activation overhead. In \emph{steady state}, refresh modestly degrades streaming bandwidth, while bank utilization remains between 75.2\% and 98.9\%.
The 2K-token prefill completes in 0.1~s (TTFT), and steady-state decode sustains a TPOT of 0.45~ms; the 94.1\% streaming utilization delivers 15.1~TB/s bandwidth.

\subsubsection{Accuracy}
DYNAMO affects accuracy through exponent
pre-alignment and the reduced 28-bit HRBA accumulator. 
Using the complete DYNAMO-ALL pipeline, we evaluate accuracy against an FP16 reference. Across the 
workloads, the degradation is bounded by a 0.21
absolute perplexity increase, a 0.29\%
top-1 accuracy loss, and a 0.38 FID increase. This is because of the narrow intra-group activation range, which makes few mantissa bits discarded
during alignment. SD exhibits the
largest degradation because errors accumulate across
repeated U-Net denoising steps. For accuracy-sensitive layers,
reducing the alignment-group size from $N=9$ to $N=4$ lowers the FID from 0.38 to 0.10 at a 4.8\% throughput cost.

\subsection{\texorpdfstring{\rev{Isolating ECBA from 3D Bandwidth}}{Isolating ECBA from 3D Bandwidth}}\label{sec:dense}
\begin{figure*}[t]
  \centering
  \includegraphics[width=\linewidth]{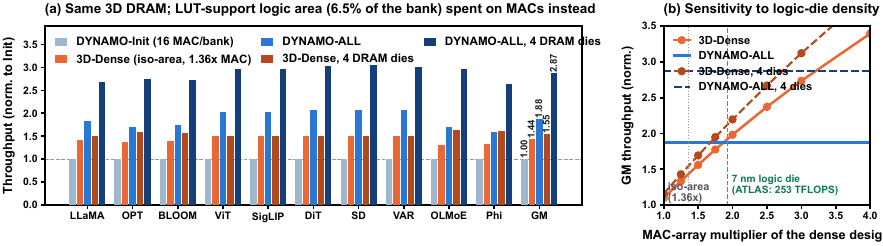}
  \caption{\rev{(a) Throughput of 3D-Dense and DYNAMO-ALL. (b) Throughput versus the MAC-array size of the dense design.}}
    \label{fig:dense}
\end{figure*}

\revc{Following the methodology of earlier works~\cite{hypim-micro26,elmoe3d}, we isolate the LUT conversion from the hybrid-bonded bandwidth.} Fig.~\ref{fig:dense}(a) compares DYNAMO-Init, 3D-Dense, and DYNAMO-ALL. Spending the LUT-support area on MAC units raises throughput by 1.32--1.51$\times$ over DYNAMO-Init (1.51$\times$ in compute-bound phases), whereas converting bandwidth into compute raises it by \revd{1.59--2.08$\times$}; DYNAMO-ALL outperforms 3D-Dense by \revd{1.20--1.38$\times$. As Fig.~\ref{fig:dense}(b) shows, with the DRAM fixed, 3D-Dense needs a 1.9$\times$ larger MAC array to match DYNAMO-ALL, because the LUT path scales with the number of banks and layers (\revd{2.6--3.1$\times$} over DYNAMO-Init with four DRAM dies) while the MAC array is pinned to the logic-die area.}
\begin{takeaway}{Takeaway 1}
\revc{Lookups are compute that scales with the memory stack; MAC units are compute that scales with the logic node.}
\end{takeaway}

\subsection{\texorpdfstring{\rev{Capacity Overhead}}{Capacity Overhead}}\label{sec:capacity}
\begin{figure}[t]
  \centering
  \includegraphics[width=\linewidth]{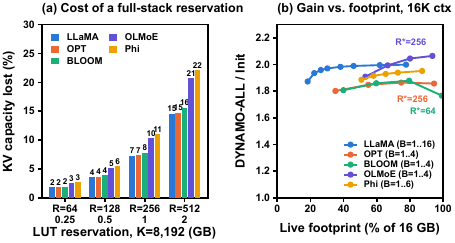}
  \caption{(a) KV-cache cost of the LUT reservation. (b) DYNAMO-ALL over DYNAMO-Init versus the live footprint.}
    \label{fig:capacity}
\end{figure}

The tables occupy $K R\times512$~B. Fig.~\ref{fig:capacity}(a) shows the reservation into KV-cache capacity: at $R$=512 the maximum batch at a given context shrinks by 15--16\% for the three dense 1--2B models and by 21--22\% for the two MoE models, whose 6.4--7.0~GB of weights leave less room, and by 7--11\% at $R$=256 and 2--3\% at $R$=64. Fig.~\ref{fig:capacity}(b) sweeps the live footprint to 99\% of the capacity by growing the batch at a 16K context: the allocator reduces $R$ to 256 rows once the footprint exceeds 94--95\% (OLMoE, OPT) and to 64 rows at 99\% (BLOOM), and the gain over DYNAMO-Init stays between 1.8$\times$ and 2.1$\times$ up to the last feasible batch of every model.

\subsection{\texorpdfstring{\rev{Online Serving Dynamics}}{Online Serving Dynamics}}\label{sec:serving}
\begin{figure}[t]
  \centering
  \includegraphics[width=\linewidth]{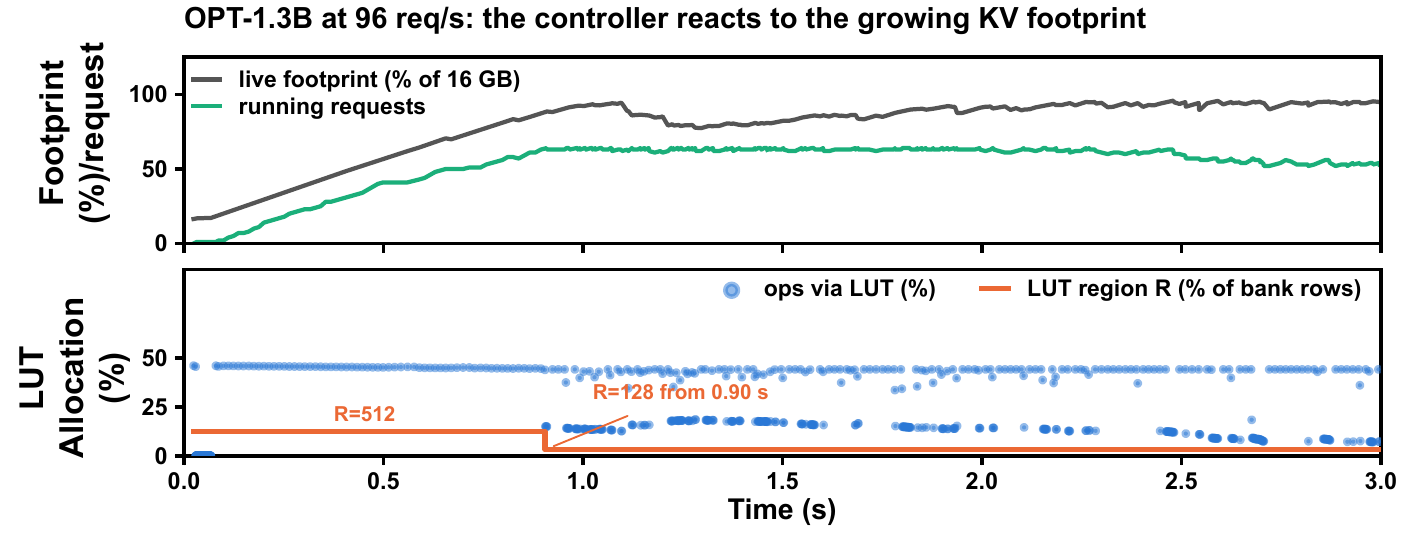}
  \caption{The controller's reaction to the KV footprint.}
    \label{fig:serving}
\end{figure}

For the three models whose KV cache fills the stack at high load: OPT-1.3B and BLOOM-1.7B (192~KB/token) and OLMoE-1B-7B (128~KB/token next to 6.4~GB of weights), DYNAMO sustains 13.9K, 10.6K, and 17.0K~tokens/s, 1.82--2.01$\times$ DYNAMO-Init. The elastic controller instead shrinks $R$ from 512 to 128 rows about 0.9~s into the run (Fig.~\ref{fig:serving}) and keeps the tables resident: it reconfigures 0.07--0.47 times per second, and table construction plus relocation consume 0.0005--0.0026\% of the bank access slots at the highest loads. \revd{For LLaMA-3.2-1B (32~KB/token) and Phi-tiny-MoE (64~KB/token), capacity is never binding at these loads and the elastic design achieves 16.5K~tokens/s, 1.98$\times$ DYNAMO-Init.} The 4.1-$\mu$s control epoch is two orders of magnitude shorter than the 0.2--4~ms iterations.
\begin{takeaway}{Takeaway 2}
\revc{Elasticity is cheap because the expensive event (rebuilding a table) is rare: a controller spends \textless0.01\% of accesses on elasticity.}
\end{takeaway}

\subsection{Design Space Exploration}
\subsubsection{Ablation of SLC, CLC, and ERPE}\label{sec:ablation}
\begin{figure}[t]
  \centering
  \includegraphics[width=\linewidth]{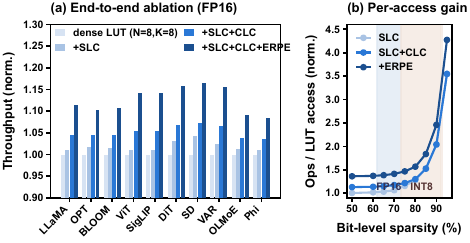}
  \caption{\rev{(a) Incremental contribution of SLC, CLC, and ERPE (FP16). (b) Per-access gain versus bit-level sparsity.}}
    \label{fig:ablation}
\end{figure}

Fig.~\ref{fig:ablation}(a) presents three LUT optimizations. SLC alone contributes 1--4.5\%: at 62--73\% sparsity the optimal configuration is already $(N,K)=(9,4)$, so most of SLC's benefit is the larger table that CLC makes affordable; SLC+CLC reach 3.5--7.5\%, and ERPE adds another 5--9\% by removing 17\% of the column accesses, for 8--17\% end to end (DYNAMO-LUTOpt). Fig.~\ref{fig:ablation}(b) shows the per-access gain as a function of sparsity: the mechanisms matter most for INT8 execution, whose post-scaling sparsity of 70--92\% raises the optimum to $(11,3)$ and $(22,2)$ and the per-access throughput by 1.6--2.5$\times$ (4.3$\times$ at 95\%).

\subsubsection{LUT Region Sizing}\label{sec:lutsize}
\begin{figure}[t]
  \centering
  \includegraphics[width=\linewidth]{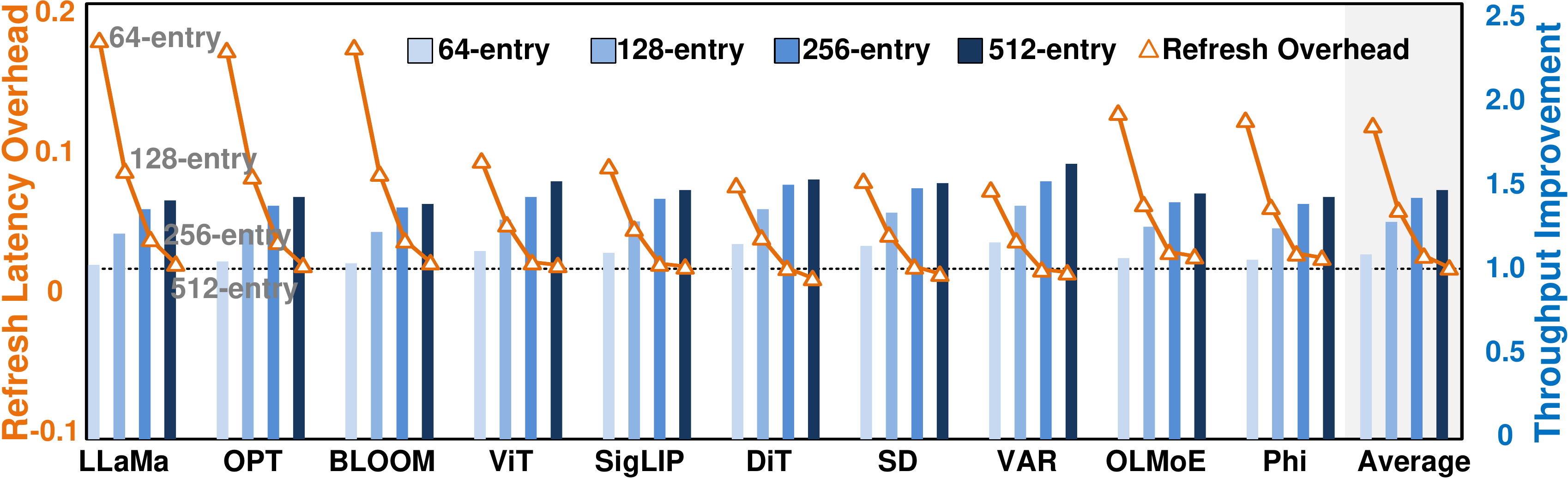}
  \caption{Throughput and overhead for different LUT sizes.}
    \label{fig:lutsize}
\end{figure}

Fig.~\ref{fig:lutsize} evaluates the per-bank LUT region size $R$ from 64 to 512 rows, exposing the trade-off between table reuse and data-capacity overhead. The sweep also derives the phase-specific update cost $U_i(R)$ used by the allocator in Eq.~(\ref{equ:latency}). With $R=64$, frequent table eviction and reconstruction increase refresh-visible overhead to 11.63\%. Increasing $R$ to 128 and 256 rows reduces this overhead to 5.81\% and 2.65\%, respectively, while improving throughput from 1.06$\times$ to 1.38$\times$. $R=512$ reduces overhead by a further 0.82\% and reaches 1.43$\times$ throughput.

\subsubsection{HRBA Design}
\begin{figure}[t]
  \centering
  \includegraphics[width=\linewidth]{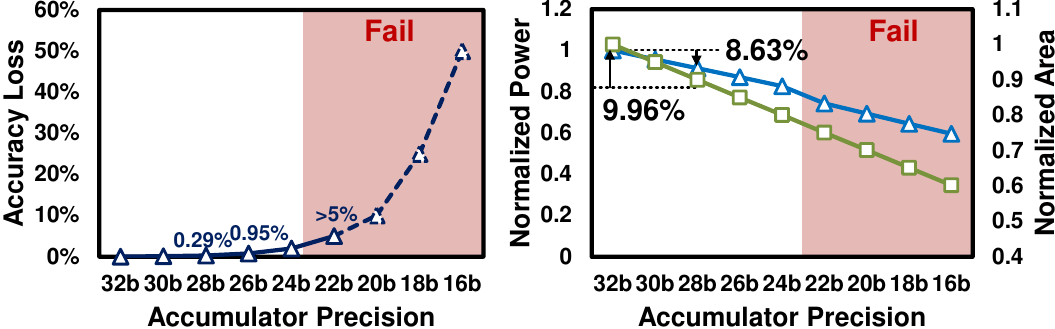}
  \caption{Accuracy, power, and area of accumulator designs.}
    \label{fig:hrba}
\end{figure}

 As illustrated in Fig.~\ref{fig:hrba}, accuracy is sensitive to reduced precision. Configurations using 22 bits or fewer exhibit more than 5\% accuracy degradation due to cumulative truncation. To ensure numerical stability, this work adopts a 28-bit adder, which achieves only 0.29\% accuracy loss. Correspondingly, HRBA achieves an 8.63\% reduction in normalized area and a 9.96\% reduction in power consumption compared to a 32-bit accumulator. 

\subsubsection{ERPE Buffer Design}
\begin{figure}[t]
  \centering
  \includegraphics[width=\linewidth]{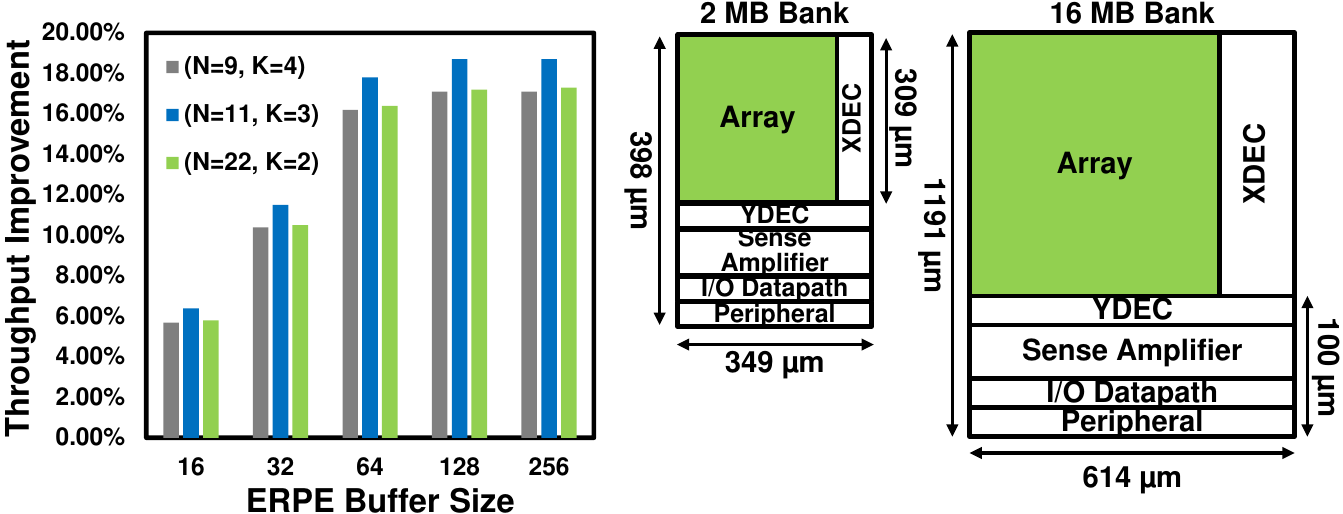}
  \caption{Throughput for different ERPE sizes and floorplans of DRAM banks.}
    \label{fig:trebank}
\end{figure}

As Fig.~\ref{fig:trebank} shows, a small  ERPE buffer (16--32 entries) is insufficient to capture recurring access patterns; expanding the buffer to 64 entries improves reuse, capturing 16.5--18.2\% of redundant accesses. Increasing the buffer size to 128 or 256 entries allows the buffer to cover nearly the entire active pattern set. However, the additional improvement is less than 1\%, while incurring a 2--4$\times$ increase in area. Therefore, a 64-entry ERPE provides the best trade-off between performance and cost.

\subsubsection{DRAM Granularity Design}
Fig.~\ref{fig:trebank} (right) illustrates the layout of a bank. Each 2~MB bank is organized as a 4,096$\times$4,096 array, with peripheral circuits such as row/column decoders (XDEC/YDEC), and sense amplifiers. The bank occupies $0.139$\,mm$^2$, where 77.3\% of the area is dedicated to the array and the remaining 22.7\% to peripheral circuitry. As bank capacity scales to 16~MB ($0.731$\,mm$^2$), area efficiency improves by 12.8\%, but this also introduces higher latency. Furthermore, bank parallelism decreases by 8$\times$. Even finer granularity requires denser memory controllers, making NoC wiring eventually infeasible. Overall, a 2~MB bank enables fine-grained ECBA and the practical implementation of NoC hardware. The memory controller incurs an 11.8\% area overhead.

\section{Related Work}\label{sec:related}
\textbf{3D-Stacked Memory Systems:} Early 3D-integration studies stack memory on logic, or split logic across dies, to shorten wires and bring memory closer to processors~\cite{diestacking-micro06,xie3d-jetc06,picoserver-asplos06,nim-isca06,lohxie-ieeemicro07,loh3d-isca08,sram3d-tc09,madan-hpca09,tsvbw-hpca10,photonic3d-isca11,emma3d-hpca14}. Die-stacked DRAM is organized as a cache or as part of main memory~\cite{loh-micro09,dong-sc10,lohhill-micro11,alloycache-micro12,mostlyclean-micro12,footprintcache-isca13,gpu3dmem-taco13,unisoncache-micro14,cameo-micro14,pom-micro14,bear-isca15,tagless-isca15,hma-hpca15,swdiestack-pact15,haag-ics15,exascale-ieeemicro15,batman-memsys17,ehp-hpca17,stackeddram-ics18}, and its bandwidth, refresh, reliability, power delivery, and thermal behavior have been studied extensively~\cite{thermal3d-dac06,thermalherding-hpca07,smartrefresh-micro07,cacti3dd-date12,mcn-pact13,pdn3d-micro13,resilientdram-isca13,citadel-micro14,smla-taco16,fgdram-micro17,memcubes-isca17,xylem-micro17,hmcchar-iiswc17,hmcnoc-ispass18,dataconvection-pomacs22}. TSV-based stacks are commercialized as HMC and HBM~\cite{tsvddr3-jssc10,hmc-vlsit12,hbm-isscc14,hbm2-jssc17,hbm-imw17}, and stacked processors have been demonstrated in silicon~\cite{3dmaps-isscc12,centip3de-isscc12,foveros-iedm19,lakefield-isscc20,wow12nm-iedm20,9731673}.

\textbf{3D-Stacked PIM:} The logic layer of a memory stack makes processing-in-memory (PIM) practical~\cite{ndpworkshop-ieeemicro14,pimworkload-ibmjrd19,nmcsurvey-micpro19}. Early designs such as TOP-PIM and the Active Memory Cube target HPC and big-data workloads~\cite{spgemm3d-hpec13,lim3d-3dic13,toppim-hpdc14,ndc-ispass14,ndcmr-ieeemicro14,amc-ibmjrd15,amcopt-cf15}. Tesseract~\cite{tesseract-isca15} places a core under each DRAM vault for graph processing and is followed by a line of HMC-based graph accelerators~\cite{hmc2-memsys15,graphpim-hpca17,graphp-hpca18,coolpim-ipdps18,graphq-micro19,graphh-tcad19}. Other designs accelerate analytics, databases, and pointer-intensive or scientific kernels~\cite{ndp-pact15,dramreorg-isca15,hrl-hpca16,impica-iccd16,linkedlist-pact16,nmpspec-date16,mondrian-isca17,hipe-date18,pim3dds-date18,grimfilter-bmc18,charon-micro19,nero-fpl20,natsa-iccd20,9407163,polynesia-icde22,sparsepim-ics25}, GPU, vector, and consumer workloads~\cite{hmcvec-memsys15,tom-isca16,gpupim-pact16,nmpprefetch-ics16,hive-date16,rvu-date17,pimgraphics-hpca17,gpundp-sc17,googleworkloads-asplos18,gpupim-ics20,mpu-taco23}, or integrate logic with individual DRAM dies and banks~\cite{7056040,drama-cal15,9138985,fulcrum-hpca20,10.1145/3470496.3527402,3dlpim-tetc24}. System support covers offloading, coherence, synchronization, address translation, scheduling, and inter-stack communication~\cite{pei-isca15,smc-arcs16,cairo-taco17,lazypim-cal17,smcnet-tvlsi17,dipta-pact17,conda-isca19,activerouting-hpca19,syncron-hpca21,abndp-asplos23}, complemented by design-space and workload studies~\cite{pimdse-jsa17,pimdse3d-cf18,napel-dac19,damov-access21}.

\textbf{3D-Stacked ML/AI Accelerators:} Neurocube~\cite{neurocube-isca16} and TETRIS~\cite{10.1145/3037697.3037702} embed neural engines in the logic die of an HMC-style stack. Related designs target training, recommendation, and edge inference~\cite{bssync-pact15,xnorpop-islped17,nimhmc-arc17,neurostream-tpds18,deeptrain-tcad18,pimtrain-micro18,ntx-tc19,neuralhmc-aspdac19,parana-tpds19,bihiwe-pact20,dlux-tcad21,space-isca21,mensa-pact21,nicepim-tcad24,glint-aspdac24,qeihan-jsa25}. HBM-based PIM has reached silicon~\cite{fimdram-isscc21,9499894,9567191,aquabolt-ieeemicro22,pimhbm-fpga22,inproceedingsHBM}, and PIM-enabled memory is widely studied for LLM inference~\cite{10.1145/3620665.3640422,10.1145/3620666.3651380,10764531,10946299,10.1145/3676641.3716009}.

\textbf{Memory-on-Logic and Monolithic 3D:} Memory-on-logic 3D ICs stack SRAM, eDRAM, or CIM tiers on DNN and Transformer accelerators~\cite{quest-isscc18,maestro-asap19,dnn3dic-isqed21,crossring-jetcas21,polyomino-tcasi23,murali-tvlsi23,tensorcore-hipc23,h3datten-tvlsi23,h3dtransformer-todaes24,h3dfact-date24,hetrax-islped24,atleus-tcad25,dnnxplorer3d-tvlsi25}. Monolithic 3D integration, pioneered by N3XT, provides even denser inter-tier vias for logic and memory~\cite{n3xt-computer15,shulaker-nature17,hdcnt-isscc18,liquidsilicon-asplos18,n3xt-pieee19,m3dproc-isca19,m3dstow-dac19,m3dtft-date20,m3darm-tvlsi21,ultradense3d-date23,revamp3d-taco26} and for CIM and DNN accelerators~\cite{m3dsram-islped18,m3dcim-iedm20,m3dimc-tvlsi21,m3dtemp-aspdac21,marvel-date21,m3dthermal-jxcdc21,mocca-glsvlsi22,treadm3d-tcad23,capless3d-aicas24,heirs-dac24,m3drram-igsc24,stratum-micro25,chime-arxiv26,m3dflow-arxiv26}. 3D NAND and 3D ReRAM arrays also serve as in-situ compute substrates~\cite{radar-dac18,nand3d-iedm19,nand3dvmm-tvlsi19,rfacc-ics19,ragra-date19,memristor3d-natelec20,reg3d-jetc20,nand3d-edl21,nand3dcim-dac21,acortex3d-nce21,accured-tcad21,regraphx-date21,fpim3d-micro22,flashcosmos-micro22,rram3d-natelec22,nasic-arxiv26}.

\textbf{Hybrid-Bonding Accelerators:} Hybrid bonding replaces TSVs and microbumps with fine-pitch Cu--Cu pillars~\cite{9372039,9731565,sedram-vlsi23,uam3d-tvlsi25}. Recent accelerators exploit it, mostly by bonding DRAM onto logic, for recommendation, vision, and LLM workloads~\cite{9731694,10609595,10.1145/3695053.3731008,yue20253d,hbllm-dac25,h2eal-iccad25,accelstack-iccad25,tasa2025,lamosys35d,1l2d-ieice26,flow3d-date26,hiband-dac26,resac3d-dac26,p2d1l-isscc26,hybridspec-isca26,raptor-isca26,compair-isca26,atlas-micro26,helios-micro26,voxel-micro26,deepstack-micro26,symphony-micro26,tessa-micro26,crossspec-micro26,elmoe3d,hdamoe-arxiv26,tristackpim-arxiv26,rethinking3dnmp-arxiv26,tiledram-arxiv26}. These designs demonstrate the bandwidth benefit of 3D integration, but they fix the roles of memory and logic at design time. In contrast, DYNAMO turns each DRAM bank into an elastic compute-bandwidth unit (ECBU) that is re-partitioned between storage and LUT-based computation at runtime, following the operational intensity of each phase of the workload.

\section{Conclusion}
This work presents DYNAMO, a hybrid bonding-enabled elastic compute-bandwidth architecture that dynamically adapts to the diverse characteristics of emerging AI workloads. We first identify the fundamental limitations of heterogeneous architectures, including excessive inter-device data movement and poor adaptability to varying operational intensities. DYNAMO addresses these
limitations by unifying computation and memory within a hybrid-bonded DRAM system and enabling fine-grained
elasticity through LUT-based processing. Through evaluation across AI workloads, DYNAMO delivers 1.9--2.3$\times$ throughput improvement over hybrid bonding architectures, and 3.1$\times$ over prior heterogeneous architectures.

\balance
\bibliographystyle{ACM-Reference-Format}
\bibliography{refs}


\begin{thebibliography}{375}

%%% except for \shownote{} and \showURL{}.  The latter does
%%% not use final punctuation, in order to avoid confusing it with
%%% the Web address.

\ifx \showCODEN    \undefined \def \showCODEN     #1{\unskip}     \fi
\ifx \showISBNx    \undefined \def \showISBNx     #1{\unskip}     \fi
\ifx \showISBNxiii \undefined \def \showISBNxiii  #1{\unskip}     \fi
\ifx \showISSN     \undefined \def \showISSN      #1{\unskip}     \fi
\ifx \showLCCN     \undefined \def \showLCCN      #1{\unskip}     \fi
\ifx \shownote     \undefined \def \shownote      #1{#1}          \fi
\ifx \showarticletitle \undefined \def \showarticletitle #1{#1}   \fi
\ifx \showURL      \undefined \def \showURL       {\relax}        \fi
% invisible to TeX
\providecommand\bibfield[2]{#2}
\providecommand\bibinfo[2]{#2}
\providecommand\natexlab[1]{#1}
\providecommand\showeprint[2][]{arXiv:#2}
\makeatletter
\@ifundefined{NAT@parse@date}{}{\let\NAT@parse@date@orig\NAT@parse@date}
\@ifundefined{NAT@parse@date}{}{\def\NAT@parse@date#1#2#3#4#5#6@@{\NAT@parse@date@orig#1#2#3#4#5#6@@\def\NAT@tempyear{0000}\def\NAT@tempexlab{{?}}\ifx\NAT@year\NAT@tempyear\ifx\NAT@exlab\NAT@tempexlab\def\NAT@date{[n.\,d.]}\else\edef\NAT@date{[n.\,d.]\NAT@exlab}\fi\fi}}
\makeatother

\bibitem[Agrawal et~al\mbox{.}(2023)]%
        {agrawal2023sarathiefficientllminference}
\bibfield{author}{\bibinfo{person}{Amey Agrawal}, \bibinfo{person}{Ashish
  Panwar}, \bibinfo{person}{Jayashree Mohan}, \bibinfo{person}{Nipun Kwatra},
  \bibinfo{person}{Bhargav~S. Gulavani}, {and} \bibinfo{person}{Ramachandran
  Ramjee}.} \bibinfo{year}{2023}\natexlab{}.
\newblock \bibinfo{title}{SARATHI: Efficient LLM Inference by Piggybacking
  Decodes with Chunked Prefills}.
\newblock
\showeprint[arxiv]{2308.16369}~[cs.LG]
\urldef\tempurl%
\url{https://arxiv.org/abs/2308.16369}
\showURL{%
\tempurl}


\bibitem[Agrawal et~al\mbox{.}(2017)]%
        {xylem-micro17}
\bibfield{author}{\bibinfo{person}{Aditya Agrawal}, \bibinfo{person}{Josep
  Torrellas}, {and} \bibinfo{person}{Sachin Idgunji}.}
  \bibinfo{year}{2017}\natexlab{}.
\newblock \showarticletitle{Xylem: Enhancing Vertical Thermal Conduction in 3D
  Processor-Memory Stacks}. In \bibinfo{booktitle}{\emph{Proceedings of the
  50th Annual IEEE/ACM International Symposium on Microarchitecture (MICRO)}}.
  \bibinfo{pages}{546--559}.
\newblock
\href{https://doi.org/10.1145/3123939.3124547}{doi:\nolinkurl{10.1145/3123939.3124547}}


\bibitem[Ahn et~al\mbox{.}(2015a)]%
        {tesseract-isca15}
\bibfield{author}{\bibinfo{person}{Junwhan Ahn}, \bibinfo{person}{Sungpack
  Hong}, \bibinfo{person}{Sungjoo Yoo}, \bibinfo{person}{Onur Mutlu}, {and}
  \bibinfo{person}{Kiyoung Choi}.} \bibinfo{year}{2015}\natexlab{a}.
\newblock \showarticletitle{A Scalable Processing-in-Memory Accelerator for
  Parallel Graph Processing}. In \bibinfo{booktitle}{\emph{Proceedings of the
  42nd Annual International Symposium on Computer Architecture (ISCA)}}.
  \bibinfo{pages}{105--117}.
\newblock
\href{https://doi.org/10.1145/2749469.2750386}{doi:\nolinkurl{10.1145/2749469.2750386}}


\bibitem[Ahn et~al\mbox{.}(2015b)]%
        {pei-isca15}
\bibfield{author}{\bibinfo{person}{Junwhan Ahn}, \bibinfo{person}{Sungjoo Yoo},
  \bibinfo{person}{Onur Mutlu}, {and} \bibinfo{person}{Kiyoung Choi}.}
  \bibinfo{year}{2015}\natexlab{b}.
\newblock \showarticletitle{PIM-Enabled Instructions: A Low-Overhead,
  Locality-Aware Processing-in-Memory Architecture}. In
  \bibinfo{booktitle}{\emph{Proceedings of the 42nd Annual International
  Symposium on Computer Architecture (ISCA)}}. \bibinfo{pages}{336--348}.
\newblock
\href{https://doi.org/10.1145/2749469.2750385}{doi:\nolinkurl{10.1145/2749469.2750385}}


\bibitem[Ai et~al\mbox{.}(2026)]%
        {rethinking3dnmp-arxiv26}
\bibfield{author}{\bibinfo{person}{Chenyang Ai}, \bibinfo{person}{Yixing
  Zhang}, \bibinfo{person}{Haoran Wu}, \bibinfo{person}{Yudong Pan},
  \bibinfo{person}{Lechuan Zhao}, {and} \bibinfo{person}{Wenhui Ou}.}
  \bibinfo{year}{2026}\natexlab{}.
\newblock \bibinfo{title}{Rethinking Compute Substrates for 3D-Stacked
  Near-Memory LLM Decoding: Microarchitecture--Scheduling Co-Design}.
\newblock \bibinfo{howpublished}{arXiv:2604.04253}.
\newblock


\bibitem[Akin et~al\mbox{.}(2015)]%
        {dramreorg-isca15}
\bibfield{author}{\bibinfo{person}{Berkin Akin}, \bibinfo{person}{Franz
  Franchetti}, {and} \bibinfo{person}{James~C. Hoe}.}
  \bibinfo{year}{2015}\natexlab{}.
\newblock \showarticletitle{Data Reorganization in Memory Using 3D-Stacked
  DRAM}. In \bibinfo{booktitle}{\emph{Proceedings of the 42nd Annual
  International Symposium on Computer Architecture (ISCA)}}.
  \bibinfo{pages}{131--143}.
\newblock
\href{https://doi.org/10.1145/2749469.2750397}{doi:\nolinkurl{10.1145/2749469.2750397}}


\bibitem[Alvarez et~al\mbox{.}(2018)]%
        {stackeddram-ics18}
\bibfield{author}{\bibinfo{person}{Lluc Alvarez}, \bibinfo{person}{Marc Casas},
  \bibinfo{person}{Jesus Labarta}, \bibinfo{person}{Eduard Ayguade},
  \bibinfo{person}{Mateo Valero}, {and} \bibinfo{person}{Miquel Moreto}.}
  \bibinfo{year}{2018}\natexlab{}.
\newblock \showarticletitle{Runtime-Guided Management of Stacked DRAM Memories
  in Task Parallel Programs}. In \bibinfo{booktitle}{\emph{Proceedings of the
  32nd ACM International Conference on Supercomputing (ICS)}}.
  \bibinfo{pages}{218--228}.
\newblock
\href{https://doi.org/10.1145/3205289.3205312}{doi:\nolinkurl{10.1145/3205289.3205312}}


\bibitem[Alves et~al\mbox{.}(2016)]%
        {hive-date16}
\bibfield{author}{\bibinfo{person}{Marco A.~Z. Alves},
  \bibinfo{person}{Matthias Diener}, \bibinfo{person}{Paulo~C. Santos}, {and}
  \bibinfo{person}{Luigi Carro}.} \bibinfo{year}{2016}\natexlab{}.
\newblock \showarticletitle{Large Vector Extensions Inside the HMC}. In
  \bibinfo{booktitle}{\emph{Proceedings of the 2016 Design, Automation \& Test
  in Europe Conference (DATE)}}. \bibinfo{pages}{1249--1254}.
\newblock
\href{https://doi.org/10.3850/9783981537079_0093}{doi:\nolinkurl{10.3850/9783981537079_0093}}


\bibitem[Alves et~al\mbox{.}(2015)]%
        {hmcvec-memsys15}
\bibfield{author}{\bibinfo{person}{Marco A.~Z. Alves},
  \bibinfo{person}{Paulo~C. Santos}, \bibinfo{person}{Matthias Diener}, {and}
  \bibinfo{person}{Luigi Carro}.} \bibinfo{year}{2015}\natexlab{}.
\newblock \showarticletitle{Opportunities and Challenges of Performing Vector
  Operations inside the DRAM}. In \bibinfo{booktitle}{\emph{Proceedings of the
  2015 International Symposium on Memory Systems (MEMSYS)}}.
  \bibinfo{pages}{22--28}.
\newblock
\href{https://doi.org/10.1145/2818950.2818953}{doi:\nolinkurl{10.1145/2818950.2818953}}


\bibitem[Arka et~al\mbox{.}(2021)]%
        {regraphx-date21}
\bibfield{author}{\bibinfo{person}{Aqeeb~Iqbal Arka},
  \bibinfo{person}{Janardhan~Rao Doppa}, \bibinfo{person}{Partha~Pratim Pande},
  \bibinfo{person}{Biresh~Kumar Joardar}, {and} \bibinfo{person}{Krishnendu
  Chakrabarty}.} \bibinfo{year}{2021}\natexlab{}.
\newblock \showarticletitle{ReGraphX: NoC-enabled 3D Heterogeneous ReRAM
  Architecture for Training Graph Neural Networks}. In
  \bibinfo{booktitle}{\emph{Proceedings of the 2021 Design, Automation \& Test
  in Europe Conference (DATE)}}. \bibinfo{pages}{1667--1672}.
\newblock
\href{https://doi.org/10.23919/date51398.2021.9473949}{doi:\nolinkurl{10.23919/date51398.2021.9473949}}


\bibitem[Asghari-Moghaddam et~al\mbox{.}(2016)]%
        {10.5555/3195638.3195699}
\bibfield{author}{\bibinfo{person}{Hadi Asghari-Moghaddam},
  \bibinfo{person}{Young~Hoon Son}, \bibinfo{person}{Jung~Ho Ahn}, {and}
  \bibinfo{person}{Nam~Sung Kim}.} \bibinfo{year}{2016}\natexlab{}.
\newblock \showarticletitle{Chameleon: versatile and practical near-DRAM
  acceleration architecture for large memory systems}. In
  \bibinfo{booktitle}{\emph{The 49th Annual IEEE/ACM International Symposium on
  Microarchitecture}} (Taipei, Taiwan) \emph{(\bibinfo{series}{MICRO-49})}.
  \bibinfo{publisher}{IEEE Press}, Article \bibinfo{articleno}{50},
  \bibinfo{numpages}{13}~pages.
\newblock


\bibitem[Azarkhish et~al\mbox{.}(2017)]%
        {smcnet-tvlsi17}
\bibfield{author}{\bibinfo{person}{Erfan Azarkhish}, \bibinfo{person}{Christoph
  Pfister}, \bibinfo{person}{Davide Rossi}, \bibinfo{person}{Igor Loi}, {and}
  \bibinfo{person}{Luca Benini}.} \bibinfo{year}{2017}\natexlab{}.
\newblock \showarticletitle{Logic-Base Interconnect Design for Near Memory
  Computing in the Smart Memory Cube}.
\newblock \bibinfo{journal}{\emph{IEEE Transactions on Very Large Scale
  Integration (VLSI) Systems}} \bibinfo{volume}{25}, \bibinfo{number}{1}
  (\bibinfo{year}{2017}), \bibinfo{pages}{210--223}.
\newblock
\href{https://doi.org/10.1109/tvlsi.2016.2570283}{doi:\nolinkurl{10.1109/tvlsi.2016.2570283}}


\bibitem[Azarkhish et~al\mbox{.}(2016)]%
        {smc-arcs16}
\bibfield{author}{\bibinfo{person}{Erfan Azarkhish}, \bibinfo{person}{Davide
  Rossi}, \bibinfo{person}{Igor Loi}, {and} \bibinfo{person}{Luca Benini}.}
  \bibinfo{year}{2016}\natexlab{}.
\newblock \showarticletitle{Design and Evaluation of a Processing-in-Memory
  Architecture for the Smart Memory Cube}. In
  \bibinfo{booktitle}{\emph{Proceedings of the 29th International Conference on
  Architecture of Computing Systems (ARCS)}}. \bibinfo{pages}{19--31}.
\newblock
\href{https://doi.org/10.1007/978-3-319-30695-7_2}{doi:\nolinkurl{10.1007/978-3-319-30695-7_2}}


\bibitem[Azarkhish et~al\mbox{.}(2018)]%
        {neurostream-tpds18}
\bibfield{author}{\bibinfo{person}{Erfan Azarkhish}, \bibinfo{person}{Davide
  Rossi}, \bibinfo{person}{Igor Loi}, {and} \bibinfo{person}{Luca Benini}.}
  \bibinfo{year}{2018}\natexlab{}.
\newblock \showarticletitle{Neurostream: Scalable and Energy Efficient Deep
  Learning with Smart Memory Cubes}.
\newblock \bibinfo{journal}{\emph{IEEE Transactions on Parallel and Distributed
  Systems}} \bibinfo{volume}{29}, \bibinfo{number}{2} (\bibinfo{year}{2018}),
  \bibinfo{pages}{420--434}.
\newblock
\href{https://doi.org/10.1109/TPDS.2017.2752706}{doi:\nolinkurl{10.1109/TPDS.2017.2752706}}


\bibitem[Bai et~al\mbox{.}(2025)]%
        {accelstack-iccad25}
\bibfield{author}{\bibinfo{person}{Chen Bai}, \bibinfo{person}{Xin Fan},
  \bibinfo{person}{Zhenhua Zhu}, \bibinfo{person}{Wei Zhang}, {and}
  \bibinfo{person}{Yuan Xie}.} \bibinfo{year}{2025}\natexlab{}.
\newblock \showarticletitle{AccelStack: A Cost-Driven Analysis of 3D-Stacked
  LLM Accelerators}. In \bibinfo{booktitle}{\emph{Proceedings of the 2025
  IEEE/ACM International Conference on Computer-Aided Design (ICCAD)}}.
  \bibinfo{pages}{1--9}.
\newblock
\href{https://doi.org/10.1109/iccad66269.2025.11240867}{doi:\nolinkurl{10.1109/iccad66269.2025.11240867}}


\bibitem[Balasubramonian et~al\mbox{.}(2014)]%
        {ndpworkshop-ieeemicro14}
\bibfield{author}{\bibinfo{person}{Rajeev Balasubramonian},
  \bibinfo{person}{Jichuan Chang}, \bibinfo{person}{Troy Manning},
  \bibinfo{person}{Jaime~H. Moreno}, \bibinfo{person}{Richard Murphy},
  \bibinfo{person}{Ravi Nair}, {and} \bibinfo{person}{Steven Swanson}.}
  \bibinfo{year}{2014}\natexlab{}.
\newblock \showarticletitle{Near-Data Processing: Insights from a MICRO-46
  Workshop}.
\newblock \bibinfo{journal}{\emph{IEEE Micro}} \bibinfo{volume}{34},
  \bibinfo{number}{4} (\bibinfo{year}{2014}), \bibinfo{pages}{36--42}.
\newblock
\href{https://doi.org/10.1109/mm.2014.55}{doi:\nolinkurl{10.1109/mm.2014.55}}


\bibitem[Bavandpour et~al\mbox{.}(2021)]%
        {acortex3d-nce21}
\bibfield{author}{\bibinfo{person}{Mohammad Bavandpour},
  \bibinfo{person}{Shubham Sahay}, \bibinfo{person}{Mohammad~Reza Mahmoodi},
  {and} \bibinfo{person}{Dmitri~B. Strukov}.} \bibinfo{year}{2021}\natexlab{}.
\newblock \showarticletitle{3D-aCortex: An Ultra-Compact Energy-Efficient
  Neurocomputing Platform Based on Commercial 3D-NAND Flash Memories}.
\newblock \bibinfo{journal}{\emph{Neuromorphic Computing and Engineering}}
  \bibinfo{volume}{1}, \bibinfo{number}{1} (\bibinfo{year}{2021}),
  \bibinfo{pages}{014001}.
\newblock
\href{https://doi.org/10.1088/2634-4386/ac0775}{doi:\nolinkurl{10.1088/2634-4386/ac0775}}


\bibitem[Bavikadi et~al\mbox{.}(2024)]%
        {reapproxpim-tcad24}
\bibfield{author}{\bibinfo{person}{Sathwika Bavikadi},
  \bibinfo{person}{Purab~Ranjan Sutradhar}, \bibinfo{person}{Mark~A. Indovina},
  \bibinfo{person}{Amlan Ganguly}, {and} \bibinfo{person}{Sai~Manoj
  Pudukotai~Dinakarrao}.} \bibinfo{year}{2024}\natexlab{}.
\newblock \showarticletitle{{ReApprox-PIM}: Reconfigurable Approximate
  Lookup-Table ({LUT})-Based Processing-in-Memory ({PIM}) Machine Learning
  Accelerator}.
\newblock \bibinfo{journal}{\emph{IEEE Transactions on Computer-Aided Design of
  Integrated Circuits and Systems}} \bibinfo{volume}{43}, \bibinfo{number}{8}
  (\bibinfo{year}{2024}), \bibinfo{pages}{2288--2300}.
\newblock
\href{https://doi.org/10.1109/TCAD.2024.3367822}{doi:\nolinkurl{10.1109/TCAD.2024.3367822}}


\bibitem[Black et~al\mbox{.}(2006)]%
        {diestacking-micro06}
\bibfield{author}{\bibinfo{person}{Bryan Black}, \bibinfo{person}{Murali
  Annavaram}, \bibinfo{person}{Ned Brekelbaum}, \bibinfo{person}{John DeVale},
  \bibinfo{person}{Lei Jiang}, \bibinfo{person}{Gabriel~H. Loh},
  \bibinfo{person}{Don McCauley}, \bibinfo{person}{Pat Morrow},
  \bibinfo{person}{Donald~W. Nelson}, \bibinfo{person}{Daniel Pantuso},
  \bibinfo{person}{Paul Reed}, \bibinfo{person}{Jeff Rupley},
  \bibinfo{person}{Sadasivan Shankar}, \bibinfo{person}{John Shen}, {and}
  \bibinfo{person}{Clair Webb}.} \bibinfo{year}{2006}\natexlab{}.
\newblock \showarticletitle{Die Stacking (3D) Microarchitecture}. In
  \bibinfo{booktitle}{\emph{Proceedings of the 39th Annual IEEE/ACM
  International Symposium on Microarchitecture (MICRO)}}.
  \bibinfo{pages}{469--479}.
\newblock
\href{https://doi.org/10.1109/MICRO.2006.18}{doi:\nolinkurl{10.1109/MICRO.2006.18}}


\bibitem[Boroumand et~al\mbox{.}(2021)]%
        {mensa-pact21}
\bibfield{author}{\bibinfo{person}{Amirali Boroumand}, \bibinfo{person}{Saugata
  Ghose}, \bibinfo{person}{Berkin Akin}, \bibinfo{person}{Ravi Narayanaswami},
  \bibinfo{person}{Geraldo~F. Oliveira}, \bibinfo{person}{Xiaoyu Ma},
  \bibinfo{person}{Eric Shiu}, {and} \bibinfo{person}{Onur Mutlu}.}
  \bibinfo{year}{2021}\natexlab{}.
\newblock \showarticletitle{Google Neural Network Models for Edge Devices:
  Analyzing and Mitigating Machine Learning Inference Bottlenecks}. In
  \bibinfo{booktitle}{\emph{Proceedings of the 30th International Conference on
  Parallel Architectures and Compilation Techniques (PACT)}}.
  \bibinfo{pages}{159--172}.
\newblock
\href{https://doi.org/10.1109/PACT52795.2021.00019}{doi:\nolinkurl{10.1109/PACT52795.2021.00019}}


\bibitem[Boroumand et~al\mbox{.}(2018)]%
        {googleworkloads-asplos18}
\bibfield{author}{\bibinfo{person}{Amirali Boroumand}, \bibinfo{person}{Saugata
  Ghose}, \bibinfo{person}{Youngsok Kim}, \bibinfo{person}{Rachata
  Ausavarungnirun}, \bibinfo{person}{Eric Shiu}, \bibinfo{person}{Rahul
  Thakur}, \bibinfo{person}{Daehyun Kim}, \bibinfo{person}{Aki Kuusela},
  \bibinfo{person}{Allan Knies}, \bibinfo{person}{Parthasarathy Ranganathan},
  {and} \bibinfo{person}{Onur Mutlu}.} \bibinfo{year}{2018}\natexlab{}.
\newblock \showarticletitle{Google Workloads for Consumer Devices: Mitigating
  Data Movement Bottlenecks}. In \bibinfo{booktitle}{\emph{Proceedings of the
  23rd International Conference on Architectural Support for Programming
  Languages and Operating Systems (ASPLOS)}}. \bibinfo{pages}{316--331}.
\newblock
\href{https://doi.org/10.1145/3173162.3173177}{doi:\nolinkurl{10.1145/3173162.3173177}}


\bibitem[Boroumand et~al\mbox{.}(2022)]%
        {polynesia-icde22}
\bibfield{author}{\bibinfo{person}{Amirali Boroumand}, \bibinfo{person}{Saugata
  Ghose}, \bibinfo{person}{Geraldo~F. Oliveira}, {and} \bibinfo{person}{Onur
  Mutlu}.} \bibinfo{year}{2022}\natexlab{}.
\newblock \showarticletitle{Polynesia: Enabling High-Performance and
  Energy-Efficient Hybrid Transactional/Analytical Databases with
  Hardware/Software Co-Design}. In \bibinfo{booktitle}{\emph{Proceedings of the
  38th IEEE International Conference on Data Engineering (ICDE)}}.
  \bibinfo{pages}{2997--3011}.
\newblock
\href{https://doi.org/10.1109/icde53745.2022.00270}{doi:\nolinkurl{10.1109/icde53745.2022.00270}}


\bibitem[Boroumand et~al\mbox{.}(2019)]%
        {conda-isca19}
\bibfield{author}{\bibinfo{person}{Amirali Boroumand}, \bibinfo{person}{Saugata
  Ghose}, \bibinfo{person}{Minesh Patel}, \bibinfo{person}{Hasan Hassan},
  \bibinfo{person}{Brandon Lucia}, \bibinfo{person}{Rachata Ausavarungnirun},
  \bibinfo{person}{Kevin Hsieh}, \bibinfo{person}{Nastaran Hajinazar},
  \bibinfo{person}{Krishna~T. Malladi}, \bibinfo{person}{Hongzhong Zheng},
  {and} \bibinfo{person}{Onur Mutlu}.} \bibinfo{year}{2019}\natexlab{}.
\newblock \showarticletitle{CoNDA: Efficient Cache Coherence Support for
  Near-Data Accelerators}. In \bibinfo{booktitle}{\emph{Proceedings of the 46th
  Annual International Symposium on Computer Architecture (ISCA)}}.
  \bibinfo{pages}{629--642}.
\newblock
\href{https://doi.org/10.1145/3307650.3322266}{doi:\nolinkurl{10.1145/3307650.3322266}}


\bibitem[Boroumand et~al\mbox{.}(2017)]%
        {lazypim-cal17}
\bibfield{author}{\bibinfo{person}{Amirali Boroumand}, \bibinfo{person}{Saugata
  Ghose}, \bibinfo{person}{Minesh Patel}, \bibinfo{person}{Hasan Hassan},
  \bibinfo{person}{Brandon Lucia}, \bibinfo{person}{Kevin Hsieh},
  \bibinfo{person}{Krishna~T. Malladi}, \bibinfo{person}{Hongzhong Zheng},
  {and} \bibinfo{person}{Onur Mutlu}.} \bibinfo{year}{2017}\natexlab{}.
\newblock \showarticletitle{LazyPIM: An Efficient Cache Coherence Mechanism for
  Processing-in-Memory}.
\newblock \bibinfo{journal}{\emph{IEEE Computer Architecture Letters}}
  \bibinfo{volume}{16}, \bibinfo{number}{1} (\bibinfo{year}{2017}),
  \bibinfo{pages}{46--50}.
\newblock
\href{https://doi.org/10.1109/lca.2016.2577557}{doi:\nolinkurl{10.1109/lca.2016.2577557}}


\bibitem[Brown et~al\mbox{.}(2020)]%
        {neurips-gpt3}
\bibfield{author}{\bibinfo{person}{Tom Brown}, \bibinfo{person}{Benjamin Mann},
  \bibinfo{person}{Nick Ryder}, \bibinfo{person}{Melanie Subbiah},
  \bibinfo{person}{Jared~D Kaplan}, \bibinfo{person}{Prafulla Dhariwal},
  \bibinfo{person}{Arvind Neelakantan}, \bibinfo{person}{Pranav Shyam},
  \bibinfo{person}{Girish Sastry}, \bibinfo{person}{Amanda Askell},
  {et~al\mbox{.}}} \bibinfo{year}{2020}\natexlab{}.
\newblock \showarticletitle{{Language Models are Few-Shot Learners}}. In
  \bibinfo{booktitle}{\emph{NeurIPS}}.
\newblock


\bibitem[Cao et~al\mbox{.}(2026)]%
        {p2d1l-isscc26}
\bibfield{author}{\bibinfo{person}{Yue Cao}, \bibinfo{person}{Jinghao Jiang},
  \bibinfo{person}{Haijun Jiang}, \bibinfo{person}{Qian Zhang},
  \bibinfo{person}{Xuanzhi Liu}, \bibinfo{person}{Jinhui Cheng},
  \bibinfo{person}{Zhongze Han}, \bibinfo{person}{Xiping Jiang},
  \bibinfo{person}{Fengguo Zuo}, \bibinfo{person}{Song Wang},
  \bibinfo{person}{Fujun Bai}, \bibinfo{person}{Yixin Guo},
  \bibinfo{person}{Chunmeng Dou}, \bibinfo{person}{Jianguo Yang},
  \bibinfo{person}{Hangbing Lv}, \bibinfo{person}{Qi Liu}, {and}
  \bibinfo{person}{Ming Liu}.} \bibinfo{year}{2026}\natexlab{}.
\newblock \showarticletitle{A 1.2GHz 12.77GB/s/mm$^2$ 3D Two-DRAM-One-Logic
  Process-Near-Memory Chip for Edge LLM Applications}. In
  \bibinfo{booktitle}{\emph{2026 IEEE International Solid-State Circuits
  Conference (ISSCC)}}. \bibinfo{pages}{524--526}.
\newblock
\href{https://doi.org/10.1109/isscc49663.2026.11409184}{doi:\nolinkurl{10.1109/isscc49663.2026.11409184}}


\bibitem[Chen et~al\mbox{.}(2021)]%
        {marvel-date21}
\bibfield{author}{\bibinfo{person}{Fan Chen}, \bibinfo{person}{Linghao Song},
  \bibinfo{person}{Hai Li}, {and} \bibinfo{person}{Yiran Chen}.}
  \bibinfo{year}{2021}\natexlab{}.
\newblock \showarticletitle{Marvel: A Vertical Resistive Accelerator for
  Low-Power Deep Learning Inference in Monolithic 3D}. In
  \bibinfo{booktitle}{\emph{Proceedings of the 2021 Design, Automation \& Test
  in Europe Conference (DATE)}}. \bibinfo{pages}{1240--1245}.
\newblock
\href{https://doi.org/10.23919/date51398.2021.9474208}{doi:\nolinkurl{10.23919/date51398.2021.9474208}}


\bibitem[Chen et~al\mbox{.}(2015)]%
        {haag-ics15}
\bibfield{author}{\bibinfo{person}{Ke Chen}, \bibinfo{person}{Sheng Li},
  \bibinfo{person}{Jung~Ho Ahn}, \bibinfo{person}{Naveen Muralimanohar},
  \bibinfo{person}{Jishen Zhao}, \bibinfo{person}{Cong Xu},
  \bibinfo{person}{Seongil O}, \bibinfo{person}{Yuan Xie},
  \bibinfo{person}{Jay~B. Brockman}, {and} \bibinfo{person}{Norman~P. Jouppi}.}
  \bibinfo{year}{2015}\natexlab{}.
\newblock \showarticletitle{History-Assisted Adaptive-Granularity Caches
  (HAAG\$) for High Performance 3D DRAM Architectures}. In
  \bibinfo{booktitle}{\emph{Proceedings of the 29th ACM International
  Conference on Supercomputing (ICS)}}. \bibinfo{pages}{251--261}.
\newblock
\href{https://doi.org/10.1145/2751205.2751227}{doi:\nolinkurl{10.1145/2751205.2751227}}


\bibitem[Chen et~al\mbox{.}(2012)]%
        {cacti3dd-date12}
\bibfield{author}{\bibinfo{person}{Ke Chen}, \bibinfo{person}{Sheng Li},
  \bibinfo{person}{Naveen Muralimanohar}, \bibinfo{person}{Jung~Ho Ahn},
  \bibinfo{person}{Jay~B. Brockman}, {and} \bibinfo{person}{Norman~P. Jouppi}.}
  \bibinfo{year}{2012}\natexlab{}.
\newblock \showarticletitle{CACTI-3DD: Architecture-level Modeling for 3D
  Die-stacked DRAM Main Memory}. In \bibinfo{booktitle}{\emph{Proceedings of
  the 2012 Design, Automation \& Test in Europe Conference (DATE)}}.
  \bibinfo{pages}{33--38}.
\newblock
\href{https://doi.org/10.1109/date.2012.6176428}{doi:\nolinkurl{10.1109/date.2012.6176428}}


\bibitem[Chen et~al\mbox{.}(2025b)]%
        {chen2025asyncdimm}
\bibfield{author}{\bibinfo{person}{Liyan Chen}, \bibinfo{person}{Dongxu Lyu},
  \bibinfo{person}{Jianfei Jiang}, \bibinfo{person}{Qin Wang},
  \bibinfo{person}{Zhigang Mao}, {and} \bibinfo{person}{Naifeng Jing}.}
  \bibinfo{year}{2025}\natexlab{b}.
\newblock \showarticletitle{AsyncDIMM: Achieving Asynchronous Execution in
  DIMM-Based Near-Memory Processing}. In \bibinfo{booktitle}{\emph{2025 IEEE
  International Symposium on High Performance Computer Architecture (HPCA)}}.
  IEEE, \bibinfo{pages}{518--532}.
\newblock


\bibitem[Chen et~al\mbox{.}(2025c)]%
        {heat-micro25}
\bibfield{author}{\bibinfo{person}{Ruiyang Chen}, \bibinfo{person}{Zhuoran
  Song}, \bibinfo{person}{Yicheng Zheng}, \bibinfo{person}{Zeyu Zhu},
  \bibinfo{person}{Gang Li}, \bibinfo{person}{Naifeng Jing},
  \bibinfo{person}{Xiaoyao Liang}, {and} \bibinfo{person}{Haibing Guan}.}
  \bibinfo{year}{2025}\natexlab{c}.
\newblock \showarticletitle{HEAT: NPU-NDP HEterogeneous Architecture for
  Transformer-Empowered Graph Neural Networks}. In
  \bibinfo{booktitle}{\emph{Proceedings of the 58th IEEE/ACM International
  Symposium on Microarchitecture}} \emph{(\bibinfo{series}{MICRO '25})}.
  \bibinfo{publisher}{Association for Computing Machinery},
  \bibinfo{address}{New York, NY, USA}.
\newblock
\showISBNx{9798400715730}
\href{https://doi.org/10.1145/3725843.3756117}{doi:\nolinkurl{10.1145/3725843.3756117}}


\bibitem[Chen et~al\mbox{.}(2025a)]%
        {chen2025p3llmintegratednpupimaccelerator}
\bibfield{author}{\bibinfo{person}{Yuzong Chen}, \bibinfo{person}{Chao Fang},
  \bibinfo{person}{Xilai Dai}, \bibinfo{person}{Yuheng Wu},
  \bibinfo{person}{Thierry Tambe}, \bibinfo{person}{Marian Verhelst}, {and}
  \bibinfo{person}{Mohamed~S. Abdelfattah}.} \bibinfo{year}{2025}\natexlab{a}.
\newblock \bibinfo{title}{P3-LLM: An Integrated NPU-PIM Accelerator for LLM
  Inference Using Hybrid Numerical Formats}.
\newblock
\showeprint[arxiv]{2511.06838}~[cs.AR]
\urldef\tempurl%
\url{https://arxiv.org/abs/2511.06838}
\showURL{%
\tempurl}


\bibitem[Chen et~al\mbox{.}(2024)]%
        {10.1109/MICRO61859.2024.00048}
\bibfield{author}{\bibinfo{person}{Yuzong Chen}, \bibinfo{person}{Jian Meng},
  \bibinfo{person}{Jae-sun Seo}, {and} \bibinfo{person}{Mohamed~S.
  Abdelfattah}.} \bibinfo{year}{2024}\natexlab{}.
\newblock \showarticletitle{BBS: Bi-Directional Bit-Level Sparsity for Deep
  Learning Acceleration}. In \bibinfo{booktitle}{\emph{Proceedings of the 2024
  57th IEEE/ACM International Symposium on Microarchitecture}} (Austin, TX,
  USA) \emph{(\bibinfo{series}{MICRO '24})}. \bibinfo{publisher}{IEEE Press},
  \bibinfo{pages}{551–564}.
\newblock
\href{https://doi.org/10.1109/MICRO61859.2024.00048}{doi:\nolinkurl{10.1109/MICRO61859.2024.00048}}


\bibitem[Chen et~al\mbox{.}(2026)]%
        {chime-arxiv26}
\bibfield{author}{\bibinfo{person}{Yanru Chen}, \bibinfo{person}{Runyang Tian},
  \bibinfo{person}{Yue Pan}, \bibinfo{person}{Zheyu Li},
  \bibinfo{person}{Weihong Xu}, {and} \bibinfo{person}{Tajana Rosing}.}
  \bibinfo{year}{2026}\natexlab{}.
\newblock \bibinfo{title}{CHIME: Chiplet-based Heterogeneous Near-Memory
  Acceleration for Edge Multimodal LLM Inference}.
\newblock \bibinfo{howpublished}{arXiv:2601.19908}.
\newblock


\bibitem[Chen et~al\mbox{.}(2016)]%
        {chen2016eyeriss}
\bibfield{author}{\bibinfo{person}{Yu-Hsin Chen}, \bibinfo{person}{Tushar
  Krishna}, \bibinfo{person}{Joel~S Emer}, {and} \bibinfo{person}{Vivienne
  Sze}.} \bibinfo{year}{2016}\natexlab{}.
\newblock \showarticletitle{Eyeriss: An energy-efficient reconfigurable
  accelerator for deep convolutional neural networks}.
\newblock \bibinfo{journal}{\emph{IEEE journal of solid-state circuits}}
  \bibinfo{volume}{52}, \bibinfo{number}{1} (\bibinfo{year}{2016}),
  \bibinfo{pages}{127--138}.
\newblock


\bibitem[Chi et~al\mbox{.}(2016)]%
        {prime-isca16}
\bibfield{author}{\bibinfo{person}{Ping Chi}, \bibinfo{person}{Shuangchen Li},
  \bibinfo{person}{Cong Xu}, \bibinfo{person}{Tao Zhang},
  \bibinfo{person}{Jishen Zhao}, \bibinfo{person}{Yongpan Liu},
  \bibinfo{person}{Yu Wang}, {and} \bibinfo{person}{Yuan Xie}.}
  \bibinfo{year}{2016}\natexlab{}.
\newblock \showarticletitle{PRIME: A Novel Processing-in-Memory Architecture
  for Neural Network Computation in ReRAM-Based Main Memory}. In
  \bibinfo{booktitle}{\emph{Proceedings of the 43rd Annual International
  Symposium on Computer Architecture (ISCA)}}. \bibinfo{pages}{27--39}.
\newblock
\href{https://doi.org/10.1109/ISCA.2016.13}{doi:\nolinkurl{10.1109/ISCA.2016.13}}


\bibitem[Cho et~al\mbox{.}(2025)]%
        {librapim-pact25}
\bibfield{author}{\bibinfo{person}{Hyeongjun Cho}, \bibinfo{person}{Yoonho
  Jang}, \bibinfo{person}{Hyungi Kim}, \bibinfo{person}{Seongwook Kim},
  \bibinfo{person}{Keewon Kwon}, \bibinfo{person}{Gwangsun Kim}, {and}
  \bibinfo{person}{Seokin Hong}.} \bibinfo{year}{2025}\natexlab{}.
\newblock \showarticletitle{{LibraPIM}: Dynamic Load Rebalancing to Maximize
  Utilization in {PIM}-Assisted {LLM} Inference Systems}. In
  \bibinfo{booktitle}{\emph{2025 34th International Conference on Parallel
  Architectures and Compilation Techniques}}. \bibinfo{pages}{43--56}.
\newblock
\href{https://doi.org/10.1109/PACT65351.2025.00016}{doi:\nolinkurl{10.1109/PACT65351.2025.00016}}


\bibitem[Choi et~al\mbox{.}(2026b)]%
        {nelssa-micro26}
\bibfield{author}{\bibinfo{person}{Sookyung Choi}, \bibinfo{person}{Seungyong
  Lee}, \bibinfo{person}{Kangkyu Park}, \bibinfo{person}{Yunseo Chun},
  \bibinfo{person}{Junseok Lee}, \bibinfo{person}{Hyeongseok Gwak},
  \bibinfo{person}{Myunghyun Rhee}, \bibinfo{person}{Euiseok Kim},
  \bibinfo{person}{Donguk Moon}, \bibinfo{person}{Kwangsik Shin},
  \bibinfo{person}{Guseul Heo}, \bibinfo{person}{Youngpyo Joo},
  \bibinfo{person}{Hoshik Kim}, {and} \bibinfo{person}{Jongse Park}.}
  \bibinfo{year}{2026}\natexlab{b}.
\newblock \showarticletitle{{NELSSA}: A {GPU}--{PNM} Heterogeneous System for
  Mixed-Length {LLM} Serving via Length-based Request Placement}. In
  \bibinfo{booktitle}{\emph{Proceedings of the 59th IEEE/ACM International
  Symposium on Microarchitecture (MICRO)}}.
\newblock
\newblock
\shownote{arXiv:2607.26633}.


\bibitem[Choi et~al\mbox{.}(2026a)]%
        {elmoe3d}
\bibfield{author}{\bibinfo{person}{Yuseon Choi}, \bibinfo{person}{Jingu Lee},
  \bibinfo{person}{Jungjun Oh}, \bibinfo{person}{Sunjoo Whang},
  \bibinfo{person}{Byeongcheol Kim}, \bibinfo{person}{Minsung Kim},
  \bibinfo{person}{Hoi-Jun Yoo}, {and} \bibinfo{person}{Sangjin Kim}.}
  \bibinfo{year}{2026}\natexlab{a}.
\newblock \bibinfo{title}{{ELMoE-3D}: Leveraging Intrinsic Elasticity of {MoE}
  for Hybrid-Bonding-Enabled Self-Speculative Decoding in On-Premises Serving}.
\newblock \bibinfo{howpublished}{arXiv:2604.14626}.
\newblock


\bibitem[Choquette(2023)]%
        {choquette2023nvidia}
\bibfield{author}{\bibinfo{person}{Jack Choquette}.}
  \bibinfo{year}{2023}\natexlab{}.
\newblock \showarticletitle{{NVIDIA Hopper H100 GPU: Scaling Performance}}.
\newblock \bibinfo{journal}{\emph{IEEE Micro}} \bibinfo{volume}{43},
  \bibinfo{number}{3} (\bibinfo{year}{2023}), \bibinfo{pages}{9--17}.
\newblock
\href{https://doi.org/10.1109/MM.2023.3256796}{doi:\nolinkurl{10.1109/MM.2023.3256796}}


\bibitem[Chou et~al\mbox{.}(2017)]%
        {batman-memsys17}
\bibfield{author}{\bibinfo{person}{Chiachen Chou}, \bibinfo{person}{Aamer
  Jaleel}, {and} \bibinfo{person}{Moinuddin Qureshi}.}
  \bibinfo{year}{2017}\natexlab{}.
\newblock \showarticletitle{BATMAN: Techniques for Maximizing System Bandwidth
  of Memory Systems with Stacked-DRAM}. In
  \bibinfo{booktitle}{\emph{Proceedings of the 2017 International Symposium on
  Memory Systems (MEMSYS)}}. \bibinfo{pages}{268--280}.
\newblock
\href{https://doi.org/10.1145/3132402.3132404}{doi:\nolinkurl{10.1145/3132402.3132404}}


\bibitem[Chou et~al\mbox{.}(2015)]%
        {bear-isca15}
\bibfield{author}{\bibinfo{person}{Chiachen Chou}, \bibinfo{person}{Aamer
  Jaleel}, {and} \bibinfo{person}{Moinuddin~K. Qureshi}.}
  \bibinfo{year}{2015}\natexlab{}.
\newblock \showarticletitle{BEAR: Techniques for Mitigating Bandwidth Bloat in
  Gigascale DRAM Caches}. In \bibinfo{booktitle}{\emph{Proceedings of the 42nd
  Annual International Symposium on Computer Architecture (ISCA)}}.
  \bibinfo{pages}{198--210}.
\newblock
\href{https://doi.org/10.1145/2749469.2750387}{doi:\nolinkurl{10.1145/2749469.2750387}}


\bibitem[Chou et~al\mbox{.}(2014)]%
        {cameo-micro14}
\bibfield{author}{\bibinfo{person}{Chia~Chen Chou}, \bibinfo{person}{Aamer
  Jaleel}, {and} \bibinfo{person}{Moinuddin~K. Qureshi}.}
  \bibinfo{year}{2014}\natexlab{}.
\newblock \showarticletitle{CAMEO: A Two-Level Memory Organization with
  Capacity of Main Memory and Flexibility of Hardware-Managed Cache}. In
  \bibinfo{booktitle}{\emph{Proceedings of the 47th Annual IEEE/ACM
  International Symposium on Microarchitecture (MICRO)}}.
  \bibinfo{pages}{1--12}.
\newblock
\href{https://doi.org/10.1109/micro.2014.63}{doi:\nolinkurl{10.1109/micro.2014.63}}


\bibitem[{d-Matrix}(2026)]%
        {raptor-isca26}
\bibfield{author}{\bibinfo{person}{{d-Matrix}}.}
  \bibinfo{year}{2026}\natexlab{}.
\newblock \showarticletitle{Early Silicon of {Raptor}: The First {3D-DRAM}
  Accelerator for Generative Inference}. In
  \bibinfo{booktitle}{\emph{Proceedings of the 53rd Annual International
  Symposium on Computer Architecture (ISCA)}}.
\newblock


\bibitem[Dai et~al\mbox{.}(2019)]%
        {graphh-tcad19}
\bibfield{author}{\bibinfo{person}{Guohao Dai}, \bibinfo{person}{Tianhao
  Huang}, \bibinfo{person}{Yuze Chi}, \bibinfo{person}{Jishen Zhao},
  \bibinfo{person}{Guangyu Sun}, \bibinfo{person}{Yongpan Liu},
  \bibinfo{person}{Yu Wang}, \bibinfo{person}{Yuan Xie}, {and}
  \bibinfo{person}{Huazhong Yang}.} \bibinfo{year}{2019}\natexlab{}.
\newblock \showarticletitle{GraphH: A Processing-in-Memory Architecture for
  Large-Scale Graph Processing}.
\newblock \bibinfo{journal}{\emph{IEEE Transactions on Computer-Aided Design of
  Integrated Circuits and Systems}} \bibinfo{volume}{38}, \bibinfo{number}{4}
  (\bibinfo{year}{2019}), \bibinfo{pages}{640--653}.
\newblock
\href{https://doi.org/10.1109/TCAD.2018.2821565}{doi:\nolinkurl{10.1109/TCAD.2018.2821565}}


\bibitem[Davis et~al\mbox{.}(2005)]%
        {article3D}
\bibfield{author}{\bibinfo{person}{William Davis}, \bibinfo{person}{Johnette
  Wilson}, \bibinfo{person}{Stephen Mick}, \bibinfo{person}{Jian Xu},
  \bibinfo{person}{Hao Hua}, \bibinfo{person}{C. Mineo},
  \bibinfo{person}{Ambarish Sule}, \bibinfo{person}{M. Steer}, {and}
  \bibinfo{person}{Paul Franzon}.} \bibinfo{year}{2005}\natexlab{}.
\newblock \showarticletitle{Demystifying 3D ICs: The Pros and Cons of Going
  Vertical}.
\newblock \bibinfo{journal}{\emph{Design \& Test of Computers, IEEE}}
  \bibinfo{volume}{22} (\bibinfo{date}{12} \bibinfo{year}{2005}),
  \bibinfo{pages}{498 -- 510}.
\newblock
\href{https://doi.org/10.1109/MDT.2005.136}{doi:\nolinkurl{10.1109/MDT.2005.136}}


\bibitem[de~Lima et~al\mbox{.}(2018)]%
        {pimdse3d-cf18}
\bibfield{author}{\bibinfo{person}{Jo{\~a}o Paulo~C. de Lima},
  \bibinfo{person}{Paulo~Cesar Santos}, \bibinfo{person}{Marco A.~Z. Alves},
  \bibinfo{person}{Antonio C.~S. Beck}, {and} \bibinfo{person}{Luigi Carro}.}
  \bibinfo{year}{2018}\natexlab{}.
\newblock \showarticletitle{Design Space Exploration for PIM Architectures in
  3D-Stacked Memories}. In \bibinfo{booktitle}{\emph{Proceedings of the 15th
  ACM International Conference on Computing Frontiers (CF)}}.
  \bibinfo{pages}{113--120}.
\newblock
\href{https://doi.org/10.1145/3203217.3203280}{doi:\nolinkurl{10.1145/3203217.3203280}}


\bibitem[Deng et~al\mbox{.}(2009)]%
        {5206848}
\bibfield{author}{\bibinfo{person}{Jia Deng}, \bibinfo{person}{Wei Dong},
  \bibinfo{person}{Richard Socher}, \bibinfo{person}{Li-Jia Li},
  \bibinfo{person}{Kai Li}, {and} \bibinfo{person}{Li Fei-Fei}.}
  \bibinfo{year}{2009}\natexlab{}.
\newblock \showarticletitle{ImageNet: A large-scale hierarchical image
  database}. In \bibinfo{booktitle}{\emph{2009 IEEE Conference on Computer
  Vision and Pattern Recognition}}. \bibinfo{pages}{248--255}.
\newblock
\href{https://doi.org/10.1109/CVPR.2009.5206848}{doi:\nolinkurl{10.1109/CVPR.2009.5206848}}


\bibitem[Deng et~al\mbox{.}(2019)]%
        {DBLP:conf/dac/DengZZY19}
\bibfield{author}{\bibinfo{person}{Quan Deng}, \bibinfo{person}{Youtao Zhang},
  \bibinfo{person}{Minxuan Zhang}, {and} \bibinfo{person}{Jun Yang}.}
  \bibinfo{year}{2019}\natexlab{}.
\newblock \showarticletitle{LAcc: Exploiting Lookup Table-based Fast and
  Accurate Vector Multiplication in DRAM-based {CNN} Accelerator}. In
  \bibinfo{booktitle}{\emph{Proceedings of the 56th Annual Design Automation
  Conference 2019, {DAC} 2019, Las Vegas, NV, USA, June 02-06, 2019}}.
  \bibinfo{publisher}{{ACM}}, \bibinfo{pages}{128}.
\newblock
\href{https://doi.org/10.1145/3316781.3317845}{doi:\nolinkurl{10.1145/3316781.3317845}}


\bibitem[Dhingra et~al\mbox{.}(2024)]%
        {hetrax-islped24}
\bibfield{author}{\bibinfo{person}{Pratyush Dhingra},
  \bibinfo{person}{Janardhan~Rao Doppa}, {and} \bibinfo{person}{Partha~Pratim
  Pande}.} \bibinfo{year}{2024}\natexlab{}.
\newblock \showarticletitle{HeTraX: Energy Efficient 3D Heterogeneous Manycore
  Architecture for Transformer Acceleration}. In
  \bibinfo{booktitle}{\emph{Proceedings of the 2024 ACM/IEEE International
  Symposium on Low Power Electronics and Design (ISLPED)}}.
  \bibinfo{pages}{1--6}.
\newblock
\href{https://doi.org/10.1145/3665314.3670814}{doi:\nolinkurl{10.1145/3665314.3670814}}


\bibitem[Dhingra et~al\mbox{.}(2025)]%
        {atleus-tcad25}
\bibfield{author}{\bibinfo{person}{Pratyush Dhingra},
  \bibinfo{person}{Janardhan~Rao Doppa}, {and} \bibinfo{person}{Partha~Pratim
  Pande}.} \bibinfo{year}{2025}\natexlab{}.
\newblock \showarticletitle{Atleus: Accelerating Transformers on the Edge
  Enabled by 3D Heterogeneous Manycore Architectures}.
\newblock \bibinfo{journal}{\emph{IEEE Transactions on Computer-Aided Design of
  Integrated Circuits and Systems}} \bibinfo{volume}{44}, \bibinfo{number}{8}
  (\bibinfo{year}{2025}), \bibinfo{pages}{2842--2855}.
\newblock
\href{https://doi.org/10.1109/tcad.2025.3531255}{doi:\nolinkurl{10.1109/tcad.2025.3531255}}


\bibitem[Dong et~al\mbox{.}(2010)]%
        {dong-sc10}
\bibfield{author}{\bibinfo{person}{Xiangyu Dong}, \bibinfo{person}{Yuan Xie},
  \bibinfo{person}{Naveen Muralimanohar}, {and} \bibinfo{person}{Norman~P.
  Jouppi}.} \bibinfo{year}{2010}\natexlab{}.
\newblock \showarticletitle{Simple but Effective Heterogeneous Main Memory with
  On-Chip Memory Controller Support}. In \bibinfo{booktitle}{\emph{Proceedings
  of the International Conference for High Performance Computing, Networking,
  Storage and Analysis (SC)}}. \bibinfo{pages}{1--11}.
\newblock
\href{https://doi.org/10.1109/sc.2010.50}{doi:\nolinkurl{10.1109/sc.2010.50}}


\bibitem[Dosovitskiy et~al\mbox{.}(2021)]%
        {2021Ansim}
\bibfield{author}{\bibinfo{person}{A. Dosovitskiy}, \bibinfo{person}{L. Beyer},
  \bibinfo{person}{A. Kolesnikov}, \bibinfo{person}{D. Weissenborn},
  \bibinfo{person}{X. Zhai}, \bibinfo{person}{T. Unterthiner},
  \bibinfo{person}{M. Dehghani}, \bibinfo{person}{M. Minderer},
  \bibinfo{person}{G. Heigold}, {and} \bibinfo{person}{S. Gelly}.}
  \bibinfo{year}{2021}\natexlab{}.
\newblock \showarticletitle{{An Image is Worth 16x16 Words: {Transformers} for
  Image Recognition at Scale}}. In \bibinfo{booktitle}{\emph{ICLR}}.
\newblock


\bibitem[Drumond et~al\mbox{.}(2017)]%
        {mondrian-isca17}
\bibfield{author}{\bibinfo{person}{Mario Drumond}, \bibinfo{person}{Alexandros
  Daglis}, \bibinfo{person}{Nooshin Mirzadeh}, \bibinfo{person}{Dmitrii
  Ustiugov}, \bibinfo{person}{Javier Picorel}, \bibinfo{person}{Babak Falsafi},
  \bibinfo{person}{Boris Grot}, {and} \bibinfo{person}{Dionisios
  Pnevmatikatos}.} \bibinfo{year}{2017}\natexlab{}.
\newblock \showarticletitle{The Mondrian Data Engine}. In
  \bibinfo{booktitle}{\emph{Proceedings of the 44th Annual International
  Symposium on Computer Architecture (ISCA)}}. \bibinfo{pages}{639--651}.
\newblock
\href{https://doi.org/10.1145/3079856.3080233}{doi:\nolinkurl{10.1145/3079856.3080233}}


\bibitem[Emma et~al\mbox{.}(2014)]%
        {emma3d-hpca14}
\bibfield{author}{\bibinfo{person}{Philip Emma}, \bibinfo{person}{Alper
  Buyuktosunoglu}, \bibinfo{person}{Michael Healy}, \bibinfo{person}{Krishnan
  Kailas}, \bibinfo{person}{Valentin Puente}, \bibinfo{person}{Roy Yu},
  \bibinfo{person}{Allan Hartstein}, \bibinfo{person}{Pradip Bose}, {and}
  \bibinfo{person}{Jaime Moreno}.} \bibinfo{year}{2014}\natexlab{}.
\newblock \showarticletitle{3D Stacking of High-Performance Processors}. In
  \bibinfo{booktitle}{\emph{Proceedings of the 20th IEEE International
  Symposium on High-Performance Computer Architecture (HPCA)}}.
  \bibinfo{pages}{500--511}.
\newblock
\href{https://doi.org/10.1109/hpca.2014.6835959}{doi:\nolinkurl{10.1109/hpca.2014.6835959}}


\bibitem[Engers et~al\mbox{.}(2022)]%
        {mocca-glsvlsi22}
\bibfield{author}{\bibinfo{person}{Samuel~J. Engers}, \bibinfo{person}{Cheng
  Chu}, \bibinfo{person}{Dawen Xu}, \bibinfo{person}{Ying Wang}, {and}
  \bibinfo{person}{Fan Chen}.} \bibinfo{year}{2022}\natexlab{}.
\newblock \showarticletitle{MOCCA: A Process Variation Tolerant Systolic DNN
  Accelerator using CNFETs in Monolithic 3D}. In
  \bibinfo{booktitle}{\emph{Proceedings of the Great Lakes Symposium on VLSI
  2022 (GLSVLSI)}}. \bibinfo{pages}{379--382}.
\newblock
\href{https://doi.org/10.1145/3526241.3530380}{doi:\nolinkurl{10.1145/3526241.3530380}}


\bibitem[Farmahini-Farahani et~al\mbox{.}(2015a)]%
        {drama-cal15}
\bibfield{author}{\bibinfo{person}{Amin Farmahini-Farahani},
  \bibinfo{person}{Jung~Ho Ahn}, \bibinfo{person}{Katherine Morrow}, {and}
  \bibinfo{person}{Nam~Sung Kim}.} \bibinfo{year}{2015}\natexlab{a}.
\newblock \showarticletitle{DRAMA: An Architecture for Accelerated Processing
  Near Memory}.
\newblock \bibinfo{journal}{\emph{IEEE Computer Architecture Letters}}
  \bibinfo{volume}{14}, \bibinfo{number}{1} (\bibinfo{year}{2015}),
  \bibinfo{pages}{26--29}.
\newblock
\href{https://doi.org/10.1109/lca.2014.2333735}{doi:\nolinkurl{10.1109/lca.2014.2333735}}


\bibitem[Farmahini-Farahani et~al\mbox{.}(2015b)]%
        {7056040}
\bibfield{author}{\bibinfo{person}{Amin Farmahini-Farahani},
  \bibinfo{person}{Jung~Ho Ahn}, \bibinfo{person}{Katherine Morrow}, {and}
  \bibinfo{person}{Nam~Sung Kim}.} \bibinfo{year}{2015}\natexlab{b}.
\newblock \showarticletitle{NDA: Near-DRAM acceleration architecture leveraging
  commodity DRAM devices and standard memory modules}. In
  \bibinfo{booktitle}{\emph{2015 IEEE 21st International Symposium on High
  Performance Computer Architecture (HPCA)}}. \bibinfo{pages}{283--295}.
\newblock
\href{https://doi.org/10.1109/HPCA.2015.7056040}{doi:\nolinkurl{10.1109/HPCA.2015.7056040}}


\bibitem[Felfel et~al\mbox{.}(2020)]%
        {m3dtft-date20}
\bibfield{author}{\bibinfo{person}{Abdallah~M. Felfel},
  \bibinfo{person}{Kamalika Datta}, \bibinfo{person}{Arko Dutt},
  \bibinfo{person}{Hasita Veluri}, \bibinfo{person}{Ahmed Zaky},
  \bibinfo{person}{Aaron Voon-Yew Thean}, {and} \bibinfo{person}{Mohamed~M.
  Sabry~Aly}.} \bibinfo{year}{2020}\natexlab{}.
\newblock \showarticletitle{Quantifying the Benefits of Monolithic 3D Computing
  Systems Enabled by TFT and RRAM}. In \bibinfo{booktitle}{\emph{Proceedings of
  the 2020 Design, Automation \& Test in Europe Conference (DATE)}}.
  \bibinfo{pages}{43--48}.
\newblock
\href{https://doi.org/10.23919/date48585.2020.9116410}{doi:\nolinkurl{10.23919/date48585.2020.9116410}}


\bibitem[Fernandez et~al\mbox{.}(2020)]%
        {natsa-iccd20}
\bibfield{author}{\bibinfo{person}{Ivan Fernandez}, \bibinfo{person}{Ricardo
  Quislant}, \bibinfo{person}{Eladio Gutierrez}, \bibinfo{person}{Oscar Plata},
  \bibinfo{person}{Christina Giannoula}, \bibinfo{person}{Mohammed Alser},
  \bibinfo{person}{Juan Gomez-Luna}, {and} \bibinfo{person}{Onur Mutlu}.}
  \bibinfo{year}{2020}\natexlab{}.
\newblock \showarticletitle{NATSA: A Near-Data Processing Accelerator for Time
  Series Analysis}. In \bibinfo{booktitle}{\emph{Proceedings of the 38th IEEE
  International Conference on Computer Design (ICCD)}}.
  \bibinfo{pages}{120--129}.
\newblock
\href{https://doi.org/10.1109/iccd50377.2020.00035}{doi:\nolinkurl{10.1109/iccd50377.2020.00035}}


\bibitem[Ferreira et~al\mbox{.}(2022)]%
        {DBLP:conf/micro/Ferreira0GA0SKO22}
\bibfield{author}{\bibinfo{person}{Jo{\~{a}}o~Dinis Ferreira},
  \bibinfo{person}{Gabriel Falc{\~{a}}o}, \bibinfo{person}{Juan
  G{\'{o}}mez{-}Luna}, \bibinfo{person}{Mohammed Alser}, \bibinfo{person}{Lois
  Orosa}, \bibinfo{person}{Mohammad Sadrosadati}, \bibinfo{person}{Jeremie~S.
  Kim}, \bibinfo{person}{Geraldo~F. Oliveira}, \bibinfo{person}{Taha
  Shahroodi}, \bibinfo{person}{Anant Nori}, {and} \bibinfo{person}{Onur
  Mutlu}.} \bibinfo{year}{2022}\natexlab{}.
\newblock \showarticletitle{pLUTo: Enabling Massively Parallel Computation in
  {DRAM} via Lookup Tables}. In \bibinfo{booktitle}{\emph{55th {IEEE/ACM}
  International Symposium on Microarchitecture, {MICRO} 2022, Chicago, IL, USA,
  October 1-5, 2022}}. \bibinfo{publisher}{{IEEE}}, \bibinfo{pages}{900--919}.
\newblock
\href{https://doi.org/10.1109/MICRO56248.2022.00067}{doi:\nolinkurl{10.1109/MICRO56248.2022.00067}}


\bibitem[Fick et~al\mbox{.}(2012)]%
        {centip3de-isscc12}
\bibfield{author}{\bibinfo{person}{David Fick}, \bibinfo{person}{Ronald~G.
  Dreslinski}, \bibinfo{person}{Bharan Giridhar}, \bibinfo{person}{Gyouho Kim},
  \bibinfo{person}{Sangwon Seo}, \bibinfo{person}{Matthew Fojtik},
  \bibinfo{person}{Sudhir Satpathy}, \bibinfo{person}{Yoonmyung Lee},
  \bibinfo{person}{Daeyeon Kim}, \bibinfo{person}{Nurrachman Liu},
  \bibinfo{person}{Michael Wieckowski}, \bibinfo{person}{Gregory Chen},
  \bibinfo{person}{Trevor Mudge}, \bibinfo{person}{Dennis Sylvester}, {and}
  \bibinfo{person}{David Blaauw}.} \bibinfo{year}{2012}\natexlab{}.
\newblock \showarticletitle{Centip3De: A 3930DMIPS/W Configurable
  Near-Threshold 3D Stacked System with 64 ARM Cortex-M3 Cores}. In
  \bibinfo{booktitle}{\emph{2012 IEEE International Solid-State Circuits
  Conference (ISSCC)}}. \bibinfo{pages}{190--192}.
\newblock
\href{https://doi.org/10.1109/isscc.2012.6176970}{doi:\nolinkurl{10.1109/isscc.2012.6176970}}


\bibitem[Forys et~al\mbox{.}(2026)]%
        {heteropanacea-micro26}
\bibfield{author}{\bibinfo{person}{Przemyslaw Forys}, \bibinfo{person}{Can
  Xiao}, \bibinfo{person}{Tony Liu}, \bibinfo{person}{Haoran Wu},
  \bibinfo{person}{Jiayi Nie}, \bibinfo{person}{Rika Antonova},
  \bibinfo{person}{Timothy Jones}, \bibinfo{person}{Robert Mullins},
  \bibinfo{person}{Wayne Luk}, \bibinfo{person}{Aaron Zhao}, {and}
  \bibinfo{person}{George~A. Constantinides}.} \bibinfo{year}{2026}\natexlab{}.
\newblock \bibinfo{title}{When Does Disaggregation Pay? Simulating
  Prefill--Decode--Attention--{FFN} Specialization for Agentic {LLM}
  Inference}.
\newblock \bibinfo{howpublished}{arXiv:2608.03741}.
\newblock


\bibitem[Fu et~al\mbox{.}(2025)]%
        {h2eal-iccad25}
\bibfield{author}{\bibinfo{person}{Zizhuo Fu}, \bibinfo{person}{Xiaotian Guo},
  \bibinfo{person}{Wenxuan Zeng}, \bibinfo{person}{Shuzhang Zhong},
  \bibinfo{person}{Yadong Zhang}, \bibinfo{person}{Peiyu Chen},
  \bibinfo{person}{Runsheng Wang}, \bibinfo{person}{Le Ye}, {and}
  \bibinfo{person}{Meng Li}.} \bibinfo{year}{2025}\natexlab{}.
\newblock \showarticletitle{{H2EAL}: Hybrid-Bonding Architecture with Hybrid
  Sparse Attention for Efficient Long-Context {LLM} Inference}. In
  \bibinfo{booktitle}{\emph{2025 IEEE/ACM International Conference on
  Computer-Aided Design}}.
\newblock
\href{https://doi.org/10.1109/ICCAD66269.2025.11240713}{doi:\nolinkurl{10.1109/ICCAD66269.2025.11240713}}


\bibitem[Fujun et~al\mbox{.}(2020)]%
        {9372039}
\bibfield{author}{\bibinfo{person}{Bai Fujun}, \bibinfo{person}{Jiang Xiping},
  \bibinfo{person}{Wang Song}, \bibinfo{person}{Yu Bing}, \bibinfo{person}{Tan
  Jie}, \bibinfo{person}{Zuo Fengguo}, \bibinfo{person}{Wang Chunjuan},
  \bibinfo{person}{Wang Fan}, \bibinfo{person}{Long Xiaodong},
  \bibinfo{person}{Yu Guoqing}, \bibinfo{person}{Fu Ni}, \bibinfo{person}{Li
  Qiannan}, \bibinfo{person}{Li Hua}, \bibinfo{person}{Wang Kexin},
  \bibinfo{person}{Duan Huifu}, \bibinfo{person}{Bai Liang},
  \bibinfo{person}{Jia Xuerong}, \bibinfo{person}{Li Jin}, \bibinfo{person}{Li
  Mei}, \bibinfo{person}{Wang Zhengwen}, \bibinfo{person}{Hu Sheng},
  \bibinfo{person}{Zhou Jun}, \bibinfo{person}{Zhan Qiong},
  \bibinfo{person}{Sun Peng}, \bibinfo{person}{Yang Daohong},
  \bibinfo{person}{Cheichan Kau}, \bibinfo{person}{David Yang},
  \bibinfo{person}{Ching-Sung Ho}, \bibinfo{person}{Sun Hongbin},
  \bibinfo{person}{Lv Hangbing}, \bibinfo{person}{Liu Ming},
  \bibinfo{person}{Kang Yi}, {and} \bibinfo{person}{Ren Qiwei}.}
  \bibinfo{year}{2020}\natexlab{}.
\newblock \showarticletitle{A Stacked Embedded DRAM Array for LPDDR4/4X using
  Hybrid Bonding 3D Integration with 34GB/s/1Gb 0.88pJ/b Logic-to-Memory
  Interface}. In \bibinfo{booktitle}{\emph{2020 IEEE International Electron
  Devices Meeting (IEDM)}}. \bibinfo{pages}{6.6.1--6.6.4}.
\newblock
\href{https://doi.org/10.1109/IEDM13553.2020.9372039}{doi:\nolinkurl{10.1109/IEDM13553.2020.9372039}}


\bibitem[Gao et~al\mbox{.}(2015)]%
        {ndp-pact15}
\bibfield{author}{\bibinfo{person}{Mingyu Gao}, \bibinfo{person}{Grant Ayers},
  {and} \bibinfo{person}{Christos Kozyrakis}.} \bibinfo{year}{2015}\natexlab{}.
\newblock \showarticletitle{Practical Near-Data Processing for In-Memory
  Analytics Frameworks}. In \bibinfo{booktitle}{\emph{Proceedings of the 24th
  International Conference on Parallel Architectures and Compilation Techniques
  (PACT)}}. \bibinfo{pages}{113--124}.
\newblock
\href{https://doi.org/10.1109/PACT.2015.22}{doi:\nolinkurl{10.1109/PACT.2015.22}}


\bibitem[Gao et~al\mbox{.}(2016)]%
        {draf_isca16}
\bibfield{author}{\bibinfo{person}{Mingyu Gao}, \bibinfo{person}{Christina
  Delimitrou}, \bibinfo{person}{Dimin Niu}, \bibinfo{person}{Krishna~T.
  Malladi}, \bibinfo{person}{Hongzhong Zheng}, \bibinfo{person}{Bob Brennan},
  {and} \bibinfo{person}{Christos Kozyrakis}.} \bibinfo{year}{2016}\natexlab{}.
\newblock \showarticletitle{DRAF: a low-power DRAM-based reconfigurable
  acceleration fabric}. In \bibinfo{booktitle}{\emph{Proceedings of the 43rd
  International Symposium on Computer Architecture}} (Seoul, Republic of Korea)
  \emph{(\bibinfo{series}{ISCA '16})}. \bibinfo{publisher}{IEEE Press},
  \bibinfo{pages}{506–518}.
\newblock
\showISBNx{9781467389471}
\href{https://doi.org/10.1109/ISCA.2016.51}{doi:\nolinkurl{10.1109/ISCA.2016.51}}


\bibitem[Gao and Kozyrakis(2016)]%
        {hrl-hpca16}
\bibfield{author}{\bibinfo{person}{Mingyu Gao} {and} \bibinfo{person}{Christos
  Kozyrakis}.} \bibinfo{year}{2016}\natexlab{}.
\newblock \showarticletitle{HRL: Efficient and Flexible Reconfigurable Logic
  for Near-Data Processing}. In \bibinfo{booktitle}{\emph{Proceedings of the
  22nd IEEE International Symposium on High-Performance Computer Architecture
  (HPCA)}}. \bibinfo{pages}{126--137}.
\newblock
\href{https://doi.org/10.1109/HPCA.2016.7446059}{doi:\nolinkurl{10.1109/HPCA.2016.7446059}}


\bibitem[Gao et~al\mbox{.}(2017)]%
        {10.1145/3037697.3037702}
\bibfield{author}{\bibinfo{person}{Mingyu Gao}, \bibinfo{person}{Jing Pu},
  \bibinfo{person}{Xuan Yang}, \bibinfo{person}{Mark Horowitz}, {and}
  \bibinfo{person}{Christos Kozyrakis}.} \bibinfo{year}{2017}\natexlab{}.
\newblock \showarticletitle{TETRIS: Scalable and Efficient Neural Network
  Acceleration with 3D Memory}. In \bibinfo{booktitle}{\emph{Proceedings of the
  Twenty-Second International Conference on Architectural Support for
  Programming Languages and Operating Systems}} (Xi'an, China)
  \emph{(\bibinfo{series}{ASPLOS '17})}. \bibinfo{publisher}{Association for
  Computing Machinery}, \bibinfo{address}{New York, NY, USA},
  \bibinfo{pages}{751–764}.
\newblock
\showISBNx{9781450344654}
\href{https://doi.org/10.1145/3037697.3037702}{doi:\nolinkurl{10.1145/3037697.3037702}}


\bibitem[Ghodrati et~al\mbox{.}(2020)]%
        {bihiwe-pact20}
\bibfield{author}{\bibinfo{person}{Soroush Ghodrati}, \bibinfo{person}{Hardik
  Sharma}, \bibinfo{person}{Sean Kinzer}, \bibinfo{person}{Amir Yazdanbakhsh},
  \bibinfo{person}{Jongse Park}, \bibinfo{person}{Nam~Sung Kim},
  \bibinfo{person}{Doug Burger}, {and} \bibinfo{person}{Hadi Esmaeilzadeh}.}
  \bibinfo{year}{2020}\natexlab{}.
\newblock \showarticletitle{Mixed-Signal Charge-Domain Acceleration of Deep
  Neural Networks through Interleaved Bit-Partitioned Arithmetic}. In
  \bibinfo{booktitle}{\emph{Proceedings of the 29th International Conference on
  Parallel Architectures and Compilation Techniques (PACT)}}.
  \bibinfo{pages}{399--411}.
\newblock
\href{https://doi.org/10.1145/3410463.3414634}{doi:\nolinkurl{10.1145/3410463.3414634}}


\bibitem[Ghose et~al\mbox{.}(2019)]%
        {pimworkload-ibmjrd19}
\bibfield{author}{\bibinfo{person}{Saugata Ghose}, \bibinfo{person}{Amirali
  Boroumand}, \bibinfo{person}{Jeremie~S. Kim}, \bibinfo{person}{Juan
  G{\'o}mez-Luna}, {and} \bibinfo{person}{Onur Mutlu}.}
  \bibinfo{year}{2019}\natexlab{}.
\newblock \showarticletitle{Processing-in-Memory: A Workload-Driven
  Perspective}.
\newblock \bibinfo{journal}{\emph{IBM Journal of Research and Development}}
  \bibinfo{volume}{63}, \bibinfo{number}{6} (\bibinfo{year}{2019}),
  \bibinfo{pages}{3:1--3:19}.
\newblock
\href{https://doi.org/10.1147/jrd.2019.2934048}{doi:\nolinkurl{10.1147/jrd.2019.2934048}}


\bibitem[Ghosh and Lee(2007)]%
        {smartrefresh-micro07}
\bibfield{author}{\bibinfo{person}{Mrinmoy Ghosh} {and}
  \bibinfo{person}{Hsien-Hsin~S. Lee}.} \bibinfo{year}{2007}\natexlab{}.
\newblock \showarticletitle{Smart Refresh: An Enhanced Memory Controller Design
  for Reducing Energy in Conventional and 3D Die-Stacked DRAMs}. In
  \bibinfo{booktitle}{\emph{Proceedings of the 40th Annual IEEE/ACM
  International Symposium on Microarchitecture (MICRO)}}.
  \bibinfo{pages}{134--145}.
\newblock
\href{https://doi.org/10.1109/micro.2007.4408251}{doi:\nolinkurl{10.1109/micro.2007.4408251}}


\bibitem[Giannoula et~al\mbox{.}(2021)]%
        {syncron-hpca21}
\bibfield{author}{\bibinfo{person}{Christina Giannoula},
  \bibinfo{person}{Nandita Vijaykumar}, \bibinfo{person}{Nikela Papadopoulou},
  \bibinfo{person}{Vasileios Karakostas}, \bibinfo{person}{Ivan Fernandez},
  \bibinfo{person}{Juan Gomez-Luna}, \bibinfo{person}{Lois Orosa},
  \bibinfo{person}{Nectarios Koziris}, \bibinfo{person}{Georgios Goumas}, {and}
  \bibinfo{person}{Onur Mutlu}.} \bibinfo{year}{2021}\natexlab{}.
\newblock \showarticletitle{SynCron: Efficient Synchronization Support for
  Near-Data-Processing Architectures}. In \bibinfo{booktitle}{\emph{Proceedings
  of the 27th IEEE International Symposium on High-Performance Computer
  Architecture (HPCA)}}. \bibinfo{pages}{263--276}.
\newblock
\href{https://doi.org/10.1109/hpca51647.2021.00031}{doi:\nolinkurl{10.1109/hpca51647.2021.00031}}


\bibitem[Glint et~al\mbox{.}(2024)]%
        {glint-aspdac24}
\bibfield{author}{\bibinfo{person}{Tom Glint}, \bibinfo{person}{Manu Awasthi},
  {and} \bibinfo{person}{Joycee Mekie}.} \bibinfo{year}{2024}\natexlab{}.
\newblock \showarticletitle{Hardware-Software Co-Design of a Collaborative DNN
  Accelerator for 3D Stacked Memories with Multi-Channel Data}. In
  \bibinfo{booktitle}{\emph{Proceedings of the 29th Asia and South Pacific
  Design Automation Conference (ASP-DAC)}}. \bibinfo{pages}{454--459}.
\newblock
\href{https://doi.org/10.1109/asp-dac58780.2024.10473935}{doi:\nolinkurl{10.1109/asp-dac58780.2024.10473935}}


\bibitem[Gomes et~al\mbox{.}(2020)]%
        {lakefield-isscc20}
\bibfield{author}{\bibinfo{person}{Wilfred Gomes}, \bibinfo{person}{Sanjeev
  Khushu}, \bibinfo{person}{Doug~B. Ingerly}, \bibinfo{person}{Patrick~N.
  Stover}, \bibinfo{person}{Nasirul~I. Chowdhury}, \bibinfo{person}{Frank
  O'Mahony}, \bibinfo{person}{Ajay Balankutty}, \bibinfo{person}{Noam Dolev},
  \bibinfo{person}{Martin~G. Dixon}, \bibinfo{person}{Lei Jiang},
  \bibinfo{person}{Surya Prekke}, \bibinfo{person}{Biswajit Patra},
  \bibinfo{person}{Pavel~V. Rott}, {and} \bibinfo{person}{Rajesh Kumar}.}
  \bibinfo{year}{2020}\natexlab{}.
\newblock \showarticletitle{Lakefield and Mobility Compute: A 3D Stacked 10nm
  and 22FFL Hybrid Processor System in 12$\times$12mm$^2$, 1mm
  Package-on-Package}. In \bibinfo{booktitle}{\emph{2020 IEEE International
  Solid-State Circuits Conference (ISSCC)}}. \bibinfo{pages}{144--146}.
\newblock
\href{https://doi.org/10.1109/isscc19947.2020.9062957}{doi:\nolinkurl{10.1109/isscc19947.2020.9062957}}


\bibitem[Gomes et~al\mbox{.}(2022)]%
        {9731673}
\bibfield{author}{\bibinfo{person}{Wilfred Gomes}, \bibinfo{person}{Altug
  Koker}, \bibinfo{person}{Pat Stover}, \bibinfo{person}{Doug Ingerly},
  \bibinfo{person}{Scott Siers}, \bibinfo{person}{Srikrishnan Venkataraman},
  \bibinfo{person}{Chris Pelto}, \bibinfo{person}{Tejas Shah},
  \bibinfo{person}{Amreesh Rao}, \bibinfo{person}{Frank O'Mahony},
  \bibinfo{person}{Eric Karl}, \bibinfo{person}{Lance Cheney},
  \bibinfo{person}{Iqbal Rajwani}, \bibinfo{person}{Hemant Jain},
  \bibinfo{person}{Ryan Cortez}, \bibinfo{person}{Arun Chandrasekhar},
  \bibinfo{person}{Basavaraj Kanthi}, {and} \bibinfo{person}{Raja Koduri}.}
  \bibinfo{year}{2022}\natexlab{}.
\newblock \showarticletitle{Ponte Vecchio: A Multi-Tile 3D Stacked Processor
  for Exascale Computing}. In \bibinfo{booktitle}{\emph{2022 IEEE International
  Solid-State Circuits Conference (ISSCC)}}, Vol.~\bibinfo{volume}{65}.
  \bibinfo{pages}{42--44}.
\newblock
\href{https://doi.org/10.1109/ISSCC42614.2022.9731673}{doi:\nolinkurl{10.1109/ISSCC42614.2022.9731673}}


\bibitem[Gopireddy and Torrellas(2019)]%
        {m3dproc-isca19}
\bibfield{author}{\bibinfo{person}{Bhargava Gopireddy} {and}
  \bibinfo{person}{Josep Torrellas}.} \bibinfo{year}{2019}\natexlab{}.
\newblock \showarticletitle{Designing Vertical Processors in Monolithic 3D}. In
  \bibinfo{booktitle}{\emph{Proceedings of the 46th Annual International
  Symposium on Computer Architecture (ISCA)}}. \bibinfo{pages}{643--656}.
\newblock
\href{https://doi.org/10.1145/3307650.3322233}{doi:\nolinkurl{10.1145/3307650.3322233}}


\bibitem[Grattafiori et~al\mbox{.}(2024)]%
        {grattafiori2024llama3herdmodels}
\bibfield{author}{\bibinfo{person}{Aaron Grattafiori},
  \bibinfo{person}{Abhimanyu Dubey}, \bibinfo{person}{Abhinav Jauhri},
  \bibinfo{person}{Abhinav Pandey}, \bibinfo{person}{Abhishek Kadian},
  \bibinfo{person}{Ahmad Al-Dahle}, \bibinfo{person}{Aiesha Letman},
  \bibinfo{person}{Akhil Mathur}, \bibinfo{person}{Alan Schelten},
  \bibinfo{person}{Alex Vaughan}, \bibinfo{person}{Amy Yang},
  \bibinfo{person}{Angela Fan}, \bibinfo{person}{Anirudh Goyal},
  \bibinfo{person}{Anthony Hartshorn}, \bibinfo{person}{Aobo Yang},
  \bibinfo{person}{Archi Mitra}, \bibinfo{person}{Archie Sravankumar},
  \bibinfo{person}{Artem Korenev}, \bibinfo{person}{Arthur Hinsvark},
  \bibinfo{person}{Arun Rao}, \bibinfo{person}{Aston Zhang},
  \bibinfo{person}{Aurelien Rodriguez}, \bibinfo{person}{Austen Gregerson},
  \bibinfo{person}{Ava Spataru}, \bibinfo{person}{Baptiste Roziere},
  \bibinfo{person}{Bethany Biron}, \bibinfo{person}{Binh Tang},
  \bibinfo{person}{Bobbie Chern}, \bibinfo{person}{Charlotte Caucheteux},
  \bibinfo{person}{Chaya Nayak}, \bibinfo{person}{Chloe Bi},
  \bibinfo{person}{Chris Marra}, \bibinfo{person}{Chris McConnell},
  \bibinfo{person}{Christian Keller}, \bibinfo{person}{Christophe Touret},
  \bibinfo{person}{Chunyang Wu}, \bibinfo{person}{Corinne Wong},
  \bibinfo{person}{Cristian~Canton Ferrer}, \bibinfo{person}{Cyrus Nikolaidis},
  \bibinfo{person}{Damien Allonsius}, \bibinfo{person}{Daniel Song},
  \bibinfo{person}{Danielle Pintz}, \bibinfo{person}{Danny Livshits},
  \bibinfo{person}{Danny Wyatt}, \bibinfo{person}{David Esiobu},
  \bibinfo{person}{Dhruv Choudhary}, \bibinfo{person}{Dhruv Mahajan},
  \bibinfo{person}{Diego Garcia-Olano}, \bibinfo{person}{Diego Perino},
  \bibinfo{person}{Dieuwke Hupkes}, \bibinfo{person}{Egor Lakomkin},
  \bibinfo{person}{Ehab AlBadawy}, \bibinfo{person}{Elina Lobanova},
  \bibinfo{person}{Emily Dinan}, \bibinfo{person}{Eric~Michael Smith},
  \bibinfo{person}{Filip Radenovic}, \bibinfo{person}{Francisco Guzmán},
  \bibinfo{person}{Frank Zhang}, \bibinfo{person}{Gabriel Synnaeve},
  \bibinfo{person}{Gabrielle Lee}, \bibinfo{person}{Georgia~Lewis Anderson},
  \bibinfo{person}{Govind Thattai}, \bibinfo{person}{Graeme Nail},
  \bibinfo{person}{Gregoire Mialon}, \bibinfo{person}{Guan Pang},
  \bibinfo{person}{Guillem Cucurell}, \bibinfo{person}{Hailey Nguyen},
  \bibinfo{person}{Hannah Korevaar}, \bibinfo{person}{Hu Xu},
  \bibinfo{person}{Hugo Touvron}, \bibinfo{person}{Iliyan Zarov},
  \bibinfo{person}{Imanol~Arrieta Ibarra}, \bibinfo{person}{Isabel Kloumann},
  \bibinfo{person}{Ishan Misra}, \bibinfo{person}{Ivan Evtimov},
  \bibinfo{person}{Jack Zhang}, \bibinfo{person}{Jade Copet},
  \bibinfo{person}{Jaewon Lee}, \bibinfo{person}{Jan Geffert},
  \bibinfo{person}{Jana Vranes}, \bibinfo{person}{Jason Park},
  \bibinfo{person}{Jay Mahadeokar}, \bibinfo{person}{Jeet Shah},
  \bibinfo{person}{Jelmer van~der Linde}, \bibinfo{person}{Jennifer Billock},
  \bibinfo{person}{Jenny Hong}, \bibinfo{person}{Jenya Lee},
  \bibinfo{person}{Jeremy Fu}, \bibinfo{person}{Jianfeng Chi},
  \bibinfo{person}{Jianyu Huang}, \bibinfo{person}{Jiawen Liu},
  \bibinfo{person}{Jie Wang}, \bibinfo{person}{Jiecao Yu},
  \bibinfo{person}{Joanna Bitton}, \bibinfo{person}{Joe Spisak},
  \bibinfo{person}{Jongsoo Park}, \bibinfo{person}{Joseph Rocca},
  \bibinfo{person}{Joshua Johnstun}, \bibinfo{person}{Joshua Saxe},
  \bibinfo{person}{Junteng Jia}, \bibinfo{person}{Kalyan~Vasuden Alwala},
  \bibinfo{person}{Karthik Prasad}, \bibinfo{person}{Kartikeya Upasani},
  \bibinfo{person}{Kate Plawiak}, \bibinfo{person}{Ke Li},
  \bibinfo{person}{Kenneth Heafield}, \bibinfo{person}{Kevin Stone},
  \bibinfo{person}{Khalid El-Arini}, \bibinfo{person}{Krithika Iyer},
  \bibinfo{person}{Kshitiz Malik}, \bibinfo{person}{Kuenley Chiu},
  \bibinfo{person}{Kunal Bhalla}, \bibinfo{person}{Kushal Lakhotia},
  \bibinfo{person}{Lauren Rantala-Yeary}, \bibinfo{person}{Laurens van~der
  Maaten}, \bibinfo{person}{Lawrence Chen}, \bibinfo{person}{Liang Tan},
  \bibinfo{person}{Liz Jenkins}, \bibinfo{person}{Louis Martin},
  \bibinfo{person}{Lovish Madaan}, \bibinfo{person}{Lubo Malo},
  \bibinfo{person}{Lukas Blecher}, \bibinfo{person}{Lukas Landzaat},
  \bibinfo{person}{Luke de Oliveira}, \bibinfo{person}{Madeline Muzzi},
  \bibinfo{person}{Mahesh Pasupuleti}, \bibinfo{person}{Mannat Singh},
  \bibinfo{person}{Manohar Paluri}, \bibinfo{person}{Marcin Kardas},
  \bibinfo{person}{Maria Tsimpoukelli}, \bibinfo{person}{Mathew Oldham},
  \bibinfo{person}{Mathieu Rita}, \bibinfo{person}{Maya Pavlova},
  \bibinfo{person}{Melanie Kambadur}, \bibinfo{person}{Mike Lewis},
  \bibinfo{person}{Min Si}, \bibinfo{person}{Mitesh~Kumar Singh},
  \bibinfo{person}{Mona Hassan}, \bibinfo{person}{Naman Goyal},
  \bibinfo{person}{Narjes Torabi}, \bibinfo{person}{Nikolay Bashlykov},
  \bibinfo{person}{Nikolay Bogoychev}, \bibinfo{person}{Niladri Chatterji},
  \bibinfo{person}{Ning Zhang}, \bibinfo{person}{Olivier Duchenne},
  \bibinfo{person}{Onur Çelebi}, \bibinfo{person}{Patrick Alrassy},
  \bibinfo{person}{Pengchuan Zhang}, \bibinfo{person}{Pengwei Li},
  \bibinfo{person}{Petar Vasic}, \bibinfo{person}{Peter Weng},
  \bibinfo{person}{Prajjwal Bhargava}, \bibinfo{person}{Pratik Dubal},
  \bibinfo{person}{Praveen Krishnan}, \bibinfo{person}{Punit~Singh Koura},
  \bibinfo{person}{Puxin Xu}, \bibinfo{person}{Qing He},
  \bibinfo{person}{Qingxiao Dong}, \bibinfo{person}{Ragavan Srinivasan},
  \bibinfo{person}{Raj Ganapathy}, \bibinfo{person}{Ramon Calderer},
  \bibinfo{person}{Ricardo~Silveira Cabral}, \bibinfo{person}{Robert Stojnic},
  \bibinfo{person}{Roberta Raileanu}, \bibinfo{person}{Rohan Maheswari},
  \bibinfo{person}{Rohit Girdhar}, \bibinfo{person}{Rohit Patel},
  \bibinfo{person}{Romain Sauvestre}, \bibinfo{person}{Ronnie Polidoro},
  \bibinfo{person}{Roshan Sumbaly}, \bibinfo{person}{Ross Taylor},
  \bibinfo{person}{Ruan Silva}, \bibinfo{person}{Rui Hou}, \bibinfo{person}{Rui
  Wang}, \bibinfo{person}{Saghar Hosseini}, \bibinfo{person}{Sahana
  Chennabasappa}, \bibinfo{person}{Sanjay Singh}, \bibinfo{person}{Sean Bell},
  \bibinfo{person}{Seohyun~Sonia Kim}, \bibinfo{person}{Sergey Edunov},
  \bibinfo{person}{Shaoliang Nie}, \bibinfo{person}{Sharan Narang},
  \bibinfo{person}{Sharath Raparthy}, \bibinfo{person}{Sheng Shen},
  \bibinfo{person}{Shengye Wan}, \bibinfo{person}{Shruti Bhosale},
  \bibinfo{person}{Shun Zhang}, \bibinfo{person}{Simon Vandenhende},
  \bibinfo{person}{Soumya Batra}, \bibinfo{person}{Spencer Whitman},
  \bibinfo{person}{Sten Sootla}, \bibinfo{person}{Stephane Collot},
  \bibinfo{person}{Suchin Gururangan}, \bibinfo{person}{Sydney Borodinsky},
  \bibinfo{person}{Tamar Herman}, \bibinfo{person}{Tara Fowler},
  \bibinfo{person}{Tarek Sheasha}, \bibinfo{person}{Thomas Georgiou},
  \bibinfo{person}{Thomas Scialom}, \bibinfo{person}{Tobias Speckbacher},
  \bibinfo{person}{Todor Mihaylov}, \bibinfo{person}{Tong Xiao},
  \bibinfo{person}{Ujjwal Karn}, \bibinfo{person}{Vedanuj Goswami},
  \bibinfo{person}{Vibhor Gupta}, \bibinfo{person}{Vignesh Ramanathan},
  \bibinfo{person}{Viktor Kerkez}, \bibinfo{person}{Vincent Gonguet},
  \bibinfo{person}{Virginie Do}, \bibinfo{person}{Vish Vogeti},
  \bibinfo{person}{Vítor Albiero}, \bibinfo{person}{Vladan Petrovic},
  \bibinfo{person}{Weiwei Chu}, \bibinfo{person}{Wenhan Xiong},
  \bibinfo{person}{Wenyin Fu}, \bibinfo{person}{Whitney Meers},
  \bibinfo{person}{Xavier Martinet}, \bibinfo{person}{Xiaodong Wang},
  \bibinfo{person}{Xiaofang Wang}, \bibinfo{person}{Xiaoqing~Ellen Tan},
  \bibinfo{person}{Xide Xia}, \bibinfo{person}{Xinfeng Xie},
  \bibinfo{person}{Xuchao Jia}, \bibinfo{person}{Xuewei Wang},
  \bibinfo{person}{Yaelle Goldschlag}, \bibinfo{person}{Yashesh Gaur},
  \bibinfo{person}{Yasmine Babaei}, \bibinfo{person}{Yi Wen},
  \bibinfo{person}{Yiwen Song}, \bibinfo{person}{Yuchen Zhang},
  \bibinfo{person}{Yue Li}, \bibinfo{person}{Yuning Mao},
  \bibinfo{person}{Zacharie~Delpierre Coudert}, \bibinfo{person}{Zheng Yan},
  \bibinfo{person}{Zhengxing Chen}, \bibinfo{person}{Zoe Papakipos},
  \bibinfo{person}{Aaditya Singh}, \bibinfo{person}{Aayushi Srivastava},
  \bibinfo{person}{Abha Jain}, \bibinfo{person}{Adam Kelsey},
  \bibinfo{person}{Adam Shajnfeld}, \bibinfo{person}{Adithya Gangidi},
  \bibinfo{person}{Adolfo Victoria}, \bibinfo{person}{Ahuva Goldstand},
  \bibinfo{person}{Ajay Menon}, \bibinfo{person}{Ajay Sharma},
  \bibinfo{person}{Alex Boesenberg}, \bibinfo{person}{Alexei Baevski},
  \bibinfo{person}{Allie Feinstein}, \bibinfo{person}{Amanda Kallet},
  \bibinfo{person}{Amit Sangani}, \bibinfo{person}{Amos Teo},
  \bibinfo{person}{Anam Yunus}, \bibinfo{person}{Andrei Lupu},
  \bibinfo{person}{Andres Alvarado}, \bibinfo{person}{Andrew Caples},
  \bibinfo{person}{Andrew Gu}, \bibinfo{person}{Andrew Ho},
  \bibinfo{person}{Andrew Poulton}, \bibinfo{person}{Andrew Ryan},
  \bibinfo{person}{Ankit Ramchandani}, \bibinfo{person}{Annie Dong},
  \bibinfo{person}{Annie Franco}, \bibinfo{person}{Anuj Goyal},
  \bibinfo{person}{Aparajita Saraf}, \bibinfo{person}{Arkabandhu Chowdhury},
  \bibinfo{person}{Ashley Gabriel}, \bibinfo{person}{Ashwin Bharambe},
  \bibinfo{person}{Assaf Eisenman}, \bibinfo{person}{Azadeh Yazdan},
  \bibinfo{person}{Beau James}, \bibinfo{person}{Ben Maurer},
  \bibinfo{person}{Benjamin Leonhardi}, \bibinfo{person}{Bernie Huang},
  \bibinfo{person}{Beth Loyd}, \bibinfo{person}{Beto~De Paola},
  \bibinfo{person}{Bhargavi Paranjape}, \bibinfo{person}{Bing Liu},
  \bibinfo{person}{Bo Wu}, \bibinfo{person}{Boyu Ni}, \bibinfo{person}{Braden
  Hancock}, \bibinfo{person}{Bram Wasti}, \bibinfo{person}{Brandon Spence},
  \bibinfo{person}{Brani Stojkovic}, \bibinfo{person}{Brian Gamido},
  \bibinfo{person}{Britt Montalvo}, \bibinfo{person}{Carl Parker},
  \bibinfo{person}{Carly Burton}, \bibinfo{person}{Catalina Mejia},
  \bibinfo{person}{Ce Liu}, \bibinfo{person}{Changhan Wang},
  \bibinfo{person}{Changkyu Kim}, \bibinfo{person}{Chao Zhou},
  \bibinfo{person}{Chester Hu}, \bibinfo{person}{Ching-Hsiang Chu},
  \bibinfo{person}{Chris Cai}, \bibinfo{person}{Chris Tindal},
  \bibinfo{person}{Christoph Feichtenhofer}, \bibinfo{person}{Cynthia Gao},
  \bibinfo{person}{Damon Civin}, \bibinfo{person}{Dana Beaty},
  \bibinfo{person}{Daniel Kreymer}, \bibinfo{person}{Daniel Li},
  \bibinfo{person}{David Adkins}, \bibinfo{person}{David Xu},
  \bibinfo{person}{Davide Testuggine}, \bibinfo{person}{Delia David},
  \bibinfo{person}{Devi Parikh}, \bibinfo{person}{Diana Liskovich},
  \bibinfo{person}{Didem Foss}, \bibinfo{person}{Dingkang Wang},
  \bibinfo{person}{Duc Le}, \bibinfo{person}{Dustin Holland},
  \bibinfo{person}{Edward Dowling}, \bibinfo{person}{Eissa Jamil},
  \bibinfo{person}{Elaine Montgomery}, \bibinfo{person}{Eleonora Presani},
  \bibinfo{person}{Emily Hahn}, \bibinfo{person}{Emily Wood},
  \bibinfo{person}{Eric-Tuan Le}, \bibinfo{person}{Erik Brinkman},
  \bibinfo{person}{Esteban Arcaute}, \bibinfo{person}{Evan Dunbar},
  \bibinfo{person}{Evan Smothers}, \bibinfo{person}{Fei Sun},
  \bibinfo{person}{Felix Kreuk}, \bibinfo{person}{Feng Tian},
  \bibinfo{person}{Filippos Kokkinos}, \bibinfo{person}{Firat Ozgenel},
  \bibinfo{person}{Francesco Caggioni}, \bibinfo{person}{Frank Kanayet},
  \bibinfo{person}{Frank Seide}, \bibinfo{person}{Gabriela~Medina Florez},
  \bibinfo{person}{Gabriella Schwarz}, \bibinfo{person}{Gada Badeer},
  \bibinfo{person}{Georgia Swee}, \bibinfo{person}{Gil Halpern},
  \bibinfo{person}{Grant Herman}, \bibinfo{person}{Grigory Sizov},
  \bibinfo{person}{Guangyi}, \bibinfo{person}{Zhang}, \bibinfo{person}{Guna
  Lakshminarayanan}, \bibinfo{person}{Hakan Inan}, \bibinfo{person}{Hamid
  Shojanazeri}, \bibinfo{person}{Han Zou}, \bibinfo{person}{Hannah Wang},
  \bibinfo{person}{Hanwen Zha}, \bibinfo{person}{Haroun Habeeb},
  \bibinfo{person}{Harrison Rudolph}, \bibinfo{person}{Helen Suk},
  \bibinfo{person}{Henry Aspegren}, \bibinfo{person}{Hunter Goldman},
  \bibinfo{person}{Hongyuan Zhan}, \bibinfo{person}{Ibrahim Damlaj},
  \bibinfo{person}{Igor Molybog}, \bibinfo{person}{Igor Tufanov},
  \bibinfo{person}{Ilias Leontiadis}, \bibinfo{person}{Irina-Elena Veliche},
  \bibinfo{person}{Itai Gat}, \bibinfo{person}{Jake Weissman},
  \bibinfo{person}{James Geboski}, \bibinfo{person}{James Kohli},
  \bibinfo{person}{Janice Lam}, \bibinfo{person}{Japhet Asher},
  \bibinfo{person}{Jean-Baptiste Gaya}, \bibinfo{person}{Jeff Marcus},
  \bibinfo{person}{Jeff Tang}, \bibinfo{person}{Jennifer Chan},
  \bibinfo{person}{Jenny Zhen}, \bibinfo{person}{Jeremy Reizenstein},
  \bibinfo{person}{Jeremy Teboul}, \bibinfo{person}{Jessica Zhong},
  \bibinfo{person}{Jian Jin}, \bibinfo{person}{Jingyi Yang},
  \bibinfo{person}{Joe Cummings}, \bibinfo{person}{Jon Carvill},
  \bibinfo{person}{Jon Shepard}, \bibinfo{person}{Jonathan McPhie},
  \bibinfo{person}{Jonathan Torres}, \bibinfo{person}{Josh Ginsburg},
  \bibinfo{person}{Junjie Wang}, \bibinfo{person}{Kai Wu},
  \bibinfo{person}{Kam~Hou U}, \bibinfo{person}{Karan Saxena},
  \bibinfo{person}{Kartikay Khandelwal}, \bibinfo{person}{Katayoun Zand},
  \bibinfo{person}{Kathy Matosich}, \bibinfo{person}{Kaushik Veeraraghavan},
  \bibinfo{person}{Kelly Michelena}, \bibinfo{person}{Keqian Li},
  \bibinfo{person}{Kiran Jagadeesh}, \bibinfo{person}{Kun Huang},
  \bibinfo{person}{Kunal Chawla}, \bibinfo{person}{Kyle Huang},
  \bibinfo{person}{Lailin Chen}, \bibinfo{person}{Lakshya Garg},
  \bibinfo{person}{Lavender A}, \bibinfo{person}{Leandro Silva},
  \bibinfo{person}{Lee Bell}, \bibinfo{person}{Lei Zhang},
  \bibinfo{person}{Liangpeng Guo}, \bibinfo{person}{Licheng Yu},
  \bibinfo{person}{Liron Moshkovich}, \bibinfo{person}{Luca Wehrstedt},
  \bibinfo{person}{Madian Khabsa}, \bibinfo{person}{Manav Avalani},
  \bibinfo{person}{Manish Bhatt}, \bibinfo{person}{Martynas Mankus},
  \bibinfo{person}{Matan Hasson}, \bibinfo{person}{Matthew Lennie},
  \bibinfo{person}{Matthias Reso}, \bibinfo{person}{Maxim Groshev},
  \bibinfo{person}{Maxim Naumov}, \bibinfo{person}{Maya Lathi},
  \bibinfo{person}{Meghan Keneally}, \bibinfo{person}{Miao Liu},
  \bibinfo{person}{Michael~L. Seltzer}, \bibinfo{person}{Michal Valko},
  \bibinfo{person}{Michelle Restrepo}, \bibinfo{person}{Mihir Patel},
  \bibinfo{person}{Mik Vyatskov}, \bibinfo{person}{Mikayel Samvelyan},
  \bibinfo{person}{Mike Clark}, \bibinfo{person}{Mike Macey},
  \bibinfo{person}{Mike Wang}, \bibinfo{person}{Miquel~Jubert Hermoso},
  \bibinfo{person}{Mo Metanat}, \bibinfo{person}{Mohammad Rastegari},
  \bibinfo{person}{Munish Bansal}, \bibinfo{person}{Nandhini Santhanam},
  \bibinfo{person}{Natascha Parks}, \bibinfo{person}{Natasha White},
  \bibinfo{person}{Navyata Bawa}, \bibinfo{person}{Nayan Singhal},
  \bibinfo{person}{Nick Egebo}, \bibinfo{person}{Nicolas Usunier},
  \bibinfo{person}{Nikhil Mehta}, \bibinfo{person}{Nikolay~Pavlovich Laptev},
  \bibinfo{person}{Ning Dong}, \bibinfo{person}{Norman Cheng},
  \bibinfo{person}{Oleg Chernoguz}, \bibinfo{person}{Olivia Hart},
  \bibinfo{person}{Omkar Salpekar}, \bibinfo{person}{Ozlem Kalinli},
  \bibinfo{person}{Parkin Kent}, \bibinfo{person}{Parth Parekh},
  \bibinfo{person}{Paul Saab}, \bibinfo{person}{Pavan Balaji},
  \bibinfo{person}{Pedro Rittner}, \bibinfo{person}{Philip Bontrager},
  \bibinfo{person}{Pierre Roux}, \bibinfo{person}{Piotr Dollar},
  \bibinfo{person}{Polina Zvyagina}, \bibinfo{person}{Prashant Ratanchandani},
  \bibinfo{person}{Pritish Yuvraj}, \bibinfo{person}{Qian Liang},
  \bibinfo{person}{Rachad Alao}, \bibinfo{person}{Rachel Rodriguez},
  \bibinfo{person}{Rafi Ayub}, \bibinfo{person}{Raghotham Murthy},
  \bibinfo{person}{Raghu Nayani}, \bibinfo{person}{Rahul Mitra},
  \bibinfo{person}{Rangaprabhu Parthasarathy}, \bibinfo{person}{Raymond Li},
  \bibinfo{person}{Rebekkah Hogan}, \bibinfo{person}{Robin Battey},
  \bibinfo{person}{Rocky Wang}, \bibinfo{person}{Russ Howes},
  \bibinfo{person}{Ruty Rinott}, \bibinfo{person}{Sachin Mehta},
  \bibinfo{person}{Sachin Siby}, \bibinfo{person}{Sai~Jayesh Bondu},
  \bibinfo{person}{Samyak Datta}, \bibinfo{person}{Sara Chugh},
  \bibinfo{person}{Sara Hunt}, \bibinfo{person}{Sargun Dhillon},
  \bibinfo{person}{Sasha Sidorov}, \bibinfo{person}{Satadru Pan},
  \bibinfo{person}{Saurabh Mahajan}, \bibinfo{person}{Saurabh Verma},
  \bibinfo{person}{Seiji Yamamoto}, \bibinfo{person}{Sharadh Ramaswamy},
  \bibinfo{person}{Shaun Lindsay}, \bibinfo{person}{Shaun Lindsay},
  \bibinfo{person}{Sheng Feng}, \bibinfo{person}{Shenghao Lin},
  \bibinfo{person}{Shengxin~Cindy Zha}, \bibinfo{person}{Shishir Patil},
  \bibinfo{person}{Shiva Shankar}, \bibinfo{person}{Shuqiang Zhang},
  \bibinfo{person}{Shuqiang Zhang}, \bibinfo{person}{Sinong Wang},
  \bibinfo{person}{Sneha Agarwal}, \bibinfo{person}{Soji Sajuyigbe},
  \bibinfo{person}{Soumith Chintala}, \bibinfo{person}{Stephanie Max},
  \bibinfo{person}{Stephen Chen}, \bibinfo{person}{Steve Kehoe},
  \bibinfo{person}{Steve Satterfield}, \bibinfo{person}{Sudarshan
  Govindaprasad}, \bibinfo{person}{Sumit Gupta}, \bibinfo{person}{Summer Deng},
  \bibinfo{person}{Sungmin Cho}, \bibinfo{person}{Sunny Virk},
  \bibinfo{person}{Suraj Subramanian}, \bibinfo{person}{Sy Choudhury},
  \bibinfo{person}{Sydney Goldman}, \bibinfo{person}{Tal Remez},
  \bibinfo{person}{Tamar Glaser}, \bibinfo{person}{Tamara Best},
  \bibinfo{person}{Thilo Koehler}, \bibinfo{person}{Thomas Robinson},
  \bibinfo{person}{Tianhe Li}, \bibinfo{person}{Tianjun Zhang},
  \bibinfo{person}{Tim Matthews}, \bibinfo{person}{Timothy Chou},
  \bibinfo{person}{Tzook Shaked}, \bibinfo{person}{Varun Vontimitta},
  \bibinfo{person}{Victoria Ajayi}, \bibinfo{person}{Victoria Montanez},
  \bibinfo{person}{Vijai Mohan}, \bibinfo{person}{Vinay~Satish Kumar},
  \bibinfo{person}{Vishal Mangla}, \bibinfo{person}{Vlad Ionescu},
  \bibinfo{person}{Vlad Poenaru}, \bibinfo{person}{Vlad~Tiberiu Mihailescu},
  \bibinfo{person}{Vladimir Ivanov}, \bibinfo{person}{Wei Li},
  \bibinfo{person}{Wenchen Wang}, \bibinfo{person}{Wenwen Jiang},
  \bibinfo{person}{Wes Bouaziz}, \bibinfo{person}{Will Constable},
  \bibinfo{person}{Xiaocheng Tang}, \bibinfo{person}{Xiaojian Wu},
  \bibinfo{person}{Xiaolan Wang}, \bibinfo{person}{Xilun Wu},
  \bibinfo{person}{Xinbo Gao}, \bibinfo{person}{Yaniv Kleinman},
  \bibinfo{person}{Yanjun Chen}, \bibinfo{person}{Ye Hu}, \bibinfo{person}{Ye
  Jia}, \bibinfo{person}{Ye Qi}, \bibinfo{person}{Yenda Li},
  \bibinfo{person}{Yilin Zhang}, \bibinfo{person}{Ying Zhang},
  \bibinfo{person}{Yossi Adi}, \bibinfo{person}{Youngjin Nam},
  \bibinfo{person}{Yu}, \bibinfo{person}{Wang}, \bibinfo{person}{Yu Zhao},
  \bibinfo{person}{Yuchen Hao}, \bibinfo{person}{Yundi Qian},
  \bibinfo{person}{Yunlu Li}, \bibinfo{person}{Yuzi He}, \bibinfo{person}{Zach
  Rait}, \bibinfo{person}{Zachary DeVito}, \bibinfo{person}{Zef Rosnbrick},
  \bibinfo{person}{Zhaoduo Wen}, \bibinfo{person}{Zhenyu Yang},
  \bibinfo{person}{Zhiwei Zhao}, {and} \bibinfo{person}{Zhiyu Ma}.}
  \bibinfo{year}{2024}\natexlab{}.
\newblock \bibinfo{title}{{The Llama 3 Herd of Models}}.
\newblock \bibinfo{howpublished}{arXiv:2407.21783 [cs.AI]}.
\newblock


\bibitem[Gu and Dao(2024)]%
        {gu2024mamba}
\bibfield{author}{\bibinfo{person}{Albert Gu} {and} \bibinfo{person}{Tri Dao}.}
  \bibinfo{year}{2024}\natexlab{}.
\newblock \showarticletitle{{Mamba: Linear-Time Sequence Modeling with
  Selective State Spaces}}. In \bibinfo{booktitle}{\emph{First Conference on
  Language Modeling}}.
\newblock


\bibitem[Gu et~al\mbox{.}(2020)]%
        {9138985}
\bibfield{author}{\bibinfo{person}{Peng Gu}, \bibinfo{person}{Xinfeng Xie},
  \bibinfo{person}{Yufei Ding}, \bibinfo{person}{Guoyang Chen},
  \bibinfo{person}{Weifeng Zhang}, \bibinfo{person}{Dimin Niu}, {and}
  \bibinfo{person}{Yuan Xie}.} \bibinfo{year}{2020}\natexlab{}.
\newblock \showarticletitle{iPIM: Programmable In-Memory Image Processing
  Accelerator Using Near-Bank Architecture}. In \bibinfo{booktitle}{\emph{2020
  ACM/IEEE 47th Annual International Symposium on Computer Architecture
  (ISCA)}}. \bibinfo{pages}{804--817}.
\newblock
\href{https://doi.org/10.1109/ISCA45697.2020.00071}{doi:\nolinkurl{10.1109/ISCA45697.2020.00071}}


\bibitem[Gu et~al\mbox{.}(2021)]%
        {dlux-tcad21}
\bibfield{author}{\bibinfo{person}{Peng Gu}, \bibinfo{person}{Xinfeng Xie},
  \bibinfo{person}{Shuangchen Li}, \bibinfo{person}{Dimin Niu},
  \bibinfo{person}{Hongzhong Zheng}, \bibinfo{person}{Krishna~T. Malladi},
  {and} \bibinfo{person}{Yuan Xie}.} \bibinfo{year}{2021}\natexlab{}.
\newblock \showarticletitle{DLUX: A LUT-Based Near-Bank Accelerator for Data
  Center Deep Learning Training Workloads}.
\newblock \bibinfo{journal}{\emph{IEEE Transactions on Computer-Aided Design of
  Integrated Circuits and Systems}} \bibinfo{volume}{40}, \bibinfo{number}{8}
  (\bibinfo{year}{2021}), \bibinfo{pages}{1586--1599}.
\newblock
\href{https://doi.org/10.1109/TCAD.2020.3021336}{doi:\nolinkurl{10.1109/TCAD.2020.3021336}}


\bibitem[Guo et~al\mbox{.}(2025)]%
        {guo2025transitivearrayefficientgemm}
\bibfield{author}{\bibinfo{person}{Cong Guo}, \bibinfo{person}{Chiyue Wei},
  \bibinfo{person}{Jiaming Tang}, \bibinfo{person}{Bowen Duan},
  \bibinfo{person}{Song Han}, \bibinfo{person}{Hai Li}, {and}
  \bibinfo{person}{Yiran Chen}.} \bibinfo{year}{2025}\natexlab{}.
\newblock \bibinfo{title}{Transitive Array: An Efficient GEMM Accelerator with
  Result Reuse}.
\newblock
\showeprint[arxiv]{2504.16339}~[cs.AR]
\urldef\tempurl%
\url{https://arxiv.org/abs/2504.16339}
\showURL{%
\tempurl}


\bibitem[Hadidi et~al\mbox{.}(2017a)]%
        {hmcchar-iiswc17}
\bibfield{author}{\bibinfo{person}{Ramyad Hadidi}, \bibinfo{person}{Bahar
  Asgari}, \bibinfo{person}{Burhan~Ahmad Mudassar}, \bibinfo{person}{Saibal
  Mukhopadhyay}, \bibinfo{person}{Sudhakar Yalamanchili}, {and}
  \bibinfo{person}{Hyesoon Kim}.} \bibinfo{year}{2017}\natexlab{a}.
\newblock \showarticletitle{Demystifying the Characteristics of 3D-Stacked
  Memories: A Case Study for Hybrid Memory Cube}. In
  \bibinfo{booktitle}{\emph{Proceedings of the 2017 IEEE International
  Symposium on Workload Characterization (IISWC)}}. \bibinfo{pages}{66--75}.
\newblock
\href{https://doi.org/10.1109/iiswc.2017.8167757}{doi:\nolinkurl{10.1109/iiswc.2017.8167757}}


\bibitem[Hadidi et~al\mbox{.}(2018)]%
        {hmcnoc-ispass18}
\bibfield{author}{\bibinfo{person}{Ramyad Hadidi}, \bibinfo{person}{Bahar
  Asgari}, \bibinfo{person}{Jeffrey Young}, \bibinfo{person}{Burhan~Ahmad
  Mudassar}, \bibinfo{person}{Kartikay Garg}, \bibinfo{person}{Tushar Krishna},
  {and} \bibinfo{person}{Hyesoon Kim}.} \bibinfo{year}{2018}\natexlab{}.
\newblock \showarticletitle{Performance Implications of NoCs on 3D-Stacked
  Memories: Insights from the Hybrid Memory Cube}. In
  \bibinfo{booktitle}{\emph{Proceedings of the 2018 IEEE International
  Symposium on Performance Analysis of Systems and Software (ISPASS)}}.
  \bibinfo{pages}{99--108}.
\newblock
\href{https://doi.org/10.1109/ispass.2018.00018}{doi:\nolinkurl{10.1109/ispass.2018.00018}}


\bibitem[Hadidi et~al\mbox{.}(2017b)]%
        {cairo-taco17}
\bibfield{author}{\bibinfo{person}{Ramyad Hadidi}, \bibinfo{person}{Lifeng
  Nai}, \bibinfo{person}{Hyojong Kim}, {and} \bibinfo{person}{Hyesoon Kim}.}
  \bibinfo{year}{2017}\natexlab{b}.
\newblock \showarticletitle{CAIRO: A Compiler-Assisted Technique for Enabling
  Instruction-Level Offloading of Processing-In-Memory}.
\newblock \bibinfo{journal}{\emph{ACM Transactions on Architecture and Code
  Optimization}} \bibinfo{volume}{14}, \bibinfo{number}{4}
  (\bibinfo{year}{2017}), \bibinfo{pages}{1--25}.
\newblock
\href{https://doi.org/10.1145/3155287}{doi:\nolinkurl{10.1145/3155287}}


\bibitem[Han et~al\mbox{.}(2025)]%
        {hbllm-dac25}
\bibfield{author}{\bibinfo{person}{Sanghyeok Han}, \bibinfo{person}{Byungkuk
  Yoon}, \bibinfo{person}{Gyeonghwan Park}, \bibinfo{person}{Choungki Song},
  \bibinfo{person}{Dongkyun Kim}, {and} \bibinfo{person}{Jae-Joon Kim}.}
  \bibinfo{year}{2025}\natexlab{}.
\newblock \showarticletitle{Near-Memory LLM Inference Processor based on 3D
  DRAM-to-Logic Hybrid Bonding}. In \bibinfo{booktitle}{\emph{Proceedings of
  the 62nd ACM/IEEE Design Automation Conference (DAC)}}.
  \bibinfo{pages}{1--7}.
\newblock
\href{https://doi.org/10.1109/dac63849.2025.11132870}{doi:\nolinkurl{10.1109/dac63849.2025.11132870}}


\bibitem[Han et~al\mbox{.}(2026)]%
        {1l2d-ieice26}
\bibfield{author}{\bibinfo{person}{Zhongze Han}, \bibinfo{person}{Yue Cao},
  \bibinfo{person}{Xuanzhi Liu}, \bibinfo{person}{Jinhui Cheng}, {and}
  \bibinfo{person}{Jianguo Yang}.} \bibinfo{year}{2026}\natexlab{}.
\newblock \showarticletitle{A Scalable 1L2D Multi-Core Near-DRAM Computing
  Accelerator Based on 3D Hybrid Bonding for AI Models}.
\newblock \bibinfo{journal}{\emph{IEICE Transactions on Electronics}}
  \bibinfo{volume}{E109-C}, \bibinfo{number}{3} (\bibinfo{year}{2026}),
  \bibinfo{pages}{101--110}.
\newblock
\href{https://doi.org/10.1587/transele.2025ecp5020}{doi:\nolinkurl{10.1587/transele.2025ecp5020}}


\bibitem[He et~al\mbox{.}(2020)]%
        {newton-micro20}
\bibfield{author}{\bibinfo{person}{Mingxuan He}, \bibinfo{person}{Choungki
  Song}, \bibinfo{person}{Ilkon Kim}, \bibinfo{person}{Chunseok Jeong},
  \bibinfo{person}{Seho Kim}, \bibinfo{person}{Il Park},
  \bibinfo{person}{Mithuna Thottethodi}, {and} \bibinfo{person}{T.~N.
  Vijaykumar}.} \bibinfo{year}{2020}\natexlab{}.
\newblock \showarticletitle{Newton: A {DRAM}-Maker's Accelerator-in-Memory
  ({AiM}) Architecture for Machine Learning}. In \bibinfo{booktitle}{\emph{2020
  53rd Annual IEEE/ACM International Symposium on Microarchitecture}}.
  \bibinfo{pages}{372--385}.
\newblock
\href{https://doi.org/10.1109/MICRO50266.2020.00040}{doi:\nolinkurl{10.1109/MICRO50266.2020.00040}}


\bibitem[He et~al\mbox{.}(2025b)]%
        {tasa2025}
\bibfield{author}{\bibinfo{person}{Siyuan He}, \bibinfo{person}{Peiran Yan},
  \bibinfo{person}{Yandong He}, \bibinfo{person}{Youwei Zhuo}, {and}
  \bibinfo{person}{Tianyu Jia}.} \bibinfo{year}{2025}\natexlab{b}.
\newblock \bibinfo{title}{Tasa: Thermal-aware {3D}-Stacked Architecture Design
  with Bandwidth Sharing for {LLM} Inference}.
\newblock \bibinfo{howpublished}{arXiv:2508.07252}.
\newblock


\bibitem[He et~al\mbox{.}(2024)]%
        {10454323}
\bibfield{author}{\bibinfo{person}{Yifan He}, \bibinfo{person}{Shupei Fan},
  \bibinfo{person}{Xuan Li}, \bibinfo{person}{Luchang Lei},
  \bibinfo{person}{Wenbin Jia}, \bibinfo{person}{Chen Tang},
  \bibinfo{person}{Yaolei Li}, \bibinfo{person}{Zongle Huang},
  \bibinfo{person}{Zhike Du}, \bibinfo{person}{Jinshan Yue},
  \bibinfo{person}{Xueqing Li}, \bibinfo{person}{Huazhong Yang},
  \bibinfo{person}{Hongyang Jia}, {and} \bibinfo{person}{Yongpan Liu}.}
  \bibinfo{year}{2024}\natexlab{}.
\newblock \showarticletitle{34.7 A 28nm 2.4Mb/mm2 6.9 - 16.3TOPS/mm2
  eDRAM-LUT-Based Digital-Computing-in-Memory Macro with In-Memory Encoding and
  Refreshing}. In \bibinfo{booktitle}{\emph{2024 IEEE International Solid-State
  Circuits Conference (ISSCC)}}, Vol.~\bibinfo{volume}{67}.
  \bibinfo{pages}{578--580}.
\newblock
\href{https://doi.org/10.1109/ISSCC49657.2024.10454323}{doi:\nolinkurl{10.1109/ISSCC49657.2024.10454323}}


\bibitem[He et~al\mbox{.}(2025a)]%
        {10.1145/3676641.3716009}
\bibfield{author}{\bibinfo{person}{Yintao He}, \bibinfo{person}{Haiyu Mao},
  \bibinfo{person}{Christina Giannoula}, \bibinfo{person}{Mohammad
  Sadrosadati}, \bibinfo{person}{Juan G\'{o}mez-Luna}, \bibinfo{person}{Huawei
  Li}, \bibinfo{person}{Xiaowei Li}, \bibinfo{person}{Ying Wang}, {and}
  \bibinfo{person}{Onur Mutlu}.} \bibinfo{year}{2025}\natexlab{a}.
\newblock \bibinfo{booktitle}{\emph{PAPI: Exploiting Dynamic Parallelism in
  Large Language Model Decoding with a Processing-In-Memory-Enabled Computing
  System}}.
\newblock \bibinfo{publisher}{Association for Computing Machinery},
  \bibinfo{address}{New York, NY, USA}, \bibinfo{pages}{766–782}.
\newblock
\showISBNx{9798400710797}
\urldef\tempurl%
\url{https://doi.org/10.1145/3676641.3716009}
\showURL{%
\tempurl}


\bibitem[Heo et~al\mbox{.}(2024)]%
        {10.1145/3620666.3651380}
\bibfield{author}{\bibinfo{person}{Guseul Heo}, \bibinfo{person}{Sangyeop Lee},
  \bibinfo{person}{Jaehong Cho}, \bibinfo{person}{Hyunmin Choi},
  \bibinfo{person}{Sanghyeon Lee}, \bibinfo{person}{Hyungkyu Ham},
  \bibinfo{person}{Gwangsun Kim}, \bibinfo{person}{Divya Mahajan}, {and}
  \bibinfo{person}{Jongse Park}.} \bibinfo{year}{2024}\natexlab{}.
\newblock \showarticletitle{NeuPIMs: NPU-PIM Heterogeneous Acceleration for
  Batched LLM Inferencing}. In \bibinfo{booktitle}{\emph{Proceedings of the
  29th ACM International Conference on Architectural Support for Programming
  Languages and Operating Systems, Volume 3}} (La Jolla, CA, USA)
  \emph{(\bibinfo{series}{ASPLOS '24})}. \bibinfo{publisher}{Association for
  Computing Machinery}, \bibinfo{address}{New York, NY, USA},
  \bibinfo{pages}{722–737}.
\newblock
\showISBNx{9798400703867}
\href{https://doi.org/10.1145/3620666.3651380}{doi:\nolinkurl{10.1145/3620666.3651380}}


\bibitem[Ho et~al\mbox{.}(2020)]%
        {ho2020denoising}
\bibfield{author}{\bibinfo{person}{Jonathan Ho}, \bibinfo{person}{Ajay Jain},
  {and} \bibinfo{person}{Pieter Abbeel}.} \bibinfo{year}{2020}\natexlab{}.
\newblock \showarticletitle{{Denoising Diffusion Probabilistic Models}}. In
  \bibinfo{booktitle}{\emph{NeurIPS}}.
\newblock


\bibitem[Hong et~al\mbox{.}(2016)]%
        {linkedlist-pact16}
\bibfield{author}{\bibinfo{person}{Byungchul Hong}, \bibinfo{person}{Gwangsun
  Kim}, \bibinfo{person}{Jung~Ho Ahn}, \bibinfo{person}{Yongkee Kwon},
  \bibinfo{person}{Hongsik Kim}, {and} \bibinfo{person}{John Kim}.}
  \bibinfo{year}{2016}\natexlab{}.
\newblock \showarticletitle{Accelerating Linked-list Traversal Through
  Near-Data Processing}. In \bibinfo{booktitle}{\emph{Proceedings of the 25th
  International Conference on Parallel Architectures and Compilation Techniques
  (PACT)}}. \bibinfo{pages}{113--124}.
\newblock
\href{https://doi.org/10.1145/2967938.2967958}{doi:\nolinkurl{10.1145/2967938.2967958}}


\bibitem[Hong et~al\mbox{.}(2026a)]%
        {11408523}
\bibfield{author}{\bibinfo{person}{Junguk Hong}, \bibinfo{person}{Changmin
  Shin}, \bibinfo{person}{Sukjin Kim}, \bibinfo{person}{Si~Ung Noh},
  \bibinfo{person}{Taehee Kwon}, \bibinfo{person}{Seongyeon Park},
  \bibinfo{person}{Hanjun Kim}, \bibinfo{person}{Youngsok Kim}, {and}
  \bibinfo{person}{Jinho Lee}.} \bibinfo{year}{2026}\natexlab{a}.
\newblock \showarticletitle{LoCaLUT: Harnessing Capacity–Computation
  Tradeoffs for LUT-Based Inference in DRAM-PIM}. In
  \bibinfo{booktitle}{\emph{2026 IEEE International Symposium on High
  Performance Computer Architecture (HPCA)}}. \bibinfo{pages}{1--16}.
\newblock
\href{https://doi.org/10.1109/HPCA68181.2026.11408523}{doi:\nolinkurl{10.1109/HPCA68181.2026.11408523}}


\bibitem[Hong et~al\mbox{.}(2026b)]%
        {repa-asplos26}
\bibfield{author}{\bibinfo{person}{Yang Hong}, \bibinfo{person}{Junlong Yang},
  \bibinfo{person}{Bo Peng}, {and} \bibinfo{person}{Jianguo Yao}.}
  \bibinfo{year}{2026}\natexlab{b}.
\newblock \showarticletitle{REPA: Reconfigurable PIM for the Joint Acceleration
  of KV Cache Offloading and Processing}. In
  \bibinfo{booktitle}{\emph{Proceedings of the 31st ACM International
  Conference on Architectural Support for Programming Languages and Operating
  Systems, Volume 2}} (USA) \emph{(\bibinfo{series}{ASPLOS '26})}.
  \bibinfo{publisher}{Association for Computing Machinery},
  \bibinfo{address}{New York, NY, USA}.
\newblock
\showISBNx{9798400723599}
\href{https://doi.org/10.1145/3779212.3790212}{doi:\nolinkurl{10.1145/3779212.3790212}}


\bibitem[Hsieh et~al\mbox{.}(2016a)]%
        {tom-isca16}
\bibfield{author}{\bibinfo{person}{Kevin Hsieh}, \bibinfo{person}{Eiman
  Ebrahimi}, \bibinfo{person}{Gwangsun Kim}, \bibinfo{person}{Niladrish
  Chatterjee}, \bibinfo{person}{Mike O'Connor}, \bibinfo{person}{Nandita
  Vijaykumar}, \bibinfo{person}{Onur Mutlu}, {and} \bibinfo{person}{Stephen~W.
  Keckler}.} \bibinfo{year}{2016}\natexlab{a}.
\newblock \showarticletitle{Transparent Offloading and Mapping (TOM): Enabling
  Programmer-Transparent Near-Data Processing in GPU Systems}. In
  \bibinfo{booktitle}{\emph{Proceedings of the 43rd Annual International
  Symposium on Computer Architecture (ISCA)}}. \bibinfo{pages}{204--216}.
\newblock
\href{https://doi.org/10.1109/ISCA.2016.27}{doi:\nolinkurl{10.1109/ISCA.2016.27}}


\bibitem[Hsieh et~al\mbox{.}(2016b)]%
        {impica-iccd16}
\bibfield{author}{\bibinfo{person}{Kevin Hsieh}, \bibinfo{person}{Samira Khan},
  \bibinfo{person}{Nandita Vijaykumar}, \bibinfo{person}{Kevin~K. Chang},
  \bibinfo{person}{Amirali Boroumand}, \bibinfo{person}{Saugata Ghose}, {and}
  \bibinfo{person}{Onur Mutlu}.} \bibinfo{year}{2016}\natexlab{b}.
\newblock \showarticletitle{Accelerating Pointer Chasing in 3D-Stacked Memory:
  Challenges, Mechanisms, Evaluation}. In \bibinfo{booktitle}{\emph{Proceedings
  of the 34th IEEE International Conference on Computer Design (ICCD)}}.
  \bibinfo{pages}{25--32}.
\newblock
\href{https://doi.org/10.1109/ICCD.2016.7753257}{doi:\nolinkurl{10.1109/ICCD.2016.7753257}}


\bibitem[Huang et~al\mbox{.}(2026b)]%
        {hdamoe-arxiv26}
\bibfield{author}{\bibinfo{person}{Haochen Huang}, \bibinfo{person}{Shuzhang
  Zhong}, \bibinfo{person}{Shengxuan Qiu}, \bibinfo{person}{Zhe Zhang},
  \bibinfo{person}{Shuangchen Li}, \bibinfo{person}{Cong Li},
  \bibinfo{person}{Dimin Niu}, \bibinfo{person}{Hongzhong Zheng},
  \bibinfo{person}{Guangyu Sun}, \bibinfo{person}{Runsheng Wang}, {and}
  \bibinfo{person}{Meng Li}.} \bibinfo{year}{2026}\natexlab{b}.
\newblock \bibinfo{title}{HDA-MoE: Hybrid Parallelism and Dynamic, Adaptive
  Scheduling for Mixture-of-Experts with 3D Near-Memory Processing}.
\newblock \bibinfo{howpublished}{arXiv:2609.08682}.
\newblock


\bibitem[Huang et~al\mbox{.}(2019a)]%
        {activerouting-hpca19}
\bibfield{author}{\bibinfo{person}{Jiayi Huang}, \bibinfo{person}{Ramprakash
  Reddy~Puli}, \bibinfo{person}{Pritam Majumder}, \bibinfo{person}{Sungkeun
  Kim}, \bibinfo{person}{Rahul Boyapati}, \bibinfo{person}{Ki~Hwan Yum}, {and}
  \bibinfo{person}{Eun~Jung Kim}.} \bibinfo{year}{2019}\natexlab{a}.
\newblock \showarticletitle{Active-Routing: Compute on the Way for Near-Data
  Processing}. In \bibinfo{booktitle}{\emph{Proceedings of the 25th IEEE
  International Symposium on High-Performance Computer Architecture (HPCA)}}.
  \bibinfo{pages}{674--686}.
\newblock
\href{https://doi.org/10.1109/HPCA.2019.00018}{doi:\nolinkurl{10.1109/HPCA.2019.00018}}


\bibitem[Huang et~al\mbox{.}(2019b)]%
        {ragra-date19}
\bibfield{author}{\bibinfo{person}{Yu Huang}, \bibinfo{person}{Long Zheng},
  \bibinfo{person}{Xiaofei Liao}, \bibinfo{person}{Hai Jin},
  \bibinfo{person}{Pengcheng Yao}, {and} \bibinfo{person}{Chuangyi Gui}.}
  \bibinfo{year}{2019}\natexlab{b}.
\newblock \showarticletitle{RAGra: Leveraging Monolithic 3D ReRAM for
  Massively-Parallel Graph Processing}. In
  \bibinfo{booktitle}{\emph{Proceedings of the 2019 Design, Automation \& Test
  in Europe Conference (DATE)}}. \bibinfo{pages}{1273--1276}.
\newblock
\href{https://doi.org/10.23919/date.2019.8715192}{doi:\nolinkurl{10.23919/date.2019.8715192}}


\bibitem[Huang et~al\mbox{.}(2026a)]%
        {hybridspec-isca26}
\bibfield{author}{\bibinfo{person}{Zongle Huang}, \bibinfo{person}{Wenbin Jia},
  \bibinfo{person}{Yaolei Li}, \bibinfo{person}{Xinyuan Lin},
  \bibinfo{person}{Shupei Fan}, \bibinfo{person}{Chen Tang},
  \bibinfo{person}{Shuwen Deng}, {and} \bibinfo{person}{Yongpan Liu}.}
  \bibinfo{year}{2026}\natexlab{a}.
\newblock \showarticletitle{HybridSpec: Exploiting Hybrid-bonding Memory to
  Accelerate LLM Serving through Heterogeneous Architecture and Speculative
  Decoding}. In \bibinfo{booktitle}{\emph{Proceedings of the 53rd Annual
  International Symposium on Computer Architecture (ISCA)}}.
  \bibinfo{pages}{588--603}.
\newblock
\href{https://doi.org/10.1109/isca66397.2026.00054}{doi:\nolinkurl{10.1109/isca66397.2026.00054}}


\bibitem[Huangfu et~al\mbox{.}(2018)]%
        {radar-dac18}
\bibfield{author}{\bibinfo{person}{Wenqin Huangfu}, \bibinfo{person}{Shuangchen
  Li}, \bibinfo{person}{Xing Hu}, {and} \bibinfo{person}{Yuan Xie}.}
  \bibinfo{year}{2018}\natexlab{}.
\newblock \showarticletitle{RADAR: A 3D-ReRAM based DNA Alignment Accelerator
  Architecture}. In \bibinfo{booktitle}{\emph{Proceedings of the 55th ACM/IEEE
  Design Automation Conference (DAC)}}. \bibinfo{pages}{1--6}.
\newblock
\href{https://doi.org/10.1145/3195970.3196098}{doi:\nolinkurl{10.1145/3195970.3196098}}


\bibitem[Huo et~al\mbox{.}(2022)]%
        {rram3d-natelec22}
\bibfield{author}{\bibinfo{person}{Qiang Huo}, \bibinfo{person}{Yiming Yang},
  \bibinfo{person}{Yiming Wang}, \bibinfo{person}{Dengyun Lei},
  \bibinfo{person}{Xiangqu Fu}, \bibinfo{person}{Qirui Ren},
  \bibinfo{person}{Xiaoxin Xu}, \bibinfo{person}{Qing Luo},
  \bibinfo{person}{Guozhong Xing}, \bibinfo{person}{Chengying Chen},
  \bibinfo{person}{Xin Si}, \bibinfo{person}{Hao Wu}, \bibinfo{person}{Yiyang
  Yuan}, \bibinfo{person}{Qiang Li}, \bibinfo{person}{Xiaoran Li},
  \bibinfo{person}{Xinghua Wang}, \bibinfo{person}{Meng-Fan Chang},
  \bibinfo{person}{Feng Zhang}, {and} \bibinfo{person}{Ming Liu}.}
  \bibinfo{year}{2022}\natexlab{}.
\newblock \showarticletitle{A Computing-in-Memory Macro Based on
  Three-Dimensional Resistive Random-Access Memory}.
\newblock \bibinfo{journal}{\emph{Nature Electronics}} \bibinfo{volume}{5},
  \bibinfo{number}{7} (\bibinfo{year}{2022}), \bibinfo{pages}{469--477}.
\newblock
\href{https://doi.org/10.1038/s41928-022-00795-x}{doi:\nolinkurl{10.1038/s41928-022-00795-x}}


\bibitem[Hyun et~al\mbox{.}(2024)]%
        {hyun2024pathfinding}
\bibfield{author}{\bibinfo{person}{Bongjoon Hyun}, \bibinfo{person}{Taehun
  Kim}, \bibinfo{person}{Dongjae Lee}, {and} \bibinfo{person}{Minsoo Rhu}.}
  \bibinfo{year}{2024}\natexlab{}.
\newblock \showarticletitle{Pathfinding future pim architectures by
  demystifying a commercial pim technology}. In \bibinfo{booktitle}{\emph{2024
  IEEE International Symposium on High-Performance Computer Architecture
  (HPCA)}}. IEEE, \bibinfo{pages}{263--279}.
\newblock


\bibitem[Im and Yoo(2024)]%
        {DBLP:conf/hpca/ImY24}
\bibfield{author}{\bibinfo{person}{Dongseok Im} {and}
  \bibinfo{person}{Hoi{-}Jun Yoo}.} \bibinfo{year}{2024}\natexlab{}.
\newblock \showarticletitle{LUTein: Dense-Sparse Bit-Slice Architecture With
  Radix-4 LUT-Based Slice-Tensor Processing Units}. In
  \bibinfo{booktitle}{\emph{{IEEE} International Symposium on High-Performance
  Computer Architecture, {HPCA} 2024, Edinburgh, United Kingdom, March 2-6,
  2024}}. \bibinfo{publisher}{{IEEE}}, \bibinfo{pages}{747--759}.
\newblock
\href{https://doi.org/10.1109/HPCA57654.2024.00063}{doi:\nolinkurl{10.1109/HPCA57654.2024.00063}}


\bibitem[Imani et~al\mbox{.}(2019)]%
        {floatpim-isca19}
\bibfield{author}{\bibinfo{person}{Mohsen Imani}, \bibinfo{person}{Saransh
  Gupta}, \bibinfo{person}{Yeseong Kim}, {and} \bibinfo{person}{Tajana
  Rosing}.} \bibinfo{year}{2019}\natexlab{}.
\newblock \showarticletitle{FloatPIM: In-Memory Acceleration of Deep Neural
  Network Training with High Precision}. In
  \bibinfo{booktitle}{\emph{Proceedings of the 46th Annual International
  Symposium on Computer Architecture (ISCA)}}. \bibinfo{pages}{802--815}.
\newblock
\href{https://doi.org/10.1145/3307650.3322237}{doi:\nolinkurl{10.1145/3307650.3322237}}


\bibitem[Ingerly et~al\mbox{.}(2019)]%
        {foveros-iedm19}
\bibfield{author}{\bibinfo{person}{D.~B. Ingerly}, \bibinfo{person}{S. Amin},
  \bibinfo{person}{L. Aryasomayajula}, \bibinfo{person}{A. Balankutty},
  \bibinfo{person}{D. Borst}, \bibinfo{person}{A. Chandra}, \bibinfo{person}{K.
  Cheemalapati}, \bibinfo{person}{C.~S. Cook}, \bibinfo{person}{R. Criss},
  \bibinfo{person}{K. Enamul}, \bibinfo{person}{W. Gomes}, \bibinfo{person}{D.
  Jones}, \bibinfo{person}{K.~C. Kolluru}, \bibinfo{person}{A. Kandas},
  \bibinfo{person}{G.-S. Kim}, \bibinfo{person}{H. Ma}, \bibinfo{person}{D.
  Pantuso}, \bibinfo{person}{C.F. Petersburg}, \bibinfo{person}{M.
  Phen-givoni}, \bibinfo{person}{A.~M. Pillai}, \bibinfo{person}{A. Sairam},
  \bibinfo{person}{P. Shekhar}, \bibinfo{person}{P. Sinha}, \bibinfo{person}{P.
  Stover}, \bibinfo{person}{A. Telang}, {and} \bibinfo{person}{Z. Zell}.}
  \bibinfo{year}{2019}\natexlab{}.
\newblock \showarticletitle{Foveros: 3D Integration and the Use of Face-to-Face
  Chip Stacking for Logic Devices}. In \bibinfo{booktitle}{\emph{2019 IEEE
  International Electron Devices Meeting (IEDM)}}.
  \bibinfo{pages}{19.6.1--19.6.4}.
\newblock
\href{https://doi.org/10.1109/iedm19573.2019.8993637}{doi:\nolinkurl{10.1109/iedm19573.2019.8993637}}


\bibitem[Jain(2022)]%
        {jain2022hugging}
\bibfield{author}{\bibinfo{person}{Shashank~Mohan Jain}.}
  \bibinfo{year}{2022}\natexlab{}.
\newblock \showarticletitle{Hugging face}.
\newblock In \bibinfo{booktitle}{\emph{Introduction to transformers for NLP:
  With the hugging face library and models to solve problems}}.
  \bibinfo{publisher}{Springer}, \bibinfo{pages}{51--67}.
\newblock


\bibitem[Jang et~al\mbox{.}(2019)]%
        {charon-micro19}
\bibfield{author}{\bibinfo{person}{Jaeyoung Jang}, \bibinfo{person}{Jun Heo},
  \bibinfo{person}{Yejin Lee}, \bibinfo{person}{Jaeyeon Won},
  \bibinfo{person}{Seonghak Kim}, \bibinfo{person}{Sung~Jun Jung},
  \bibinfo{person}{Hakbeom Jang}, \bibinfo{person}{Tae~Jun Ham}, {and}
  \bibinfo{person}{Jae~W. Lee}.} \bibinfo{year}{2019}\natexlab{}.
\newblock \showarticletitle{Charon: Specialized Near-Memory Processing
  Architecture for Clearing Dead Objects in Memory}. In
  \bibinfo{booktitle}{\emph{Proceedings of the 52nd Annual IEEE/ACM
  International Symposium on Microarchitecture (MICRO)}}.
  \bibinfo{pages}{726--739}.
\newblock
\href{https://doi.org/10.1145/3352460.3358297}{doi:\nolinkurl{10.1145/3352460.3358297}}


\bibitem[Jang et~al\mbox{.}(2025)]%
        {ralm_accel-micro25}
\bibfield{author}{\bibinfo{person}{Je-Woo Jang}, \bibinfo{person}{Junyong Oh},
  \bibinfo{person}{Youngbae Kong}, \bibinfo{person}{Jae-Youn Hong},
  \bibinfo{person}{Sung-Hyuk Cho}, \bibinfo{person}{Jeongyeol Lee},
  \bibinfo{person}{Hoeseok Yang}, {and} \bibinfo{person}{Joon-Sung Yang}.}
  \bibinfo{year}{2025}\natexlab{}.
\newblock \showarticletitle{Accelerating Retrieval Augmented Language Model via
  PIM and PNM Integration}. In \bibinfo{booktitle}{\emph{Proceedings of the
  58th IEEE/ACM International Symposium on Microarchitecture}}
  \emph{(\bibinfo{series}{MICRO '25})}. \bibinfo{publisher}{Association for
  Computing Machinery}, \bibinfo{address}{New York, NY, USA}.
\newblock
\showISBNx{9798400715730}
\href{https://doi.org/10.1145/3725843.3756020}{doi:\nolinkurl{10.1145/3725843.3756020}}


\bibitem[Jeddeloh and Keeth(2012)]%
        {hmc-vlsit12}
\bibfield{author}{\bibinfo{person}{Joe Jeddeloh} {and} \bibinfo{person}{Brent
  Keeth}.} \bibinfo{year}{2012}\natexlab{}.
\newblock \showarticletitle{Hybrid Memory Cube New DRAM Architecture Increases
  Density and Performance}. In \bibinfo{booktitle}{\emph{2012 Symposium on VLSI
  Technology (VLSIT)}}. \bibinfo{pages}{87--88}.
\newblock
\href{https://doi.org/10.1109/vlsit.2012.6242474}{doi:\nolinkurl{10.1109/vlsit.2012.6242474}}


\bibitem[Jeon et~al\mbox{.}(2020)]%
        {9355306}
\bibfield{author}{\bibinfo{person}{Yongkweon Jeon}, \bibinfo{person}{Baeseong
  Park}, \bibinfo{person}{Se~Jung Kwon}, \bibinfo{person}{Byeongwook Kim},
  \bibinfo{person}{Jeongin Yun}, {and} \bibinfo{person}{Dongsoo Lee}.}
  \bibinfo{year}{2020}\natexlab{}.
\newblock \showarticletitle{BiQGEMM: Matrix Multiplication with Lookup Table
  for Binary-Coding-Based Quantized DNNs}. In \bibinfo{booktitle}{\emph{SC20:
  International Conference for High Performance Computing, Networking, Storage
  and Analysis}}. \bibinfo{pages}{1--14}.
\newblock
\href{https://doi.org/10.1109/SC41405.2020.00099}{doi:\nolinkurl{10.1109/SC41405.2020.00099}}


\bibitem[Jerger et~al\mbox{.}(2014)]%
        {10.1109/MICRO.2014.61}
\bibfield{author}{\bibinfo{person}{Natalie~Enright Jerger},
  \bibinfo{person}{Ajaykumar Kannan}, \bibinfo{person}{Zimo Li}, {and}
  \bibinfo{person}{Gabriel~H. Loh}.} \bibinfo{year}{2014}\natexlab{}.
\newblock \showarticletitle{NoC Architectures for Silicon Interposer Systems:
  Why Pay for more Wires when you Can Get them (from your interposer) for
  Free?}. In \bibinfo{booktitle}{\emph{Proceedings of the 47th Annual IEEE/ACM
  International Symposium on Microarchitecture}} (Cambridge, United Kingdom)
  \emph{(\bibinfo{series}{MICRO-47})}. \bibinfo{publisher}{IEEE Computer
  Society}, \bibinfo{address}{USA}, \bibinfo{pages}{458–470}.
\newblock
\showISBNx{9781479969982}
\href{https://doi.org/10.1109/MICRO.2014.61}{doi:\nolinkurl{10.1109/MICRO.2014.61}}


\bibitem[Jevdjic et~al\mbox{.}(2014)]%
        {unisoncache-micro14}
\bibfield{author}{\bibinfo{person}{Djordje Jevdjic},
  \bibinfo{person}{Gabriel~H. Loh}, \bibinfo{person}{Cansu Kaynak}, {and}
  \bibinfo{person}{Babak Falsafi}.} \bibinfo{year}{2014}\natexlab{}.
\newblock \showarticletitle{Unison Cache: A Scalable and Effective Die-Stacked
  DRAM Cache}. In \bibinfo{booktitle}{\emph{Proceedings of the 47th Annual
  IEEE/ACM International Symposium on Microarchitecture (MICRO)}}.
  \bibinfo{pages}{25--37}.
\newblock
\href{https://doi.org/10.1109/micro.2014.51}{doi:\nolinkurl{10.1109/micro.2014.51}}


\bibitem[Jevdjic et~al\mbox{.}(2013)]%
        {footprintcache-isca13}
\bibfield{author}{\bibinfo{person}{Djordje Jevdjic}, \bibinfo{person}{Stavros
  Volos}, {and} \bibinfo{person}{Babak Falsafi}.}
  \bibinfo{year}{2013}\natexlab{}.
\newblock \showarticletitle{Die-Stacked DRAM Caches for Servers: Hit Ratio,
  Latency, or Bandwidth? Have It All with Footprint Cache}. In
  \bibinfo{booktitle}{\emph{Proceedings of the 40th Annual International
  Symposium on Computer Architecture (ISCA)}}. \bibinfo{pages}{404--415}.
\newblock
\href{https://doi.org/10.1145/2485922.2485957}{doi:\nolinkurl{10.1145/2485922.2485957}}


\bibitem[Jia et~al\mbox{.}(2026b)]%
        {tristackpim-arxiv26}
\bibfield{author}{\bibinfo{person}{Shuao Jia}, \bibinfo{person}{Zichao Ling},
  \bibinfo{person}{Chen Bai}, \bibinfo{person}{Kang Zhao}, {and}
  \bibinfo{person}{Jianwang Zhai}.} \bibinfo{year}{2026}\natexlab{b}.
\newblock \bibinfo{title}{Tri-Stack-PIM: A Heterogeneous Multi-Die
  3D-Integrated Processing-in-Memory Architecture for Efficient LLM Inference}.
\newblock \bibinfo{howpublished}{arXiv:2611.13644}.
\newblock


\bibitem[Jia et~al\mbox{.}(2026a)]%
        {resac3d-dac26}
\bibfield{author}{\bibinfo{person}{Wenbin Jia}, \bibinfo{person}{Haocheng Li},
  \bibinfo{person}{Xiang Li}, \bibinfo{person}{Xinyuan Lin}, {and}
  \bibinfo{person}{Yongpan Liu}.} \bibinfo{year}{2026}\natexlab{a}.
\newblock \showarticletitle{3D-ReSAC: A Near-3D-Stacked-DRAM Processor with
  Area-Efficient Sequential Refresh-Skip and High-Link-Utilization ArrowMesh
  Communication for Fast Low-batch LLM Inference}. In
  \bibinfo{booktitle}{\emph{Proceedings of the 63rd ACM/IEEE Design Automation
  Conference (DAC)}}. \bibinfo{pages}{1--7}.
\newblock
\href{https://doi.org/10.1145/3770743.3803939}{doi:\nolinkurl{10.1145/3770743.3803939}}


\bibitem[Jiang et~al\mbox{.}(2017)]%
        {xnorpop-islped17}
\bibfield{author}{\bibinfo{person}{Lei Jiang}, \bibinfo{person}{Minje Kim},
  \bibinfo{person}{Wujie Wen}, {and} \bibinfo{person}{Danghui Wang}.}
  \bibinfo{year}{2017}\natexlab{}.
\newblock \showarticletitle{XNOR-POP: A Processing-in-Memory Architecture for
  Binary Convolutional Neural Networks in Wide-IO2 DRAMs}. In
  \bibinfo{booktitle}{\emph{Proceedings of the 2017 ACM/IEEE International
  Symposium on Low Power Electronics and Design (ISLPED)}}.
  \bibinfo{pages}{1--6}.
\newblock
\href{https://doi.org/10.1109/islped.2017.8009163}{doi:\nolinkurl{10.1109/islped.2017.8009163}}


\bibitem[Joardar et~al\mbox{.}(2021)]%
        {accured-tcad21}
\bibfield{author}{\bibinfo{person}{Biresh~Kumar Joardar},
  \bibinfo{person}{Janardhan~Rao Doppa}, \bibinfo{person}{Partha~Pratim Pande},
  \bibinfo{person}{Hai Li}, {and} \bibinfo{person}{Krishnendu Chakrabarty}.}
  \bibinfo{year}{2021}\natexlab{}.
\newblock \showarticletitle{AccuReD: High Accuracy Training of CNNs on
  ReRAM/GPU Heterogeneous 3-D Architecture}.
\newblock \bibinfo{journal}{\emph{IEEE Transactions on Computer-Aided Design of
  Integrated Circuits and Systems}} \bibinfo{volume}{40}, \bibinfo{number}{5}
  (\bibinfo{year}{2021}), \bibinfo{pages}{971--984}.
\newblock
\href{https://doi.org/10.1109/tcad.2020.3013194}{doi:\nolinkurl{10.1109/tcad.2020.3013194}}


\bibitem[Joseph et~al\mbox{.}(2021)]%
        {dnn3dic-isqed21}
\bibfield{author}{\bibinfo{person}{Jan~Moritz Joseph}, \bibinfo{person}{Ananda
  Samajdar}, \bibinfo{person}{Lingjun Zhu}, \bibinfo{person}{Rainer Leupers},
  \bibinfo{person}{Sung~Kyu Lim}, \bibinfo{person}{Thilo Pionteck}, {and}
  \bibinfo{person}{Tushar Krishna}.} \bibinfo{year}{2021}\natexlab{}.
\newblock \showarticletitle{Architecture, Dataflow and Physical Design
  Implications of 3D-ICs for DNN-Accelerators}. In
  \bibinfo{booktitle}{\emph{Proceedings of the 22nd International Symposium on
  Quality Electronic Design (ISQED)}}. \bibinfo{pages}{60--66}.
\newblock
\href{https://doi.org/10.1109/ISQED51717.2021.9424349}{doi:\nolinkurl{10.1109/ISQED51717.2021.9424349}}


\bibitem[Jouppi et~al\mbox{.}(2023)]%
        {10.1145/3579371.3589350}
\bibfield{author}{\bibinfo{person}{Norm Jouppi}, \bibinfo{person}{George
  Kurian}, \bibinfo{person}{Sheng Li}, \bibinfo{person}{Peter Ma},
  \bibinfo{person}{Rahul Nagarajan}, \bibinfo{person}{Lifeng Nai},
  \bibinfo{person}{Nishant Patil}, \bibinfo{person}{Suvinay Subramanian},
  \bibinfo{person}{Andy Swing}, \bibinfo{person}{Brian Towles},
  \bibinfo{person}{Clifford Young}, \bibinfo{person}{Xiang Zhou},
  \bibinfo{person}{Zongwei Zhou}, {and} \bibinfo{person}{David~A Patterson}.}
  \bibinfo{year}{2023}\natexlab{}.
\newblock \showarticletitle{TPU v4: An Optically Reconfigurable Supercomputer
  for Machine Learning with Hardware Support for Embeddings}. In
  \bibinfo{booktitle}{\emph{Proceedings of the 50th Annual International
  Symposium on Computer Architecture}} (Orlando, FL, USA)
  \emph{(\bibinfo{series}{ISCA '23})}. \bibinfo{publisher}{Association for
  Computing Machinery}, \bibinfo{address}{New York, NY, USA}, Article
  \bibinfo{articleno}{82}, \bibinfo{numpages}{14}~pages.
\newblock
\showISBNx{9798400700958}
\href{https://doi.org/10.1145/3579371.3589350}{doi:\nolinkurl{10.1145/3579371.3589350}}


\bibitem[Jouppi et~al\mbox{.}(2017)]%
        {jouppi2017datacenter}
\bibfield{author}{\bibinfo{person}{Norman~P Jouppi}, \bibinfo{person}{Cliff
  Young}, \bibinfo{person}{Nishant Patil}, \bibinfo{person}{David Patterson},
  \bibinfo{person}{Gaurav Agrawal}, \bibinfo{person}{Raminder Bajwa},
  \bibinfo{person}{Sarah Bates}, \bibinfo{person}{Suresh Bhatia},
  \bibinfo{person}{Nan Boden}, \bibinfo{person}{Al Borchers}, {et~al\mbox{.}}}
  \bibinfo{year}{2017}\natexlab{}.
\newblock \showarticletitle{In-datacenter performance analysis of a tensor
  processing unit}. In \bibinfo{booktitle}{\emph{Proceedings of the 44th annual
  international symposium on computer architecture}}. \bibinfo{pages}{1--12}.
\newblock


\bibitem[Jun et~al\mbox{.}(2017)]%
        {hbm-imw17}
\bibfield{author}{\bibinfo{person}{Hongshin Jun}, \bibinfo{person}{Jinhee Cho},
  \bibinfo{person}{Kangseol Lee}, \bibinfo{person}{Ho-Young Son},
  \bibinfo{person}{Kwiwook Kim}, \bibinfo{person}{Hanho Jin}, {and}
  \bibinfo{person}{Keith Kim}.} \bibinfo{year}{2017}\natexlab{}.
\newblock \showarticletitle{HBM (High Bandwidth Memory) DRAM Technology and
  Architecture}. In \bibinfo{booktitle}{\emph{Proceedings of the 2017 IEEE
  International Memory Workshop (IMW)}}. \bibinfo{pages}{1--4}.
\newblock
\href{https://doi.org/10.1109/imw.2017.7939084}{doi:\nolinkurl{10.1109/imw.2017.7939084}}


\bibitem[Jung et~al\mbox{.}(2026)]%
        {nova-micro26}
\bibfield{author}{\bibinfo{person}{In-Jun Jung}, \bibinfo{person}{Jaeha Min},
  {and} \bibinfo{person}{Joo-Young Kim}.} \bibinfo{year}{2026}\natexlab{}.
\newblock \showarticletitle{{NOVA}: Technology-Architecture Co-Design of
  Near-Memory Processing for Attention-{SSM}-{MoE} Hybrid {LLM} Inference}. In
  \bibinfo{booktitle}{\emph{Proceedings of the 59th IEEE/ACM International
  Symposium on Microarchitecture (MICRO)}}.
\newblock
\newblock
\shownote{arXiv:2608.22613}.


\bibitem[Kal et~al\mbox{.}(2021)]%
        {space-isca21}
\bibfield{author}{\bibinfo{person}{Hongju Kal}, \bibinfo{person}{Seokmin Lee},
  \bibinfo{person}{Gun Ko}, {and} \bibinfo{person}{Won~Woo Ro}.}
  \bibinfo{year}{2021}\natexlab{}.
\newblock \showarticletitle{SPACE: Locality-Aware Processing in Heterogeneous
  Memory for Personalized Recommendations}. In
  \bibinfo{booktitle}{\emph{Proceedings of the 48th Annual International
  Symposium on Computer Architecture (ISCA)}}. \bibinfo{pages}{679--691}.
\newblock
\href{https://doi.org/10.1109/ISCA52012.2021.00059}{doi:\nolinkurl{10.1109/ISCA52012.2021.00059}}


\bibitem[Kang et~al\mbox{.}(2022)]%
        {pimhbm-fpga22}
\bibfield{author}{\bibinfo{person}{Shinhaeng Kang}, \bibinfo{person}{Sukhan
  Lee}, \bibinfo{person}{Byeongho Kim}, \bibinfo{person}{Hweesoo Kim},
  \bibinfo{person}{Kyomin Sohn}, \bibinfo{person}{Nam~Sung Kim}, {and}
  \bibinfo{person}{Eojin Lee}.} \bibinfo{year}{2022}\natexlab{}.
\newblock \showarticletitle{An FPGA-based RNN-T Inference Accelerator with
  PIM-HBM}. In \bibinfo{booktitle}{\emph{Proceedings of the 2022 ACM/SIGDA
  International Symposium on Field-Programmable Gate Arrays (FPGA)}}.
  \bibinfo{pages}{146--152}.
\newblock
\href{https://doi.org/10.1145/3490422.3502355}{doi:\nolinkurl{10.1145/3490422.3502355}}


\bibitem[Kang et~al\mbox{.}(2025)]%
        {sparsepim-ics25}
\bibfield{author}{\bibinfo{person}{Taewoon Kang}, \bibinfo{person}{Geonwoo
  Choi}, \bibinfo{person}{Taeweon Suh}, {and} \bibinfo{person}{Gunjae Koo}.}
  \bibinfo{year}{2025}\natexlab{}.
\newblock \showarticletitle{SparsePIM: An Efficient HBM-Based PIM Architecture
  for Sparse Matrix-Vector Multiplications}. In
  \bibinfo{booktitle}{\emph{Proceedings of the 39th ACM International
  Conference on Supercomputing (ICS)}}. \bibinfo{pages}{495--512}.
\newblock
\href{https://doi.org/10.1145/3721145.3735111}{doi:\nolinkurl{10.1145/3721145.3735111}}


\bibitem[Kang et~al\mbox{.}(2010)]%
        {tsvddr3-jssc10}
\bibfield{author}{\bibinfo{person}{Uksong Kang}, \bibinfo{person}{Hoe-Ju
  Chung}, \bibinfo{person}{Seongmoo Heo}, \bibinfo{person}{Duk-Ha Park},
  \bibinfo{person}{Hoon Lee}, \bibinfo{person}{Jin~Ho Kim},
  \bibinfo{person}{Soon-Hong Ahn}, \bibinfo{person}{Soo-Ho Cha},
  \bibinfo{person}{Jaesung Ahn}, \bibinfo{person}{DukMin Kwon},
  \bibinfo{person}{Jae-Wook Lee}, \bibinfo{person}{Han-Sung Joo},
  \bibinfo{person}{Woo-Seop Kim}, \bibinfo{person}{Dong~Hyeon Jang},
  \bibinfo{person}{Nam~Seog Kim}, \bibinfo{person}{Jung-Hwan Choi},
  \bibinfo{person}{Tae-Gyeong Chung}, \bibinfo{person}{Jei-Hwan Yoo},
  \bibinfo{person}{Joo~Sun Choi}, \bibinfo{person}{Changhyun Kim}, {and}
  \bibinfo{person}{Young-Hyun Jun}.} \bibinfo{year}{2010}\natexlab{}.
\newblock \showarticletitle{8 Gb 3-D DDR3 DRAM Using Through-Silicon-Via
  Technology}.
\newblock \bibinfo{journal}{\emph{IEEE Journal of Solid-State Circuits}}
  \bibinfo{volume}{45}, \bibinfo{number}{1} (\bibinfo{year}{2010}),
  \bibinfo{pages}{111--119}.
\newblock
\href{https://doi.org/10.1109/jssc.2009.2034408}{doi:\nolinkurl{10.1109/jssc.2009.2034408}}


\bibitem[Ke et~al\mbox{.}(2020)]%
        {9138955}
\bibfield{author}{\bibinfo{person}{Liu Ke}, \bibinfo{person}{Udit Gupta},
  \bibinfo{person}{Benjamin~Youngjae Cho}, \bibinfo{person}{David Brooks},
  \bibinfo{person}{Vikas Chandra}, \bibinfo{person}{Utku Diril},
  \bibinfo{person}{Amin Firoozshahian}, \bibinfo{person}{Kim Hazelwood},
  \bibinfo{person}{Bill Jia}, \bibinfo{person}{Hsien-Hsin~S. Lee},
  \bibinfo{person}{Meng Li}, \bibinfo{person}{Bert Maher},
  \bibinfo{person}{Dheevatsa Mudigere}, \bibinfo{person}{Maxim Naumov},
  \bibinfo{person}{Martin Schatz}, \bibinfo{person}{Mikhail Smelyanskiy},
  \bibinfo{person}{Xiaodong Wang}, \bibinfo{person}{Brandon Reagen},
  \bibinfo{person}{Carole-Jean Wu}, \bibinfo{person}{Mark Hempstead}, {and}
  \bibinfo{person}{Xuan Zhang}.} \bibinfo{year}{2020}\natexlab{}.
\newblock \showarticletitle{{ RecNMP: Accelerating Personalized Recommendation
  with Near-Memory Processing }}. In \bibinfo{booktitle}{\emph{2020 ACM/IEEE
  47th Annual International Symposium on Computer Architecture (ISCA)}}.
  \bibinfo{publisher}{IEEE Computer Society}, \bibinfo{address}{Los Alamitos,
  CA, USA}, \bibinfo{pages}{790--803}.
\newblock
\href{https://doi.org/10.1109/ISCA45697.2020.00070}{doi:\nolinkurl{10.1109/ISCA45697.2020.00070}}


\bibitem[Kgil et~al\mbox{.}(2006)]%
        {picoserver-asplos06}
\bibfield{author}{\bibinfo{person}{Taeho Kgil}, \bibinfo{person}{Shaun
  D'Souza}, \bibinfo{person}{Ali Saidi}, \bibinfo{person}{Nathan Binkert},
  \bibinfo{person}{Ronald Dreslinski}, \bibinfo{person}{Trevor Mudge},
  \bibinfo{person}{Steven Reinhardt}, {and} \bibinfo{person}{Krisztian
  Flautner}.} \bibinfo{year}{2006}\natexlab{}.
\newblock \showarticletitle{PicoServer: Using 3D Stacking Technology to Enable
  a Compact Energy Efficient Chip Multiprocessor}. In
  \bibinfo{booktitle}{\emph{Proceedings of the 12th International Conference on
  Architectural Support for Programming Languages and Operating Systems
  (ASPLOS)}}. \bibinfo{pages}{117--128}.
\newblock
\href{https://doi.org/10.1145/1168857.1168873}{doi:\nolinkurl{10.1145/1168857.1168873}}


\bibitem[Khabbazan et~al\mbox{.}(2025)]%
        {qeihan-jsa25}
\bibfield{author}{\bibinfo{person}{Bahareh Khabbazan},
  \bibinfo{person}{Mohammad Sabri}, \bibinfo{person}{Marc Riera}, {and}
  \bibinfo{person}{Antonio Gonz{\'a}lez}.} \bibinfo{year}{2025}\natexlab{}.
\newblock \showarticletitle{An Energy-Efficient Near-Data Processing
  Accelerator for DNNs to Optimize Memory Accesses}.
\newblock \bibinfo{journal}{\emph{Journal of Systems Architecture}}
  \bibinfo{volume}{159} (\bibinfo{year}{2025}), \bibinfo{pages}{103320}.
\newblock
\href{https://doi.org/10.1016/j.sysarc.2024.103320}{doi:\nolinkurl{10.1016/j.sysarc.2024.103320}}


\bibitem[Khadirsharbiyani et~al\mbox{.}(2022)]%
        {dataconvection-pomacs22}
\bibfield{author}{\bibinfo{person}{Soheil Khadirsharbiyani},
  \bibinfo{person}{Jagadish Kotra}, \bibinfo{person}{Karthik Rao}, {and}
  \bibinfo{person}{Mahmut Kandemir}.} \bibinfo{year}{2022}\natexlab{}.
\newblock \showarticletitle{Data Convection: A GPU-Driven Case Study for
  Thermal-Aware Data Placement in 3D DRAMs}.
\newblock \bibinfo{journal}{\emph{Proceedings of the ACM on Measurement and
  Analysis of Computing Systems}} \bibinfo{volume}{6}, \bibinfo{number}{1}
  (\bibinfo{year}{2022}), \bibinfo{pages}{1--25}.
\newblock
\href{https://doi.org/10.1145/3508027}{doi:\nolinkurl{10.1145/3508027}}


\bibitem[Kim et~al\mbox{.}(2016)]%
        {neurocube-isca16}
\bibfield{author}{\bibinfo{person}{Duckhwan Kim}, \bibinfo{person}{Jaeha Kung},
  \bibinfo{person}{Sek Chai}, \bibinfo{person}{Sudhakar Yalamanchili}, {and}
  \bibinfo{person}{Saibal Mukhopadhyay}.} \bibinfo{year}{2016}\natexlab{}.
\newblock \showarticletitle{Neurocube: A Programmable Digital Neuromorphic
  Architecture with High-Density 3D Memory}. In
  \bibinfo{booktitle}{\emph{Proceedings of the 43rd Annual International
  Symposium on Computer Architecture (ISCA)}}. \bibinfo{pages}{380--392}.
\newblock
\href{https://doi.org/10.1109/ISCA.2016.41}{doi:\nolinkurl{10.1109/ISCA.2016.41}}


\bibitem[Kim et~al\mbox{.}(2018a)]%
        {deeptrain-tcad18}
\bibfield{author}{\bibinfo{person}{Duckhwan Kim}, \bibinfo{person}{Taesik Na},
  \bibinfo{person}{Sudhakar Yalamanchili}, {and} \bibinfo{person}{Saibal
  Mukhopadhyay}.} \bibinfo{year}{2018}\natexlab{a}.
\newblock \showarticletitle{DeepTrain: A Programmable Embedded Platform for
  Training Deep Neural Networks}.
\newblock \bibinfo{journal}{\emph{IEEE Transactions on Computer-Aided Design of
  Integrated Circuits and Systems}} \bibinfo{volume}{37}, \bibinfo{number}{11}
  (\bibinfo{year}{2018}), \bibinfo{pages}{2360--2370}.
\newblock
\href{https://doi.org/10.1109/tcad.2018.2858358}{doi:\nolinkurl{10.1109/tcad.2018.2858358}}


\bibitem[Kim et~al\mbox{.}(2012)]%
        {3dmaps-isscc12}
\bibfield{author}{\bibinfo{person}{Dae~Hyun Kim}, \bibinfo{person}{Krit
  Athikulwongse}, \bibinfo{person}{Michael Healy}, \bibinfo{person}{Mohammad
  Hossain}, \bibinfo{person}{Moongon Jung}, \bibinfo{person}{Ilya Khorosh},
  \bibinfo{person}{Gokul Kumar}, \bibinfo{person}{Young-Joon Lee},
  \bibinfo{person}{Dean Lewis}, \bibinfo{person}{Tzu-Wei Lin},
  \bibinfo{person}{Chang Liu}, \bibinfo{person}{Shreepad Panth},
  \bibinfo{person}{Mohit Pathak}, \bibinfo{person}{Minzhen Ren},
  \bibinfo{person}{Guanhao Shen}, \bibinfo{person}{Taigon Song},
  \bibinfo{person}{Dong~Hyuk Woo}, \bibinfo{person}{Xin Zhao},
  \bibinfo{person}{Joungho Kim}, \bibinfo{person}{Ho Choi},
  \bibinfo{person}{Gabriel Loh}, \bibinfo{person}{Hsien-Hsin Lee}, {and}
  \bibinfo{person}{Sung~Kyu Lim}.} \bibinfo{year}{2012}\natexlab{}.
\newblock \showarticletitle{3D-MAPS: 3D Massively Parallel Processor with
  Stacked Memory}. In \bibinfo{booktitle}{\emph{2012 IEEE International
  Solid-State Circuits Conference (ISSCC)}}. \bibinfo{pages}{188--190}.
\newblock
\href{https://doi.org/10.1109/ISSCC.2012.6176969}{doi:\nolinkurl{10.1109/ISSCC.2012.6176969}}


\bibitem[Kim et~al\mbox{.}(2017)]%
        {gpundp-sc17}
\bibfield{author}{\bibinfo{person}{Gwangsun Kim}, \bibinfo{person}{Niladrish
  Chatterjee}, \bibinfo{person}{Mike O'Connor}, {and} \bibinfo{person}{Kevin
  Hsieh}.} \bibinfo{year}{2017}\natexlab{}.
\newblock \showarticletitle{Toward Standardized Near-Data Processing with
  Unrestricted Data Placement for {GPUs}}. In
  \bibinfo{booktitle}{\emph{Proceedings of the International Conference for
  High Performance Computing, Networking, Storage and Analysis (SC)}}.
  \bibinfo{pages}{1--12}.
\newblock
\href{https://doi.org/10.1145/3126908.3126965}{doi:\nolinkurl{10.1145/3126908.3126965}}


\bibitem[Kim et~al\mbox{.}(2013)]%
        {mcn-pact13}
\bibfield{author}{\bibinfo{person}{Gwangsun Kim}, \bibinfo{person}{John Kim},
  \bibinfo{person}{Jung~Ho Ahn}, {and} \bibinfo{person}{Jaeha Kim}.}
  \bibinfo{year}{2013}\natexlab{}.
\newblock \showarticletitle{Memory-Centric System Interconnect Design with
  Hybrid Memory Cubes}. In \bibinfo{booktitle}{\emph{Proceedings of the 22nd
  International Conference on Parallel Architectures and Compilation Techniques
  (PACT)}}. \bibinfo{pages}{145--156}.
\newblock
\href{https://doi.org/10.1109/pact.2013.6618805}{doi:\nolinkurl{10.1109/pact.2013.6618805}}


\bibitem[Kim et~al\mbox{.}(2024a)]%
        {10664793}
\bibfield{author}{\bibinfo{person}{Guhyun Kim}, \bibinfo{person}{Jinkwon Kim},
  \bibinfo{person}{Nahsung Kim}, \bibinfo{person}{Woojae Shin},
  \bibinfo{person}{Jongsoon Won}, \bibinfo{person}{Hyunha Joo},
  \bibinfo{person}{Haerang Choi}, \bibinfo{person}{Byeongju An},
  \bibinfo{person}{Gyeongcheol Shin}, \bibinfo{person}{Dayeon Yun},
  \bibinfo{person}{Jeongbin Kim}, \bibinfo{person}{Changhyun Kim},
  \bibinfo{person}{Ilkon Kim}, \bibinfo{person}{Jaehan Park},
  \bibinfo{person}{Yosub Song}, \bibinfo{person}{Byeongsu Yang},
  \bibinfo{person}{Hyeongdeok Lee}, \bibinfo{person}{Seungyeong Park},
  \bibinfo{person}{Wonjun Lee}, \bibinfo{person}{Seonghun Kim},
  \bibinfo{person}{Yonghoon Park}, \bibinfo{person}{Yousub Jung},
  \bibinfo{person}{Gi-Ho Park}, {and} \bibinfo{person}{Euicheol Lim}.}
  \bibinfo{year}{2024}\natexlab{a}.
\newblock \showarticletitle{SK Hynix AI-Specific Computing Memory Solution:
  From AiM Device to Heterogeneous AiMX-xPU System for Comprehensive LLM
  Inference}. In \bibinfo{booktitle}{\emph{2024 IEEE Hot Chips 36 Symposium
  (HCS)}}. \bibinfo{pages}{1--26}.
\newblock
\href{https://doi.org/10.1109/HCS61935.2024.10664793}{doi:\nolinkurl{10.1109/HCS61935.2024.10664793}}


\bibitem[Kim et~al\mbox{.}(2021b)]%
        {DBLP:conf/hpca/KimPKCLRLCL21}
\bibfield{author}{\bibinfo{person}{Heesu Kim}, \bibinfo{person}{Hanmin Park},
  \bibinfo{person}{Taehyun Kim}, \bibinfo{person}{Kwanheum Cho},
  \bibinfo{person}{Eojin Lee}, \bibinfo{person}{Soojung Ryu},
  \bibinfo{person}{Hyuk{-}Jae Lee}, \bibinfo{person}{Kiyoung Choi}, {and}
  \bibinfo{person}{Jinho Lee}.} \bibinfo{year}{2021}\natexlab{b}.
\newblock \showarticletitle{GradPIM: {A} Practical Processing-in-DRAM
  Architecture for Gradient Descent}. In \bibinfo{booktitle}{\emph{{IEEE}
  International Symposium on High-Performance Computer Architecture, {HPCA}
  2021}}. \bibinfo{publisher}{{IEEE}}, \bibinfo{pages}{249--262}.
\newblock
\href{https://doi.org/10.1109/HPCA51647.2021.00030}{doi:\nolinkurl{10.1109/HPCA51647.2021.00030}}


\bibitem[Kim et~al\mbox{.}(2026)]%
        {aurora-ics26}
\bibfield{author}{\bibinfo{person}{Hyeonu Kim}, \bibinfo{person}{Seunghyuk Yu},
  \bibinfo{person}{Minje Kim}, \bibinfo{person}{Jungsul Lee},
  \bibinfo{person}{Hyojin Sung}, {and} \bibinfo{person}{Eojin Lee}.}
  \bibinfo{year}{2026}\natexlab{}.
\newblock \showarticletitle{Aurora: A Disaggregated GPU-PNM-PIM System for
  High-Throughput Mixed-Length LLM Inference}. In
  \bibinfo{booktitle}{\emph{Proceedings of the 40th ACM International
  Conference on Supercomputing (ICS)}}. \bibinfo{pages}{893--905}.
\newblock
\href{https://doi.org/10.1145/3797905.3800536}{doi:\nolinkurl{10.1145/3797905.3800536}}


\bibitem[Kim et~al\mbox{.}(2023)]%
        {inproceedingsHBM}
\bibfield{author}{\bibinfo{person}{Jin Kim}, \bibinfo{person}{Yuhwan Ro},
  \bibinfo{person}{Jinin So}, \bibinfo{person}{Sukhan Lee},
  \bibinfo{person}{Shin-haeng Kang}, \bibinfo{person}{YeonGon Cho},
  \bibinfo{person}{Hyeonsu Kim}, \bibinfo{person}{Byeongho Kim},
  \bibinfo{person}{Kyungsoo Kim}, \bibinfo{person}{Sangsoo Park},
  \bibinfo{person}{Jin-Seong Kim}, \bibinfo{person}{Sanghoon Cha},
  \bibinfo{person}{Won-Jo Lee}, \bibinfo{person}{Jin Jung},
  \bibinfo{person}{Jong-Geon Lee}, \bibinfo{person}{Jieun Lee},
  \bibinfo{person}{JoonHo Song}, \bibinfo{person}{Seungwon Lee},
  \bibinfo{person}{Jeonghyeon Cho}, {and} \bibinfo{person}{Kyomin Sohn}.}
  \bibinfo{year}{2023}\natexlab{}.
\newblock \showarticletitle{Samsung PIM/PNM for Transfmer Based AI : Energy
  Efficiency on PIM/PNM Cluster}. In \bibinfo{booktitle}{\emph{2023 IEEE Hot
  Chips 35 Symposium (HCS)}}. \bibinfo{pages}{1--31}.
\newblock
\href{https://doi.org/10.1109/HCS59251.2023.10254711}{doi:\nolinkurl{10.1109/HCS59251.2023.10254711}}


\bibitem[Kim et~al\mbox{.}(2022)]%
        {aquabolt-ieeemicro22}
\bibfield{author}{\bibinfo{person}{Jin~Hyun Kim}, \bibinfo{person}{Shin-Haeng
  Kang}, \bibinfo{person}{Sukhan Lee}, \bibinfo{person}{Hyeonsu Kim},
  \bibinfo{person}{Yuhwan Ro}, \bibinfo{person}{Seungwon Lee},
  \bibinfo{person}{David Wang}, \bibinfo{person}{Jihyun Choi},
  \bibinfo{person}{Jinin So}, \bibinfo{person}{YeonGon Cho},
  \bibinfo{person}{JoonHo Song}, \bibinfo{person}{Jeonghyeon Cho},
  \bibinfo{person}{Kyomin Sohn}, {and} \bibinfo{person}{Nam~Sung Kim}.}
  \bibinfo{year}{2022}\natexlab{}.
\newblock \showarticletitle{Aquabolt-XL HBM2-PIM, LPDDR5-PIM With In-Memory
  Processing, and AXDIMM With Acceleration Buffer}.
\newblock \bibinfo{journal}{\emph{IEEE Micro}} \bibinfo{volume}{42},
  \bibinfo{number}{3} (\bibinfo{year}{2022}), \bibinfo{pages}{20--30}.
\newblock
\href{https://doi.org/10.1109/mm.2022.3164651}{doi:\nolinkurl{10.1109/mm.2022.3164651}}


\bibitem[Kim et~al\mbox{.}(2021a)]%
        {9567191}
\bibfield{author}{\bibinfo{person}{Jin~Hyun Kim}, \bibinfo{person}{Shin-haeng
  Kang}, \bibinfo{person}{Sukhan Lee}, \bibinfo{person}{Hyeonsu Kim},
  \bibinfo{person}{Woongjae Song}, \bibinfo{person}{Yuhwan Ro},
  \bibinfo{person}{Seungwon Lee}, \bibinfo{person}{David Wang},
  \bibinfo{person}{Hyunsung Shin}, \bibinfo{person}{Bengseng Phuah},
  \bibinfo{person}{Jihyun Choi}, \bibinfo{person}{Jinin So},
  \bibinfo{person}{YeonGon Cho}, \bibinfo{person}{JoonHo Song},
  \bibinfo{person}{Jangseok Choi}, \bibinfo{person}{Jeonghyeon Cho},
  \bibinfo{person}{Kyomin Sohn}, \bibinfo{person}{Youngsoo Sohn},
  \bibinfo{person}{Kwangil Park}, {and} \bibinfo{person}{Nam~Sung Kim}.}
  \bibinfo{year}{2021}\natexlab{a}.
\newblock \showarticletitle{Aquabolt-XL: Samsung HBM2-PIM with in-memory
  processing for ML accelerators and beyond}. In \bibinfo{booktitle}{\emph{2021
  IEEE Hot Chips 33 Symposium (HCS)}}. \bibinfo{pages}{1--26}.
\newblock
\href{https://doi.org/10.1109/HCS52781.2021.9567191}{doi:\nolinkurl{10.1109/HCS52781.2021.9567191}}


\bibitem[Kim et~al\mbox{.}(2018b)]%
        {grimfilter-bmc18}
\bibfield{author}{\bibinfo{person}{Jeremie~S. Kim}, \bibinfo{person}{Damla
  {Senol Cali}}, \bibinfo{person}{Hongyi Xin}, \bibinfo{person}{Donghyuk Lee},
  \bibinfo{person}{Saugata Ghose}, \bibinfo{person}{Mohammed Alser},
  \bibinfo{person}{Hasan Hassan}, \bibinfo{person}{Oguz Ergin},
  \bibinfo{person}{Can Alkan}, {and} \bibinfo{person}{Onur Mutlu}.}
  \bibinfo{year}{2018}\natexlab{b}.
\newblock \showarticletitle{GRIM-Filter: Fast Seed Location Filtering in DNA
  Read Mapping Using Processing-in-Memory Technologies}.
\newblock \bibinfo{journal}{\emph{BMC Genomics}} \bibinfo{volume}{19},
  \bibinfo{number}{S2} (\bibinfo{year}{2018}), \bibinfo{pages}{89}.
\newblock
\href{https://doi.org/10.1186/s12864-018-4460-0}{doi:\nolinkurl{10.1186/s12864-018-4460-0}}


\bibitem[Kim et~al\mbox{.}(2024b)]%
        {dynaplasia-jssc24}
\bibfield{author}{\bibinfo{person}{Sangjin Kim}, \bibinfo{person}{Zhiyong Li},
  \bibinfo{person}{Soyeon Um}, \bibinfo{person}{Wooyoung Jo},
  \bibinfo{person}{Sangwoo Ha}, \bibinfo{person}{Juhyoung Lee},
  \bibinfo{person}{Sangyeob Kim}, \bibinfo{person}{Donghyeon Han}, {and}
  \bibinfo{person}{Hoi-Jun Yoo}.} \bibinfo{year}{2024}\natexlab{b}.
\newblock \showarticletitle{{DynaPlasia}: An {eDRAM} In-Memory Computing-Based
  Reconfigurable Spatial Accelerator With Triple-Mode Cell}.
\newblock \bibinfo{journal}{\emph{IEEE Journal of Solid-State Circuits}}
  \bibinfo{volume}{59}, \bibinfo{number}{1} (\bibinfo{year}{2024}),
  \bibinfo{pages}{102--115}.
\newblock
\href{https://doi.org/10.1109/JSSC.2023.3319962}{doi:\nolinkurl{10.1109/JSSC.2023.3319962}}


\bibitem[Kipf and Welling(2016)]%
        {gcn-iclr2017}
\bibfield{author}{\bibinfo{person}{Thomas~N Kipf} {and} \bibinfo{person}{Max
  Welling}.} \bibinfo{year}{2016}\natexlab{}.
\newblock \bibinfo{title}{{Semi-Supervised Classification with Graph
  Convolutional Networks}}.
\newblock \bibinfo{howpublished}{arXiv:1609.02907 [cs.LG]}.
\newblock


\bibitem[Kung(1982)]%
        {kung1982systolic}
\bibfield{author}{\bibinfo{person}{Hsiang-Tsung Kung}.}
  \bibinfo{year}{1982}\natexlab{}.
\newblock \showarticletitle{Why Systolic Architectures?}
\newblock \bibinfo{journal}{\emph{Computer}} \bibinfo{volume}{15},
  \bibinfo{number}{1} (\bibinfo{year}{1982}), \bibinfo{pages}{37--46}.
\newblock
\href{https://doi.org/10.1109/MC.1982.1653825}{doi:\nolinkurl{10.1109/MC.1982.1653825}}


\bibitem[Kung et~al\mbox{.}(2019)]%
        {maestro-asap19}
\bibfield{author}{\bibinfo{person}{H.~T. Kung}, \bibinfo{person}{Bradley
  McDanel}, \bibinfo{person}{Sai~Qian Zhang}, \bibinfo{person}{Xin Dong}, {and}
  \bibinfo{person}{Chih~Chiang Chen}.} \bibinfo{year}{2019}\natexlab{}.
\newblock \showarticletitle{Maestro: A Memory-on-Logic Architecture for
  Coordinated Parallel Use of Many Systolic Arrays}. In
  \bibinfo{booktitle}{\emph{Proceedings of the 30th IEEE International
  Conference on Application-specific Systems, Architectures and Processors
  (ASAP)}}. \bibinfo{pages}{42--50}.
\newblock
\href{https://doi.org/10.1109/ASAP.2019.00-31}{doi:\nolinkurl{10.1109/ASAP.2019.00-31}}


\bibitem[Kwon et~al\mbox{.}(2026)]%
        {pimphony-hpca26}
\bibfield{author}{\bibinfo{person}{Hyucksung Kwon}, \bibinfo{person}{Kyungmo
  Koo}, \bibinfo{person}{Janghyeon Kim}, \bibinfo{person}{Woongkyu Lee},
  \bibinfo{person}{Minjae Lee}, \bibinfo{person}{Gyeonggeun Jung},
  \bibinfo{person}{Hyungdeok Lee}, \bibinfo{person}{Yousub Jung},
  \bibinfo{person}{Jaehan Park}, \bibinfo{person}{Yosub Song},
  \bibinfo{person}{Byeongsu Yang}, \bibinfo{person}{Haerang Choi},
  \bibinfo{person}{Guhyun Kim}, \bibinfo{person}{Jongsoon Won},
  \bibinfo{person}{Woojae Shin}, \bibinfo{person}{Changhyun Kim},
  \bibinfo{person}{Gyeongcheol Shin}, \bibinfo{person}{Yongkee Kwon},
  \bibinfo{person}{Ilkon Kim}, \bibinfo{person}{Euicheol Lim},
  \bibinfo{person}{John Kim}, {and} \bibinfo{person}{Jungwook Choi}.}
  \bibinfo{year}{2026}\natexlab{}.
\newblock \showarticletitle{{PIMphony}: Overcoming Bandwidth and Capacity
  Inefficiency in {PIM}-Based Long-Context {LLM} Inference System}. In
  \bibinfo{booktitle}{\emph{2026 IEEE International Symposium on High
  Performance Computer Architecture}}.
\newblock
\href{https://doi.org/10.1109/HPCA68181.2026.11408592}{doi:\nolinkurl{10.1109/HPCA68181.2026.11408592}}


\bibitem[Kwon et~al\mbox{.}(2019)]%
        {tensordimm-micro19}
\bibfield{author}{\bibinfo{person}{Youngeun Kwon}, \bibinfo{person}{Yunjae
  Lee}, {and} \bibinfo{person}{Minsoo Rhu}.} \bibinfo{year}{2019}\natexlab{}.
\newblock \showarticletitle{TensorDIMM: A Practical Near-Memory Processing
  Architecture for Embeddings and Tensor Operations in Deep Learning}. In
  \bibinfo{booktitle}{\emph{Proceedings of the 52nd Annual IEEE/ACM
  International Symposium on Microarchitecture (MICRO)}}.
  \bibinfo{pages}{740--753}.
\newblock
\href{https://doi.org/10.1145/3352460.3358284}{doi:\nolinkurl{10.1145/3352460.3358284}}


\bibitem[Kwon et~al\mbox{.}(2021)]%
        {fimdram-isscc21}
\bibfield{author}{\bibinfo{person}{Young-Cheon Kwon}, \bibinfo{person}{Suk~Han
  Lee}, \bibinfo{person}{Jaehoon Lee}, \bibinfo{person}{Sang-Hyuk Kwon},
  \bibinfo{person}{Je~Min Ryu}, \bibinfo{person}{Jong-Pil Son},
  \bibinfo{person}{Seongil O}, \bibinfo{person}{Hak-Soo Yu},
  \bibinfo{person}{Haesuk Lee}, \bibinfo{person}{Soo~Young Kim},
  \bibinfo{person}{Youngmin Cho}, \bibinfo{person}{Jin~Guk Kim},
  \bibinfo{person}{Jongyoon Choi}, \bibinfo{person}{Hyun-Sung Shin},
  \bibinfo{person}{Jin Kim}, \bibinfo{person}{BengSeng Phuah},
  \bibinfo{person}{HyoungMin Kim}, \bibinfo{person}{Myeong~Jun Song},
  \bibinfo{person}{Ahn Choi}, \bibinfo{person}{Daeho Kim},
  \bibinfo{person}{SooYoung Kim}, \bibinfo{person}{Eun-Bong Kim},
  \bibinfo{person}{David Wang}, \bibinfo{person}{Shinhaeng Kang},
  \bibinfo{person}{Yuhwan Ro}, \bibinfo{person}{Seungwoo Seo},
  \bibinfo{person}{JoonHo Song}, \bibinfo{person}{Jaeyoun Youn},
  \bibinfo{person}{Kyomin Sohn}, {and} \bibinfo{person}{Nam~Sung Kim}.}
  \bibinfo{year}{2021}\natexlab{}.
\newblock \showarticletitle{A 20nm 6GB Function-In-Memory DRAM, Based on HBM2
  with a 1.2TFLOPS Programmable Computing Unit Using Bank-Level Parallelism,
  for Machine Learning Applications}. In \bibinfo{booktitle}{\emph{2021 IEEE
  International Solid-State Circuits Conference (ISSCC)}}.
  \bibinfo{pages}{350--352}.
\newblock
\href{https://doi.org/10.1109/isscc42613.2021.9365862}{doi:\nolinkurl{10.1109/isscc42613.2021.9365862}}


\bibitem[Lai et~al\mbox{.}(2024)]%
        {lcm-ics24}
\bibfield{author}{\bibinfo{person}{Chengtao Lai}, \bibinfo{person}{Zhongchun
  Zhou}, \bibinfo{person}{Akash Poptani}, {and} \bibinfo{person}{Wei Zhang}.}
  \bibinfo{year}{2024}\natexlab{}.
\newblock \showarticletitle{LCM: LLM-focused Hybrid SPM-cache Architecture with
  Cache Management for Multi-Core AI Accelerators}. In
  \bibinfo{booktitle}{\emph{Proceedings of the 38th ACM International
  Conference on Supercomputing (ICS)}}. \bibinfo{pages}{62--73}.
\newblock
\href{https://doi.org/10.1145/3650200.3656592}{doi:\nolinkurl{10.1145/3650200.3656592}}


\bibitem[Laskar et~al\mbox{.}(2026)]%
        {symphony-micro26}
\bibfield{author}{\bibinfo{person}{Sabuj Laskar}, \bibinfo{person}{Hyojong
  Kim}, \bibinfo{person}{Devesh Singh}, \bibinfo{person}{Mrinmoy Ghosh}, {and}
  \bibinfo{person}{EJ Kim}.} \bibinfo{year}{2026}\natexlab{}.
\newblock \showarticletitle{{SYMPHONY}: Harmonizing Memory and Communication in
  {LLM} Inference on {3D} {DRAM} Accelerators}. In
  \bibinfo{booktitle}{\emph{Proceedings of the 59th IEEE/ACM International
  Symposium on Microarchitecture (MICRO)}}.
\newblock


\bibitem[Lee et~al\mbox{.}(2016)]%
        {smla-taco16}
\bibfield{author}{\bibinfo{person}{Donghyuk Lee}, \bibinfo{person}{Saugata
  Ghose}, \bibinfo{person}{Gennady Pekhimenko}, \bibinfo{person}{Samira Khan},
  {and} \bibinfo{person}{Onur Mutlu}.} \bibinfo{year}{2016}\natexlab{}.
\newblock \showarticletitle{Simultaneous Multi-Layer Access: Improving
  3D-Stacked Memory Bandwidth at Low Cost}.
\newblock \bibinfo{journal}{\emph{ACM Transactions on Architecture and Code
  Optimization}} \bibinfo{volume}{12}, \bibinfo{number}{4}
  (\bibinfo{year}{2016}), \bibinfo{pages}{1--29}.
\newblock
\href{https://doi.org/10.1145/2832911}{doi:\nolinkurl{10.1145/2832911}}


\bibitem[Lee et~al\mbox{.}(2024)]%
        {lee2024pim}
\bibfield{author}{\bibinfo{person}{Dongjae Lee}, \bibinfo{person}{Bongjoon
  Hyun}, \bibinfo{person}{Taehun Kim}, {and} \bibinfo{person}{Minsoo Rhu}.}
  \bibinfo{year}{2024}\natexlab{}.
\newblock \showarticletitle{PIM-MMU: A Memory Management Unit for Accelerating
  Data Transfers in Commercial PIM Systems}. In \bibinfo{booktitle}{\emph{2024
  57th IEEE/ACM International Symposium on Microarchitecture (MICRO)}}. IEEE,
  \bibinfo{pages}{627--642}.
\newblock


\bibitem[Lee et~al\mbox{.}(2014)]%
        {hbm-isscc14}
\bibfield{author}{\bibinfo{person}{Dong~Uk Lee}, \bibinfo{person}{Kyung~Whan
  Kim}, \bibinfo{person}{Kwan~Weon Kim}, \bibinfo{person}{Hongjung Kim},
  \bibinfo{person}{Ju~Young Kim}, \bibinfo{person}{Young~Jun Park},
  \bibinfo{person}{Jae~Hwan Kim}, \bibinfo{person}{Dae~Suk Kim},
  \bibinfo{person}{Heat~Bit Park}, \bibinfo{person}{Jin~Wook Shin},
  \bibinfo{person}{Jang~Hwan Cho}, \bibinfo{person}{Ki~Hun Kwon},
  \bibinfo{person}{Min~Jeong Kim}, \bibinfo{person}{Jaejin Lee},
  \bibinfo{person}{Kun~Woo Park}, \bibinfo{person}{Byongtae Chung}, {and}
  \bibinfo{person}{Sungjoo Hong}.} \bibinfo{year}{2014}\natexlab{}.
\newblock \showarticletitle{A 1.2V 8Gb 8-Channel 128GB/s High-Bandwidth Memory
  (HBM) Stacked DRAM with Effective Microbump I/O Test Methods Using 29nm
  Process and TSV}. In \bibinfo{booktitle}{\emph{2014 IEEE International
  Solid-State Circuits Conference (ISSCC)}}. \bibinfo{pages}{432--433}.
\newblock
\href{https://doi.org/10.1109/isscc.2014.6757501}{doi:\nolinkurl{10.1109/isscc.2014.6757501}}


\bibitem[Lee et~al\mbox{.}(2025)]%
        {10946299}
\bibfield{author}{\bibinfo{person}{Hyojung Lee}, \bibinfo{person}{Daehyeon
  Baek}, \bibinfo{person}{Jimyoung Son}, \bibinfo{person}{Jieun Choi},
  \bibinfo{person}{Kihyo Moon}, {and} \bibinfo{person}{Minsung Jang}.}
  \bibinfo{year}{2025}\natexlab{}.
\newblock \showarticletitle{{ PAISE: PIM-Accelerated Inference Scheduling
  Engine for Transformer-based LLM }}. In \bibinfo{booktitle}{\emph{2025 IEEE
  International Symposium on High Performance Computer Architecture (HPCA)}}.
  \bibinfo{publisher}{IEEE Computer Society}, \bibinfo{address}{Los Alamitos,
  CA, USA}, \bibinfo{pages}{1707--1719}.
\newblock
\href{https://doi.org/10.1109/HPCA61900.2025.00126}{doi:\nolinkurl{10.1109/HPCA61900.2025.00126}}


\bibitem[Lee et~al\mbox{.}(2022a)]%
        {fpim3d-micro22}
\bibfield{author}{\bibinfo{person}{Hunjun Lee}, \bibinfo{person}{Minseop Kim},
  \bibinfo{person}{Dongmoon Min}, \bibinfo{person}{Joonsung Kim},
  \bibinfo{person}{Jongwon Back}, \bibinfo{person}{Honam Yoo},
  \bibinfo{person}{Jong-Ho Lee}, {and} \bibinfo{person}{Jangwoo Kim}.}
  \bibinfo{year}{2022}\natexlab{a}.
\newblock \showarticletitle{3D-FPIM: An Extreme Energy-Efficient DNN
  Acceleration System Using 3D NAND Flash-Based In-Situ PIM Unit}. In
  \bibinfo{booktitle}{\emph{Proceedings of the 55th Annual IEEE/ACM
  International Symposium on Microarchitecture (MICRO)}}.
  \bibinfo{pages}{1359--1376}.
\newblock
\href{https://doi.org/10.1109/MICRO56248.2022.00093}{doi:\nolinkurl{10.1109/MICRO56248.2022.00093}}


\bibitem[Lee et~al\mbox{.}(2018)]%
        {8310262}
\bibfield{author}{\bibinfo{person}{Jinmook Lee}, \bibinfo{person}{Changhyeon
  Kim}, \bibinfo{person}{Sanghoon Kang}, \bibinfo{person}{Dongjoo Shin},
  \bibinfo{person}{Sangyeob Kim}, {and} \bibinfo{person}{Hoi-Jun Yoo}.}
  \bibinfo{year}{2018}\natexlab{}.
\newblock \showarticletitle{UNPU: A 50.6TOPS/W unified deep neural network
  accelerator with 1b-to-16b fully-variable weight bit-precision}. In
  \bibinfo{booktitle}{\emph{2018 IEEE International Solid-State Circuits
  Conference - (ISSCC)}}. \bibinfo{pages}{218--220}.
\newblock
\href{https://doi.org/10.1109/ISSCC.2018.8310262}{doi:\nolinkurl{10.1109/ISSCC.2018.8310262}}


\bibitem[Lee et~al\mbox{.}(2015b)]%
        {bssync-pact15}
\bibfield{author}{\bibinfo{person}{Joo~Hwan Lee}, \bibinfo{person}{Jaewoong
  Sim}, {and} \bibinfo{person}{Hyesoon Kim}.} \bibinfo{year}{2015}\natexlab{b}.
\newblock \showarticletitle{BSSync: Processing Near Memory for Machine Learning
  Workloads with Bounded Staleness Consistency Models}. In
  \bibinfo{booktitle}{\emph{Proceedings of the 24th International Conference on
  Parallel Architectures and Compilation Techniques (PACT)}}.
  \bibinfo{pages}{241--252}.
\newblock
\href{https://doi.org/10.1109/pact.2015.42}{doi:\nolinkurl{10.1109/pact.2015.42}}


\bibitem[Lee et~al\mbox{.}(2021)]%
        {9499894}
\bibfield{author}{\bibinfo{person}{Sukhan Lee}, \bibinfo{person}{Shin-haeng
  Kang}, \bibinfo{person}{Jaehoon Lee}, \bibinfo{person}{Hyeonsu Kim},
  \bibinfo{person}{Eojin Lee}, \bibinfo{person}{Seungwoo Seo},
  \bibinfo{person}{Hosang Yoon}, \bibinfo{person}{Seungwon Lee},
  \bibinfo{person}{Kyounghwan Lim}, \bibinfo{person}{Hyunsung Shin},
  \bibinfo{person}{Jinhyun Kim}, \bibinfo{person}{O Seongil},
  \bibinfo{person}{Anand Iyer}, \bibinfo{person}{David Wang},
  \bibinfo{person}{Kyomin Sohn}, {and} \bibinfo{person}{Nam~Sung Kim}.}
  \bibinfo{year}{2021}\natexlab{}.
\newblock \showarticletitle{{ Hardware Architecture and Software Stack for PIM
  Based on Commercial DRAM Technology : Industrial Product }}. In
  \bibinfo{booktitle}{\emph{2021 ACM/IEEE 48th Annual International Symposium
  on Computer Architecture (ISCA)}}. \bibinfo{publisher}{IEEE Computer
  Society}, \bibinfo{address}{Los Alamitos, CA, USA}, \bibinfo{pages}{43--56}.
\newblock
\href{https://doi.org/10.1109/ISCA52012.2021.00013}{doi:\nolinkurl{10.1109/ISCA52012.2021.00013}}


\bibitem[Lee et~al\mbox{.}(2022b)]%
        {9731711}
\bibfield{author}{\bibinfo{person}{Seongju Lee}, \bibinfo{person}{Kyuyoung
  Kim}, \bibinfo{person}{Sanghoon Oh}, \bibinfo{person}{Joonhong Park},
  \bibinfo{person}{Gimoon Hong}, \bibinfo{person}{Dongyoon Ka},
  \bibinfo{person}{Kyudong Hwang}, \bibinfo{person}{Jeongje Park},
  \bibinfo{person}{Kyeongpil Kang}, \bibinfo{person}{Jungyeon Kim},
  \bibinfo{person}{Junyeol Jeon}, \bibinfo{person}{Nahsung Kim},
  \bibinfo{person}{Yongkee Kwon}, \bibinfo{person}{Kornijcuk Vladimir},
  \bibinfo{person}{Woojae Shin}, \bibinfo{person}{Jongsoon Won},
  \bibinfo{person}{Minkyu Lee}, \bibinfo{person}{Hyunha Joo},
  \bibinfo{person}{Haerang Choi}, \bibinfo{person}{Jaewook Lee},
  \bibinfo{person}{Donguc Ko}, \bibinfo{person}{Younggun Jun},
  \bibinfo{person}{Keewon Cho}, \bibinfo{person}{Ilwoong Kim},
  \bibinfo{person}{Choungki Song}, \bibinfo{person}{Chunseok Jeong},
  \bibinfo{person}{Daehan Kwon}, \bibinfo{person}{Jieun Jang},
  \bibinfo{person}{Il Park}, \bibinfo{person}{Junhyun Chun}, {and}
  \bibinfo{person}{Joohwan Cho}.} \bibinfo{year}{2022}\natexlab{b}.
\newblock \showarticletitle{{A 1ynm 1.25V 8Gb, 16Gb/s/Pin GDDR6-Based
  Accelerator-in-Memory Supporting 1TFLOPS MAC Operation and Various Activation
  Functions for Deep-Learning Applications}}. In
  \bibinfo{booktitle}{\emph{ISSCC}}.
\newblock


\bibitem[Lee et~al\mbox{.}(2015a)]%
        {tagless-isca15}
\bibfield{author}{\bibinfo{person}{Yongjun Lee}, \bibinfo{person}{Jongwon Kim},
  \bibinfo{person}{Hakbeom Jang}, \bibinfo{person}{Hyunggyun Yang},
  \bibinfo{person}{Jangwoo Kim}, \bibinfo{person}{Jinkyu Jeong}, {and}
  \bibinfo{person}{Jae~W. Lee}.} \bibinfo{year}{2015}\natexlab{a}.
\newblock \showarticletitle{A Fully Associative, Tagless DRAM Cache}. In
  \bibinfo{booktitle}{\emph{Proceedings of the 42nd Annual International
  Symposium on Computer Architecture (ISCA)}}. \bibinfo{pages}{211--222}.
\newblock
\href{https://doi.org/10.1145/2749469.2750383}{doi:\nolinkurl{10.1145/2749469.2750383}}


\bibitem[Lenjani et~al\mbox{.}(2022)]%
        {10.1145/3470496.3527402}
\bibfield{author}{\bibinfo{person}{Marzieh Lenjani}, \bibinfo{person}{Alif
  Ahmed}, \bibinfo{person}{Mircea Stan}, {and} \bibinfo{person}{Kevin
  Skadron}.} \bibinfo{year}{2022}\natexlab{}.
\newblock \showarticletitle{Gearbox: a case for supporting accumulation
  dispatching and hybrid partitioning in PIM-based accelerators}. In
  \bibinfo{booktitle}{\emph{Proceedings of the 49th Annual International
  Symposium on Computer Architecture}} (New York, New York)
  \emph{(\bibinfo{series}{ISCA '22})}. \bibinfo{publisher}{Association for
  Computing Machinery}, \bibinfo{address}{New York, NY, USA},
  \bibinfo{pages}{218–230}.
\newblock
\showISBNx{9781450386104}
\href{https://doi.org/10.1145/3470496.3527402}{doi:\nolinkurl{10.1145/3470496.3527402}}


\bibitem[Lenjani et~al\mbox{.}(2020)]%
        {fulcrum-hpca20}
\bibfield{author}{\bibinfo{person}{Marzieh Lenjani}, \bibinfo{person}{Patricia
  Gonzalez}, \bibinfo{person}{Elaheh Sadredini}, \bibinfo{person}{Shuangchen
  Li}, \bibinfo{person}{Yuan Xie}, \bibinfo{person}{Ameen Akel},
  \bibinfo{person}{Sean Eilert}, \bibinfo{person}{Mircea~R. Stan}, {and}
  \bibinfo{person}{Kevin Skadron}.} \bibinfo{year}{2020}\natexlab{}.
\newblock \showarticletitle{Fulcrum: A Simplified Control and Access Mechanism
  Toward Flexible and Practical In-Situ Accelerators}. In
  \bibinfo{booktitle}{\emph{Proceedings of the 26th IEEE International
  Symposium on High-Performance Computer Architecture (HPCA)}}.
  \bibinfo{pages}{556--569}.
\newblock
\href{https://doi.org/10.1109/hpca47549.2020.00052}{doi:\nolinkurl{10.1109/hpca47549.2020.00052}}


\bibitem[Li et~al\mbox{.}(2020)]%
        {reg3d-jetc20}
\bibfield{author}{\bibinfo{person}{Bing Li}, \bibinfo{person}{Janardhan~Rao
  Doppa}, \bibinfo{person}{Partha~Pratim Pande}, \bibinfo{person}{Krishnendu
  Chakrabarty}, \bibinfo{person}{Joe~X. Qiu}, {and} \bibinfo{person}{Hai Li}.}
  \bibinfo{year}{2020}\natexlab{}.
\newblock \showarticletitle{3D-ReG: A 3D ReRAM-based Heterogeneous Architecture
  for Training Deep Neural Networks}.
\newblock \bibinfo{journal}{\emph{ACM Journal on Emerging Technologies in
  Computing Systems}} \bibinfo{volume}{16}, \bibinfo{number}{2}
  (\bibinfo{year}{2020}), \bibinfo{pages}{1--24}.
\newblock
\href{https://doi.org/10.1145/3375699}{doi:\nolinkurl{10.1145/3375699}}


\bibitem[Li et~al\mbox{.}(2026b)]%
        {atlas-micro26}
\bibfield{author}{\bibinfo{person}{Cong Li}, \bibinfo{person}{Chenhao Xue},
  \bibinfo{person}{Yi Ren}, \bibinfo{person}{Xiping Dong}, \bibinfo{person}{Yu
  Cheng}, \bibinfo{person}{Yinbo Hu}, \bibinfo{person}{Fujun Bai},
  \bibinfo{person}{Yixin Guo}, \bibinfo{person}{Xiping Jiang},
  \bibinfo{person}{Qiang Wu}, \bibinfo{person}{Zhi Yang}, \bibinfo{person}{Zhe
  Cheng}, \bibinfo{person}{Yuan Xie}, {and} \bibinfo{person}{Guangyu Sun}.}
  \bibinfo{year}{2026}\natexlab{b}.
\newblock \showarticletitle{{ATLAS}: Pathfinding Efficient {3D-DRAM}-based
  {LLM} Inference Accelerator Design via Silicon-Proven Full-Stack Simulation}.
  In \bibinfo{booktitle}{\emph{Proceedings of the 59th IEEE/ACM International
  Symposium on Microarchitecture (MICRO)}}. \bibinfo{pages}{112--128}.
\newblock
\href{https://doi.org/10.1109/MICRO67795.2026.00024}{doi:\nolinkurl{10.1109/MICRO67795.2026.00024}}


\bibitem[Li et~al\mbox{.}(2025d)]%
        {10.1145/3695053.3731008}
\bibfield{author}{\bibinfo{person}{Cong Li}, \bibinfo{person}{Yihan Yin},
  \bibinfo{person}{Xintong Wu}, \bibinfo{person}{Jingchen Zhu},
  \bibinfo{person}{Zhutianya Gao}, \bibinfo{person}{Dimin Niu},
  \bibinfo{person}{Qiang Wu}, \bibinfo{person}{Xin Si}, \bibinfo{person}{Yuan
  Xie}, \bibinfo{person}{Chen Zhang}, {and} \bibinfo{person}{Guangyu Sun}.}
  \bibinfo{year}{2025}\natexlab{d}.
\newblock \showarticletitle{{H2-LLM: Hardware-Dataflow Co-Exploration for
  Heterogeneous Hybrid-Bonding-based Low-Batch LLM Inference}}. In
  \bibinfo{booktitle}{\emph{ISCA}}.
\newblock


\bibitem[Li et~al\mbox{.}(2026c)]%
        {helios-micro26}
\bibfield{author}{\bibinfo{person}{Cong Li}, \bibinfo{person}{Yihan Yin},
  \bibinfo{person}{Chenhao Xue}, \bibinfo{person}{Zhao Wang},
  \bibinfo{person}{Fujun Bai}, \bibinfo{person}{Yixin Guo},
  \bibinfo{person}{Xiping Jiang}, \bibinfo{person}{Qiang Wu},
  \bibinfo{person}{Yuan Xie}, {and} \bibinfo{person}{Guangyu Sun}.}
  \bibinfo{year}{2026}\natexlab{c}.
\newblock \showarticletitle{Helios: Enabling Dynamic {KV} Cache Management for
  Near-Memory Processing via Hybrid-Bonding-based {3D-DRAM}}. In
  \bibinfo{booktitle}{\emph{Proceedings of the 59th IEEE/ACM International
  Symposium on Microarchitecture (MICRO)}}.
\newblock
\newblock
\shownote{arXiv:2603.04797}.


\bibitem[Li et~al\mbox{.}(2024b)]%
        {pim-dl_asplos24}
\bibfield{author}{\bibinfo{person}{Cong Li}, \bibinfo{person}{Zhe Zhou},
  \bibinfo{person}{Yang Wang}, \bibinfo{person}{Fan Yang},
  \bibinfo{person}{Ting Cao}, \bibinfo{person}{Mao Yang}, \bibinfo{person}{Yun
  Liang}, {and} \bibinfo{person}{Guangyu Sun}.}
  \bibinfo{year}{2024}\natexlab{b}.
\newblock \showarticletitle{PIM-DL: Expanding the Applicability of Commodity
  DRAM-PIMs for Deep Learning via Algorithm-System Co-Optimization}. In
  \bibinfo{booktitle}{\emph{Proceedings of the 29th ACM International
  Conference on Architectural Support for Programming Languages and Operating
  Systems, Volume 2}} (La Jolla, CA, USA) \emph{(\bibinfo{series}{ASPLOS
  '24})}. \bibinfo{publisher}{Association for Computing Machinery},
  \bibinfo{address}{New York, NY, USA}, \bibinfo{pages}{879–896}.
\newblock
\showISBNx{9798400703850}
\href{https://doi.org/10.1145/3620665.3640376}{doi:\nolinkurl{10.1145/3620665.3640376}}


\bibitem[Li et~al\mbox{.}(2024c)]%
        {10.1145/3620666.3651352}
\bibfield{author}{\bibinfo{person}{Cong Li}, \bibinfo{person}{Zhe Zhou},
  \bibinfo{person}{Size Zheng}, \bibinfo{person}{Jiaxi Zhang},
  \bibinfo{person}{Yun Liang}, {and} \bibinfo{person}{Guangyu Sun}.}
  \bibinfo{year}{2024}\natexlab{c}.
\newblock \showarticletitle{SpecPIM: Accelerating Speculative Inference on
  PIM-Enabled System via Architecture-Dataflow Co-Exploration}. In
  \bibinfo{booktitle}{\emph{Proceedings of the 29th ACM International
  Conference on Architectural Support for Programming Languages and Operating
  Systems, Volume 3}} (La Jolla, CA, USA) \emph{(\bibinfo{series}{ASPLOS
  '24})}. \bibinfo{publisher}{Association for Computing Machinery},
  \bibinfo{address}{New York, NY, USA}.
\newblock
\showISBNx{9798400703867}
\href{https://doi.org/10.1145/3620666.3651352}{doi:\nolinkurl{10.1145/3620666.3651352}}


\bibitem[Li et~al\mbox{.}(2006)]%
        {nim-isca06}
\bibfield{author}{\bibinfo{person}{Feihui Li}, \bibinfo{person}{Chrysostomos
  Nicopoulos}, \bibinfo{person}{Thomas Richardson}, \bibinfo{person}{Yuan Xie},
  \bibinfo{person}{Vijaykrishnan Narayanan}, {and} \bibinfo{person}{Mahmut
  Kandemir}.} \bibinfo{year}{2006}\natexlab{}.
\newblock \showarticletitle{Design and Management of 3D Chip Multiprocessors
  Using Network-in-Memory}. In \bibinfo{booktitle}{\emph{Proceedings of the
  33rd Annual International Symposium on Computer Architecture (ISCA)}}.
  \bibinfo{pages}{130--141}.
\newblock
\href{https://doi.org/10.1109/isca.2006.18}{doi:\nolinkurl{10.1109/isca.2006.18}}


\bibitem[Li et~al\mbox{.}(2025c)]%
        {lut-dla_hpca25}
\bibfield{author}{\bibinfo{person}{Guoyu Li}, \bibinfo{person}{Shengyu Ye},
  \bibinfo{person}{Chunyun Chen}, \bibinfo{person}{Yang Wang},
  \bibinfo{person}{Fan Yang}, \bibinfo{person}{Ting Cao},
  \bibinfo{person}{Cheng Liu}, \bibinfo{person}{Mohamed M.~Sabry Aly}, {and}
  \bibinfo{person}{Mao Yang}.} \bibinfo{year}{2025}\natexlab{c}.
\newblock \showarticletitle{LUT-DLA: Lookup Table as Efficient Extreme Low-Bit
  Deep Learning Accelerator}. In \bibinfo{booktitle}{\emph{2025 IEEE
  International Symposium on High Performance Computer Architecture (HPCA)}}.
  \bibinfo{pages}{671--684}.
\newblock
\href{https://doi.org/10.1109/HPCA61900.2025.00057}{doi:\nolinkurl{10.1109/HPCA61900.2025.00057}}


\bibitem[Li et~al\mbox{.}(2026a)]%
        {compair-isca26}
\bibfield{author}{\bibinfo{person}{Hongyi Li}, \bibinfo{person}{Songchen Ma},
  \bibinfo{person}{Huanyu Qu}, \bibinfo{person}{Weihao Zhang},
  \bibinfo{person}{Jia Chen}, \bibinfo{person}{Junfeng Lin},
  \bibinfo{person}{Fengbin Tu}, {and} \bibinfo{person}{Rong Zhao}.}
  \bibinfo{year}{2026}\natexlab{a}.
\newblock \showarticletitle{Bridging Efficiency and Scalability in {LLM}
  Systems via {3D} Hybrid {PIM} with {2D} In-Transit Computation}. In
  \bibinfo{booktitle}{\emph{2026 ACM/IEEE 53rd Annual International Symposium
  on Computer Architecture}}. \bibinfo{pages}{2615--2631}.
\newblock
\href{https://doi.org/10.1109/ISCA66397.2026.00182}{doi:\nolinkurl{10.1109/ISCA66397.2026.00182}}


\bibitem[Li et~al\mbox{.}(2025a)]%
        {orches-micro25}
\bibfield{author}{\bibinfo{person}{Sixu Li}, \bibinfo{person}{Yuzhou Chen},
  \bibinfo{person}{Chaojian Li}, \bibinfo{person}{Yonggan Fu},
  \bibinfo{person}{Zheng Wang}, \bibinfo{person}{Zhongzhi Yu},
  \bibinfo{person}{Haoran You}, \bibinfo{person}{Zhifan Ye},
  \bibinfo{person}{Wei Zhou}, \bibinfo{person}{Yongan Zhang}, {and}
  \bibinfo{person}{Yingyan~(Celine) Lin}.} \bibinfo{year}{2025}\natexlab{a}.
\newblock \showarticletitle{ORCHES: Orchestrated Test-Time-Compute-based LLM
  Reasoning on Collaborative GPU-PIM HEterogeneous System}. In
  \bibinfo{booktitle}{\emph{Proceedings of the 58th IEEE/ACM International
  Symposium on Microarchitecture}} \emph{(\bibinfo{series}{MICRO '25})}.
  \bibinfo{publisher}{Association for Computing Machinery},
  \bibinfo{address}{New York, NY, USA}.
\newblock
\showISBNx{9798400715730}
\href{https://doi.org/10.1145/3725843.3756039}{doi:\nolinkurl{10.1145/3725843.3756039}}


\bibitem[Li and Sapatnekar(2017)]%
        {10.1109/ICCAD.2017.8203838}
\bibfield{author}{\bibinfo{person}{Tengtao Li} {and} \bibinfo{person}{Sachin~S.
  Sapatnekar}.} \bibinfo{year}{2017}\natexlab{}.
\newblock \showarticletitle{Stress-aware performance evaluation of 3D-stacked
  wide I/O DRAMs}. In \bibinfo{booktitle}{\emph{2017 IEEE/ACM International
  Conference on Computer-Aided Design (ICCAD)}} (Irvine, CA, USA).
  \bibinfo{publisher}{IEEE Press}, \bibinfo{pages}{645–650}.
\newblock
\href{https://doi.org/10.1109/ICCAD.2017.8203838}{doi:\nolinkurl{10.1109/ICCAD.2017.8203838}}


\bibitem[Li et~al\mbox{.}(2023)]%
        {h3datten-tvlsi23}
\bibfield{author}{\bibinfo{person}{Wantong Li}, \bibinfo{person}{Madison
  Manley}, \bibinfo{person}{James Read}, \bibinfo{person}{Ankit Kaul},
  \bibinfo{person}{Muhannad~S. Bakir}, {and} \bibinfo{person}{Shimeng Yu}.}
  \bibinfo{year}{2023}\natexlab{}.
\newblock \showarticletitle{H3DAtten: Heterogeneous 3-D Integrated Hybrid
  Analog and Digital Compute-in-Memory Accelerator for Vision Transformer
  Self-Attention}.
\newblock \bibinfo{journal}{\emph{IEEE Transactions on Very Large Scale
  Integration (VLSI) Systems}} \bibinfo{volume}{31}, \bibinfo{number}{10}
  (\bibinfo{year}{2023}), \bibinfo{pages}{1592--1602}.
\newblock
\href{https://doi.org/10.1109/TVLSI.2023.3299509}{doi:\nolinkurl{10.1109/TVLSI.2023.3299509}}


\bibitem[Li et~al\mbox{.}(2024a)]%
        {li2024stream}
\bibfield{author}{\bibinfo{person}{Yiwei Li}, \bibinfo{person}{Boyu Tian},
  \bibinfo{person}{Yi Ren}, {and} \bibinfo{person}{Mingyu Gao}.}
  \bibinfo{year}{2024}\natexlab{a}.
\newblock \showarticletitle{Stream-Based Data Placement for Near-Data
  Processing with Extended Memory}. In \bibinfo{booktitle}{\emph{2024 57th
  IEEE/ACM International Symposium on Microarchitecture (MICRO)}}. IEEE,
  \bibinfo{pages}{1648--1662}.
\newblock


\bibitem[Li et~al\mbox{.}(2025b)]%
        {li2025slimmoestructuredcompressionlarge}
\bibfield{author}{\bibinfo{person}{Zichong Li}, \bibinfo{person}{Chen Liang},
  \bibinfo{person}{Zixuan Zhang}, \bibinfo{person}{Ilgee Hong},
  \bibinfo{person}{Young~Jin Kim}, \bibinfo{person}{Weizhu Chen}, {and}
  \bibinfo{person}{Tuo Zhao}.} \bibinfo{year}{2025}\natexlab{b}.
\newblock \bibinfo{title}{{SlimMoE: Structured Compression of Large MoE Models
  via Expert Slimming and Distillation}}.
\newblock \bibinfo{howpublished}{arXiv:2506.18349 [cs.LG]}.
\newblock


\bibitem[Li et~al\mbox{.}(2022)]%
        {bevformer-eccv2022}
\bibfield{author}{\bibinfo{person}{Zhiqi Li}, \bibinfo{person}{Wenhai Wang},
  \bibinfo{person}{Hongyang Li}, \bibinfo{person}{Enze Xie},
  \bibinfo{person}{Chonghao Sima}, \bibinfo{person}{Tong Lu},
  \bibinfo{person}{Qiao Yu}, {and} \bibinfo{person}{Jifeng Dai}.}
  \bibinfo{year}{2022}\natexlab{}.
\newblock \bibinfo{title}{{BEVFormer: Learning Bird's-Eye-View Representation
  from Multi-Camera Images via Spatiotemporal Transformers}}.
\newblock \bibinfo{howpublished}{arXiv:2203.17270 [cs.CV]}.
\newblock


\bibitem[Lin et~al\mbox{.}(2020)]%
        {memristor3d-natelec20}
\bibfield{author}{\bibinfo{person}{Peng Lin}, \bibinfo{person}{Can Li},
  \bibinfo{person}{Zhongrui Wang}, \bibinfo{person}{Yunning Li},
  \bibinfo{person}{Hao Jiang}, \bibinfo{person}{Wenhao Song},
  \bibinfo{person}{Mingyi Rao}, \bibinfo{person}{Ye Zhuo},
  \bibinfo{person}{Navnidhi~K. Upadhyay}, \bibinfo{person}{Mark Barnell},
  \bibinfo{person}{Qing Wu}, \bibinfo{person}{J.~Joshua Yang}, {and}
  \bibinfo{person}{Qiangfei Xia}.} \bibinfo{year}{2020}\natexlab{}.
\newblock \showarticletitle{Three-Dimensional Memristor Circuits as Complex
  Neural Networks}.
\newblock \bibinfo{journal}{\emph{Nature Electronics}} \bibinfo{volume}{3},
  \bibinfo{number}{4} (\bibinfo{year}{2020}), \bibinfo{pages}{225--232}.
\newblock
\href{https://doi.org/10.1038/s41928-020-0397-9}{doi:\nolinkurl{10.1038/s41928-020-0397-9}}


\bibitem[Ling(1990)]%
        {53588}
\bibfield{author}{\bibinfo{person}{H. Ling}.} \bibinfo{year}{1990}\natexlab{}.
\newblock \showarticletitle{An approach to implementing multiplication with
  small tables}.
\newblock \bibinfo{journal}{\emph{IEEE Trans. Comput.}} \bibinfo{volume}{39},
  \bibinfo{number}{5} (\bibinfo{year}{1990}), \bibinfo{pages}{717--718}.
\newblock
\href{https://doi.org/10.1109/12.53588}{doi:\nolinkurl{10.1109/12.53588}}


\bibitem[Liu et~al\mbox{.}(2025a)]%
        {heterrag-isca25}
\bibfield{author}{\bibinfo{person}{Chaoqiang Liu}, \bibinfo{person}{Haifeng
  Liu}, \bibinfo{person}{Dan Chen}, \bibinfo{person}{Yu Huang},
  \bibinfo{person}{Yi Zhang}, \bibinfo{person}{Wenjing Xiao},
  \bibinfo{person}{Xiaofei Liao}, {and} \bibinfo{person}{Hai Jin}.}
  \bibinfo{year}{2025}\natexlab{a}.
\newblock \showarticletitle{HeterRAG: Heterogeneous Processing-in-Memory
  Acceleration for Retrieval-augmented Generation}. In
  \bibinfo{booktitle}{\emph{Proceedings of the 52nd Annual International
  Symposium on Computer Architecture}} \emph{(\bibinfo{series}{ISCA '25})}.
  \bibinfo{publisher}{Association for Computing Machinery},
  \bibinfo{address}{New York, NY, USA}.
\newblock
\showISBNx{9798400712616}
\href{https://doi.org/10.1145/3695053.3731089}{doi:\nolinkurl{10.1145/3695053.3731089}}


\bibitem[Liu et~al\mbox{.}(2024)]%
        {ReCXL-isca24}
\bibfield{author}{\bibinfo{person}{Haifeng Liu}, \bibinfo{person}{Long Zheng},
  \bibinfo{person}{Yu Huang}, \bibinfo{person}{Jingyi Zhou},
  \bibinfo{person}{Chaoqiang Liu}, \bibinfo{person}{Runze Wang},
  \bibinfo{person}{Xiaofei Liao}, \bibinfo{person}{Hai Jin}, {and}
  \bibinfo{person}{Jingling Xue}.} \bibinfo{year}{2024}\natexlab{}.
\newblock \showarticletitle{Enabling Efficient Large Recommendation Model
  Training with Near CXL Memory Processing}. In \bibinfo{booktitle}{\emph{2024
  ACM/IEEE 51st Annual International Symposium on Computer Architecture
  (ISCA)}}. \bibinfo{pages}{382--395}.
\newblock
\href{https://doi.org/10.1109/ISCA59077.2024.00036}{doi:\nolinkurl{10.1109/ISCA59077.2024.00036}}


\bibitem[Liu et~al\mbox{.}(2018)]%
        {pimtrain-micro18}
\bibfield{author}{\bibinfo{person}{Jiawen Liu}, \bibinfo{person}{Hengyu Zhao},
  \bibinfo{person}{Matheus~A. Ogleari}, \bibinfo{person}{Dong Li}, {and}
  \bibinfo{person}{Jishen Zhao}.} \bibinfo{year}{2018}\natexlab{}.
\newblock \showarticletitle{Processing-in-Memory for Energy-Efficient Neural
  Network Training: A Heterogeneous Approach}. In
  \bibinfo{booktitle}{\emph{Proceedings of the 51st Annual IEEE/ACM
  International Symposium on Microarchitecture (MICRO)}}.
  \bibinfo{pages}{655--668}.
\newblock
\href{https://doi.org/10.1109/MICRO.2018.00059}{doi:\nolinkurl{10.1109/MICRO.2018.00059}}


\bibitem[Liu et~al\mbox{.}(2025c)]%
        {liu2025optipim}
\bibfield{author}{\bibinfo{person}{Jiantao Liu}, \bibinfo{person}{Minxuan
  Zhou}, \bibinfo{person}{Yue Pan}, \bibinfo{person}{Chien-Yi Yang},
  \bibinfo{person}{Lana Josipovi{\'c}}, {and} \bibinfo{person}{Tajana Rosing}.}
  \bibinfo{year}{2025}\natexlab{c}.
\newblock \showarticletitle{OptiPIM: Optimizing Processing-in-Memory
  Acceleration Using Integer Linear Programming}. In
  \bibinfo{booktitle}{\emph{Proceedings of the 52nd Annual International
  Symposium on Computer Architecture}}. \bibinfo{pages}{867--883}.
\newblock


\bibitem[Liu et~al\mbox{.}(2025b)]%
        {10946712}
\bibfield{author}{\bibinfo{person}{Lian Liu}, \bibinfo{person}{Shixin Zhao},
  \bibinfo{person}{Bing Li}, \bibinfo{person}{Haimeng Ren},
  \bibinfo{person}{Zhaohui Xu}, \bibinfo{person}{Mengdi Wang},
  \bibinfo{person}{Xiaowei Li}, \bibinfo{person}{Yinhe Han}, {and}
  \bibinfo{person}{Ying Wang}.} \bibinfo{year}{2025}\natexlab{b}.
\newblock \showarticletitle{{ Make LLM Inference Affordable to Everyone:
  Augmenting GPU Memory with NDP-DIMM }}. In \bibinfo{booktitle}{\emph{2025
  IEEE International Symposium on High Performance Computer Architecture
  (HPCA)}}. \bibinfo{publisher}{IEEE Computer Society}, \bibinfo{address}{Los
  Alamitos, CA, USA}, \bibinfo{pages}{1751--1765}.
\newblock
\href{https://doi.org/10.1109/HPCA61900.2025.00129}{doi:\nolinkurl{10.1109/HPCA61900.2025.00129}}


\bibitem[Liu et~al\mbox{.}(2026a)]%
        {voxel-micro26}
\bibfield{author}{\bibinfo{person}{Yiqi Liu}, \bibinfo{person}{Noelle
  Crawford}, \bibinfo{person}{Michael Wang}, \bibinfo{person}{Jilong Xue},
  {and} \bibinfo{person}{Jian Huang}.} \bibinfo{year}{2026}\natexlab{a}.
\newblock \showarticletitle{Exploring the Efficiency of {3D}-Stacked {AI} Chip
  Architecture for {LLM} Inference with {VOXEL}}. In
  \bibinfo{booktitle}{\emph{Proceedings of the 59th IEEE/ACM International
  Symposium on Microarchitecture (MICRO)}}.
\newblock
\newblock
\shownote{arXiv:2604.26821}.


\bibitem[Liu et~al\mbox{.}(2026b)]%
        {liu2026ouroboroswaferscalesramcim}
\bibfield{author}{\bibinfo{person}{Yiqi Liu}, \bibinfo{person}{Yudong Pan},
  \bibinfo{person}{Mengdi Wang}, \bibinfo{person}{Shixin Zhao},
  \bibinfo{person}{Haonan Zhu}, \bibinfo{person}{Yinhe Han},
  \bibinfo{person}{Lei Zhang}, {and} \bibinfo{person}{Ying Wang}.}
  \bibinfo{year}{2026}\natexlab{b}.
\newblock \bibinfo{title}{Ouroboros: Wafer-Scale SRAM CIM with Token-Grained
  Pipelining for Large Language Model Inference}.
\newblock
\showeprint[arxiv]{2603.02737}~[cs.AR]
\urldef\tempurl%
\url{https://arxiv.org/abs/2603.02737}
\showURL{%
\tempurl}


\bibitem[Loh(2008)]%
        {loh3d-isca08}
\bibfield{author}{\bibinfo{person}{Gabriel~H. Loh}.}
  \bibinfo{year}{2008}\natexlab{}.
\newblock \showarticletitle{3D-Stacked Memory Architectures for Multi-core
  Processors}. In \bibinfo{booktitle}{\emph{Proceedings of the 35th Annual
  International Symposium on Computer Architecture (ISCA)}}.
  \bibinfo{pages}{453--464}.
\newblock
\href{https://doi.org/10.1109/ISCA.2008.15}{doi:\nolinkurl{10.1109/ISCA.2008.15}}


\bibitem[Loh(2009)]%
        {loh-micro09}
\bibfield{author}{\bibinfo{person}{Gabriel~H. Loh}.}
  \bibinfo{year}{2009}\natexlab{}.
\newblock \showarticletitle{Extending the Effectiveness of 3D-Stacked DRAM
  Caches with an Adaptive Multi-Queue Policy}. In
  \bibinfo{booktitle}{\emph{Proceedings of the 42nd Annual IEEE/ACM
  International Symposium on Microarchitecture (MICRO)}}.
  \bibinfo{pages}{201--212}.
\newblock
\href{https://doi.org/10.1145/1669112.1669139}{doi:\nolinkurl{10.1145/1669112.1669139}}


\bibitem[Loh and Hill(2011)]%
        {lohhill-micro11}
\bibfield{author}{\bibinfo{person}{Gabriel~H. Loh} {and}
  \bibinfo{person}{Mark~D. Hill}.} \bibinfo{year}{2011}\natexlab{}.
\newblock \showarticletitle{Efficiently Enabling Conventional Block Sizes for
  Very Large Die-Stacked DRAM Caches}. In \bibinfo{booktitle}{\emph{Proceedings
  of the 44th Annual IEEE/ACM International Symposium on Microarchitecture
  (MICRO)}}. \bibinfo{pages}{454--464}.
\newblock
\href{https://doi.org/10.1145/2155620.2155673}{doi:\nolinkurl{10.1145/2155620.2155673}}


\bibitem[Loh et~al\mbox{.}(2007)]%
        {lohxie-ieeemicro07}
\bibfield{author}{\bibinfo{person}{Gabriel~H. Loh}, \bibinfo{person}{Yuan Xie},
  {and} \bibinfo{person}{Bryan Black}.} \bibinfo{year}{2007}\natexlab{}.
\newblock \showarticletitle{Processor Design in 3D Die-Stacking Technologies}.
\newblock \bibinfo{journal}{\emph{IEEE Micro}} \bibinfo{volume}{27},
  \bibinfo{number}{3} (\bibinfo{year}{2007}), \bibinfo{pages}{31--48}.
\newblock
\href{https://doi.org/10.1109/mm.2007.59}{doi:\nolinkurl{10.1109/mm.2007.59}}


\bibitem[Loi et~al\mbox{.}(2006)]%
        {thermal3d-dac06}
\bibfield{author}{\bibinfo{person}{Gian~Luca Loi}, \bibinfo{person}{Banit
  Agrawal}, \bibinfo{person}{Navin Srivastava}, \bibinfo{person}{Sheng-Chih
  Lin}, \bibinfo{person}{Timothy Sherwood}, {and} \bibinfo{person}{Kaustav
  Banerjee}.} \bibinfo{year}{2006}\natexlab{}.
\newblock \showarticletitle{A Thermally-Aware Performance Analysis of
  Vertically Integrated (3-D) Processor-Memory Hierarchy}. In
  \bibinfo{booktitle}{\emph{Proceedings of the 43rd ACM/IEEE Design Automation
  Conference (DAC)}}. \bibinfo{pages}{991--996}.
\newblock
\href{https://doi.org/10.1145/1146909.1147160}{doi:\nolinkurl{10.1145/1146909.1147160}}


\bibitem[Lu et~al\mbox{.}(2021a)]%
        {10.1145/3466752.3480123}
\bibfield{author}{\bibinfo{person}{Hang Lu}, \bibinfo{person}{Liang Chang},
  \bibinfo{person}{Chenglong Li}, \bibinfo{person}{Zixuan Zhu},
  \bibinfo{person}{Shengjian Lu}, \bibinfo{person}{Yanhuan Liu}, {and}
  \bibinfo{person}{Mingzhe Zhang}.} \bibinfo{year}{2021}\natexlab{a}.
\newblock \showarticletitle{Distilling Bit-level Sparsity Parallelism for
  General Purpose Deep Learning Acceleration}. In
  \bibinfo{booktitle}{\emph{MICRO-54: 54th Annual IEEE/ACM International
  Symposium on Microarchitecture}} (Virtual Event, Greece)
  \emph{(\bibinfo{series}{MICRO '21})}. \bibinfo{publisher}{Association for
  Computing Machinery}, \bibinfo{address}{New York, NY, USA},
  \bibinfo{pages}{963–976}.
\newblock
\showISBNx{9781450385572}
\href{https://doi.org/10.1145/3466752.3480123}{doi:\nolinkurl{10.1145/3466752.3480123}}


\bibitem[Lu et~al\mbox{.}(2021b)]%
        {crossring-jetcas21}
\bibfield{author}{\bibinfo{person}{Wei Lu}, \bibinfo{person}{Po-Tsang Huang},
  \bibinfo{person}{Hung-Ming Chen}, {and} \bibinfo{person}{Wei Hwang}.}
  \bibinfo{year}{2021}\natexlab{b}.
\newblock \showarticletitle{An Energy-Efficient 3D Cross-Ring Accelerator with
  3D-SRAM Cubes for Hybrid Deep Neural Networks}.
\newblock \bibinfo{journal}{\emph{IEEE Journal on Emerging and Selected Topics
  in Circuits and Systems}} \bibinfo{volume}{11}, \bibinfo{number}{4}
  (\bibinfo{year}{2021}), \bibinfo{pages}{776--788}.
\newblock
\href{https://doi.org/10.1109/jetcas.2021.3116611}{doi:\nolinkurl{10.1109/jetcas.2021.3116611}}


\bibitem[Lue et~al\mbox{.}(2019)]%
        {nand3d-iedm19}
\bibfield{author}{\bibinfo{person}{Hang-Ting Lue}, \bibinfo{person}{Po-Kai
  Hsu}, \bibinfo{person}{Ming-Liang Wei}, \bibinfo{person}{Teng-Hao Yeh},
  \bibinfo{person}{Pei-Ying Du}, \bibinfo{person}{Wei-Chen Chen},
  \bibinfo{person}{Keh-Chung Wang}, {and} \bibinfo{person}{Chih-Yuan Lu}.}
  \bibinfo{year}{2019}\natexlab{}.
\newblock \showarticletitle{Optimal Design Methods to Transform 3D NAND Flash
  into a High-Density, High-Bandwidth and Low-Power Nonvolatile Computing in
  Memory (nvCIM) Accelerator for Deep-Learning Neural Networks (DNN)}. In
  \bibinfo{booktitle}{\emph{2019 IEEE International Electron Devices Meeting
  (IEDM)}}. \bibinfo{pages}{38.1.1--38.1.4}.
\newblock
\href{https://doi.org/10.1109/iedm19573.2019.8993652}{doi:\nolinkurl{10.1109/iedm19573.2019.8993652}}


\bibitem[Luo et~al\mbox{.}(2024)]%
        {ramulator2-cal24}
\bibfield{author}{\bibinfo{person}{Haocong Luo}, \bibinfo{person}{Yahya~Can
  Tugrul}, \bibinfo{person}{F.~Nisa Bostanci}, \bibinfo{person}{Ataberk Olgun},
  \bibinfo{person}{Abdullah~Giray Yaglik{\c{c}}i}, {and} \bibinfo{person}{Onur
  Mutlu}.} \bibinfo{year}{2024}\natexlab{}.
\newblock \showarticletitle{{Ramulator 2.0}: A Modern, Modular, and Extensible
  {DRAM} Simulator}.
\newblock \bibinfo{journal}{\emph{IEEE Computer Architecture Letters}}
  \bibinfo{volume}{23}, \bibinfo{number}{1} (\bibinfo{year}{2024}),
  \bibinfo{pages}{112--116}.
\newblock
\href{https://doi.org/10.1109/LCA.2023.3333759}{doi:\nolinkurl{10.1109/LCA.2023.3333759}}


\bibitem[Luo and Yu(2024)]%
        {h3dtransformer-todaes24}
\bibfield{author}{\bibinfo{person}{Yandong Luo} {and} \bibinfo{person}{Shimeng
  Yu}.} \bibinfo{year}{2024}\natexlab{}.
\newblock \showarticletitle{H3D-Transformer: A Heterogeneous 3D (H3D) Computing
  Platform for Transformer Model Acceleration on Edge Devices}.
\newblock \bibinfo{journal}{\emph{ACM Transactions on Design Automation of
  Electronic Systems}} \bibinfo{volume}{29}, \bibinfo{number}{3}
  (\bibinfo{year}{2024}), \bibinfo{pages}{1--19}.
\newblock
\href{https://doi.org/10.1145/3649219}{doi:\nolinkurl{10.1145/3649219}}


\bibitem[Madan et~al\mbox{.}(2009)]%
        {madan-hpca09}
\bibfield{author}{\bibinfo{person}{Niti Madan}, \bibinfo{person}{Li Zhao},
  \bibinfo{person}{Naveen Muralimanohar}, \bibinfo{person}{Aniruddha Udipi},
  \bibinfo{person}{Rajeev Balasubramonian}, \bibinfo{person}{Ravishankar Iyer},
  \bibinfo{person}{Srihari Makineni}, {and} \bibinfo{person}{Donald Newell}.}
  \bibinfo{year}{2009}\natexlab{}.
\newblock \showarticletitle{Optimizing Communication and Capacity in a 3D
  Stacked Reconfigurable Cache Hierarchy}. In
  \bibinfo{booktitle}{\emph{Proceedings of the 15th IEEE International
  Symposium on High-Performance Computer Architecture (HPCA)}}.
  \bibinfo{pages}{262--274}.
\newblock
\href{https://doi.org/10.1109/hpca.2009.4798261}{doi:\nolinkurl{10.1109/hpca.2009.4798261}}


\bibitem[Magar et~al\mbox{.}(2026)]%
        {m3dflow-arxiv26}
\bibfield{author}{\bibinfo{person}{Bipin~Thapa Magar}, \bibinfo{person}{Ishan
  Thakkar}, {and} \bibinfo{person}{Sudeep Pasricha}.}
  \bibinfo{year}{2026}\natexlab{}.
\newblock \bibinfo{title}{M3D-FLOW: A Monolithic 3-D-Stackable
  Processing-Near-DRAM Architecture for Generative Normalizing Flow
  Applications}.
\newblock \bibinfo{howpublished}{arXiv:2610.27371}.
\newblock


\bibitem[{Mansouri Ghiasi} et~al\mbox{.}(2026)]%
        {revamp3d-taco26}
\bibfield{author}{\bibinfo{person}{Nika {Mansouri Ghiasi}},
  \bibinfo{person}{Mohammad Sadrosadati}, \bibinfo{person}{Geraldo~F.
  Oliveira}, \bibinfo{person}{Konstantinos Kanellopoulos},
  \bibinfo{person}{Rachata Ausavarungnirun}, \bibinfo{person}{Juan
  G{\'o}mez-Luna}, \bibinfo{person}{Jo{\~a}o Ferreira},
  \bibinfo{person}{Jeremie~S. Kim}, \bibinfo{person}{Christina Giannoula},
  \bibinfo{person}{Nandita Vijaykumar}, \bibinfo{person}{Jisung Park}, {and}
  \bibinfo{person}{Onur Mutlu}.} \bibinfo{year}{2026}\natexlab{}.
\newblock \showarticletitle{RevaMp3D: Architecting the Processor Core and Cache
  Hierarchy for Systems with Monolithically-Integrated Logic and Memory}.
\newblock \bibinfo{journal}{\emph{ACM Transactions on Architecture and Code
  Optimization}} \bibinfo{volume}{23}, \bibinfo{number}{3}
  (\bibinfo{year}{2026}), \bibinfo{pages}{1--30}.
\newblock
\href{https://doi.org/10.1145/3822173}{doi:\nolinkurl{10.1145/3822173}}


\bibitem[Mathur et~al\mbox{.}(2021)]%
        {m3dthermal-jxcdc21}
\bibfield{author}{\bibinfo{person}{Rahul Mathur}, \bibinfo{person}{Ajay
  Krishna~Ananda Kumar}, \bibinfo{person}{Lizy John}, {and}
  \bibinfo{person}{Jaydeep~P. Kulkarni}.} \bibinfo{year}{2021}\natexlab{}.
\newblock \showarticletitle{Thermal-Aware Design Space Exploration of 3-D
  Systolic ML Accelerators}.
\newblock \bibinfo{journal}{\emph{IEEE Journal on Exploratory Solid-State
  Computational Devices and Circuits}} \bibinfo{volume}{7}, \bibinfo{number}{1}
  (\bibinfo{year}{2021}), \bibinfo{pages}{70--78}.
\newblock
\href{https://doi.org/10.1109/jxcdc.2021.3092436}{doi:\nolinkurl{10.1109/jxcdc.2021.3092436}}


\bibitem[Matsushima et~al\mbox{.}(2026)]%
        {aqpim-hpca26}
\bibfield{author}{\bibinfo{person}{Kosuke Matsushima},
  \bibinfo{person}{Yasuyuki Okoshi}, \bibinfo{person}{Masato Motomura}, {and}
  \bibinfo{person}{Daichi Fujiki}.} \bibinfo{year}{2026}\natexlab{}.
\newblock \showarticletitle{AQPIM: Breaking the PIM Capacity Wall for LLMs with
  in-Memory Activation Quantization}. In \bibinfo{booktitle}{\emph{2026 IEEE
  International Symposium on High Performance Computer Architecture (HPCA)}}.
  \bibinfo{pages}{1--17}.
\newblock
\href{https://doi.org/10.1109/HPCA68181.2026.11408452}{doi:\nolinkurl{10.1109/HPCA68181.2026.11408452}}


\bibitem[Merity et~al\mbox{.}(2016)]%
        {merity2016pointer}
\bibfield{author}{\bibinfo{person}{Stephen Merity}, \bibinfo{person}{Caiming
  Xiong}, \bibinfo{person}{James Bradbury}, {and} \bibinfo{person}{Richard
  Socher}.} \bibinfo{year}{2016}\natexlab{}.
\newblock \showarticletitle{Pointer sentinel mixture models}.
\newblock \bibinfo{journal}{\emph{arXiv preprint arXiv:1609.07843}}
  (\bibinfo{year}{2016}).
\newblock


\bibitem[Meswani et~al\mbox{.}(2015)]%
        {hma-hpca15}
\bibfield{author}{\bibinfo{person}{Mitesh~R. Meswani}, \bibinfo{person}{Sergey
  Blagodurov}, \bibinfo{person}{David Roberts}, \bibinfo{person}{John Slice},
  \bibinfo{person}{Mike Ignatowski}, {and} \bibinfo{person}{Gabriel~H. Loh}.}
  \bibinfo{year}{2015}\natexlab{}.
\newblock \showarticletitle{Heterogeneous Memory Architectures: A HW/SW
  Approach for Mixing Die-stacked and Off-package Memories}. In
  \bibinfo{booktitle}{\emph{Proceedings of the 21st IEEE International
  Symposium on High-Performance Computer Architecture (HPCA)}}.
  \bibinfo{pages}{126--136}.
\newblock
\href{https://doi.org/10.1109/hpca.2015.7056027}{doi:\nolinkurl{10.1109/hpca.2015.7056027}}


\bibitem[Min et~al\mbox{.}(2019)]%
        {neuralhmc-aspdac19}
\bibfield{author}{\bibinfo{person}{Chuhan Min}, \bibinfo{person}{Jiachen Mao},
  \bibinfo{person}{Hai Li}, {and} \bibinfo{person}{Yiran Chen}.}
  \bibinfo{year}{2019}\natexlab{}.
\newblock \showarticletitle{NeuralHMC: An Efficient HMC-Based Accelerator for
  Deep Neural Networks}. In \bibinfo{booktitle}{\emph{Proceedings of the 24th
  Asia and South Pacific Design Automation Conference (ASP-DAC)}}.
  \bibinfo{pages}{394--399}.
\newblock
\href{https://doi.org/10.1145/3287624.3287642}{doi:\nolinkurl{10.1145/3287624.3287642}}


\bibitem[Mo et~al\mbox{.}(2026)]%
        {deepstack-micro26}
\bibfield{author}{\bibinfo{person}{Zhiwen Mo}, \bibinfo{person}{Guoyu Li},
  \bibinfo{person}{Hao~Mark Chen}, \bibinfo{person}{Yu Cheng},
  \bibinfo{person}{Zhengju Tang}, \bibinfo{person}{Qianzhou Wang},
  \bibinfo{person}{Lei Wang}, \bibinfo{person}{Shuang Liang},
  \bibinfo{person}{Lingxiao Ma}, \bibinfo{person}{Xianqi Zhou},
  \bibinfo{person}{Yuxiao Guo}, \bibinfo{person}{Wayne Luk},
  \bibinfo{person}{Jilong Xue}, {and} \bibinfo{person}{Hongxiang Fan}.}
  \bibinfo{year}{2026}\natexlab{}.
\newblock \showarticletitle{{DeepStack}: Facilitating Co-Design Exploration of
  {3D} {DRAM}-Stacked Accelerators for Distributed {LLM} Inference}. In
  \bibinfo{booktitle}{\emph{Proceedings of the 59th IEEE/ACM International
  Symposium on Microarchitecture (MICRO)}}.
\newblock
\newblock
\shownote{arXiv:2604.04750}.


\bibitem[Mo et~al\mbox{.}(2025)]%
        {10.1145/3695053.3731057}
\bibfield{author}{\bibinfo{person}{Zhiwen Mo}, \bibinfo{person}{Lei Wang},
  \bibinfo{person}{Jianyu Wei}, \bibinfo{person}{Zhichen Zeng},
  \bibinfo{person}{Shijie Cao}, \bibinfo{person}{Lingxiao Ma},
  \bibinfo{person}{Naifeng Jing}, \bibinfo{person}{Ting Cao},
  \bibinfo{person}{Jilong Xue}, \bibinfo{person}{Fan Yang}, {and}
  \bibinfo{person}{Mao Yang}.} \bibinfo{year}{2025}\natexlab{}.
\newblock \showarticletitle{LUT Tensor Core: A Software-Hardware Co-Design for
  LUT-Based Low-Bit LLM Inference}. In \bibinfo{booktitle}{\emph{Proceedings of
  the 52nd Annual International Symposium on Computer Architecture}}
  \emph{(\bibinfo{series}{ISCA '25})}. \bibinfo{publisher}{Association for
  Computing Machinery}, \bibinfo{address}{New York, NY, USA},
  \bibinfo{pages}{514–528}.
\newblock
\showISBNx{9798400712616}
\href{https://doi.org/10.1145/3695053.3731057}{doi:\nolinkurl{10.1145/3695053.3731057}}


\bibitem[Muennighoff et~al\mbox{.}(2025)]%
        {muennighoff2025olmoeopenmixtureofexpertslanguage}
\bibfield{author}{\bibinfo{person}{Niklas Muennighoff}, \bibinfo{person}{Luca
  Soldaini}, \bibinfo{person}{Dirk Groeneveld}, \bibinfo{person}{Kyle Lo},
  \bibinfo{person}{Jacob Morrison}, \bibinfo{person}{Sewon Min},
  \bibinfo{person}{Weijia Shi}, \bibinfo{person}{Pete Walsh},
  \bibinfo{person}{Oyvind Tafjord}, \bibinfo{person}{Nathan Lambert},
  \bibinfo{person}{Yuling Gu}, \bibinfo{person}{Shane Arora},
  \bibinfo{person}{Akshita Bhagia}, \bibinfo{person}{Dustin Schwenk},
  \bibinfo{person}{David Wadden}, \bibinfo{person}{Alexander Wettig},
  \bibinfo{person}{Binyuan Hui}, \bibinfo{person}{Tim Dettmers},
  \bibinfo{person}{Douwe Kiela}, \bibinfo{person}{Ali Farhadi},
  \bibinfo{person}{Noah~A. Smith}, \bibinfo{person}{Pang~Wei Koh},
  \bibinfo{person}{Amanpreet Singh}, {and} \bibinfo{person}{Hannaneh
  Hajishirzi}.} \bibinfo{year}{2025}\natexlab{}.
\newblock \bibinfo{title}{{OLMoE: Open Mixture-of-Experts Language Models}}.
\newblock \bibinfo{howpublished}{arXiv:2409.02060 [cs.CL]}.
\newblock


\bibitem[Murali et~al\mbox{.}(2023)]%
        {murali-tvlsi23}
\bibfield{author}{\bibinfo{person}{Gauthaman Murali}, \bibinfo{person}{Aditya
  Iyer}, \bibinfo{person}{Lingjun Zhu}, \bibinfo{person}{Jianming Tong},
  \bibinfo{person}{Francisco Mu{\~n}oz-Mart{\'\i}nez},
  \bibinfo{person}{Srivatsa Srinivasa}, \bibinfo{person}{Tanay Karnik},
  \bibinfo{person}{Tushar Krishna}, {and} \bibinfo{person}{Sung~Kyu Lim}.}
  \bibinfo{year}{2023}\natexlab{}.
\newblock \showarticletitle{On Continuing DNN Accelerator Architecture Scaling
  Using Tightly Coupled Compute-on-Memory 3-D ICs}.
\newblock \bibinfo{journal}{\emph{IEEE Transactions on Very Large Scale
  Integration (VLSI) Systems}} \bibinfo{volume}{31}, \bibinfo{number}{10}
  (\bibinfo{year}{2023}), \bibinfo{pages}{1603--1613}.
\newblock
\href{https://doi.org/10.1109/TVLSI.2023.3299564}{doi:\nolinkurl{10.1109/TVLSI.2023.3299564}}


\bibitem[Murali et~al\mbox{.}(2025)]%
        {dnnxplorer3d-tvlsi25}
\bibfield{author}{\bibinfo{person}{Gauthaman Murali}, \bibinfo{person}{Min~Gyu
  Park}, {and} \bibinfo{person}{Sung~Kyu Lim}.}
  \bibinfo{year}{2025}\natexlab{}.
\newblock \showarticletitle{3DNN-Xplorer: A Machine Learning Framework for
  Design Space Exploration of Heterogeneous 3-D DNN Accelerators}.
\newblock \bibinfo{journal}{\emph{IEEE Transactions on Very Large Scale
  Integration (VLSI) Systems}} \bibinfo{volume}{33}, \bibinfo{number}{2}
  (\bibinfo{year}{2025}), \bibinfo{pages}{358--370}.
\newblock
\href{https://doi.org/10.1109/tvlsi.2024.3471496}{doi:\nolinkurl{10.1109/tvlsi.2024.3471496}}


\bibitem[Murali et~al\mbox{.}(2021)]%
        {m3dimc-tvlsi21}
\bibfield{author}{\bibinfo{person}{Gauthaman Murali}, \bibinfo{person}{Xiaoyu
  Sun}, \bibinfo{person}{Shimeng Yu}, {and} \bibinfo{person}{Sung~Kyu Lim}.}
  \bibinfo{year}{2021}\natexlab{}.
\newblock \showarticletitle{Heterogeneous Mixed-Signal Monolithic 3-D In-Memory
  Computing Using Resistive RAM}.
\newblock \bibinfo{journal}{\emph{IEEE Transactions on Very Large Scale
  Integration (VLSI) Systems}} \bibinfo{volume}{29}, \bibinfo{number}{2}
  (\bibinfo{year}{2021}), \bibinfo{pages}{386--396}.
\newblock
\href{https://doi.org/10.1109/tvlsi.2020.3042411}{doi:\nolinkurl{10.1109/tvlsi.2020.3042411}}


\bibitem[Nai et~al\mbox{.}(2017)]%
        {graphpim-hpca17}
\bibfield{author}{\bibinfo{person}{Lifeng Nai}, \bibinfo{person}{Ramyad
  Hadidi}, \bibinfo{person}{Jaewoong Sim}, \bibinfo{person}{Hyojong Kim},
  \bibinfo{person}{Pranith Kumar}, {and} \bibinfo{person}{Hyesoon Kim}.}
  \bibinfo{year}{2017}\natexlab{}.
\newblock \showarticletitle{GraphPIM: Enabling Instruction-Level PIM Offloading
  in Graph Computing Frameworks}. In \bibinfo{booktitle}{\emph{Proceedings of
  the 23rd IEEE International Symposium on High-Performance Computer
  Architecture (HPCA)}}. \bibinfo{pages}{457--468}.
\newblock
\href{https://doi.org/10.1109/HPCA.2017.54}{doi:\nolinkurl{10.1109/HPCA.2017.54}}


\bibitem[Nai et~al\mbox{.}(2018)]%
        {coolpim-ipdps18}
\bibfield{author}{\bibinfo{person}{Lifeng Nai}, \bibinfo{person}{Ramyad
  Hadidi}, \bibinfo{person}{He Xiao}, \bibinfo{person}{Hyojong Kim},
  \bibinfo{person}{Jaewoong Sim}, {and} \bibinfo{person}{Hyesoon Kim}.}
  \bibinfo{year}{2018}\natexlab{}.
\newblock \showarticletitle{CoolPIM: Thermal-Aware Source Throttling for
  Efficient PIM Instruction Offloading}. In
  \bibinfo{booktitle}{\emph{Proceedings of the 32nd IEEE International Parallel
  and Distributed Processing Symposium (IPDPS)}}. \bibinfo{pages}{680--689}.
\newblock
\href{https://doi.org/10.1109/IPDPS.2018.00077}{doi:\nolinkurl{10.1109/IPDPS.2018.00077}}


\bibitem[Nai and Kim(2015)]%
        {hmc2-memsys15}
\bibfield{author}{\bibinfo{person}{Lifeng Nai} {and} \bibinfo{person}{Hyesoon
  Kim}.} \bibinfo{year}{2015}\natexlab{}.
\newblock \showarticletitle{Instruction Offloading with HMC 2.0 Standard: A
  Case Study for Graph Traversals}. In \bibinfo{booktitle}{\emph{Proceedings of
  the 2015 International Symposium on Memory Systems (MEMSYS)}}.
  \bibinfo{pages}{258--261}.
\newblock
\href{https://doi.org/10.1145/2818950.2818982}{doi:\nolinkurl{10.1145/2818950.2818982}}


\bibitem[Nair et~al\mbox{.}(2014)]%
        {citadel-micro14}
\bibfield{author}{\bibinfo{person}{Prashant~J. Nair}, \bibinfo{person}{David~A.
  Roberts}, {and} \bibinfo{person}{Moinuddin~K. Qureshi}.}
  \bibinfo{year}{2014}\natexlab{}.
\newblock \showarticletitle{Citadel: Efficiently Protecting Stacked Memory from
  Large Granularity Failures}. In \bibinfo{booktitle}{\emph{Proceedings of the
  47th Annual IEEE/ACM International Symposium on Microarchitecture (MICRO)}}.
  \bibinfo{pages}{51--62}.
\newblock
\href{https://doi.org/10.1109/MICRO.2014.57}{doi:\nolinkurl{10.1109/MICRO.2014.57}}


\bibitem[Nair et~al\mbox{.}(2015)]%
        {amc-ibmjrd15}
\bibfield{author}{\bibinfo{person}{R. Nair}, \bibinfo{person}{S.~F. Antao},
  \bibinfo{person}{C. Bertolli}, \bibinfo{person}{P. Bose},
  \bibinfo{person}{J.~R. Brunheroto}, \bibinfo{person}{T. Chen},
  \bibinfo{person}{C.-Y. Cher}, \bibinfo{person}{C.~H.~A. Costa},
  \bibinfo{person}{J. Doi}, \bibinfo{person}{C. Evangelinos},
  \bibinfo{person}{B.~M. Fleischer}, \bibinfo{person}{T.~W. Fox},
  \bibinfo{person}{D.~S. Gallo}, \bibinfo{person}{L. Grinberg},
  \bibinfo{person}{J.~A. Gunnels}, \bibinfo{person}{A.~C. Jacob},
  \bibinfo{person}{P. Jacob}, \bibinfo{person}{H.~M. Jacobson},
  \bibinfo{person}{T. Karkhanis}, \bibinfo{person}{C. Kim},
  \bibinfo{person}{J.~H. Moreno}, \bibinfo{person}{J.~K. O'Brien},
  \bibinfo{person}{M. Ohmacht}, \bibinfo{person}{Y. Park},
  \bibinfo{person}{D.~A. Prener}, \bibinfo{person}{B.~S. Rosenburg},
  \bibinfo{person}{K.~D. Ryu}, \bibinfo{person}{O. Sallenave},
  \bibinfo{person}{M.~J. Serrano}, \bibinfo{person}{P.~D.~M. Siegl},
  \bibinfo{person}{K. Sugavanam}, {and} \bibinfo{person}{Z. Sura}.}
  \bibinfo{year}{2015}\natexlab{}.
\newblock \showarticletitle{Active Memory Cube: A Processing-in-Memory
  Architecture for Exascale Systems}.
\newblock \bibinfo{journal}{\emph{IBM Journal of Research and Development}}
  \bibinfo{volume}{59}, \bibinfo{number}{2/3} (\bibinfo{year}{2015}),
  \bibinfo{pages}{17:1--17:14}.
\newblock
\href{https://doi.org/10.1147/jrd.2015.2409732}{doi:\nolinkurl{10.1147/jrd.2015.2409732}}


\bibitem[Naumov et~al\mbox{.}(2019)]%
        {dlrm}
\bibfield{author}{\bibinfo{person}{Maxim Naumov}, \bibinfo{person}{Dheevatsa
  Mudigere}, \bibinfo{person}{Hao-Jun~Michael Shi}, \bibinfo{person}{Jianyu
  Huang}, \bibinfo{person}{Narayanan Sundaraman}, \bibinfo{person}{Jongsoo
  Park}, \bibinfo{person}{Xiaodong Wang}, \bibinfo{person}{Udit Gupta},
  \bibinfo{person}{Carole-Jean Wu}, \bibinfo{person}{Alisson~G Azzolini},
  {et~al\mbox{.}}} \bibinfo{year}{2019}\natexlab{}.
\newblock \bibinfo{title}{{Deep Learning Recommendation Model for
  Personalization and Recommendation Systems}}.
\newblock \bibinfo{howpublished}{arXiv:1906.00091 [cs.IR]}.
\newblock


\bibitem[Nilsback and Zisserman(2008)]%
        {Nilsback08}
\bibfield{author}{\bibinfo{person}{Maria-Elena Nilsback} {and}
  \bibinfo{person}{Andrew Zisserman}.} \bibinfo{year}{2008}\natexlab{}.
\newblock \showarticletitle{Automated Flower Classification over a Large Number
  of Classes}. In \bibinfo{booktitle}{\emph{Indian Conference on Computer
  Vision, Graphics and Image Processing}}.
\newblock


\bibitem[Niu et~al\mbox{.}(2022)]%
        {9731694}
\bibfield{author}{\bibinfo{person}{Dimin Niu}, \bibinfo{person}{Shuangchen Li},
  \bibinfo{person}{Yuhao Wang}, \bibinfo{person}{Wei Han}, \bibinfo{person}{Zhe
  Zhang}, \bibinfo{person}{Yijin Guan}, \bibinfo{person}{Tianchan Guan},
  \bibinfo{person}{Fei Sun}, \bibinfo{person}{Fei Xue}, \bibinfo{person}{Lide
  Duan}, \bibinfo{person}{Yuanwei Fang}, \bibinfo{person}{Hongzhong Zheng},
  \bibinfo{person}{Xiping Jiang}, \bibinfo{person}{Song Wang},
  \bibinfo{person}{Fengguo Zuo}, \bibinfo{person}{Yubing Wang},
  \bibinfo{person}{Bing Yu}, \bibinfo{person}{Qiwei Ren}, {and}
  \bibinfo{person}{Yuan Xie}.} \bibinfo{year}{2022}\natexlab{}.
\newblock \showarticletitle{184QPS/W 64Mb/mm$^2$ 3D Logic-to-DRAM Hybrid
  Bonding with Process-Near-Memory Engine for Recommendation System}. In
  \bibinfo{booktitle}{\emph{2022 IEEE International Solid-State Circuits
  Conference (ISSCC)}}, Vol.~\bibinfo{volume}{65}. \bibinfo{pages}{1--3}.
\newblock
\href{https://doi.org/10.1109/ISSCC42614.2022.9731694}{doi:\nolinkurl{10.1109/ISSCC42614.2022.9731694}}


\bibitem[Noetzel(1989)]%
        {21124}
\bibfield{author}{\bibinfo{person}{A.S. Noetzel}.}
  \bibinfo{year}{1989}\natexlab{}.
\newblock \showarticletitle{An interpolating memory unit for function
  evaluation: analysis and design}.
\newblock \bibinfo{journal}{\emph{IEEE Trans. Comput.}} \bibinfo{volume}{38},
  \bibinfo{number}{3} (\bibinfo{year}{1989}), \bibinfo{pages}{377--384}.
\newblock
\href{https://doi.org/10.1109/12.21124}{doi:\nolinkurl{10.1109/12.21124}}


\bibitem[Norrie et~al\mbox{.}(2021)]%
        {norrie2021design}
\bibfield{author}{\bibinfo{person}{Thomas Norrie}, \bibinfo{person}{Nishant
  Patil}, \bibinfo{person}{Doe~Hyun Yoon}, \bibinfo{person}{George Kurian},
  \bibinfo{person}{Sheng Li}, \bibinfo{person}{James Laudon},
  \bibinfo{person}{Cliff Young}, \bibinfo{person}{Norman Jouppi}, {and}
  \bibinfo{person}{David Patterson}.} \bibinfo{year}{2021}\natexlab{}.
\newblock \showarticletitle{The design process for Google's training chips:
  TPUv2 and TPUv3}.
\newblock \bibinfo{journal}{\emph{IEEE Micro}} \bibinfo{volume}{41},
  \bibinfo{number}{2} (\bibinfo{year}{2021}), \bibinfo{pages}{56--63}.
\newblock


\bibitem[O'Connor et~al\mbox{.}(2017)]%
        {fgdram-micro17}
\bibfield{author}{\bibinfo{person}{Mike O'Connor}, \bibinfo{person}{Niladrish
  Chatterjee}, \bibinfo{person}{Donghyuk Lee}, \bibinfo{person}{John Wilson},
  \bibinfo{person}{Aditya Agrawal}, \bibinfo{person}{Stephen~W. Keckler}, {and}
  \bibinfo{person}{William~J. Dally}.} \bibinfo{year}{2017}\natexlab{}.
\newblock \showarticletitle{Fine-Grained DRAM: Energy-Efficient DRAM for
  Extreme Bandwidth Systems}. In \bibinfo{booktitle}{\emph{Proceedings of the
  50th Annual IEEE/ACM International Symposium on Microarchitecture (MICRO)}}.
  \bibinfo{pages}{41--54}.
\newblock
\href{https://doi.org/10.1145/3123939.3124545}{doi:\nolinkurl{10.1145/3123939.3124545}}


\bibitem[Oliveira et~al\mbox{.}(2021)]%
        {damov-access21}
\bibfield{author}{\bibinfo{person}{Geraldo~F. Oliveira}, \bibinfo{person}{Juan
  Gomez-Luna}, \bibinfo{person}{Lois Orosa}, \bibinfo{person}{Saugata Ghose},
  \bibinfo{person}{Nandita Vijaykumar}, \bibinfo{person}{Ivan Fernandez},
  \bibinfo{person}{Mohammad Sadrosadati}, {and} \bibinfo{person}{Onur Mutlu}.}
  \bibinfo{year}{2021}\natexlab{}.
\newblock \showarticletitle{DAMOV: A New Methodology and Benchmark Suite for
  Evaluating Data Movement Bottlenecks}.
\newblock \bibinfo{journal}{\emph{IEEE Access}}  \bibinfo{volume}{9}
  (\bibinfo{year}{2021}), \bibinfo{pages}{134457--134502}.
\newblock
\href{https://doi.org/10.1109/access.2021.3110993}{doi:\nolinkurl{10.1109/access.2021.3110993}}


\bibitem[Oliveira et~al\mbox{.}(2025)]%
        {proteus-ics25}
\bibfield{author}{\bibinfo{person}{Geraldo~F. Oliveira},
  \bibinfo{person}{Mayank Kabra}, \bibinfo{person}{Yuxin Guo},
  \bibinfo{person}{Kangqi Chen}, \bibinfo{person}{Abdullah~Giray Ya{\u
  g}l{\i}k{\c c}{\i}}, \bibinfo{person}{Melina Soysal},
  \bibinfo{person}{Mohammad Sadrosadati}, \bibinfo{person}{Joaquin
  Olivares~Bueno}, \bibinfo{person}{Saugata Ghose}, \bibinfo{person}{Juan
  G{\'o}mez-Luna}, {and} \bibinfo{person}{Onur Mutlu}.}
  \bibinfo{year}{2025}\natexlab{}.
\newblock \showarticletitle{Proteus: Achieving High-Performance
  Processing-Using-DRAM with Dynamic Bit-Precision, Adaptive Data
  Representation, and Flexible Arithmetic}. In
  \bibinfo{booktitle}{\emph{Proceedings of the 39th ACM International
  Conference on Supercomputing (ICS)}}. \bibinfo{pages}{473--494}.
\newblock
\href{https://doi.org/10.1145/3721145.3730420}{doi:\nolinkurl{10.1145/3721145.3730420}}


\bibitem[Oliveira et~al\mbox{.}(2024)]%
        {mimdram-hpca24}
\bibfield{author}{\bibinfo{person}{Geraldo~F. Oliveira},
  \bibinfo{person}{Ataberk Olgun}, \bibinfo{person}{Abdullah~Giray Ya{\u
  g}l{\i}k{\c c}{\i}}, \bibinfo{person}{F.~Nisa Bostanc{\i}},
  \bibinfo{person}{Juan G{\'o}mez-Luna}, \bibinfo{person}{Saugata Ghose}, {and}
  \bibinfo{person}{Onur Mutlu}.} \bibinfo{year}{2024}\natexlab{}.
\newblock \showarticletitle{MIMDRAM: An End-to-End Processing-Using-DRAM System
  for High-Throughput, Energy-Efficient and Programmer-Transparent
  Multiple-Instruction Multiple-Data Computing}. In
  \bibinfo{booktitle}{\emph{Proceedings of the 30th IEEE International
  Symposium on High-Performance Computer Architecture (HPCA)}}.
  \bibinfo{pages}{186--203}.
\newblock
\href{https://doi.org/10.1109/HPCA57654.2024.00024}{doi:\nolinkurl{10.1109/HPCA57654.2024.00024}}


\bibitem[Oliveira et~al\mbox{.}(2017)]%
        {nimhmc-arc17}
\bibfield{author}{\bibinfo{person}{Geraldo~F. Oliveira},
  \bibinfo{person}{Paulo~C. Santos}, \bibinfo{person}{Marco A.~Z. Alves}, {and}
  \bibinfo{person}{Luigi Carro}.} \bibinfo{year}{2017}\natexlab{}.
\newblock \showarticletitle{NIM: An HMC-Based Machine for Neuron Computation}.
  In \bibinfo{booktitle}{\emph{Proceedings of the 13th International Symposium
  on Applied Reconfigurable Computing (ARC)}}. \bibinfo{pages}{28--35}.
\newblock
\href{https://doi.org/10.1007/978-3-319-56258-2_3}{doi:\nolinkurl{10.1007/978-3-319-56258-2_3}}


\bibitem[Oskin and Loh(2015)]%
        {swdiestack-pact15}
\bibfield{author}{\bibinfo{person}{Mark Oskin} {and}
  \bibinfo{person}{Gabriel~H. Loh}.} \bibinfo{year}{2015}\natexlab{}.
\newblock \showarticletitle{A Software-Managed Approach to Die-Stacked DRAM}.
  In \bibinfo{booktitle}{\emph{Proceedings of the 24th International Conference
  on Parallel Architectures and Compilation Techniques (PACT)}}.
  \bibinfo{pages}{188--200}.
\newblock
\href{https://doi.org/10.1109/pact.2015.30}{doi:\nolinkurl{10.1109/pact.2015.30}}


\bibitem[Pan et~al\mbox{.}(2025)]%
        {stratum-micro25}
\bibfield{author}{\bibinfo{person}{Yue Pan}, \bibinfo{person}{Zihan Xia},
  \bibinfo{person}{Po-Kai Hsu}, \bibinfo{person}{Lanxiang Hu},
  \bibinfo{person}{Hyungyo Kim}, \bibinfo{person}{Janak Sharda},
  \bibinfo{person}{Minxuan Zhou}, \bibinfo{person}{Nam~Sung Kim},
  \bibinfo{person}{Shimeng Yu}, \bibinfo{person}{Tajana Rosing}, {and}
  \bibinfo{person}{Mingu Kang}.} \bibinfo{year}{2025}\natexlab{}.
\newblock \showarticletitle{Stratum: System-Hardware Co-Design with Tiered
  Monolithic 3D-Stackable DRAM for Efficient MoE Serving}. In
  \bibinfo{booktitle}{\emph{Proceedings of the 58th IEEE/ACM International
  Symposium on Microarchitecture}} \emph{(\bibinfo{series}{MICRO '25})}.
  \bibinfo{publisher}{Association for Computing Machinery},
  \bibinfo{address}{New York, NY, USA}, \bibinfo{pages}{1--17}.
\newblock
\showISBNx{9798400715730}
\href{https://doi.org/10.1145/3725843.3756043}{doi:\nolinkurl{10.1145/3725843.3756043}}


\bibitem[Panda et~al\mbox{.}(2016)]%
        {nmpprefetch-ics16}
\bibfield{author}{\bibinfo{person}{Reena Panda}, \bibinfo{person}{Yasuko
  Eckert}, \bibinfo{person}{Nuwan Jayasena}, \bibinfo{person}{Onur Kayiran},
  \bibinfo{person}{Michael Boyer}, {and} \bibinfo{person}{Lizy~Kurian John}.}
  \bibinfo{year}{2016}\natexlab{}.
\newblock \showarticletitle{Prefetching Techniques for Near-memory Throughput
  Processors}. In \bibinfo{booktitle}{\emph{Proceedings of the 30th ACM
  International Conference on Supercomputing (ICS)}}.
\newblock
\href{https://doi.org/10.1145/2925426.2926282}{doi:\nolinkurl{10.1145/2925426.2926282}}


\bibitem[Park et~al\mbox{.}(2025)]%
        {10946729}
\bibfield{author}{\bibinfo{person}{Gunho Park}, \bibinfo{person}{Hyeokjun
  Kwon}, \bibinfo{person}{Jiwoo Kim}, \bibinfo{person}{Jeongin Bae},
  \bibinfo{person}{Baeseong Park}, \bibinfo{person}{Dongsoo Lee}, {and}
  \bibinfo{person}{Youngjoo Lee}.} \bibinfo{year}{2025}\natexlab{}.
\newblock \showarticletitle{FIGLUT: An Energy-Efficient Accelerator Design for
  FP-INT GEMM Using Look-Up Tables}. In \bibinfo{booktitle}{\emph{2025 IEEE
  International Symposium on High Performance Computer Architecture (HPCA)}}.
  \bibinfo{pages}{1098--1111}.
\newblock
\href{https://doi.org/10.1109/HPCA61900.2025.00085}{doi:\nolinkurl{10.1109/HPCA61900.2025.00085}}


\bibitem[Park et~al\mbox{.}(2026)]%
        {hypim-micro26}
\bibfield{author}{\bibinfo{person}{Hyemin Park}, \bibinfo{person}{Isaac Jeong},
  \bibinfo{person}{Junghwan Lim}, \bibinfo{person}{Jungi Hyun}, {and}
  \bibinfo{person}{Hyuk-Jae Lee}.} \bibinfo{year}{2026}\natexlab{}.
\newblock \showarticletitle{{HyPIM}: A Unified {PIM} Architecture for
  Accelerating {Mamba}-{Transformer} Hybrid Model Inference}. In
  \bibinfo{booktitle}{\emph{Proceedings of the 59th IEEE/ACM International
  Symposium on Microarchitecture (MICRO)}}. \bibinfo{pages}{158--173}.
\newblock
\href{https://doi.org/10.1109/MICRO67795.2026.00027}{doi:\nolinkurl{10.1109/MICRO67795.2026.00027}}


\bibitem[Park et~al\mbox{.}(2022)]%
        {flashcosmos-micro22}
\bibfield{author}{\bibinfo{person}{Jisung Park}, \bibinfo{person}{Roknoddin
  Azizi}, \bibinfo{person}{Geraldo~F. Oliveira}, \bibinfo{person}{Mohammad
  Sadrosadati}, \bibinfo{person}{Rakesh Nadig}, \bibinfo{person}{David Novo},
  \bibinfo{person}{Juan Gomez-Luna}, \bibinfo{person}{Myungsuk Kim}, {and}
  \bibinfo{person}{Onur Mutlu}.} \bibinfo{year}{2022}\natexlab{}.
\newblock \showarticletitle{Flash-Cosmos: In-Flash Bulk Bitwise Operations
  Using Inherent Computation Capability of NAND Flash Memory}. In
  \bibinfo{booktitle}{\emph{Proceedings of the 55th Annual IEEE/ACM
  International Symposium on Microarchitecture (MICRO)}}.
  \bibinfo{pages}{937--955}.
\newblock
\href{https://doi.org/10.1109/micro56248.2022.00069}{doi:\nolinkurl{10.1109/micro56248.2022.00069}}


\bibitem[Park et~al\mbox{.}(2024a)]%
        {10.1145/3620665.3640422}
\bibfield{author}{\bibinfo{person}{Jaehyun Park}, \bibinfo{person}{Jaewan
  Choi}, \bibinfo{person}{Kwanhee Kyung}, \bibinfo{person}{Michael~Jaemin Kim},
  \bibinfo{person}{Yongsuk Kwon}, \bibinfo{person}{Nam~Sung Kim}, {and}
  \bibinfo{person}{Jung~Ho Ahn}.} \bibinfo{year}{2024}\natexlab{a}.
\newblock \showarticletitle{{AttAcc! Unleashing the Power of PIM for Batched
  Transformer-Based Generative Model Inference}}. In
  \bibinfo{booktitle}{\emph{Proceedings of the 29th ACM International
  Conference on Architectural Support for Programming Languages and Operating
  Systems, Volume 2}} \emph{(\bibinfo{series}{ASPLOS '24})}.
  \bibinfo{publisher}{Association for Computing Machinery},
  \bibinfo{address}{New York, NY, USA}, \bibinfo{pages}{103--119}.
\newblock
\showISBNx{9798400703850}
\href{https://doi.org/10.1145/3620665.3640422}{doi:\nolinkurl{10.1145/3620665.3640422}}


\bibitem[Park et~al\mbox{.}(2021)]%
        {trim-micro21}
\bibfield{author}{\bibinfo{person}{Jaehyun Park}, \bibinfo{person}{Byeongho
  Kim}, \bibinfo{person}{Sungmin Yun}, \bibinfo{person}{Eojin Lee},
  \bibinfo{person}{Minsoo Rhu}, {and} \bibinfo{person}{Jung~Ho Ahn}.}
  \bibinfo{year}{2021}\natexlab{}.
\newblock \showarticletitle{TRiM: Enhancing Processor-Memory Interfaces with
  Scalable Tensor Reduction in Memory}. In
  \bibinfo{booktitle}{\emph{Proceedings of the 54th Annual IEEE/ACM
  International Symposium on Microarchitecture (MICRO)}}.
  \bibinfo{pages}{268--281}.
\newblock
\href{https://doi.org/10.1145/3466752.3480080}{doi:\nolinkurl{10.1145/3466752.3480080}}


\bibitem[Park et~al\mbox{.}(2024b)]%
        {cxlpnm-hpca24}
\bibfield{author}{\bibinfo{person}{Sang-Soo Park}, \bibinfo{person}{KyungSoo
  Kim}, \bibinfo{person}{Jinin So}, \bibinfo{person}{Jin Jung},
  \bibinfo{person}{Jonggeon Lee}, \bibinfo{person}{Kyoungwan Woo},
  \bibinfo{person}{Nayeon Kim}, \bibinfo{person}{Younghyun Lee},
  \bibinfo{person}{Hyungyo Kim}, \bibinfo{person}{Yongsuk Kwon},
  \bibinfo{person}{Jinhyun Kim}, \bibinfo{person}{Jieun Lee},
  \bibinfo{person}{YeonGon Cho}, \bibinfo{person}{Yongmin Tai},
  \bibinfo{person}{Jeonghyeon Cho}, \bibinfo{person}{Hoyoung Song},
  \bibinfo{person}{Jung~Ho Ahn}, {and} \bibinfo{person}{Nam~Sung Kim}.}
  \bibinfo{year}{2024}\natexlab{b}.
\newblock \showarticletitle{An LPDDR-based CXL-PNM Platform for TCO-efficient
  Inference of Transformer-based Large Language Models}. In
  \bibinfo{booktitle}{\emph{Proceedings of the 30th IEEE International
  Symposium on High-Performance Computer Architecture (HPCA)}}.
  \bibinfo{pages}{970--982}.
\newblock
\href{https://doi.org/10.1109/HPCA57654.2024.00078}{doi:\nolinkurl{10.1109/HPCA57654.2024.00078}}


\bibitem[Paszke et~al\mbox{.}(2017)]%
        {Paszke2017AutomaticDI}
\bibfield{author}{\bibinfo{person}{Adam Paszke}, \bibinfo{person}{Sam Gross},
  \bibinfo{person}{Soumith Chintala}, \bibinfo{person}{Gregory Chanan},
  \bibinfo{person}{Edward Yang}, \bibinfo{person}{Zachary DeVito},
  \bibinfo{person}{Zeming Lin}, \bibinfo{person}{Alban Desmaison},
  \bibinfo{person}{Luca Antiga}, {and} \bibinfo{person}{Adam Lerer}.}
  \bibinfo{year}{2017}\natexlab{}.
\newblock \showarticletitle{Automatic differentiation in PyTorch}.
\newblock
\urldef\tempurl%
\url{https://api.semanticscholar.org/CorpusID:40027675}
\showURL{%
\tempurl}


\bibitem[Patel et~al\mbox{.}(2024)]%
        {10609649}
\bibfield{author}{\bibinfo{person}{Pratyush Patel}, \bibinfo{person}{Esha
  Choukse}, \bibinfo{person}{Chaojie Zhang}, \bibinfo{person}{Aashaka Shah},
  \bibinfo{person}{Íñigo Goiri}, \bibinfo{person}{Saeed Maleki}, {and}
  \bibinfo{person}{Ricardo Bianchini}.} \bibinfo{year}{2024}\natexlab{}.
\newblock \showarticletitle{{Splitwise: Efficient Generative LLM Inference
  Using Phase Splitting}}. In \bibinfo{booktitle}{\emph{ISCA}}.
\newblock


\bibitem[Pattnaik et~al\mbox{.}(2016)]%
        {gpupim-pact16}
\bibfield{author}{\bibinfo{person}{Ashutosh Pattnaik}, \bibinfo{person}{Xulong
  Tang}, \bibinfo{person}{Adwait Jog}, \bibinfo{person}{Onur Kayiran},
  \bibinfo{person}{Asit~K. Mishra}, \bibinfo{person}{Mahmut~T. Kandemir},
  \bibinfo{person}{Onur Mutlu}, {and} \bibinfo{person}{Chita~R. Das}.}
  \bibinfo{year}{2016}\natexlab{}.
\newblock \showarticletitle{Scheduling Techniques for GPU Architectures with
  Processing-In-Memory Capabilities}. In \bibinfo{booktitle}{\emph{Proceedings
  of the 25th International Conference on Parallel Architectures and
  Compilation Techniques (PACT)}}. \bibinfo{pages}{31--44}.
\newblock
\href{https://doi.org/10.1145/2967938.2967940}{doi:\nolinkurl{10.1145/2967938.2967940}}


\bibitem[Peebles and Xie(2023)]%
        {peebles2023scalablediffusionmodelstransformers}
\bibfield{author}{\bibinfo{person}{William Peebles} {and}
  \bibinfo{person}{Saining Xie}.} \bibinfo{year}{2023}\natexlab{}.
\newblock \bibinfo{title}{{Scalable Diffusion Models with Transformers}}.
\newblock \bibinfo{howpublished}{arXiv:2212.09748 [cs.CV]}.
\newblock


\bibitem[Peng et~al\mbox{.}(2020)]%
        {m3dcim-iedm20}
\bibfield{author}{\bibinfo{person}{Xiaochen Peng}, \bibinfo{person}{Wriddhi
  Chakraborty}, \bibinfo{person}{Ankit Kaul}, \bibinfo{person}{Wonbo Shim},
  \bibinfo{person}{Muhannad~S. Bakir}, \bibinfo{person}{Suman Datta}, {and}
  \bibinfo{person}{Shimeng Yu}.} \bibinfo{year}{2020}\natexlab{}.
\newblock \showarticletitle{Benchmarking Monolithic 3D Integration for
  Compute-in-Memory Accelerators: Overcoming ADC Bottlenecks and Maintaining
  Scalability to 7nm or Beyond}. In \bibinfo{booktitle}{\emph{2020 IEEE
  International Electron Devices Meeting (IEDM)}}.
  \bibinfo{pages}{30.4.1--30.4.4}.
\newblock
\href{https://doi.org/10.1109/iedm13553.2020.9372091}{doi:\nolinkurl{10.1109/iedm13553.2020.9372091}}


\bibitem[Picorel et~al\mbox{.}(2017)]%
        {dipta-pact17}
\bibfield{author}{\bibinfo{person}{Javier Picorel}, \bibinfo{person}{Djordje
  Jevdjic}, {and} \bibinfo{person}{Babak Falsafi}.}
  \bibinfo{year}{2017}\natexlab{}.
\newblock \showarticletitle{Near-Memory Address Translation}. In
  \bibinfo{booktitle}{\emph{Proceedings of the 26th International Conference on
  Parallel Architectures and Compilation Techniques (PACT)}}.
  \bibinfo{pages}{303--317}.
\newblock
\href{https://doi.org/10.1109/pact.2017.56}{doi:\nolinkurl{10.1109/pact.2017.56}}


\bibitem[Pope et~al\mbox{.}(2022)]%
        {pope2022efficientlyscalingtransformerinference}
\bibfield{author}{\bibinfo{person}{Reiner Pope}, \bibinfo{person}{Sholto
  Douglas}, \bibinfo{person}{Aakanksha Chowdhery}, \bibinfo{person}{Jacob
  Devlin}, \bibinfo{person}{James Bradbury}, \bibinfo{person}{Anselm Levskaya},
  \bibinfo{person}{Jonathan Heek}, \bibinfo{person}{Kefan Xiao},
  \bibinfo{person}{Shivani Agrawal}, {and} \bibinfo{person}{Jeff Dean}.}
  \bibinfo{year}{2022}\natexlab{}.
\newblock \bibinfo{title}{Efficiently Scaling Transformer Inference}.
\newblock
\showeprint[arxiv]{2211.05102}~[cs.LG]
\urldef\tempurl%
\url{https://arxiv.org/abs/2211.05102}
\showURL{%
\tempurl}


\bibitem[Poremba et~al\mbox{.}(2017)]%
        {memcubes-isca17}
\bibfield{author}{\bibinfo{person}{Matthew Poremba}, \bibinfo{person}{Itir
  Akgun}, \bibinfo{person}{Jieming Yin}, \bibinfo{person}{Onur Kayiran},
  \bibinfo{person}{Yuan Xie}, {and} \bibinfo{person}{Gabriel~H. Loh}.}
  \bibinfo{year}{2017}\natexlab{}.
\newblock \showarticletitle{There and Back Again: Optimizing the Interconnect
  in Networks of Memory Cubes}. In \bibinfo{booktitle}{\emph{Proceedings of the
  44th Annual International Symposium on Computer Architecture (ISCA)}}.
  \bibinfo{pages}{678--690}.
\newblock
\href{https://doi.org/10.1145/3079856.3080251}{doi:\nolinkurl{10.1145/3079856.3080251}}


\bibitem[Pugsley et~al\mbox{.}(2014a)]%
        {ndcmr-ieeemicro14}
\bibfield{author}{\bibinfo{person}{Seth~H. Pugsley}, \bibinfo{person}{Jeffrey
  Jestes}, \bibinfo{person}{Rajeev Balasubramonian},
  \bibinfo{person}{Vijayalakshmi Srinivasan}, \bibinfo{person}{Alper
  Buyuktosunoglu}, \bibinfo{person}{Al Davis}, {and} \bibinfo{person}{Feifei
  Li}.} \bibinfo{year}{2014}\natexlab{a}.
\newblock \showarticletitle{Comparing Implementations of Near-Data Computing
  with In-Memory MapReduce Workloads}.
\newblock \bibinfo{journal}{\emph{IEEE Micro}} \bibinfo{volume}{34},
  \bibinfo{number}{4} (\bibinfo{year}{2014}), \bibinfo{pages}{44--52}.
\newblock
\href{https://doi.org/10.1109/mm.2014.54}{doi:\nolinkurl{10.1109/mm.2014.54}}


\bibitem[Pugsley et~al\mbox{.}(2014b)]%
        {ndc-ispass14}
\bibfield{author}{\bibinfo{person}{Seth~H. Pugsley}, \bibinfo{person}{Jeffrey
  Jestes}, \bibinfo{person}{Huihui Zhang}, \bibinfo{person}{Rajeev
  Balasubramonian}, \bibinfo{person}{Vijayalakshmi Srinivasan},
  \bibinfo{person}{Alper Buyuktosunoglu}, \bibinfo{person}{Al Davis}, {and}
  \bibinfo{person}{Feifei Li}.} \bibinfo{year}{2014}\natexlab{b}.
\newblock \showarticletitle{NDC: Analyzing the Impact of 3D-Stacked
  Memory+Logic Devices on MapReduce Workloads}. In
  \bibinfo{booktitle}{\emph{Proceedings of the 2014 IEEE International
  Symposium on Performance Analysis of Systems and Software (ISPASS)}}.
  \bibinfo{pages}{190--200}.
\newblock
\href{https://doi.org/10.1109/ispass.2014.6844483}{doi:\nolinkurl{10.1109/ispass.2014.6844483}}


\bibitem[Puttaswamy and Loh(2007)]%
        {thermalherding-hpca07}
\bibfield{author}{\bibinfo{person}{Kiran Puttaswamy} {and}
  \bibinfo{person}{Gabriel~H. Loh}.} \bibinfo{year}{2007}\natexlab{}.
\newblock \showarticletitle{Thermal Herding: Microarchitecture Techniques for
  Controlling Hotspots in High-Performance 3D-Integrated Processors}. In
  \bibinfo{booktitle}{\emph{Proceedings of the 13th IEEE International
  Symposium on High-Performance Computer Architecture (HPCA)}}.
  \bibinfo{pages}{193--204}.
\newblock
\href{https://doi.org/10.1109/HPCA.2007.346197}{doi:\nolinkurl{10.1109/HPCA.2007.346197}}


\bibitem[Puttaswamy and Loh(2009)]%
        {sram3d-tc09}
\bibfield{author}{\bibinfo{person}{Kiran Puttaswamy} {and}
  \bibinfo{person}{Gabriel~H. Loh}.} \bibinfo{year}{2009}\natexlab{}.
\newblock \showarticletitle{3D-Integrated SRAM Components for High-Performance
  Microprocessors}.
\newblock \bibinfo{journal}{\emph{IEEE Trans. Comput.}} \bibinfo{volume}{58},
  \bibinfo{number}{10} (\bibinfo{year}{2009}), \bibinfo{pages}{1369--1381}.
\newblock
\href{https://doi.org/10.1109/tc.2009.92}{doi:\nolinkurl{10.1109/tc.2009.92}}


\bibitem[Qin et~al\mbox{.}(2023)]%
        {fact-isca23}
\bibfield{author}{\bibinfo{person}{Yubin Qin}, \bibinfo{person}{Yang Wang},
  \bibinfo{person}{Dazheng Deng}, \bibinfo{person}{Zhiren Zhao},
  \bibinfo{person}{Xiaolong Yang}, \bibinfo{person}{Leibo Liu},
  \bibinfo{person}{Shaojun Wei}, \bibinfo{person}{Yang Hu}, {and}
  \bibinfo{person}{Shouyi Yin}.} \bibinfo{year}{2023}\natexlab{}.
\newblock \showarticletitle{FACT: FFN-Attention Co-optimized Transformer
  Architecture with Eager Correlation Prediction}. In
  \bibinfo{booktitle}{\emph{Proceedings of the 50th Annual International
  Symposium on Computer Architecture (ISCA)}}.
\newblock
\href{https://doi.org/10.1145/3579371.3589057}{doi:\nolinkurl{10.1145/3579371.3589057}}


\bibitem[Qu et~al\mbox{.}(2022)]%
        {dota-asplos22}
\bibfield{author}{\bibinfo{person}{Zheng Qu}, \bibinfo{person}{Liu Liu},
  \bibinfo{person}{Fengbin Tu}, \bibinfo{person}{Zhaodong Chen},
  \bibinfo{person}{Yufei Ding}, {and} \bibinfo{person}{Yuan Xie}.}
  \bibinfo{year}{2022}\natexlab{}.
\newblock \showarticletitle{DOTA: Detect and Omit Weak Attentions for Scalable
  Transformer Acceleration}. In \bibinfo{booktitle}{\emph{Proceedings of the
  27th International Conference on Architectural Support for Programming
  Languages and Operating Systems (ASPLOS)}}. \bibinfo{pages}{14--26}.
\newblock
\href{https://doi.org/10.1145/3503222.3507738}{doi:\nolinkurl{10.1145/3503222.3507738}}


\bibitem[Quinn et~al\mbox{.}(2025)]%
        {longsight-micro25}
\bibfield{author}{\bibinfo{person}{Derrick Quinn}, \bibinfo{person}{E.~Ezgi
  Y\"{u}cel}, \bibinfo{person}{Jinkwon Kim}, \bibinfo{person}{Jos\'{e}~F.
  Mart\'{\i}nez}, {and} \bibinfo{person}{Mohammad Alian}.}
  \bibinfo{year}{2025}\natexlab{}.
\newblock \showarticletitle{LongSight: Compute-Enabled Memory to Accelerate
  Large-Context LLMs via Sparse Attention}. In
  \bibinfo{booktitle}{\emph{Proceedings of the 58th IEEE/ACM International
  Symposium on Microarchitecture}} \emph{(\bibinfo{series}{MICRO '25})}.
  \bibinfo{publisher}{Association for Computing Machinery},
  \bibinfo{address}{New York, NY, USA}.
\newblock
\showISBNx{9798400715730}
\href{https://doi.org/10.1145/3725843.3756062}{doi:\nolinkurl{10.1145/3725843.3756062}}


\bibitem[Qureshi and Loh(2012)]%
        {alloycache-micro12}
\bibfield{author}{\bibinfo{person}{Moinuddin~K. Qureshi} {and}
  \bibinfo{person}{Gabriel~H. Loh}.} \bibinfo{year}{2012}\natexlab{}.
\newblock \showarticletitle{Fundamental Latency Trade-off in Architecting DRAM
  Caches: Outperforming Impractical SRAM-Tags with a Simple and Practical
  Design}. In \bibinfo{booktitle}{\emph{Proceedings of the 45th Annual IEEE/ACM
  International Symposium on Microarchitecture (MICRO)}}.
  \bibinfo{pages}{235--246}.
\newblock
\href{https://doi.org/10.1109/MICRO.2012.30}{doi:\nolinkurl{10.1109/MICRO.2012.30}}


\bibitem[Radford et~al\mbox{.}(2021)]%
        {clip-icml21}
\bibfield{author}{\bibinfo{person}{Alec Radford}, \bibinfo{person}{Jong~Wook
  Kim}, \bibinfo{person}{Chris Hallacy}, \bibinfo{person}{Aditya Ramesh},
  \bibinfo{person}{Gabriel Goh}, \bibinfo{person}{Sandhini Agarwal},
  \bibinfo{person}{Girish Sastry}, \bibinfo{person}{Amanda Askell},
  \bibinfo{person}{Pamela Mishkin}, \bibinfo{person}{Jack Clark},
  \bibinfo{person}{Gretchen Krueger}, {and} \bibinfo{person}{Ilya Sutskever}.}
  \bibinfo{year}{2021}\natexlab{}.
\newblock \showarticletitle{{Learning Transferable Visual Models from Natural
  Language Supervision}}. In \bibinfo{booktitle}{\emph{ICML}}.
\newblock


\bibitem[Ramanathan et~al\mbox{.}(2020)]%
        {DBLP:conf/micro/RamanathanKSCPO20}
\bibfield{author}{\bibinfo{person}{Akshay~Krishna Ramanathan},
  \bibinfo{person}{Gurpreet~S. Kalsi}, \bibinfo{person}{Srivatsa Srinivasa},
  \bibinfo{person}{Tarun~Makesh Chandran}, \bibinfo{person}{Kamlesh~R. Pillai},
  \bibinfo{person}{Om~Ji Omer}, \bibinfo{person}{Vijaykrishnan Narayanan},
  {and} \bibinfo{person}{Sreenivas Subramoney}.}
  \bibinfo{year}{2020}\natexlab{}.
\newblock \showarticletitle{Look-Up Table based Energy Efficient Processing in
  Cache Support for Neural Network Acceleration}. In
  \bibinfo{booktitle}{\emph{53rd Annual {IEEE/ACM} International Symposium on
  Microarchitecture, {MICRO} 2020, Athens, Greece, October 17-21, 2020}}.
  \bibinfo{publisher}{{IEEE}}, \bibinfo{pages}{88--101}.
\newblock
\href{https://doi.org/10.1109/MICRO50266.2020.00020}{doi:\nolinkurl{10.1109/MICRO50266.2020.00020}}


\bibitem[Rombach et~al\mbox{.}(2022)]%
        {rombach2022high}
\bibfield{author}{\bibinfo{person}{Robin Rombach}, \bibinfo{person}{Andreas
  Blattmann}, \bibinfo{person}{Dominik Lorenz}, \bibinfo{person}{Patrick
  Esser}, {and} \bibinfo{person}{Bj{\"o}rn Ommer}.}
  \bibinfo{year}{2022}\natexlab{}.
\newblock \showarticletitle{{High-Resolution Image Synthesis with Latent
  Diffusion Models}}. In \bibinfo{booktitle}{\emph{CVPR}}.
\newblock


\bibitem[Sabry~Aly et~al\mbox{.}(2015)]%
        {n3xt-computer15}
\bibfield{author}{\bibinfo{person}{Mohamed~M. Sabry~Aly},
  \bibinfo{person}{Mingyu Gao}, \bibinfo{person}{Gage Hills},
  \bibinfo{person}{Chi-Shuen Lee}, \bibinfo{person}{Greg Pitner},
  \bibinfo{person}{Max~M. Shulaker}, \bibinfo{person}{Tony~F. Wu},
  \bibinfo{person}{Mehdi Asheghi}, \bibinfo{person}{Jeff Bokor},
  \bibinfo{person}{Franz Franchetti}, \bibinfo{person}{Kenneth~E. Goodson},
  \bibinfo{person}{Christos Kozyrakis}, \bibinfo{person}{Igor Markov},
  \bibinfo{person}{Kunle Olukotun}, \bibinfo{person}{Larry Pileggi},
  \bibinfo{person}{Eric Pop}, \bibinfo{person}{Jan Rabaey},
  \bibinfo{person}{Christopher Re}, \bibinfo{person}{H.-S.~Philip Wong}, {and}
  \bibinfo{person}{Subhasish Mitra}.} \bibinfo{year}{2015}\natexlab{}.
\newblock \showarticletitle{Energy-Efficient Abundant-Data Computing: The N3XT
  1,000$\times$}.
\newblock \bibinfo{journal}{\emph{Computer}} \bibinfo{volume}{48},
  \bibinfo{number}{12} (\bibinfo{year}{2015}), \bibinfo{pages}{24--33}.
\newblock
\href{https://doi.org/10.1109/mc.2015.376}{doi:\nolinkurl{10.1109/mc.2015.376}}


\bibitem[{Sabry Aly} et~al\mbox{.}(2019)]%
        {n3xt-pieee19}
\bibfield{author}{\bibinfo{person}{Mohamed~M. {Sabry Aly}},
  \bibinfo{person}{Tony~F. Wu}, \bibinfo{person}{Andrew Bartolo},
  \bibinfo{person}{Yash~H. Malviya}, \bibinfo{person}{William Hwang},
  \bibinfo{person}{Gage Hills}, \bibinfo{person}{Igor Markov},
  \bibinfo{person}{Mary Wootters}, \bibinfo{person}{Max~M. Shulaker},
  \bibinfo{person}{H.-S.~Philip Wong}, {and} \bibinfo{person}{Subhasish
  Mitra}.} \bibinfo{year}{2019}\natexlab{}.
\newblock \showarticletitle{The N3XT Approach to Energy-Efficient Abundant-Data
  Computing}.
\newblock \bibinfo{journal}{\emph{Proc. IEEE}} \bibinfo{volume}{107},
  \bibinfo{number}{1} (\bibinfo{year}{2019}), \bibinfo{pages}{19--48}.
\newblock
\href{https://doi.org/10.1109/JPROC.2018.2882603}{doi:\nolinkurl{10.1109/JPROC.2018.2882603}}


\bibitem[Santos et~al\mbox{.}(2018)]%
        {pim3dds-date18}
\bibfield{author}{\bibinfo{person}{Paulo~C. Santos},
  \bibinfo{person}{Geraldo~F. Oliveira}, \bibinfo{person}{Joao~P. Lima},
  \bibinfo{person}{Marco A.~Z. Alves}, \bibinfo{person}{Luigi Carro}, {and}
  \bibinfo{person}{Antonio C.~S. Beck}.} \bibinfo{year}{2018}\natexlab{}.
\newblock \showarticletitle{Processing in 3D Memories to Speed Up Operations on
  Complex Data Structures}. In \bibinfo{booktitle}{\emph{Proceedings of the
  2018 Design, Automation \& Test in Europe Conference (DATE)}}.
  \bibinfo{pages}{897--900}.
\newblock
\href{https://doi.org/10.23919/date.2018.8342135}{doi:\nolinkurl{10.23919/date.2018.8342135}}


\bibitem[Santos et~al\mbox{.}(2017)]%
        {rvu-date17}
\bibfield{author}{\bibinfo{person}{Paulo~C. Santos},
  \bibinfo{person}{Geraldo~F. Oliveira}, \bibinfo{person}{Diego~G. Tome},
  \bibinfo{person}{Marco A.~Z. Alves}, \bibinfo{person}{Eduardo~C. Almeida},
  {and} \bibinfo{person}{Luigi Carro}.} \bibinfo{year}{2017}\natexlab{}.
\newblock \showarticletitle{Operand Size Reconfiguration for Big Data
  Processing in Memory}. In \bibinfo{booktitle}{\emph{Proceedings of the 2017
  Design, Automation \& Test in Europe Conference (DATE)}}.
  \bibinfo{pages}{710--715}.
\newblock
\href{https://doi.org/10.23919/date.2017.7927081}{doi:\nolinkurl{10.23919/date.2017.7927081}}


\bibitem[Scao et~al\mbox{.}(2022)]%
        {DBLP:journals/corr/abs-2211-05100}
\bibfield{author}{\bibinfo{person}{Teven~Le Scao}, \bibinfo{person}{Angela
  Fan}, \bibinfo{person}{Christopher Akiki}, \bibinfo{person}{Ellie Pavlick},
  \bibinfo{person}{Suzana Ilic}, \bibinfo{person}{Daniel Hesslow},
  \bibinfo{person}{Roman Castagn{\'{e}}}, \bibinfo{person}{Alexandra~Sasha
  Luccioni}, \bibinfo{person}{Fran{\c{c}}ois Yvon}, \bibinfo{person}{Matthias
  Gall{\'{e}}}, \bibinfo{person}{Jonathan Tow}, \bibinfo{person}{Alexander~M.
  Rush}, \bibinfo{person}{Stella Biderman}, \bibinfo{person}{Albert Webson},
  \bibinfo{person}{Pawan~Sasanka Ammanamanchi}, \bibinfo{person}{Thomas Wang},
  \bibinfo{person}{Beno{\^{\i}}t Sagot}, \bibinfo{person}{Niklas Muennighoff},
  \bibinfo{person}{Albert~Villanova del Moral}, \bibinfo{person}{Olatunji
  Ruwase}, \bibinfo{person}{Rachel Bawden}, \bibinfo{person}{Stas Bekman},
  \bibinfo{person}{Angelina McMillan{-}Major}, \bibinfo{person}{Iz Beltagy},
  \bibinfo{person}{Huu Nguyen}, \bibinfo{person}{Lucile Saulnier},
  \bibinfo{person}{Samson Tan}, \bibinfo{person}{Pedro~Ortiz Suarez},
  \bibinfo{person}{Victor Sanh}, \bibinfo{person}{Hugo Lauren{\c{c}}on},
  \bibinfo{person}{Yacine Jernite}, \bibinfo{person}{Julien Launay},
  \bibinfo{person}{Margaret Mitchell}, \bibinfo{person}{Colin Raffel},
  \bibinfo{person}{Aaron Gokaslan}, \bibinfo{person}{Adi Simhi},
  \bibinfo{person}{Aitor Soroa}, \bibinfo{person}{Alham~Fikri Aji},
  \bibinfo{person}{Amit Alfassy}, \bibinfo{person}{Anna Rogers},
  \bibinfo{person}{Ariel~Kreisberg Nitzav}, \bibinfo{person}{Canwen Xu},
  \bibinfo{person}{Chenghao Mou}, \bibinfo{person}{Chris Emezue},
  \bibinfo{person}{Christopher Klamm}, \bibinfo{person}{Colin Leong},
  \bibinfo{person}{Daniel van Strien}, \bibinfo{person}{David~Ifeoluwa
  Adelani}, {and} \bibinfo{person}{et al.}} \bibinfo{year}{2022}\natexlab{}.
\newblock \bibinfo{title}{{{BLOOM:} {A} 176B-Parameter Open-Access Multilingual
  Language Model}}.
\newblock \bibinfo{howpublished}{arXiv:2211.05100 [cs.CL]}.
\newblock


\bibitem[Schuiki et~al\mbox{.}(2019)]%
        {ntx-tc19}
\bibfield{author}{\bibinfo{person}{Fabian Schuiki}, \bibinfo{person}{Michael
  Schaffner}, \bibinfo{person}{Frank~K. G{\"u}rkaynak}, {and}
  \bibinfo{person}{Luca Benini}.} \bibinfo{year}{2019}\natexlab{}.
\newblock \showarticletitle{A Scalable Near-Memory Architecture for Training
  Deep Neural Networks on Large In-Memory Datasets}.
\newblock \bibinfo{journal}{\emph{IEEE Trans. Comput.}} \bibinfo{volume}{68},
  \bibinfo{number}{4} (\bibinfo{year}{2019}), \bibinfo{pages}{484--497}.
\newblock
\href{https://doi.org/10.1109/TC.2018.2876312}{doi:\nolinkurl{10.1109/TC.2018.2876312}}


\bibitem[Schulte et~al\mbox{.}(2015)]%
        {exascale-ieeemicro15}
\bibfield{author}{\bibinfo{person}{Michael~J. Schulte}, \bibinfo{person}{Mike
  Ignatowski}, \bibinfo{person}{Gabriel~H. Loh}, \bibinfo{person}{Bradford~M.
  Beckmann}, \bibinfo{person}{William~C. Brantley}, \bibinfo{person}{Sudhanva
  Gurumurthi}, \bibinfo{person}{Nuwan Jayasena}, \bibinfo{person}{Indrani
  Paul}, \bibinfo{person}{Steven~K. Reinhardt}, {and} \bibinfo{person}{Gregory
  Rodgers}.} \bibinfo{year}{2015}\natexlab{}.
\newblock \showarticletitle{Achieving Exascale Capabilities through
  Heterogeneous Computing}.
\newblock \bibinfo{journal}{\emph{IEEE Micro}} \bibinfo{volume}{35},
  \bibinfo{number}{4} (\bibinfo{year}{2015}), \bibinfo{pages}{26--36}.
\newblock
\href{https://doi.org/10.1109/mm.2015.71}{doi:\nolinkurl{10.1109/mm.2015.71}}


\bibitem[Schwedock and Beckmann(2024)]%
        {leviathan-micro24}
\bibfield{author}{\bibinfo{person}{Brian~C. Schwedock} {and}
  \bibinfo{person}{Nathan Beckmann}.} \bibinfo{year}{2024}\natexlab{}.
\newblock \showarticletitle{Leviathan: A Unified System for General-Purpose
  Near-Data Computing}. In \bibinfo{booktitle}{\emph{Proceedings of the 57th
  Annual IEEE/ACM International Symposium on Microarchitecture (MICRO)}}.
  \bibinfo{pages}{1278--1294}.
\newblock
\href{https://doi.org/10.1109/MICRO61859.2024.00095}{doi:\nolinkurl{10.1109/MICRO61859.2024.00095}}


\bibitem[Scrbak et~al\mbox{.}(2017)]%
        {pimdse-jsa17}
\bibfield{author}{\bibinfo{person}{Marko Scrbak}, \bibinfo{person}{Mahzabeen
  Islam}, \bibinfo{person}{Krishna~M. Kavi}, \bibinfo{person}{Mike Ignatowski},
  {and} \bibinfo{person}{Nuwan Jayasena}.} \bibinfo{year}{2017}\natexlab{}.
\newblock \showarticletitle{Exploring the Processing-in-Memory Design Space}.
\newblock \bibinfo{journal}{\emph{Journal of Systems Architecture}}
  \bibinfo{volume}{75} (\bibinfo{year}{2017}), \bibinfo{pages}{59--67}.
\newblock
\href{https://doi.org/10.1016/j.sysarc.2016.08.001}{doi:\nolinkurl{10.1016/j.sysarc.2016.08.001}}


\bibitem[Seo et~al\mbox{.}(2024)]%
        {10.1145/3620666.3651324}
\bibfield{author}{\bibinfo{person}{Minseok Seo}, \bibinfo{person}{Xuan~Truong
  Nguyen}, \bibinfo{person}{Seok~Joong Hwang}, \bibinfo{person}{Yongkee Kwon},
  \bibinfo{person}{Guhyun Kim}, \bibinfo{person}{Chanwook Park},
  \bibinfo{person}{Ilkon Kim}, \bibinfo{person}{Jaehan Park},
  \bibinfo{person}{Jeongbin Kim}, \bibinfo{person}{Woojae Shin},
  \bibinfo{person}{Jongsoon Won}, \bibinfo{person}{Haerang Choi},
  \bibinfo{person}{Kyuyoung Kim}, \bibinfo{person}{Daehan Kwon},
  \bibinfo{person}{Chunseok Jeong}, \bibinfo{person}{Sangheon Lee},
  \bibinfo{person}{Yongseok Choi}, \bibinfo{person}{Wooseok Byun},
  \bibinfo{person}{Seungcheol Baek}, \bibinfo{person}{Hyuk-Jae Lee}, {and}
  \bibinfo{person}{John Kim}.} \bibinfo{year}{2024}\natexlab{}.
\newblock \showarticletitle{IANUS: Integrated Accelerator based on NPU-PIM
  Unified Memory System}. In \bibinfo{booktitle}{\emph{Proceedings of the 29th
  ACM International Conference on Architectural Support for Programming
  Languages and Operating Systems, Volume 3}} (La Jolla, CA, USA)
  \emph{(\bibinfo{series}{ASPLOS '24})}. \bibinfo{publisher}{Association for
  Computing Machinery}, \bibinfo{address}{New York, NY, USA},
  \bibinfo{pages}{545–560}.
\newblock
\showISBNx{9798400703867}
\href{https://doi.org/10.1145/3620666.3651324}{doi:\nolinkurl{10.1145/3620666.3651324}}


\bibitem[Seo et~al\mbox{.}(2025)]%
        {facil-hpca25}
\bibfield{author}{\bibinfo{person}{Seong~Hoon Seo}, \bibinfo{person}{Junghoon
  Kim}, \bibinfo{person}{Donghyun Lee}, \bibinfo{person}{Seonah Yoo},
  \bibinfo{person}{Seokwon Moon}, \bibinfo{person}{Yeonhong Park}, {and}
  \bibinfo{person}{Jae~W. Lee}.} \bibinfo{year}{2025}\natexlab{}.
\newblock \showarticletitle{FACIL: Flexible DRAM Address Mapping for SoC-PIM
  Cooperative On-device LLM Inference}. In \bibinfo{booktitle}{\emph{2025 IEEE
  International Symposium on High Performance Computer Architecture (HPCA)}}.
\newblock
\href{https://doi.org/10.1109/HPCA61900.2025.00127}{doi:\nolinkurl{10.1109/HPCA61900.2025.00127}}


\bibitem[Seshadri et~al\mbox{.}(2017)]%
        {ambit-micro17}
\bibfield{author}{\bibinfo{person}{Vivek Seshadri}, \bibinfo{person}{Donghyuk
  Lee}, \bibinfo{person}{Thomas Mullins}, \bibinfo{person}{Hasan Hassan},
  \bibinfo{person}{Amirali Boroumand}, \bibinfo{person}{Jeremie Kim},
  \bibinfo{person}{Michael~A. Kozuch}, \bibinfo{person}{Onur Mutlu},
  \bibinfo{person}{Phillip~B. Gibbons}, {and} \bibinfo{person}{Todd~C. Mowry}.}
  \bibinfo{year}{2017}\natexlab{}.
\newblock \showarticletitle{Ambit: In-Memory Accelerator for Bulk Bitwise
  Operations Using Commodity DRAM Technology}. In
  \bibinfo{booktitle}{\emph{Proceedings of the 50th Annual IEEE/ACM
  International Symposium on Microarchitecture (MICRO)}}.
  \bibinfo{pages}{273--287}.
\newblock
\href{https://doi.org/10.1145/3123939.3124544}{doi:\nolinkurl{10.1145/3123939.3124544}}


\bibitem[Seshadri et~al\mbox{.}(2015)]%
        {gsdram-micro15}
\bibfield{author}{\bibinfo{person}{Vivek Seshadri}, \bibinfo{person}{Thomas
  Mullins}, \bibinfo{person}{Amirali Boroumand}, \bibinfo{person}{Onur Mutlu},
  \bibinfo{person}{Phillip~B. Gibbons}, \bibinfo{person}{Michael~A. Kozuch},
  {and} \bibinfo{person}{Todd~C. Mowry}.} \bibinfo{year}{2015}\natexlab{}.
\newblock \showarticletitle{Gather-Scatter DRAM: In-DRAM Address Translation to
  Improve the Spatial Locality of Non-unit Strided Accesses}. In
  \bibinfo{booktitle}{\emph{Proceedings of the 48th Annual IEEE/ACM
  International Symposium on Microarchitecture (MICRO)}}.
  \bibinfo{pages}{267--280}.
\newblock
\href{https://doi.org/10.1145/2830772.2830820}{doi:\nolinkurl{10.1145/2830772.2830820}}


\bibitem[Sharda et~al\mbox{.}(2024)]%
        {capless3d-aicas24}
\bibfield{author}{\bibinfo{person}{Janak Sharda}, \bibinfo{person}{Po-Kai Hsu},
  {and} \bibinfo{person}{Shimeng Yu}.} \bibinfo{year}{2024}\natexlab{}.
\newblock \showarticletitle{Accelerator Design using 3D Stacked Capacitorless
  DRAM for Large Language Models}. In \bibinfo{booktitle}{\emph{Proceedings of
  the 6th IEEE International Conference on Artificial Intelligence Circuits and
  Systems (AICAS)}}. \bibinfo{pages}{487--491}.
\newblock
\href{https://doi.org/10.1109/aicas59952.2024.10595901}{doi:\nolinkurl{10.1109/aicas59952.2024.10595901}}


\bibitem[Sharma et~al\mbox{.}(2018)]%
        {bitfusion-isca18}
\bibfield{author}{\bibinfo{person}{Hardik Sharma}, \bibinfo{person}{Jongse
  Park}, \bibinfo{person}{Naveen Suda}, \bibinfo{person}{Liangzhen Lai},
  \bibinfo{person}{Benson Chau}, \bibinfo{person}{Joon~Kyung Kim},
  \bibinfo{person}{Vikas Chandra}, {and} \bibinfo{person}{Hadi Esmaeilzadeh}.}
  \bibinfo{year}{2018}\natexlab{}.
\newblock \showarticletitle{Bit Fusion: Bit-Level Dynamically Composable
  Architecture for Accelerating Deep Neural Network}. In
  \bibinfo{booktitle}{\emph{Proceedings of the 45th Annual International
  Symposium on Computer Architecture (ISCA)}}. \bibinfo{pages}{764--775}.
\newblock
\href{https://doi.org/10.1109/ISCA.2018.00069}{doi:\nolinkurl{10.1109/ISCA.2018.00069}}


\bibitem[Shevgoor et~al\mbox{.}(2013)]%
        {pdn3d-micro13}
\bibfield{author}{\bibinfo{person}{Manjunath Shevgoor},
  \bibinfo{person}{Jung-Sik Kim}, \bibinfo{person}{Niladrish Chatterjee},
  \bibinfo{person}{Rajeev Balasubramonian}, \bibinfo{person}{Al Davis}, {and}
  \bibinfo{person}{Aniruddha~N. Udipi}.} \bibinfo{year}{2013}\natexlab{}.
\newblock \showarticletitle{Quantifying the Relationship between the Power
  Delivery Network and Architectural Policies in a 3D-Stacked Memory Device}.
  In \bibinfo{booktitle}{\emph{Proceedings of the 46th Annual IEEE/ACM
  International Symposium on Microarchitecture (MICRO)}}.
  \bibinfo{pages}{198--209}.
\newblock
\href{https://doi.org/10.1145/2540708.2540726}{doi:\nolinkurl{10.1145/2540708.2540726}}


\bibitem[Shiba et~al\mbox{.}(2023)]%
        {polyomino-tcasi23}
\bibfield{author}{\bibinfo{person}{Kota Shiba}, \bibinfo{person}{Mitsuji
  Okada}, \bibinfo{person}{Atsutake Kosuge}, \bibinfo{person}{Mototsugu
  Hamada}, {and} \bibinfo{person}{Tadahiro Kuroda}.}
  \bibinfo{year}{2023}\natexlab{}.
\newblock \showarticletitle{Polyomino: A 3D-SRAM-Centric Accelerator for
  Randomly Pruned Matrix Multiplication with Simple Reordering Algorithm and
  Efficient Compression Format in 180-nm CMOS}.
\newblock \bibinfo{journal}{\emph{IEEE Transactions on Circuits and Systems I:
  Regular Papers}} \bibinfo{volume}{70}, \bibinfo{number}{9}
  (\bibinfo{year}{2023}), \bibinfo{pages}{3440--3450}.
\newblock
\href{https://doi.org/10.1109/tcsi.2023.3268772}{doi:\nolinkurl{10.1109/tcsi.2023.3268772}}


\bibitem[Shim and Yu(2021)]%
        {nand3d-edl21}
\bibfield{author}{\bibinfo{person}{Wonbo Shim} {and} \bibinfo{person}{Shimeng
  Yu}.} \bibinfo{year}{2021}\natexlab{}.
\newblock \showarticletitle{Technological Design of 3D NAND-Based
  Compute-in-Memory Architecture for GB-Scale Deep Neural Network}.
\newblock \bibinfo{journal}{\emph{IEEE Electron Device Letters}}
  \bibinfo{volume}{42}, \bibinfo{number}{2} (\bibinfo{year}{2021}),
  \bibinfo{pages}{160--163}.
\newblock
\href{https://doi.org/10.1109/led.2020.3048101}{doi:\nolinkurl{10.1109/led.2020.3048101}}


\bibitem[Shukla et~al\mbox{.}(2024)]%
        {m3drram-igsc24}
\bibfield{author}{\bibinfo{person}{Prachi Shukla},
  \bibinfo{person}{Mohammadamin Hajikhodaverdian}, \bibinfo{person}{Vasilis~F.
  Pavlidis}, \bibinfo{person}{Emre Salman}, {and} \bibinfo{person}{Ayse~K.
  Coskun}.} \bibinfo{year}{2024}\natexlab{}.
\newblock \showarticletitle{Energy-Efficient Dataflow Design for Monolithic 3D
  Systolic Arrays with Resistive RAM}. In \bibinfo{booktitle}{\emph{Proceedings
  of the 15th IEEE International Green and Sustainable Computing Conference
  (IGSC)}}. \bibinfo{pages}{67--73}.
\newblock
\href{https://doi.org/10.1109/igsc64514.2024.00022}{doi:\nolinkurl{10.1109/igsc64514.2024.00022}}


\bibitem[Shukla et~al\mbox{.}(2021)]%
        {m3dtemp-aspdac21}
\bibfield{author}{\bibinfo{person}{Prachi Shukla}, \bibinfo{person}{Sean~S.
  Nemtzow}, \bibinfo{person}{Vasilis~F. Pavlidis}, \bibinfo{person}{Emre
  Salman}, {and} \bibinfo{person}{Ayse~K. Coskun}.}
  \bibinfo{year}{2021}\natexlab{}.
\newblock \showarticletitle{Temperature-Aware Optimization of Monolithic 3D
  Deep Neural Network Accelerators}. In \bibinfo{booktitle}{\emph{Proceedings
  of the 26th Asia and South Pacific Design Automation Conference (ASP-DAC)}}.
  \bibinfo{pages}{709--714}.
\newblock
\href{https://doi.org/10.1145/3394885.3431577}{doi:\nolinkurl{10.1145/3394885.3431577}}


\bibitem[Shukla et~al\mbox{.}(2023)]%
        {treadm3d-tcad23}
\bibfield{author}{\bibinfo{person}{Prachi Shukla}, \bibinfo{person}{Vasilis~F.
  Pavlidis}, \bibinfo{person}{Emre Salman}, {and} \bibinfo{person}{Ayse~K.
  Coskun}.} \bibinfo{year}{2023}\natexlab{}.
\newblock \showarticletitle{TREAD-M3D: Temperature-Aware DNN Accelerators for
  Monolithic 3-D Mobile Systems}.
\newblock \bibinfo{journal}{\emph{IEEE Transactions on Computer-Aided Design of
  Integrated Circuits and Systems}} \bibinfo{volume}{42}, \bibinfo{number}{12}
  (\bibinfo{year}{2023}), \bibinfo{pages}{4350--4363}.
\newblock
\href{https://doi.org/10.1109/tcad.2023.3285039}{doi:\nolinkurl{10.1109/tcad.2023.3285039}}


\bibitem[Shulaker et~al\mbox{.}(2017)]%
        {shulaker-nature17}
\bibfield{author}{\bibinfo{person}{Max~M. Shulaker}, \bibinfo{person}{Gage
  Hills}, \bibinfo{person}{Rebecca~S. Park}, \bibinfo{person}{Roger~T. Howe},
  \bibinfo{person}{Krishna Saraswat}, \bibinfo{person}{H.-S.~Philip Wong},
  {and} \bibinfo{person}{Subhasish Mitra}.} \bibinfo{year}{2017}\natexlab{}.
\newblock \showarticletitle{Three-Dimensional Integration of Nanotechnologies
  for Computing and Data Storage on a Single Chip}.
\newblock \bibinfo{journal}{\emph{Nature}} \bibinfo{volume}{547},
  \bibinfo{number}{7661} (\bibinfo{year}{2017}), \bibinfo{pages}{74--78}.
\newblock
\href{https://doi.org/10.1038/nature22994}{doi:\nolinkurl{10.1038/nature22994}}


\bibitem[Sim et~al\mbox{.}(2014)]%
        {pom-micro14}
\bibfield{author}{\bibinfo{person}{Jaewoong Sim}, \bibinfo{person}{Alaa~R.
  Alameldeen}, \bibinfo{person}{Zeshan Chishti}, \bibinfo{person}{Chris
  Wilkerson}, {and} \bibinfo{person}{Hyesoon Kim}.}
  \bibinfo{year}{2014}\natexlab{}.
\newblock \showarticletitle{Transparent Hardware Management of Stacked DRAM as
  Part of Memory}. In \bibinfo{booktitle}{\emph{Proceedings of the 47th Annual
  IEEE/ACM International Symposium on Microarchitecture (MICRO)}}.
  \bibinfo{pages}{13--24}.
\newblock
\href{https://doi.org/10.1109/MICRO.2014.56}{doi:\nolinkurl{10.1109/MICRO.2014.56}}


\bibitem[Sim et~al\mbox{.}(2012)]%
        {mostlyclean-micro12}
\bibfield{author}{\bibinfo{person}{Jaewoong Sim}, \bibinfo{person}{Gabriel~H.
  Loh}, \bibinfo{person}{Hyesoon Kim}, \bibinfo{person}{Mike O'Connor}, {and}
  \bibinfo{person}{Mithuna Thottethodi}.} \bibinfo{year}{2012}\natexlab{}.
\newblock \showarticletitle{A Mostly-Clean DRAM Cache for Effective Hit
  Speculation and Self-Balancing Dispatch}. In
  \bibinfo{booktitle}{\emph{Proceedings of the 45th Annual IEEE/ACM
  International Symposium on Microarchitecture (MICRO)}}.
  \bibinfo{pages}{247--257}.
\newblock
\href{https://doi.org/10.1109/MICRO.2012.31}{doi:\nolinkurl{10.1109/MICRO.2012.31}}


\bibitem[Sim et~al\mbox{.}(2013)]%
        {resilientdram-isca13}
\bibfield{author}{\bibinfo{person}{Jaewoong Sim}, \bibinfo{person}{Gabriel~H.
  Loh}, \bibinfo{person}{Vilas Sridharan}, {and} \bibinfo{person}{Mike
  O'Connor}.} \bibinfo{year}{2013}\natexlab{}.
\newblock \showarticletitle{Resilient Die-stacked DRAM Caches}. In
  \bibinfo{booktitle}{\emph{Proceedings of the 40th Annual International
  Symposium on Computer Architecture (ISCA)}}. \bibinfo{pages}{416--427}.
\newblock
\href{https://doi.org/10.1145/2485922.2485958}{doi:\nolinkurl{10.1145/2485922.2485958}}


\bibitem[Singh et~al\mbox{.}(2019a)]%
        {nmcsurvey-micpro19}
\bibfield{author}{\bibinfo{person}{Gagandeep Singh}, \bibinfo{person}{Lorenzo
  Chelini}, \bibinfo{person}{Stefano Corda}, \bibinfo{person}{Ahsan~Javed
  Awan}, \bibinfo{person}{Sander Stuijk}, \bibinfo{person}{Roel Jordans},
  \bibinfo{person}{Henk Corporaal}, {and} \bibinfo{person}{Albert-Jan
  Boonstra}.} \bibinfo{year}{2019}\natexlab{a}.
\newblock \showarticletitle{Near-Memory Computing: Past, Present, and Future}.
\newblock \bibinfo{journal}{\emph{Microprocessors and Microsystems}}
  \bibinfo{volume}{71} (\bibinfo{year}{2019}), \bibinfo{pages}{102868}.
\newblock
\href{https://doi.org/10.1016/j.micpro.2019.102868}{doi:\nolinkurl{10.1016/j.micpro.2019.102868}}


\bibitem[Singh et~al\mbox{.}(2020)]%
        {nero-fpl20}
\bibfield{author}{\bibinfo{person}{Gagandeep Singh}, \bibinfo{person}{Dionysios
  Diamantopoulos}, \bibinfo{person}{Christoph Hagleitner},
  \bibinfo{person}{Juan Gomez-Luna}, \bibinfo{person}{Sander Stuijk},
  \bibinfo{person}{Onur Mutlu}, {and} \bibinfo{person}{Henk Corporaal}.}
  \bibinfo{year}{2020}\natexlab{}.
\newblock \showarticletitle{NERO: A Near High-Bandwidth Memory Stencil
  Accelerator for Weather Prediction Modeling}. In
  \bibinfo{booktitle}{\emph{Proceedings of the 30th International Conference on
  Field-Programmable Logic and Applications (FPL)}}. \bibinfo{pages}{9--17}.
\newblock
\href{https://doi.org/10.1109/fpl50879.2020.00014}{doi:\nolinkurl{10.1109/fpl50879.2020.00014}}


\bibitem[Singh et~al\mbox{.}(2019b)]%
        {napel-dac19}
\bibfield{author}{\bibinfo{person}{Gagandeep Singh}, \bibinfo{person}{Juan
  G{\'o}mez-Luna}, \bibinfo{person}{Giovanni Mariani},
  \bibinfo{person}{Geraldo~F. Oliveira}, \bibinfo{person}{Stefano Corda},
  \bibinfo{person}{Sander Stuijk}, \bibinfo{person}{Onur Mutlu}, {and}
  \bibinfo{person}{Henk Corporaal}.} \bibinfo{year}{2019}\natexlab{b}.
\newblock \showarticletitle{NAPEL: Near-Memory Computing Application
  Performance Prediction via Ensemble Learning}. In
  \bibinfo{booktitle}{\emph{Proceedings of the 56th ACM/IEEE Design Automation
  Conference (DAC)}}. \bibinfo{pages}{1--6}.
\newblock
\href{https://doi.org/10.1145/3316781.3317867}{doi:\nolinkurl{10.1145/3316781.3317867}}


\bibitem[Sinha et~al\mbox{.}(2020)]%
        {wow12nm-iedm20}
\bibfield{author}{\bibinfo{person}{S. Sinha}, \bibinfo{person}{S. Hung},
  \bibinfo{person}{D. Fisher}, \bibinfo{person}{X. Xu}, \bibinfo{person}{C.
  Chao}, \bibinfo{person}{P. Chandupatla}, \bibinfo{person}{F. Frederick},
  \bibinfo{person}{H. Perry}, \bibinfo{person}{D. Smith}, \bibinfo{person}{A.
  Cestero}, \bibinfo{person}{J. Safran}, \bibinfo{person}{V. Ayyavu},
  \bibinfo{person}{M. Bhargava}, \bibinfo{person}{R. Mathur},
  \bibinfo{person}{D. Prasad}, \bibinfo{person}{R. Katz}, \bibinfo{person}{A.
  Kinsbruner}, \bibinfo{person}{J. Garant}, \bibinfo{person}{J. Lubguban},
  \bibinfo{person}{S. Knickerbocker}, \bibinfo{person}{V. Soler},
  \bibinfo{person}{B. Cline}, \bibinfo{person}{R. Christy}, \bibinfo{person}{T.
  McLaurin}, \bibinfo{person}{N. Robson}, {and} \bibinfo{person}{D. Berger}.}
  \bibinfo{year}{2020}\natexlab{}.
\newblock \showarticletitle{A High-Density Logic-on-Logic 3DIC Design Using
  Face-to-Face Hybrid Wafer-Bonding on 12nm FinFET Process}. In
  \bibinfo{booktitle}{\emph{2020 IEEE International Electron Devices Meeting
  (IEDM)}}. \bibinfo{pages}{15.1.1--15.1.4}.
\newblock
\href{https://doi.org/10.1109/iedm13553.2020.9372120}{doi:\nolinkurl{10.1109/iedm13553.2020.9372120}}


\bibitem[Smith et~al\mbox{.}(2024)]%
        {smith202411}
\bibfield{author}{\bibinfo{person}{Alan Smith}, \bibinfo{person}{Eric Chapman},
  \bibinfo{person}{Chintan Patel}, \bibinfo{person}{Raja Swaminathan},
  \bibinfo{person}{John Wuu}, \bibinfo{person}{Tyrone Huang},
  \bibinfo{person}{Wonjun Jung}, \bibinfo{person}{Alexander Kaganov},
  \bibinfo{person}{Hugh McIntyre}, {and} \bibinfo{person}{Ramon Mangaser}.}
  \bibinfo{year}{2024}\natexlab{}.
\newblock \showarticletitle{11.1 AMD InstinctTM MI300 series modular chiplet
  package--HPC and AI accelerator for exa-class systems}. In
  \bibinfo{booktitle}{\emph{2024 IEEE International Solid-State Circuits
  Conference (ISSCC)}}, Vol.~\bibinfo{volume}{67}. IEEE,
  \bibinfo{pages}{490--492}.
\newblock


\bibitem[Sobti et~al\mbox{.}(2007)]%
        {4387592}
\bibfield{author}{\bibinfo{person}{K. Sobti}, \bibinfo{person}{L. Deng},
  \bibinfo{person}{C. Chakrabarti}, \bibinfo{person}{N. Pitsianis},
  \bibinfo{person}{X. Sun}, \bibinfo{person}{J. Kim}, \bibinfo{person}{P.
  Mangalagiri}, \bibinfo{person}{K. Irick}, \bibinfo{person}{M. Kandemir},
  {and} \bibinfo{person}{V. Narayanan}.} \bibinfo{year}{2007}\natexlab{}.
\newblock \showarticletitle{Efficient Function Evaluations with Lookup Tables
  for Structured Matrix Operations}. In \bibinfo{booktitle}{\emph{2007 IEEE
  Workshop on Signal Processing Systems}}. \bibinfo{pages}{463--468}.
\newblock
\href{https://doi.org/10.1109/SIPS.2007.4387592}{doi:\nolinkurl{10.1109/SIPS.2007.4387592}}


\bibitem[Sohn et~al\mbox{.}(2017)]%
        {hbm2-jssc17}
\bibfield{author}{\bibinfo{person}{Kyomin Sohn}, \bibinfo{person}{Won-Joo Yun},
  \bibinfo{person}{Reum Oh}, \bibinfo{person}{Chi-Sung Oh},
  \bibinfo{person}{Seong-Young Seo}, \bibinfo{person}{Min-Sang Park},
  \bibinfo{person}{Dong-Hak Shin}, \bibinfo{person}{Won-Chang Jung},
  \bibinfo{person}{Sang-Hoon Shin}, \bibinfo{person}{Je-Min Ryu},
  \bibinfo{person}{Hye-Seung Yu}, \bibinfo{person}{Jae-Hun Jung},
  \bibinfo{person}{Hyunui Lee}, \bibinfo{person}{Seok-Yong Kang},
  \bibinfo{person}{Young-Soo Sohn}, \bibinfo{person}{Jung-Hwan Choi},
  \bibinfo{person}{Yong-Cheol Bae}, \bibinfo{person}{Seong-Jin Jang}, {and}
  \bibinfo{person}{Gyoyoung Jin}.} \bibinfo{year}{2017}\natexlab{}.
\newblock \showarticletitle{A 1.2 V 20 nm 307 GB/s HBM DRAM With At-Speed
  Wafer-Level IO Test Scheme and Adaptive Refresh Considering Temperature
  Distribution}.
\newblock \bibinfo{journal}{\emph{IEEE Journal of Solid-State Circuits}}
  \bibinfo{volume}{52}, \bibinfo{number}{1} (\bibinfo{year}{2017}),
  \bibinfo{pages}{250--260}.
\newblock
\href{https://doi.org/10.1109/jssc.2016.2602221}{doi:\nolinkurl{10.1109/jssc.2016.2602221}}


\bibitem[Song et~al\mbox{.}(2020)]%
        {song2020denoising}
\bibfield{author}{\bibinfo{person}{Jiaming Song}, \bibinfo{person}{Chenlin
  Meng}, {and} \bibinfo{person}{Stefano Ermon}.}
  \bibinfo{year}{2020}\natexlab{}.
\newblock \bibinfo{title}{{Denoising Diffusion Implicit Models}}.
\newblock \bibinfo{howpublished}{arXiv:2010.02502 [cs.LG]}.
\newblock


\bibitem[Srimani et~al\mbox{.}(2023)]%
        {ultradense3d-date23}
\bibfield{author}{\bibinfo{person}{Tathagata Srimani},
  \bibinfo{person}{Robert~M. Radway}, \bibinfo{person}{Jinwoo Kim},
  \bibinfo{person}{Kartik Prabhu}, \bibinfo{person}{Dennis Rich},
  \bibinfo{person}{Carlo Gilardi}, \bibinfo{person}{Priyanka Raina},
  \bibinfo{person}{Max Shulaker}, \bibinfo{person}{Sung~Kyu Lim}, {and}
  \bibinfo{person}{Subhasish Mitra}.} \bibinfo{year}{2023}\natexlab{}.
\newblock \showarticletitle{Ultra-Dense 3D Physical Design Unlocks New
  Architectural Design Points with Large Benefits}. In
  \bibinfo{booktitle}{\emph{Proceedings of the 2023 Design, Automation \& Test
  in Europe Conference (DATE)}}. \bibinfo{pages}{1--6}.
\newblock
\href{https://doi.org/10.23919/date56975.2023.10137051}{doi:\nolinkurl{10.23919/date56975.2023.10137051}}


\bibitem[Srinivasa et~al\mbox{.}(2018)]%
        {m3dsram-islped18}
\bibfield{author}{\bibinfo{person}{Srivatsa Srinivasa},
  \bibinfo{person}{Akshay~Krishna Ramanathan}, \bibinfo{person}{Xueqing Li},
  \bibinfo{person}{Wei-Hao Chen}, \bibinfo{person}{Fu-Kuo Hsueh},
  \bibinfo{person}{Chih-Chao Yang}, \bibinfo{person}{Chang-Hong Shen},
  \bibinfo{person}{Jia-Min Shieh}, \bibinfo{person}{Sumeet Gupta},
  \bibinfo{person}{Meng-Fan~Marvin Chang}, \bibinfo{person}{Swaroop Ghosh},
  \bibinfo{person}{Jack Sampson}, {and} \bibinfo{person}{Vijaykrishnan
  Narayanan}.} \bibinfo{year}{2018}\natexlab{}.
\newblock \showarticletitle{A Monolithic-3D SRAM Design with Enhanced
  Robustness and In-Memory Computation Support}. In
  \bibinfo{booktitle}{\emph{Proceedings of the 2018 ACM/IEEE International
  Symposium on Low Power Electronics and Design (ISLPED)}}.
  \bibinfo{pages}{1--6}.
\newblock
\href{https://doi.org/10.1145/3218603.3218645}{doi:\nolinkurl{10.1145/3218603.3218645}}


\bibitem[Stow et~al\mbox{.}(2019)]%
        {m3dstow-dac19}
\bibfield{author}{\bibinfo{person}{Dylan Stow}, \bibinfo{person}{Itir Akgun},
  \bibinfo{person}{Wenqin Huangfu}, \bibinfo{person}{Yuan Xie},
  \bibinfo{person}{Xueqi Li}, {and} \bibinfo{person}{Gabriel~H. Loh}.}
  \bibinfo{year}{2019}\natexlab{}.
\newblock \showarticletitle{Efficient System Architecture in the Era of
  Monolithic 3D: Dynamic Inter-tier Interconnect and Processing-in-Memory}. In
  \bibinfo{booktitle}{\emph{Proceedings of the 56th ACM/IEEE Design Automation
  Conference (DAC)}}. \bibinfo{pages}{1--4}.
\newblock
\href{https://doi.org/10.1145/3316781.3323475}{doi:\nolinkurl{10.1145/3316781.3323475}}


\bibitem[Su et~al\mbox{.}(2025)]%
        {jbsa-ics25}
\bibfield{author}{\bibinfo{person}{Yang Su}, \bibinfo{person}{Sheng Li},
  \bibinfo{person}{Huilong Jiang}, \bibinfo{person}{Haofei Yin},
  \bibinfo{person}{Rongliang Fu}, \bibinfo{person}{Junying Huang},
  \bibinfo{person}{Xiaochun Ye}, \bibinfo{person}{Zhimin Zhang},
  \bibinfo{person}{Jie Ren}, \bibinfo{person}{Xiaoping Gao},
  \bibinfo{person}{Tsung-Yi Ho}, {and} \bibinfo{person}{Dongrui Fan}.}
  \bibinfo{year}{2025}\natexlab{}.
\newblock \showarticletitle{JBSA: A Bit-Serial Accelerator for Deep Neural
  Networks Using Superconducting SFQ Logic}. In
  \bibinfo{booktitle}{\emph{Proceedings of the 39th ACM International
  Conference on Supercomputing (ICS)}}. \bibinfo{pages}{1092--1105}.
\newblock
\href{https://doi.org/10.1145/3721145.3729517}{doi:\nolinkurl{10.1145/3721145.3729517}}


\bibitem[Su et~al\mbox{.}(2026)]%
        {crossspec-micro26}
\bibfield{author}{\bibinfo{person}{Yutong Su}, \bibinfo{person}{Huanyu Wang},
  \bibinfo{person}{Ruikang Guo}, \bibinfo{person}{Mengfei Shen},
  \bibinfo{person}{Huiming Han}, \bibinfo{person}{Yang Wang},
  \bibinfo{person}{Yang Hu}, {and} \bibinfo{person}{Shouyi Yin}.}
  \bibinfo{year}{2026}\natexlab{}.
\newblock \showarticletitle{{CrossSpec}: A Draft--Verify Aggregated {3D} {LLM}
  Accelerator with Thermal-Aware Cross Floorplan and Stack-Layer-wise Dynamic
  Refresh for Parallel Speculative Decoding}. In
  \bibinfo{booktitle}{\emph{Proceedings of the 59th IEEE/ACM International
  Symposium on Microarchitecture (MICRO)}}.
\newblock


\bibitem[Sukhbaatar et~al\mbox{.}(2019)]%
        {sukhbaatar2019adaptiveattentionspantransformers}
\bibfield{author}{\bibinfo{person}{Sainbayar Sukhbaatar},
  \bibinfo{person}{Edouard Grave}, \bibinfo{person}{Piotr Bojanowski}, {and}
  \bibinfo{person}{Armand Joulin}.} \bibinfo{year}{2019}\natexlab{}.
\newblock \bibinfo{title}{Adaptive Attention Span in Transformers}.
\newblock
\showeprint[arxiv]{1905.07799}~[cs.LG]
\urldef\tempurl%
\url{https://arxiv.org/abs/1905.07799}
\showURL{%
\tempurl}


\bibitem[Sundar et~al\mbox{.}(2004)]%
        {1393259}
\bibfield{author}{\bibinfo{person}{E.S. Sundar}, \bibinfo{person}{V.
  Chandrasekhar}, \bibinfo{person}{M. Sashikanth}, \bibinfo{person}{V.
  Kamakoti}, {and} \bibinfo{person}{V. Narayanan}.}
  \bibinfo{year}{2004}\natexlab{}.
\newblock \showarticletitle{A novel CLB architecture to detect and correct SEU
  in LUTs of SRAM-based FPGAs}. In \bibinfo{booktitle}{\emph{Proceedings. 2004
  IEEE International Conference on Field- Programmable Technology (IEEE Cat.
  No.04EX921)}}. \bibinfo{pages}{121--128}.
\newblock
\href{https://doi.org/10.1109/FPT.2004.1393259}{doi:\nolinkurl{10.1109/FPT.2004.1393259}}


\bibitem[Sura et~al\mbox{.}(2015)]%
        {amcopt-cf15}
\bibfield{author}{\bibinfo{person}{Zehra Sura}, \bibinfo{person}{Arpith Jacob},
  \bibinfo{person}{Tong Chen}, \bibinfo{person}{Bryan Rosenburg},
  \bibinfo{person}{Olivier Sallenave}, \bibinfo{person}{Carlo Bertolli},
  \bibinfo{person}{Samuel Antao}, \bibinfo{person}{Jose Brunheroto},
  \bibinfo{person}{Yoonho Park}, \bibinfo{person}{Kevin O'Brien}, {and}
  \bibinfo{person}{Ravi Nair}.} \bibinfo{year}{2015}\natexlab{}.
\newblock \showarticletitle{Data Access Optimization in a Processing-in-Memory
  System}. In \bibinfo{booktitle}{\emph{Proceedings of the 12th ACM
  International Conference on Computing Frontiers (CF)}}.
  \bibinfo{pages}{1--8}.
\newblock
\href{https://doi.org/10.1145/2742854.2742863}{doi:\nolinkurl{10.1145/2742854.2742863}}


\bibitem[Sutradhar et~al\mbox{.}(2024)]%
        {3dlpim-tetc24}
\bibfield{author}{\bibinfo{person}{Purab~Ranjan Sutradhar},
  \bibinfo{person}{Sathwika Bavikadi}, \bibinfo{person}{Sai~Manoj
  Pudukotai~Dinakarrao}, \bibinfo{person}{Mark~A. Indovina}, {and}
  \bibinfo{person}{Amlan Ganguly}.} \bibinfo{year}{2024}\natexlab{}.
\newblock \showarticletitle{{3DL-PIM}: A Look-Up Table Oriented Programmable
  Processing in Memory Architecture Based on the {3-D} Stacked Memory for
  Data-Intensive Applications}.
\newblock \bibinfo{journal}{\emph{IEEE Transactions on Emerging Topics in
  Computing}} \bibinfo{volume}{12}, \bibinfo{number}{1} (\bibinfo{year}{2024}),
  \bibinfo{pages}{60--72}.
\newblock
\href{https://doi.org/10.1109/TETC.2023.3293140}{doi:\nolinkurl{10.1109/TETC.2023.3293140}}


\bibitem[Sutradhar et~al\mbox{.}(2020)]%
        {ppim_cal}
\bibfield{author}{\bibinfo{person}{Purab~Ranjan Sutradhar},
  \bibinfo{person}{Mark Connolly}, \bibinfo{person}{Sathwika Bavikadi},
  \bibinfo{person}{Sai~Manoj Pudukotai~Dinakarrao}, \bibinfo{person}{Mark~A.
  Indovina}, {and} \bibinfo{person}{Amlan Ganguly}.}
  \bibinfo{year}{2020}\natexlab{}.
\newblock \showarticletitle{pPIM: A Programmable Processor-in-Memory
  Architecture With Precision-Scaling for Deep Learning}.
\newblock \bibinfo{journal}{\emph{IEEE Computer Architecture Letters}}
  \bibinfo{volume}{19}, \bibinfo{number}{2} (\bibinfo{year}{2020}),
  \bibinfo{pages}{118--121}.
\newblock
\href{https://doi.org/10.1109/LCA.2020.3011643}{doi:\nolinkurl{10.1109/LCA.2020.3011643}}


\bibitem[Tang(1991)]%
        {145565}
\bibfield{author}{\bibinfo{person}{P.T.P. Tang}.}
  \bibinfo{year}{1991}\natexlab{}.
\newblock \showarticletitle{Table-lookup algorithms for elementary functions
  and their error analysis}. In \bibinfo{booktitle}{\emph{[1991] Proceedings
  10th IEEE Symposium on Computer Arithmetic}}. \bibinfo{pages}{232--236}.
\newblock
\href{https://doi.org/10.1109/ARITH.1991.145565}{doi:\nolinkurl{10.1109/ARITH.1991.145565}}


\bibitem[Tian et~al\mbox{.}(2023)]%
        {abndp-asplos23}
\bibfield{author}{\bibinfo{person}{Boyu Tian}, \bibinfo{person}{Qihang Chen},
  {and} \bibinfo{person}{Mingyu Gao}.} \bibinfo{year}{2023}\natexlab{}.
\newblock \showarticletitle{ABNDP: Co-optimizing Data Access and Load Balance
  in Near-Data Processing}. In \bibinfo{booktitle}{\emph{Proceedings of the
  28th International Conference on Architectural Support for Programming
  Languages and Operating Systems (ASPLOS)}}. \bibinfo{pages}{3--17}.
\newblock
\href{https://doi.org/10.1145/3582016.3582026}{doi:\nolinkurl{10.1145/3582016.3582026}}


\bibitem[Tian et~al\mbox{.}(2024b)]%
        {tian2024ndpbridge}
\bibfield{author}{\bibinfo{person}{Boyu Tian}, \bibinfo{person}{Yiwei Li},
  \bibinfo{person}{Li Jiang}, \bibinfo{person}{Shuangyu Cai}, {and}
  \bibinfo{person}{Mingyu Gao}.} \bibinfo{year}{2024}\natexlab{b}.
\newblock \showarticletitle{Ndpbridge: Enabling cross-bank coordination in
  near-dram-bank processing architectures}. In \bibinfo{booktitle}{\emph{2024
  ACM/IEEE 51st Annual International Symposium on Computer Architecture
  (ISCA)}}. IEEE, \bibinfo{pages}{628--643}.
\newblock


\bibitem[Tian et~al\mbox{.}(2024a)]%
        {tian2024var}
\bibfield{author}{\bibinfo{person}{Keyu Tian}, \bibinfo{person}{Yi Jiang},
  \bibinfo{person}{Zehuan Yuan}, \bibinfo{person}{Bingyue Peng}, {and}
  \bibinfo{person}{Liwei Wang}.} \bibinfo{year}{2024}\natexlab{a}.
\newblock \showarticletitle{Visual Autoregressive Modeling: Scalable Image
  Generation via Next-Scale Prediction}. In
  \bibinfo{booktitle}{\emph{NeurIPS}}.
\newblock


\bibitem[Tiwari et~al\mbox{.}(2025)]%
        {tiwari2025quantspecselfspeculativedecodinghierarchical}
\bibfield{author}{\bibinfo{person}{Rishabh Tiwari}, \bibinfo{person}{Haocheng
  Xi}, \bibinfo{person}{Aditya Tomar}, \bibinfo{person}{Coleman Hooper},
  \bibinfo{person}{Sehoon Kim}, \bibinfo{person}{Maxwell Horton},
  \bibinfo{person}{Mahyar Najibi}, \bibinfo{person}{Michael~W. Mahoney},
  \bibinfo{person}{Kurt Keutzer}, {and} \bibinfo{person}{Amir Gholami}.}
  \bibinfo{year}{2025}\natexlab{}.
\newblock \bibinfo{title}{QuantSpec: Self-Speculative Decoding with
  Hierarchical Quantized KV Cache}.
\newblock
\showeprint[arxiv]{2502.10424}~[cs.LG]
\urldef\tempurl%
\url{https://arxiv.org/abs/2502.10424}
\showURL{%
\tempurl}


\bibitem[Tokuda et~al\mbox{.}(2026)]%
        {clutch-ics26}
\bibfield{author}{\bibinfo{person}{Daichi Tokuda}, \bibinfo{person}{Tatsuya
  Kubo}, \bibinfo{person}{{\.I}smail~Emir Y{\"u}ksel}, \bibinfo{person}{Ataberk
  Olgun}, \bibinfo{person}{Haocong Luo}, \bibinfo{person}{Tomoya Nagatani},
  \bibinfo{person}{Geraldo~F. Oliveira}, \bibinfo{person}{Abdullah~Giray Ya{\u
  g}l{\i}k{\c c}{\i}}, \bibinfo{person}{Mohammad Sadrosadati},
  \bibinfo{person}{Onur Mutlu}, {and} \bibinfo{person}{Shinya
  Takamaeda-Yamazaki}.} \bibinfo{year}{2026}\natexlab{}.
\newblock \showarticletitle{Clutch: High Performance Vector-Scalar Comparison
  Using DRAM via Chunked Temporal Coding}. In
  \bibinfo{booktitle}{\emph{Proceedings of the 40th ACM International
  Conference on Supercomputing (ICS)}}. \bibinfo{pages}{618--636}.
\newblock
\href{https://doi.org/10.1145/3797905.3800550}{doi:\nolinkurl{10.1145/3797905.3800550}}


\bibitem[Tome et~al\mbox{.}(2018)]%
        {hipe-date18}
\bibfield{author}{\bibinfo{person}{Diego~G. Tome}, \bibinfo{person}{Paulo~C.
  Santos}, \bibinfo{person}{Luigi Carro}, \bibinfo{person}{Eduardo~C. Almeida},
  {and} \bibinfo{person}{Marco A.~Z. Alves}.} \bibinfo{year}{2018}\natexlab{}.
\newblock \showarticletitle{HIPE: HMC Instruction Predication Extension Applied
  on Database Processing}. In \bibinfo{booktitle}{\emph{Proceedings of the 2018
  Design, Automation \& Test in Europe Conference (DATE)}}.
  \bibinfo{pages}{261--264}.
\newblock
\href{https://doi.org/10.23919/date.2018.8342015}{doi:\nolinkurl{10.23919/date.2018.8342015}}


\bibitem[Tschannen et~al\mbox{.}(2025)]%
        {tschannen2025siglip2multilingualvisionlanguage}
\bibfield{author}{\bibinfo{person}{Michael Tschannen}, \bibinfo{person}{Alexey
  Gritsenko}, \bibinfo{person}{Xiao Wang}, \bibinfo{person}{Muhammad~Ferjad
  Naeem}, \bibinfo{person}{Ibrahim Alabdulmohsin}, \bibinfo{person}{Nikhil
  Parthasarathy}, \bibinfo{person}{Talfan Evans}, \bibinfo{person}{Lucas
  Beyer}, \bibinfo{person}{Ye Xia}, \bibinfo{person}{Basil Mustafa},
  \bibinfo{person}{Olivier Hénaff}, \bibinfo{person}{Jeremiah Harmsen},
  \bibinfo{person}{Andreas Steiner}, {and} \bibinfo{person}{Xiaohua Zhai}.}
  \bibinfo{year}{2025}\natexlab{}.
\newblock \bibinfo{title}{{SigLIP 2: Multilingual Vision-Language Encoders with
  Improved Semantic Understanding, Localization, and Dense Features}}.
\newblock \bibinfo{howpublished}{arXiv:2502.14786 [cs.CV]}.
\newblock


\bibitem[Tu et~al\mbox{.}(2018)]%
        {rana-isca18}
\bibfield{author}{\bibinfo{person}{Fengbin Tu}, \bibinfo{person}{Weiwei Wu},
  \bibinfo{person}{Shouyi Yin}, \bibinfo{person}{Leibo Liu}, {and}
  \bibinfo{person}{Shaojun Wei}.} \bibinfo{year}{2018}\natexlab{}.
\newblock \showarticletitle{RANA: Towards Efficient Neural Acceleration with
  Refresh-Optimized Embedded DRAM}. In \bibinfo{booktitle}{\emph{Proceedings of
  the 45th Annual International Symposium on Computer Architecture (ISCA)}}.
  \bibinfo{pages}{340--352}.
\newblock
\href{https://doi.org/10.1109/ISCA.2018.00037}{doi:\nolinkurl{10.1109/ISCA.2018.00037}}


\bibitem[Udipi et~al\mbox{.}(2011)]%
        {photonic3d-isca11}
\bibfield{author}{\bibinfo{person}{Aniruddha~N. Udipi}, \bibinfo{person}{Naveen
  Muralimanohar}, \bibinfo{person}{Rajeev Balasubramonian}, \bibinfo{person}{Al
  Davis}, {and} \bibinfo{person}{Norman~P. Jouppi}.}
  \bibinfo{year}{2011}\natexlab{}.
\newblock \showarticletitle{Combining Memory and a Controller with Photonics
  through 3D-Stacking to Enable Scalable and Energy-Efficient Systems}. In
  \bibinfo{booktitle}{\emph{Proceedings of the 38th Annual International
  Symposium on Computer Architecture (ISCA)}}. \bibinfo{pages}{425--436}.
\newblock
\href{https://doi.org/10.1145/2000064.2000115}{doi:\nolinkurl{10.1145/2000064.2000115}}


\bibitem[Ueyoshi et~al\mbox{.}(2018)]%
        {quest-isscc18}
\bibfield{author}{\bibinfo{person}{Kodai Ueyoshi}, \bibinfo{person}{Kota Ando},
  \bibinfo{person}{Kazutoshi Hirose}, \bibinfo{person}{Shinya
  Takamaeda-Yamazaki}, \bibinfo{person}{Junichiro Kadomoto},
  \bibinfo{person}{Tomoki Miyata}, \bibinfo{person}{Mototsugu Hamada},
  \bibinfo{person}{Tadahiro Kuroda}, {and} \bibinfo{person}{Masato Motomura}.}
  \bibinfo{year}{2018}\natexlab{}.
\newblock \showarticletitle{QUEST: A 7.49TOPS Multi-Purpose Log-Quantized DNN
  Inference Engine Stacked on 96MB 3D SRAM Using Inductive-Coupling Technology
  in 40nm CMOS}. In \bibinfo{booktitle}{\emph{2018 IEEE International
  Solid-State Circuits Conference (ISSCC)}}. \bibinfo{pages}{216--218}.
\newblock
\href{https://doi.org/10.1109/ISSCC.2018.8310261}{doi:\nolinkurl{10.1109/ISSCC.2018.8310261}}


\bibitem[Vaswani et~al\mbox{.}(2017)]%
        {vaswani2017attention}
\bibfield{author}{\bibinfo{person}{Ashish Vaswani}, \bibinfo{person}{Noam
  Shazeer}, \bibinfo{person}{Niki Parmar}, \bibinfo{person}{Jakob Uszkoreit},
  \bibinfo{person}{Llion Jones}, \bibinfo{person}{Aidan~N Gomez},
  \bibinfo{person}{{\L}ukasz Kaiser}, {and} \bibinfo{person}{Illia
  Polosukhin}.} \bibinfo{year}{2017}\natexlab{}.
\newblock \showarticletitle{{Attention Is All You Need}}. In
  \bibinfo{booktitle}{\emph{NeurIPS}}.
\newblock


\bibitem[Vijayaraghavan et~al\mbox{.}(2017)]%
        {ehp-hpca17}
\bibfield{author}{\bibinfo{person}{Thiruvengadam Vijayaraghavan},
  \bibinfo{person}{Arun Karunanithi}, \bibinfo{person}{Onur Kayiran},
  \bibinfo{person}{Mitesh Meswani}, \bibinfo{person}{Indrani Paul},
  \bibinfo{person}{Matthew Poremba}, \bibinfo{person}{Steven Raasch},
  \bibinfo{person}{Steven~K. Reinhardt}, \bibinfo{person}{Greg Sadowski},
  \bibinfo{person}{Vilas Sridharan}, \bibinfo{person}{Yasuko Eckert},
  \bibinfo{person}{Gabriel~H. Loh}, \bibinfo{person}{Michael~J. Schulte},
  \bibinfo{person}{Mike Ignatowski}, \bibinfo{person}{Bradford~M. Beckmann},
  \bibinfo{person}{William~C. Brantley}, \bibinfo{person}{Joseph~L.
  Greathouse}, {and} \bibinfo{person}{Wei Huang}.}
  \bibinfo{year}{2017}\natexlab{}.
\newblock \showarticletitle{Design and Analysis of an APU for Exascale
  Computing}. In \bibinfo{booktitle}{\emph{Proceedings of the 23rd IEEE
  International Symposium on High-Performance Computer Architecture (HPCA)}}.
  \bibinfo{pages}{85--96}.
\newblock
\href{https://doi.org/10.1109/hpca.2017.42}{doi:\nolinkurl{10.1109/hpca.2017.42}}


\bibitem[Wan et~al\mbox{.}(2024)]%
        {h3dfact-date24}
\bibfield{author}{\bibinfo{person}{Zishen Wan}, \bibinfo{person}{Che-Kai Liu},
  \bibinfo{person}{Mohamed Ibrahim}, \bibinfo{person}{Hanchen Yang},
  \bibinfo{person}{Samuel Spetalnick}, \bibinfo{person}{Tushar Krishna}, {and}
  \bibinfo{person}{Arijit Raychowdhury}.} \bibinfo{year}{2024}\natexlab{}.
\newblock \showarticletitle{H3DFact: Heterogeneous 3D Integrated CIM for
  Factorization with Holographic Perceptual Representations}. In
  \bibinfo{booktitle}{\emph{Proceedings of the 2024 Design, Automation \& Test
  in Europe Conference (DATE)}}. \bibinfo{pages}{1--6}.
\newblock
\href{https://doi.org/10.23919/date58400.2024.10546582}{doi:\nolinkurl{10.23919/date58400.2024.10546582}}


\bibitem[Wang et~al\mbox{.}(2024a)]%
        {sofa-micro24}
\bibfield{author}{\bibinfo{person}{Huizheng Wang}, \bibinfo{person}{Jiahao
  Fang}, \bibinfo{person}{Xinru Tang}, \bibinfo{person}{Zhiheng Yue},
  \bibinfo{person}{Jinxi Li}, \bibinfo{person}{Yubin Qin},
  \bibinfo{person}{Sihan Guan}, \bibinfo{person}{Qinze Yang},
  \bibinfo{person}{Yang Wang}, \bibinfo{person}{Chao Li}, \bibinfo{person}{Yang
  Hu}, {and} \bibinfo{person}{Shouyi Yin}.} \bibinfo{year}{2024}\natexlab{a}.
\newblock \showarticletitle{SOFA: A Compute-Memory Optimized Sparsity
  Accelerator via Cross-Stage Coordinated Tiling}. In
  \bibinfo{booktitle}{\emph{Proceedings of the 57th Annual IEEE/ACM
  International Symposium on Microarchitecture (MICRO)}}.
  \bibinfo{pages}{1247--1263}.
\newblock
\href{https://doi.org/10.1109/MICRO61859.2024.00093}{doi:\nolinkurl{10.1109/MICRO61859.2024.00093}}


\bibitem[Wang et~al\mbox{.}(2026b)]%
        {hiband-dac26}
\bibfield{author}{\bibinfo{person}{Huanyu Wang}, \bibinfo{person}{Yang Wang},
  \bibinfo{person}{Yutong Su}, \bibinfo{person}{Jiaxin Yang},
  \bibinfo{person}{Yang Hu}, {and} \bibinfo{person}{Shouyi Yin}.}
  \bibinfo{year}{2026}\natexlab{b}.
\newblock \showarticletitle{HiBand: A Hierarchical Bandwidth-Aware HB-DRAM
  Accelerator with Array-Level Co-Execution and Reconfigurable NoC for LLM
  Inference}. In \bibinfo{booktitle}{\emph{Proceedings of the 63rd ACM/IEEE
  Design Automation Conference (DAC)}}. \bibinfo{pages}{1--7}.
\newblock
\href{https://doi.org/10.1145/3770743.3803944}{doi:\nolinkurl{10.1145/3770743.3803944}}


\bibitem[Wang et~al\mbox{.}(2026c)]%
        {tessa-micro26}
\bibfield{author}{\bibinfo{person}{Huanyu Wang}, \bibinfo{person}{Yang Wang},
  \bibinfo{person}{Yutong Su}, \bibinfo{person}{Jiaxin Yang},
  \bibinfo{person}{Junan Lu}, \bibinfo{person}{Huiming Han},
  \bibinfo{person}{Yang Hu}, {and} \bibinfo{person}{Shouyi Yin}.}
  \bibinfo{year}{2026}\natexlab{c}.
\newblock \showarticletitle{{TESSA}: A Thermal-Centric, Sensor-Free Framework
  with Spatially-Aware Elastic Execution for {3D}-Stacked-{DRAM}-Based {LLM}
  Accelerators}. In \bibinfo{booktitle}{\emph{Proceedings of the 59th IEEE/ACM
  International Symposium on Microarchitecture (MICRO)}}.
\newblock


\bibitem[Wang et~al\mbox{.}(2025b)]%
        {10.1145/3725843.3756037}
\bibfield{author}{\bibinfo{person}{Huizheng Wang}, \bibinfo{person}{Zichuan
  Wang}, \bibinfo{person}{Zhiheng Yue}, \bibinfo{person}{Yousheng Long},
  \bibinfo{person}{Taiquan Wei}, \bibinfo{person}{Jianxun Yang},
  \bibinfo{person}{Yang Wang}, \bibinfo{person}{Chao Li},
  \bibinfo{person}{Shaojun Wei}, \bibinfo{person}{Yang Hu}, {and}
  \bibinfo{person}{Shouyi Yin}.} \bibinfo{year}{2025}\natexlab{b}.
\newblock \showarticletitle{MCBP: A Memory-Compute Efficient LLM Inference
  Accelerator Leveraging Bit-Slice-enabled Sparsity and Repetitiveness}. In
  \bibinfo{booktitle}{\emph{Proceedings of the 58th IEEE/ACM International
  Symposium on Microarchitecture}} \emph{(\bibinfo{series}{MICRO '25})}.
  \bibinfo{publisher}{Association for Computing Machinery},
  \bibinfo{address}{New York, NY, USA}, \bibinfo{pages}{1592–1608}.
\newblock
\showISBNx{9798400715730}
\href{https://doi.org/10.1145/3725843.3756037}{doi:\nolinkurl{10.1145/3725843.3756037}}


\bibitem[Wang et~al\mbox{.}(2024b)]%
        {nicepim-tcad24}
\bibfield{author}{\bibinfo{person}{Junpeng Wang}, \bibinfo{person}{Mengke Ge},
  \bibinfo{person}{Bo Ding}, \bibinfo{person}{Qi Xu}, \bibinfo{person}{Song
  Chen}, {and} \bibinfo{person}{Yi Kang}.} \bibinfo{year}{2024}\natexlab{b}.
\newblock \showarticletitle{NicePIM: Design Space Exploration for
  Processing-In-Memory DNN Accelerators With 3-D Stacked-DRAM}.
\newblock \bibinfo{journal}{\emph{IEEE Transactions on Computer-Aided Design of
  Integrated Circuits and Systems}} \bibinfo{volume}{43}, \bibinfo{number}{5}
  (\bibinfo{year}{2024}), \bibinfo{pages}{1456--1469}.
\newblock
\href{https://doi.org/10.1109/TCAD.2023.3342605}{doi:\nolinkurl{10.1109/TCAD.2023.3342605}}


\bibitem[Wang et~al\mbox{.}(2019)]%
        {nand3dvmm-tvlsi19}
\bibfield{author}{\bibinfo{person}{Panni Wang}, \bibinfo{person}{Feng Xu},
  \bibinfo{person}{Bo Wang}, \bibinfo{person}{Bin Gao},
  \bibinfo{person}{Huaqiang Wu}, \bibinfo{person}{He Qian}, {and}
  \bibinfo{person}{Shimeng Yu}.} \bibinfo{year}{2019}\natexlab{}.
\newblock \showarticletitle{Three-Dimensional NAND Flash for Vector-Matrix
  Multiplication}.
\newblock \bibinfo{journal}{\emph{IEEE Transactions on Very Large Scale
  Integration (VLSI) Systems}} \bibinfo{volume}{27}, \bibinfo{number}{4}
  (\bibinfo{year}{2019}), \bibinfo{pages}{988--991}.
\newblock
\href{https://doi.org/10.1109/tvlsi.2018.2882194}{doi:\nolinkurl{10.1109/tvlsi.2018.2882194}}


\bibitem[Wang et~al\mbox{.}(2025c)]%
        {lamosys35d}
\bibfield{author}{\bibinfo{person}{Qipan Wang}, \bibinfo{person}{Zhe Zhang},
  \bibinfo{person}{Shuangchen Li}, \bibinfo{person}{Hongzhong Zheng},
  \bibinfo{person}{Zheng Liang}, \bibinfo{person}{Yibo Lin},
  \bibinfo{person}{Runsheng Wang}, {and} \bibinfo{person}{Ru Huang}.}
  \bibinfo{year}{2025}\natexlab{c}.
\newblock \bibinfo{title}{{LaMoSys3.5D}: Enabling {3.5D-IC}-Based Large
  Language Model Inference Serving Systems via Hardware/Software Co-Design}.
\newblock \bibinfo{howpublished}{arXiv:2512.08731}.
\newblock


\bibitem[Wang et~al\mbox{.}(2026a)]%
        {saddle-hpca26}
\bibfield{author}{\bibinfo{person}{Runze Wang}, \bibinfo{person}{Qinggang
  Wang}, \bibinfo{person}{Haifeng Liu}, \bibinfo{person}{Long Zheng},
  \bibinfo{person}{Xiaofei Liao}, \bibinfo{person}{Hai Jin}, {and}
  \bibinfo{person}{Jingling Xue}.} \bibinfo{year}{2026}\natexlab{a}.
\newblock \showarticletitle{Adaptive Draft Sequence Length: Enhancing
  Speculative Decoding Throughput on PIM-Enabled Systems}. In
  \bibinfo{booktitle}{\emph{2026 IEEE International Symposium on High
  Performance Computer Architecture (HPCA)}}. \bibinfo{pages}{1--15}.
\newblock
\href{https://doi.org/10.1109/HPCA68181.2026.11408598}{doi:\nolinkurl{10.1109/HPCA68181.2026.11408598}}


\bibitem[Wang et~al\mbox{.}(2025a)]%
        {uam3d-tvlsi25}
\bibfield{author}{\bibinfo{person}{Song Wang}, \bibinfo{person}{Yixin Guo},
  \bibinfo{person}{Wei Tao}, \bibinfo{person}{Xuerong Jia},
  \bibinfo{person}{Fujun Bai}, \bibinfo{person}{Jie Tan},
  \bibinfo{person}{Yubing Wang}, \bibinfo{person}{Liang Bai},
  \bibinfo{person}{Fuzhi Guo}, \bibinfo{person}{Qi Liu}, \bibinfo{person}{Jin
  Li}, \bibinfo{person}{Peng Yin}, \bibinfo{person}{Fenning Liu},
  \bibinfo{person}{Jing Liu}, \bibinfo{person}{Xiaodong Long},
  \bibinfo{person}{Yanwu Han}, \bibinfo{person}{Zhongcheng Yu},
  \bibinfo{person}{Mengzi Cheng}, \bibinfo{person}{Song Chen}, {and}
  \bibinfo{person}{Xiping Jiang}.} \bibinfo{year}{2025}\natexlab{a}.
\newblock \showarticletitle{A 3D Unified Analysis Method (3D-UAM) for
  Wafer-on-Wafer Stacked Near-Memory Structure}.
\newblock \bibinfo{journal}{\emph{IEEE Transactions on Very Large Scale
  Integration (VLSI) Systems}} \bibinfo{volume}{33}, \bibinfo{number}{8}
  (\bibinfo{year}{2025}), \bibinfo{pages}{2186--2199}.
\newblock
\href{https://doi.org/10.1109/tvlsi.2025.3566468}{doi:\nolinkurl{10.1109/tvlsi.2025.3566468}}


\bibitem[Wang et~al\mbox{.}(2023)]%
        {sedram-vlsi23}
\bibfield{author}{\bibinfo{person}{Song Wang}, \bibinfo{person}{Bing Yu},
  \bibinfo{person}{Wenwu Xiao}, \bibinfo{person}{Fujun Bai},
  \bibinfo{person}{Xiaodong Long}, \bibinfo{person}{Liang Bai},
  \bibinfo{person}{Xuerong Jia}, \bibinfo{person}{Fengguo Zuo},
  \bibinfo{person}{Jie Tan}, \bibinfo{person}{Yixin Guo}, \bibinfo{person}{Peng
  Sun}, \bibinfo{person}{Jun Zhou}, \bibinfo{person}{Qiong Zhan},
  \bibinfo{person}{Sheng Hu}, \bibinfo{person}{Yu Zhou}, \bibinfo{person}{Yi
  Kang}, \bibinfo{person}{Qiwei Ren}, {and} \bibinfo{person}{Xiping Jiang}.}
  \bibinfo{year}{2023}\natexlab{}.
\newblock \showarticletitle{A 135 GBps/Gbit 0.66 pJ/bit Stacked Embedded DRAM
  with Multilayer Arrays by Fine Pitch Hybrid Bonding and Mini-TSV}. In
  \bibinfo{booktitle}{\emph{2023 IEEE Symposium on VLSI Technology and Circuits
  (VLSI)}}. \bibinfo{pages}{1--2}.
\newblock
\href{https://doi.org/10.23919/vlsitechnologyandcir57934.2023.10185427}{doi:\nolinkurl{10.23919/vlsitechnologyandcir57934.2023.10185427}}


\bibitem[Wei et~al\mbox{.}(2025)]%
        {tmac-eurosys25}
\bibfield{author}{\bibinfo{person}{Jianyu Wei}, \bibinfo{person}{Shijie Cao},
  \bibinfo{person}{Ting Cao}, \bibinfo{person}{Lingxiao Ma},
  \bibinfo{person}{Lei Wang}, \bibinfo{person}{Yanyong Zhang}, {and}
  \bibinfo{person}{Mao Yang}.} \bibinfo{year}{2025}\natexlab{}.
\newblock \showarticletitle{T-MAC: CPU Renaissance via Table Lookup for Low-Bit
  LLM Deployment on Edge}. In \bibinfo{booktitle}{\emph{Proceedings of the
  Twentieth European Conference on Computer Systems}} (Rotterdam, Netherlands)
  \emph{(\bibinfo{series}{EuroSys '25})}. \bibinfo{publisher}{Association for
  Computing Machinery}, \bibinfo{address}{New York, NY, USA},
  \bibinfo{pages}{278–292}.
\newblock
\showISBNx{9798400711961}
\href{https://doi.org/10.1145/3689031.3696099}{doi:\nolinkurl{10.1145/3689031.3696099}}


\bibitem[Williams et~al\mbox{.}(2009)]%
        {williams2009roofline}
\bibfield{author}{\bibinfo{person}{Samuel Williams}, \bibinfo{person}{Andrew
  Waterman}, {and} \bibinfo{person}{David Patterson}.}
  \bibinfo{year}{2009}\natexlab{}.
\newblock \showarticletitle{Roofline: An Insightful Visual Performance Model
  for Multicore Architectures}.
\newblock \bibinfo{journal}{\emph{Commun. ACM}} \bibinfo{volume}{52},
  \bibinfo{number}{4} (\bibinfo{year}{2009}), \bibinfo{pages}{65--76}.
\newblock
\href{https://doi.org/10.1145/1498765.1498785}{doi:\nolinkurl{10.1145/1498765.1498785}}


\bibitem[Woo et~al\mbox{.}(2010)]%
        {tsvbw-hpca10}
\bibfield{author}{\bibinfo{person}{Dong~Hyuk Woo}, \bibinfo{person}{Nak~Hee
  Seong}, \bibinfo{person}{Dean~L. Lewis}, {and} \bibinfo{person}{Hsien-Hsin~S.
  Lee}.} \bibinfo{year}{2010}\natexlab{}.
\newblock \showarticletitle{An Optimized 3D-Stacked Memory Architecture by
  Exploiting Excessive, High-Density TSV Bandwidth}. In
  \bibinfo{booktitle}{\emph{Proceedings of the 16th IEEE International
  Symposium on High-Performance Computer Architecture (HPCA)}}.
\newblock
\href{https://doi.org/10.1109/HPCA.2010.5416628}{doi:\nolinkurl{10.1109/HPCA.2010.5416628}}


\bibitem[Wu et~al\mbox{.}(2018)]%
        {hdcnt-isscc18}
\bibfield{author}{\bibinfo{person}{Tony~F. Wu}, \bibinfo{person}{Haitong Li},
  \bibinfo{person}{Ping-Chen Huang}, \bibinfo{person}{Abbas Rahimi},
  \bibinfo{person}{Jan~M. Rabaey}, \bibinfo{person}{H.-S.~Philip Wong},
  \bibinfo{person}{Max~M. Shulaker}, {and} \bibinfo{person}{Subhasish Mitra}.}
  \bibinfo{year}{2018}\natexlab{}.
\newblock \showarticletitle{Brain-Inspired Computing Exploiting Carbon Nanotube
  FETs and Resistive RAM: Hyperdimensional Computing Case Study}. In
  \bibinfo{booktitle}{\emph{2018 IEEE International Solid-State Circuits
  Conference (ISSCC)}}. \bibinfo{pages}{492--494}.
\newblock
\href{https://doi.org/10.1109/isscc.2018.8310399}{doi:\nolinkurl{10.1109/isscc.2018.8310399}}


\bibitem[Wu et~al\mbox{.}(2020)]%
        {gpupim-ics20}
\bibfield{author}{\bibinfo{person}{Yudong Wu}, \bibinfo{person}{Mingyao Shen},
  \bibinfo{person}{Yi-Hui Chen}, {and} \bibinfo{person}{Yuanyuan Zhou}.}
  \bibinfo{year}{2020}\natexlab{}.
\newblock \showarticletitle{Tuning Applications for Efficient GPU Offloading to
  In-Memory Processing}. In \bibinfo{booktitle}{\emph{Proceedings of the 34th
  ACM International Conference on Supercomputing (ICS)}}.
  \bibinfo{pages}{1--12}.
\newblock
\href{https://doi.org/10.1145/3392717.3392760}{doi:\nolinkurl{10.1145/3392717.3392760}}


\bibitem[Wu et~al\mbox{.}(2024)]%
        {pimgpt-npj24}
\bibfield{author}{\bibinfo{person}{Yuting Wu}, \bibinfo{person}{Ziyu Wang},
  {and} \bibinfo{person}{Wei~D. Lu}.} \bibinfo{year}{2024}\natexlab{}.
\newblock \showarticletitle{{PIM GPT}: A Hybrid Process-in-Memory Accelerator
  for Autoregressive Transformers}.
\newblock \bibinfo{journal}{\emph{npj Unconventional Computing}}
  \bibinfo{volume}{1}, \bibinfo{number}{1} (\bibinfo{year}{2024}),
  \bibinfo{pages}{4}.
\newblock
\href{https://doi.org/10.1038/s44335-024-00004-2}{doi:\nolinkurl{10.1038/s44335-024-00004-2}}


\bibitem[Wuu et~al\mbox{.}(2022)]%
        {9731565}
\bibfield{author}{\bibinfo{person}{John Wuu}, \bibinfo{person}{Rahul Agarwal},
  \bibinfo{person}{Michael Ciraula}, \bibinfo{person}{Carl Dietz},
  \bibinfo{person}{Brett Johnson}, \bibinfo{person}{Dave Johnson},
  \bibinfo{person}{Russell Schreiber}, \bibinfo{person}{Raja Swaminathan},
  \bibinfo{person}{Will Walker}, {and} \bibinfo{person}{Samuel Naffziger}.}
  \bibinfo{year}{2022}\natexlab{}.
\newblock \showarticletitle{3D V-Cache: the Implementation of a Hybrid-Bonded
  64MB Stacked Cache for a 7nm x86-64 CPU}. In \bibinfo{booktitle}{\emph{2022
  IEEE International Solid-State Circuits Conference (ISSCC)}},
  Vol.~\bibinfo{volume}{65}. \bibinfo{pages}{428--429}.
\newblock
\href{https://doi.org/10.1109/ISSCC42614.2022.9731565}{doi:\nolinkurl{10.1109/ISSCC42614.2022.9731565}}


\bibitem[Xie et~al\mbox{.}(2017)]%
        {pimgraphics-hpca17}
\bibfield{author}{\bibinfo{person}{Chenhao Xie}, \bibinfo{person}{Shuaiwen~Leon
  Song}, \bibinfo{person}{Jing Wang}, \bibinfo{person}{Weigong Zhang}, {and}
  \bibinfo{person}{Xin Fu}.} \bibinfo{year}{2017}\natexlab{}.
\newblock \showarticletitle{Processing-in-Memory Enabled Graphics Processors
  for 3D Rendering}. In \bibinfo{booktitle}{\emph{Proceedings of the 23rd IEEE
  International Symposium on High-Performance Computer Architecture (HPCA)}}.
  \bibinfo{pages}{637--648}.
\newblock
\href{https://doi.org/10.1109/HPCA.2017.37}{doi:\nolinkurl{10.1109/HPCA.2017.37}}


\bibitem[Xie et~al\mbox{.}(2025)]%
        {xie2025unindp}
\bibfield{author}{\bibinfo{person}{Tongxin Xie}, \bibinfo{person}{Zhenhua Zhu},
  \bibinfo{person}{Bing Li}, \bibinfo{person}{Yukai He}, \bibinfo{person}{Cong
  Li}, \bibinfo{person}{Guangyu Sun}, \bibinfo{person}{Huazhong Yang},
  \bibinfo{person}{Yuan Xie}, {and} \bibinfo{person}{Yu Wang}.}
  \bibinfo{year}{2025}\natexlab{}.
\newblock \showarticletitle{UniNDP: A Unified Compilation and Simulation Tool
  for Near DRAM Processing Architectures}. In \bibinfo{booktitle}{\emph{2025
  IEEE International Symposium on High Performance Computer Architecture
  (HPCA)}}. IEEE, \bibinfo{pages}{624--640}.
\newblock


\bibitem[Xie et~al\mbox{.}(2023)]%
        {mpu-taco23}
\bibfield{author}{\bibinfo{person}{Xinfeng Xie}, \bibinfo{person}{Peng Gu},
  \bibinfo{person}{Yufei Ding}, \bibinfo{person}{Dimin Niu},
  \bibinfo{person}{Hongzhong Zheng}, {and} \bibinfo{person}{Yuan Xie}.}
  \bibinfo{year}{2023}\natexlab{}.
\newblock \showarticletitle{MPU: Memory-Centric SIMT Processor via In-DRAM
  Near-Bank Computing}.
\newblock \bibinfo{journal}{\emph{ACM Transactions on Architecture and Code
  Optimization}} \bibinfo{volume}{20}, \bibinfo{number}{3}
  (\bibinfo{year}{2023}), \bibinfo{pages}{1--26}.
\newblock
\href{https://doi.org/10.1145/3603113}{doi:\nolinkurl{10.1145/3603113}}


\bibitem[Xie et~al\mbox{.}(2021)]%
        {9407163}
\bibfield{author}{\bibinfo{person}{Xinfeng Xie}, \bibinfo{person}{Zheng Liang},
  \bibinfo{person}{Peng Gu}, \bibinfo{person}{Abanti Basak},
  \bibinfo{person}{Lei Deng}, \bibinfo{person}{Ling Liang},
  \bibinfo{person}{Xing Hu}, {and} \bibinfo{person}{Yuan Xie}.}
  \bibinfo{year}{2021}\natexlab{}.
\newblock \showarticletitle{{ SpaceA: Sparse Matrix Vector Multiplication on
  Processing-in-Memory Accelerator }}. In \bibinfo{booktitle}{\emph{2021 IEEE
  International Symposium on High-Performance Computer Architecture (HPCA)}}.
  \bibinfo{publisher}{IEEE Computer Society}, \bibinfo{address}{Los Alamitos,
  CA, USA}, \bibinfo{pages}{570--583}.
\newblock
\href{https://doi.org/10.1109/HPCA51647.2021.00055}{doi:\nolinkurl{10.1109/HPCA51647.2021.00055}}


\bibitem[Xie et~al\mbox{.}(2006)]%
        {xie3d-jetc06}
\bibfield{author}{\bibinfo{person}{Yuan Xie}, \bibinfo{person}{Gabriel~H. Loh},
  \bibinfo{person}{Bryan Black}, {and} \bibinfo{person}{Kerry Bernstein}.}
  \bibinfo{year}{2006}\natexlab{}.
\newblock \showarticletitle{Design Space Exploration for 3D Architectures}.
\newblock \bibinfo{journal}{\emph{ACM Journal on Emerging Technologies in
  Computing Systems}} \bibinfo{volume}{2}, \bibinfo{number}{2}
  (\bibinfo{year}{2006}), \bibinfo{pages}{65--103}.
\newblock
\href{https://doi.org/10.1145/1148015.1148016}{doi:\nolinkurl{10.1145/1148015.1148016}}


\bibitem[Xu et~al\mbox{.}(2026b)]%
        {tiledram-arxiv26}
\bibfield{author}{\bibinfo{person}{Guangyuan Xu}, \bibinfo{person}{Lanxuan
  Zhang}, \bibinfo{person}{Ziyang Li}, \bibinfo{person}{Zhaoshi Li}, {and}
  \bibinfo{person}{Yajun Ha}.} \bibinfo{year}{2026}\natexlab{b}.
\newblock \bibinfo{title}{TileDRAM: Compiler-Controlled Tile-to-DRAM Layouts
  for 3D DRAM GPGPUs}.
\newblock \bibinfo{howpublished}{arXiv:2610.23767}.
\newblock


\bibitem[Xu et~al\mbox{.}(2024)]%
        {heirs-dac24}
\bibfield{author}{\bibinfo{person}{Liukai Xu}, \bibinfo{person}{Shuai Yuan},
  \bibinfo{person}{Dengfeng Wang}, \bibinfo{person}{Yiming Chen},
  \bibinfo{person}{Xueqing Li}, {and} \bibinfo{person}{Yanan Sun}.}
  \bibinfo{year}{2024}\natexlab{}.
\newblock \showarticletitle{HEIRS: Hybrid Three-Dimension RRAM- and SRAM-CIM
  Architecture for Multi-Task Transformer Acceleration}. In
  \bibinfo{booktitle}{\emph{Proceedings of the 61st ACM/IEEE Design Automation
  Conference (DAC)}}. \bibinfo{pages}{1--6}.
\newblock
\href{https://doi.org/10.1145/3649329.3657327}{doi:\nolinkurl{10.1145/3649329.3657327}}


\bibitem[Xu et~al\mbox{.}(2026a)]%
        {nasic-arxiv26}
\bibfield{author}{\bibinfo{person}{Weikai Xu}, \bibinfo{person}{Meng Li},
  \bibinfo{person}{Shuzhang Zhong}, \bibinfo{person}{Tianyang Luo},
  \bibinfo{person}{Dongxue Zhao}, \bibinfo{person}{Ling Liang},
  \bibinfo{person}{Zongwei Wang}, \bibinfo{person}{Qianqian Huang},
  \bibinfo{person}{Yimao Cai}, {and} \bibinfo{person}{Ru Huang}.}
  \bibinfo{year}{2026}\natexlab{a}.
\newblock \bibinfo{title}{NASiC: 3D NAND-based CAM-Selected Multibit CIM
  Architecture for Efficient On-Device Mixture-of-Experts LLM Inference}.
\newblock \bibinfo{howpublished}{arXiv:2605.23294}.
\newblock


\bibitem[Yang et~al\mbox{.}(2026)]%
        {dops-micro26}
\bibfield{author}{\bibinfo{person}{Jiaqi Yang}, \bibinfo{person}{Jiayi Li},
  \bibinfo{person}{Yihan Fu}, \bibinfo{person}{Hongxiao Zhao},
  \bibinfo{person}{Zhan Chen}, \bibinfo{person}{Qiuping Wu},
  \bibinfo{person}{Yuchao Yang}, {and} \bibinfo{person}{Bonan Yan}.}
  \bibinfo{year}{2026}\natexlab{}.
\newblock \showarticletitle{Beyond Prefill-Decode Disaggregation: Dissecting
  {LLM} Inference for Heterogeneous Platforms via Dynamic Operator Scheduling}.
  In \bibinfo{booktitle}{\emph{Proceedings of the 59th IEEE/ACM International
  Symposium on Microarchitecture (MICRO)}}.
\newblock
\newblock
\shownote{arXiv:2607.25498}.


\bibitem[Yang et~al\mbox{.}(2023)]%
        {tensorcore-hipc23}
\bibfield{author}{\bibinfo{person}{Mengtian Yang}, \bibinfo{person}{Yipeng
  Wang}, {and} \bibinfo{person}{Jaydeep~P. Kulkarni}.}
  \bibinfo{year}{2023}\natexlab{}.
\newblock \showarticletitle{A 118 GOPS/mm$^2$ 3D eDRAM TensorCore Architecture
  for Large-Scale Matrix Multiplication}. In
  \bibinfo{booktitle}{\emph{Proceedings of the 30th IEEE International
  Conference on High Performance Computing, Data, and Analytics (HiPC)}}.
  \bibinfo{pages}{61--65}.
\newblock
\href{https://doi.org/10.1109/hipc58850.2023.00020}{doi:\nolinkurl{10.1109/hipc58850.2023.00020}}


\bibitem[Yang et~al\mbox{.}(2021)]%
        {autoprune-ics21}
\bibfield{author}{\bibinfo{person}{Siling Yang}, \bibinfo{person}{Weijian
  Chen}, \bibinfo{person}{Xuechen Zhang}, \bibinfo{person}{Shuibing He},
  \bibinfo{person}{Yanlong Yin}, {and} \bibinfo{person}{Xian-He Sun}.}
  \bibinfo{year}{2021}\natexlab{}.
\newblock \showarticletitle{AUTO-PRUNE: Automated DNN Pruning and Mapping for
  ReRAM-based Accelerator}. In \bibinfo{booktitle}{\emph{Proceedings of the
  35th ACM International Conference on Supercomputing (ICS)}}.
  \bibinfo{pages}{304--315}.
\newblock
\href{https://doi.org/10.1145/3447818.3460366}{doi:\nolinkurl{10.1145/3447818.3460366}}


\bibitem[Yin et~al\mbox{.}(2019)]%
        {parana-tpds19}
\bibfield{author}{\bibinfo{person}{Shouyi Yin}, \bibinfo{person}{Shibin Tang},
  \bibinfo{person}{Xinhan Lin}, \bibinfo{person}{Peng Ouyang},
  \bibinfo{person}{Fengbin Tu}, \bibinfo{person}{Leibo Liu},
  \bibinfo{person}{Jishen Zhao}, \bibinfo{person}{Cong Xu},
  \bibinfo{person}{Shuangcheng Li}, \bibinfo{person}{Yuan Xie}, {and}
  \bibinfo{person}{Shaojun Wei}.} \bibinfo{year}{2019}\natexlab{}.
\newblock \showarticletitle{Parana: A Parallel Neural Architecture Considering
  Thermal Problem of 3D Stacked Memory}.
\newblock \bibinfo{journal}{\emph{IEEE Transactions on Parallel and Distributed
  Systems}} \bibinfo{volume}{30}, \bibinfo{number}{1} (\bibinfo{year}{2019}),
  \bibinfo{pages}{146--160}.
\newblock
\href{https://doi.org/10.1109/TPDS.2018.2858230}{doi:\nolinkurl{10.1109/TPDS.2018.2858230}}


\bibitem[Yitbarek et~al\mbox{.}(2016)]%
        {nmpspec-date16}
\bibfield{author}{\bibinfo{person}{Salessawi~Ferede Yitbarek},
  \bibinfo{person}{Tao Yang}, \bibinfo{person}{Reetuparna Das}, {and}
  \bibinfo{person}{Todd Austin}.} \bibinfo{year}{2016}\natexlab{}.
\newblock \showarticletitle{Exploring Specialized Near-Memory Processing for
  Data Intensive Operations}. In \bibinfo{booktitle}{\emph{Proceedings of the
  2016 Design, Automation \& Test in Europe Conference (DATE)}}.
  \bibinfo{pages}{1449--1452}.
\newblock
\href{https://doi.org/10.3850/9783981537079_0681}{doi:\nolinkurl{10.3850/9783981537079_0681}}


\bibitem[Yu et~al\mbox{.}(2022)]%
        {yu2022vectorquantizedimagemodelingimproved}
\bibfield{author}{\bibinfo{person}{Jiahui Yu}, \bibinfo{person}{Xin Li},
  \bibinfo{person}{Jing~Yu Koh}, \bibinfo{person}{Han Zhang},
  \bibinfo{person}{Ruoming Pang}, \bibinfo{person}{James Qin},
  \bibinfo{person}{Alexander Ku}, \bibinfo{person}{Yuanzhong Xu},
  \bibinfo{person}{Jason Baldridge}, {and} \bibinfo{person}{Yonghui Wu}.}
  \bibinfo{year}{2022}\natexlab{}.
\newblock \bibinfo{title}{{Vector-Quantized Image Modeling with Improved
  VQGAN}}.
\newblock \bibinfo{howpublished}{arXiv:2110.04627 [cs.CV]}.
\newblock


\bibitem[Yu et~al\mbox{.}(2026a)]%
        {flow3d-date26}
\bibfield{author}{\bibinfo{person}{Jinxin Yu}, \bibinfo{person}{Yudong Pan},
  \bibinfo{person}{Mengdi Wang}, \bibinfo{person}{Huawei Li},
  \bibinfo{person}{Yinhe Han}, \bibinfo{person}{Xiaowei Li}, {and}
  \bibinfo{person}{Ying Wang}.} \bibinfo{year}{2026}\natexlab{a}.
\newblock \showarticletitle{From Buffers to Registers: Unlocking Fine-Grained
  FlashAttention with Hybrid-Bonded 3D NPU Co-Design}. In
  \bibinfo{booktitle}{\emph{Proceedings of the 2026 Design, Automation \& Test
  in Europe Conference (DATE)}}. \bibinfo{pages}{1--7}.
\newblock
\href{https://doi.org/10.23919/DATE69613.2026.11539662}{doi:\nolinkurl{10.23919/DATE69613.2026.11539662}}


\bibitem[Yu et~al\mbox{.}(2025)]%
        {yu2025compass}
\bibfield{author}{\bibinfo{person}{Seunghyuk Yu}, \bibinfo{person}{Hyeonu Kim},
  \bibinfo{person}{Kyoungho Jeun}, \bibinfo{person}{Sunyoung Hwang},
  \bibinfo{person}{Seongmin Cho}, {and} \bibinfo{person}{Eojin Lee}.}
  \bibinfo{year}{2025}\natexlab{}.
\newblock \showarticletitle{ComPASS: A Compatible PIM Protocol Architecture and
  Scheduling Solution for Processor-PIM Collaboration}. In
  \bibinfo{booktitle}{\emph{Proceedings of the 58th IEEE/ACM International
  Symposium on Microarchitecture}}. \bibinfo{pages}{49--62}.
\newblock


\bibitem[Yu et~al\mbox{.}(2026b)]%
        {amma-micro26}
\bibfield{author}{\bibinfo{person}{Zhongkai Yu}, \bibinfo{person}{Haotian Ye},
  \bibinfo{person}{Chenyang Zhou}, \bibinfo{person}{Ohm~Rishabh Venkatachalam},
  \bibinfo{person}{Zaifeng Pan}, \bibinfo{person}{Zhengding Hu},
  \bibinfo{person}{Junsung Kim}, \bibinfo{person}{Won~Woo Ro},
  \bibinfo{person}{Po-An Tsai}, \bibinfo{person}{Shuyi Pei},
  \bibinfo{person}{Yangwook Kang}, {and} \bibinfo{person}{Yufei Ding}.}
  \bibinfo{year}{2026}\natexlab{b}.
\newblock \showarticletitle{{AMMA}: A Multi-Chiplet Memory-Centric Architecture
  for Low-Latency {1M} Context Attention Serving}. In
  \bibinfo{booktitle}{\emph{Proceedings of the 59th IEEE/ACM International
  Symposium on Microarchitecture (MICRO)}}.
\newblock
\newblock
\shownote{arXiv:2604.26103}.


\bibitem[Yuan et~al\mbox{.}(2024)]%
        {yuan2024llminferenceunveiledsurvey}
\bibfield{author}{\bibinfo{person}{Zhihang Yuan}, \bibinfo{person}{Yuzhang
  Shang}, \bibinfo{person}{Yang Zhou}, \bibinfo{person}{Zhen Dong},
  \bibinfo{person}{Zhe Zhou}, \bibinfo{person}{Chenhao Xue},
  \bibinfo{person}{Bingzhe Wu}, \bibinfo{person}{Zhikai Li},
  \bibinfo{person}{Qingyi Gu}, \bibinfo{person}{Yong~Jae Lee},
  \bibinfo{person}{Yan Yan}, \bibinfo{person}{Beidi Chen},
  \bibinfo{person}{Guangyu Sun}, {and} \bibinfo{person}{Kurt Keutzer}.}
  \bibinfo{year}{2024}\natexlab{}.
\newblock \bibinfo{title}{LLM Inference Unveiled: Survey and Roofline Model
  Insights}.
\newblock
\showeprint[arxiv]{2402.16363}~[cs.CL]
\urldef\tempurl%
\url{https://arxiv.org/abs/2402.16363}
\showURL{%
\tempurl}


\bibitem[Yue et~al\mbox{.}(2024)]%
        {10609595}
\bibfield{author}{\bibinfo{person}{Zhiheng Yue}, \bibinfo{person}{Huizheng
  Wang}, \bibinfo{person}{Jiahao Fang}, \bibinfo{person}{Jinyi Deng},
  \bibinfo{person}{Guangyang Lu}, \bibinfo{person}{Fengbin Tu},
  \bibinfo{person}{Ruiqi Guo}, \bibinfo{person}{Yuxuan Li},
  \bibinfo{person}{Yubin Qin}, \bibinfo{person}{Yang Wang},
  \bibinfo{person}{Chao Li}, \bibinfo{person}{Huiming Han},
  \bibinfo{person}{Shaojun Wei}, \bibinfo{person}{Yang Hu}, {and}
  \bibinfo{person}{Shouyi Yin}.} \bibinfo{year}{2024}\natexlab{}.
\newblock \showarticletitle{Exploiting Similarity Opportunities of Emerging
  Vision AI Models on Hybrid Bonding Architecture}. In
  \bibinfo{booktitle}{\emph{2024 ACM/IEEE 51st Annual International Symposium
  on Computer Architecture (ISCA)}}. \bibinfo{pages}{396--409}.
\newblock
\href{https://doi.org/10.1109/ISCA59077.2024.00037}{doi:\nolinkurl{10.1109/ISCA59077.2024.00037}}


\bibitem[Yue et~al\mbox{.}(2025)]%
        {yue20253d}
\bibfield{author}{\bibinfo{person}{Zhiheng Yue}, \bibinfo{person}{Yang Wang},
  \bibinfo{person}{Chao Li}, \bibinfo{person}{Shaojun Wei},
  \bibinfo{person}{Yang Hu}, {and} \bibinfo{person}{Shouyi Yin}.}
  \bibinfo{year}{2025}\natexlab{}.
\newblock \showarticletitle{{3D-PATH: A Hierarchy LUT Processing-in-Memory
  Accelerator with Thermal-Aware Hybrid Bonding Integration}}. In
  \bibinfo{booktitle}{\emph{MICRO}}.
\newblock


\bibitem[Yun et~al\mbox{.}(2024)]%
        {10764531}
\bibfield{author}{\bibinfo{person}{Sungmin Yun}, \bibinfo{person}{Kwanhee
  Kyung}, \bibinfo{person}{Juhwan Cho}, \bibinfo{person}{Jaewan Choi},
  \bibinfo{person}{Jongmin Kim}, \bibinfo{person}{Byeongho Kim},
  \bibinfo{person}{Sukhan Lee}, \bibinfo{person}{Kyomin Sohn}, {and}
  \bibinfo{person}{Jung~Ho Ahn}.} \bibinfo{year}{2024}\natexlab{}.
\newblock \showarticletitle{{ Duplex: A Device for Large Language Models with
  Mixture of Experts, Grouped Query Attention, and Continuous Batching }}. In
  \bibinfo{booktitle}{\emph{2024 57th IEEE/ACM International Symposium on
  Microarchitecture (MICRO)}}. \bibinfo{publisher}{IEEE Computer Society},
  \bibinfo{address}{Los Alamitos, CA, USA}, \bibinfo{pages}{1429--1443}.
\newblock
\href{https://doi.org/10.1109/MICRO61859.2024.00105}{doi:\nolinkurl{10.1109/MICRO61859.2024.00105}}


\bibitem[Zadeh et~al\mbox{.}(2020)]%
        {gobo-micro20}
\bibfield{author}{\bibinfo{person}{Ali~Hadi Zadeh}, \bibinfo{person}{Isak Edo},
  \bibinfo{person}{Omar~Mohamed Awad}, {and} \bibinfo{person}{Andreas
  Moshovos}.} \bibinfo{year}{2020}\natexlab{}.
\newblock \showarticletitle{GOBO: Quantizing Attention-Based NLP Models for Low
  Latency and Energy Efficient Inference}. In
  \bibinfo{booktitle}{\emph{Proceedings of the 53rd Annual IEEE/ACM
  International Symposium on Microarchitecture (MICRO)}}.
  \bibinfo{pages}{811--824}.
\newblock
\href{https://doi.org/10.1109/MICRO50266.2020.00071}{doi:\nolinkurl{10.1109/MICRO50266.2020.00071}}


\bibitem[Zadeh et~al\mbox{.}(2022)]%
        {mokey-isca22}
\bibfield{author}{\bibinfo{person}{Ali~Hadi Zadeh}, \bibinfo{person}{Mostafa
  Mahmoud}, \bibinfo{person}{Ameer Abdelhadi}, {and} \bibinfo{person}{Andreas
  Moshovos}.} \bibinfo{year}{2022}\natexlab{}.
\newblock \showarticletitle{Mokey: Enabling Narrow Fixed-Point Inference for
  Out-of-the-Box Floating-Point Transformer Models}. In
  \bibinfo{booktitle}{\emph{Proceedings of the 49th Annual International
  Symposium on Computer Architecture (ISCA)}}. \bibinfo{pages}{888--901}.
\newblock
\href{https://doi.org/10.1145/3470496.3527438}{doi:\nolinkurl{10.1145/3470496.3527438}}


\bibitem[Zha and Li(2018)]%
        {liquidsilicon-asplos18}
\bibfield{author}{\bibinfo{person}{Yue Zha} {and} \bibinfo{person}{Jing Li}.}
  \bibinfo{year}{2018}\natexlab{}.
\newblock \showarticletitle{Liquid Silicon-Monona: A Reconfigurable
  Memory-Oriented Computing Fabric with Scalable Multi-Context Support}. In
  \bibinfo{booktitle}{\emph{Proceedings of the 23rd International Conference on
  Architectural Support for Programming Languages and Operating Systems
  (ASPLOS)}}. \bibinfo{pages}{214--228}.
\newblock
\href{https://doi.org/10.1145/3173162.3173167}{doi:\nolinkurl{10.1145/3173162.3173167}}


\bibitem[Zhang et~al\mbox{.}(2014)]%
        {toppim-hpdc14}
\bibfield{author}{\bibinfo{person}{Dongping Zhang}, \bibinfo{person}{Nuwan
  Jayasena}, \bibinfo{person}{Alexander Lyashevsky}, \bibinfo{person}{Joseph~L.
  Greathouse}, \bibinfo{person}{Lifan Xu}, {and} \bibinfo{person}{Michael
  Ignatowski}.} \bibinfo{year}{2014}\natexlab{}.
\newblock \showarticletitle{TOP-PIM: Throughput-Oriented Programmable
  Processing in Memory}. In \bibinfo{booktitle}{\emph{Proceedings of the 23rd
  International Symposium on High-Performance Parallel and Distributed
  Computing (HPDC)}}. \bibinfo{pages}{85--98}.
\newblock
\href{https://doi.org/10.1145/2600212.2600213}{doi:\nolinkurl{10.1145/2600212.2600213}}


\bibitem[Zhang et~al\mbox{.}(2024)]%
        {llmcompass-isca24}
\bibfield{author}{\bibinfo{person}{Hengrui Zhang}, \bibinfo{person}{August
  Ning}, \bibinfo{person}{Rohan~Baskar Prabhakar}, {and} \bibinfo{person}{David
  Wentzlaff}.} \bibinfo{year}{2024}\natexlab{}.
\newblock \showarticletitle{LLMCompass: Enabling Efficient Hardware Design for
  Large Language Model Inference}. In \bibinfo{booktitle}{\emph{Proceedings of
  the 51st Annual International Symposium on Computer Architecture (ISCA)}}.
  \bibinfo{pages}{1080--1096}.
\newblock
\href{https://doi.org/10.1109/ISCA59077.2024.00082}{doi:\nolinkurl{10.1109/ISCA59077.2024.00082}}


\bibitem[Zhang et~al\mbox{.}(2025b)]%
        {rocket-ics25}
\bibfield{author}{\bibinfo{person}{Hao Zhang}, \bibinfo{person}{Haibo Zhang},
  \bibinfo{person}{Chengpeng Xia}, \bibinfo{person}{Zhiyi Huang},
  \bibinfo{person}{Yawen Chen}, {and} \bibinfo{person}{Amanda Barnard}.}
  \bibinfo{year}{2025}\natexlab{b}.
\newblock \showarticletitle{ROCKET: An RNS-based Photonic Accelerator for
  High-Precision and Energy-Efficient DNN Training}. In
  \bibinfo{booktitle}{\emph{Proceedings of the 39th ACM International
  Conference on Supercomputing (ICS)}}. \bibinfo{pages}{1020--1033}.
\newblock
\href{https://doi.org/10.1145/3721145.3734529}{doi:\nolinkurl{10.1145/3721145.3734529}}


\bibitem[Zhang et~al\mbox{.}(2018)]%
        {graphp-hpca18}
\bibfield{author}{\bibinfo{person}{Mingxing Zhang}, \bibinfo{person}{Youwei
  Zhuo}, \bibinfo{person}{Chao Wang}, \bibinfo{person}{Mingyu Gao},
  \bibinfo{person}{Yongwei Wu}, \bibinfo{person}{Kang Chen},
  \bibinfo{person}{Christos Kozyrakis}, {and} \bibinfo{person}{Xuehai Qian}.}
  \bibinfo{year}{2018}\natexlab{}.
\newblock \showarticletitle{GraphP: Reducing Communication for PIM-Based Graph
  Processing with Efficient Data Partition}. In
  \bibinfo{booktitle}{\emph{Proceedings of the 24th IEEE International
  Symposium on High-Performance Computer Architecture (HPCA)}}.
  \bibinfo{pages}{544--557}.
\newblock
\href{https://doi.org/10.1109/HPCA.2018.00053}{doi:\nolinkurl{10.1109/HPCA.2018.00053}}


\bibitem[Zhang et~al\mbox{.}(2022)]%
        {DBLP:journals/corr/abs-2205-01068}
\bibfield{author}{\bibinfo{person}{Susan Zhang}, \bibinfo{person}{Stephen
  Roller}, \bibinfo{person}{Naman Goyal}, \bibinfo{person}{Mikel Artetxe},
  \bibinfo{person}{Moya Chen}, \bibinfo{person}{Shuohui Chen},
  \bibinfo{person}{Christopher Dewan}, \bibinfo{person}{Mona~T. Diab},
  \bibinfo{person}{Xian Li}, \bibinfo{person}{Xi~Victoria Lin},
  \bibinfo{person}{Todor Mihaylov}, \bibinfo{person}{Myle Ott},
  \bibinfo{person}{Sam Shleifer}, \bibinfo{person}{Kurt Shuster},
  \bibinfo{person}{Daniel Simig}, \bibinfo{person}{Punit~Singh Koura},
  \bibinfo{person}{Anjali Sridhar}, \bibinfo{person}{Tianlu Wang}, {and}
  \bibinfo{person}{Luke Zettlemoyer}.} \bibinfo{year}{2022}\natexlab{}.
\newblock \bibinfo{title}{{{OPT:} Open Pre-Trained Transformer Language
  Models}}.
\newblock \bibinfo{howpublished}{arXiv:2205.01068 [cs.CL]}.
\newblock


\bibitem[Zhang et~al\mbox{.}(2025a)]%
        {zhang2025aim}
\bibfield{author}{\bibinfo{person}{Yuanpeng Zhang}, \bibinfo{person}{Xing Hu},
  \bibinfo{person}{Xi Chen}, \bibinfo{person}{Zhihang Yuan},
  \bibinfo{person}{Cong Li}, \bibinfo{person}{Jingchen Zhu},
  \bibinfo{person}{Zhao Wang}, \bibinfo{person}{Chenguang Zhang},
  \bibinfo{person}{Xin Si}, \bibinfo{person}{Wei Gao}, {et~al\mbox{.}}}
  \bibinfo{year}{2025}\natexlab{a}.
\newblock \showarticletitle{AIM: Software and Hardware Co-design for
  Architecture-level IR-drop Mitigation in High-performance PIM}. In
  \bibinfo{booktitle}{\emph{Proceedings of the 52nd Annual International
  Symposium on Computer Architecture}}. \bibinfo{pages}{849--866}.
\newblock


\bibitem[Zhao et~al\mbox{.}(2013)]%
        {gpu3dmem-taco13}
\bibfield{author}{\bibinfo{person}{Jishen Zhao}, \bibinfo{person}{Guangyu Sun},
  \bibinfo{person}{Gabriel~H. Loh}, {and} \bibinfo{person}{Yuan Xie}.}
  \bibinfo{year}{2013}\natexlab{}.
\newblock \showarticletitle{Optimizing GPU Energy Efficiency with 3D
  Die-Stacking Graphics Memory and Reconfigurable Memory Interface}.
\newblock \bibinfo{journal}{\emph{ACM Transactions on Architecture and Code
  Optimization}} \bibinfo{volume}{10}, \bibinfo{number}{4}
  (\bibinfo{year}{2013}), \bibinfo{pages}{1--25}.
\newblock
\href{https://doi.org/10.1145/2541228.2541231}{doi:\nolinkurl{10.1145/2541228.2541231}}


\bibitem[Zhao et~al\mbox{.}(2019)]%
        {rfacc-ics19}
\bibfield{author}{\bibinfo{person}{Lei Zhao}, \bibinfo{person}{Quan Deng},
  \bibinfo{person}{Youtao Zhang}, {and} \bibinfo{person}{Jun Yang}.}
  \bibinfo{year}{2019}\natexlab{}.
\newblock \showarticletitle{RFAcc: A 3D ReRAM Associative Array Based Random
  Forest Accelerator}. In \bibinfo{booktitle}{\emph{Proceedings of the 33rd ACM
  International Conference on Supercomputing (ICS)}}.
  \bibinfo{pages}{473--483}.
\newblock
\href{https://doi.org/10.1145/3330345.3330387}{doi:\nolinkurl{10.1145/3330345.3330387}}


\bibitem[Zhao et~al\mbox{.}(2021)]%
        {nand3dcim-dac21}
\bibfield{author}{\bibinfo{person}{Liang Zhao}, \bibinfo{person}{Chu Yan},
  \bibinfo{person}{Fan Yang}, \bibinfo{person}{Shifan Gao},
  \bibinfo{person}{Gabriel Rosca}, \bibinfo{person}{Dan Manea},
  \bibinfo{person}{Zhichao Lu}, {and} \bibinfo{person}{Yi Zhao}.}
  \bibinfo{year}{2021}\natexlab{}.
\newblock \showarticletitle{A Compute-in-Memory Architecture Compatible with 3D
  NAND Flash that Parallelly Activates Multi-Layers}. In
  \bibinfo{booktitle}{\emph{Proceedings of the 58th ACM/IEEE Design Automation
  Conference (DAC)}}. \bibinfo{pages}{193--198}.
\newblock
\href{https://doi.org/10.1109/dac18074.2021.9586271}{doi:\nolinkurl{10.1109/dac18074.2021.9586271}}


\bibitem[Zhao et~al\mbox{.}(2026)]%
        {dualview-micro26}
\bibfield{author}{\bibinfo{person}{Shixin Zhao}, \bibinfo{person}{Lian Liu},
  \bibinfo{person}{Tianhua Han}, \bibinfo{person}{Mengdi Wang},
  \bibinfo{person}{Yinhe Han}, {and} \bibinfo{person}{Ying Wang}.}
  \bibinfo{year}{2026}\natexlab{}.
\newblock \showarticletitle{Rethinking Unified Memory for {NPU-PIM} Systems:
  Dual-View Memory for Dynamic Inference of {LLM}}. In
  \bibinfo{booktitle}{\emph{Proceedings of the 59th IEEE/ACM International
  Symposium on Microarchitecture (MICRO)}}.
\newblock
\newblock
\shownote{arXiv:2608.06989}.


\bibitem[Zhao et~al\mbox{.}(2024a)]%
        {zhao2024pim}
\bibfield{author}{\bibinfo{person}{Yilong Zhao}, \bibinfo{person}{Mingyu Gao},
  \bibinfo{person}{Fangxin Liu}, \bibinfo{person}{Yiwei Hu},
  \bibinfo{person}{Zongwu Wang}, \bibinfo{person}{Han Lin}, \bibinfo{person}{Ji
  Li}, \bibinfo{person}{He Xian}, \bibinfo{person}{Hanlin Dong},
  \bibinfo{person}{Tao Yang}, {et~al\mbox{.}}}
  \bibinfo{year}{2024}\natexlab{a}.
\newblock \showarticletitle{Um-pim: Dram-based pim with uniform \& shared
  memory space}. In \bibinfo{booktitle}{\emph{2024 ACM/IEEE 51st Annual
  International Symposium on Computer Architecture (ISCA)}}. IEEE,
  \bibinfo{pages}{644--659}.
\newblock


\bibitem[Zhao et~al\mbox{.}(2024b)]%
        {zhao2024atomlowbitquantizationefficient}
\bibfield{author}{\bibinfo{person}{Yilong Zhao}, \bibinfo{person}{Chien-Yu
  Lin}, \bibinfo{person}{Kan Zhu}, \bibinfo{person}{Zihao Ye},
  \bibinfo{person}{Lequn Chen}, \bibinfo{person}{Size Zheng},
  \bibinfo{person}{Luis Ceze}, \bibinfo{person}{Arvind Krishnamurthy},
  \bibinfo{person}{Tianqi Chen}, {and} \bibinfo{person}{Baris Kasikci}.}
  \bibinfo{year}{2024}\natexlab{b}.
\newblock \bibinfo{title}{Atom: Low-bit Quantization for Efficient and Accurate
  LLM Serving}.
\newblock
\showeprint[arxiv]{2310.19102}~[cs.LG]
\urldef\tempurl%
\url{https://arxiv.org/abs/2310.19102}
\showURL{%
\tempurl}


\bibitem[Zheng et~al\mbox{.}(2020)]%
        {lattice-dac20}
\bibfield{author}{\bibinfo{person}{Qilin Zheng}, \bibinfo{person}{Zongwei
  Wang}, \bibinfo{person}{Zishun Feng}, \bibinfo{person}{Bonan Yan},
  \bibinfo{person}{Yimao Cai}, \bibinfo{person}{Ru Huang},
  \bibinfo{person}{Yiran Chen}, \bibinfo{person}{Chia-Lin Yang}, {and}
  \bibinfo{person}{Hai~Helen Li}.} \bibinfo{year}{2020}\natexlab{}.
\newblock \showarticletitle{Lattice: An ADC/DAC-less ReRAM-based
  Processing-in-Memory Architecture for Accelerating Deep Convolution Neural
  Networks}. In \bibinfo{booktitle}{\emph{Proceedings of the 57th ACM/IEEE
  Design Automation Conference (DAC)}}. \bibinfo{pages}{1--6}.
\newblock
\href{https://doi.org/10.1109/DAC18072.2020.9218590}{doi:\nolinkurl{10.1109/DAC18072.2020.9218590}}


\bibitem[Zhou et~al\mbox{.}(2022b)]%
        {transpim-hpca22}
\bibfield{author}{\bibinfo{person}{Minxuan Zhou}, \bibinfo{person}{Weihong Xu},
  \bibinfo{person}{Jaeyoung Kang}, {and} \bibinfo{person}{Tajana Rosing}.}
  \bibinfo{year}{2022}\natexlab{b}.
\newblock \showarticletitle{{TransPIM}: A Memory-Based Acceleration via
  Software-Hardware Co-Design for Transformer}. In
  \bibinfo{booktitle}{\emph{2022 IEEE International Symposium on
  High-Performance Computer Architecture}}. \bibinfo{pages}{1071--1085}.
\newblock
\href{https://doi.org/10.1109/HPCA53966.2022.00082}{doi:\nolinkurl{10.1109/HPCA53966.2022.00082}}


\bibitem[Zhou et~al\mbox{.}(2022a)]%
        {redlut-iccad22}
\bibfield{author}{\bibinfo{person}{Ranyang Zhou}, \bibinfo{person}{Arman
  Roohi}, \bibinfo{person}{Durga Misra}, {and} \bibinfo{person}{Shaahin
  Angizi}.} \bibinfo{year}{2022}\natexlab{a}.
\newblock \showarticletitle{{ReD-LUT}: Reconfigurable In-{DRAM} {LUTs} Enabling
  Massive Parallel Computation}. In \bibinfo{booktitle}{\emph{Proceedings of
  the 41st IEEE/ACM International Conference on Computer-Aided Design}}.
  \bibinfo{pages}{1--8}.
\newblock
\href{https://doi.org/10.1145/3508352.3549469}{doi:\nolinkurl{10.1145/3508352.3549469}}


\bibitem[Zhu et~al\mbox{.}(2026)]%
        {onechiplet-micro26}
\bibfield{author}{\bibinfo{person}{Haonan Zhu}, \bibinfo{person}{Mengdi Wang},
  \bibinfo{person}{Haoyi Jiang}, \bibinfo{person}{Danqing Zhang},
  \bibinfo{person}{Lian Liu}, \bibinfo{person}{Shixin Zhao},
  \bibinfo{person}{Yutian Zhou}, \bibinfo{person}{Yudong Pan},
  \bibinfo{person}{Tianhua Han}, \bibinfo{person}{Yinhe Han}, {and}
  \bibinfo{person}{Ying Wang}.} \bibinfo{year}{2026}\natexlab{}.
\newblock \showarticletitle{One Chiplet to Build Them All: Cost-Efficient
  Hardware Specialization for Stage-Separated {LLM} Inference}. In
  \bibinfo{booktitle}{\emph{Proceedings of the 59th IEEE/ACM International
  Symposium on Microarchitecture (MICRO)}}.
\newblock


\bibitem[Zhu et~al\mbox{.}(2021)]%
        {m3darm-tvlsi21}
\bibfield{author}{\bibinfo{person}{Lingjun Zhu}, \bibinfo{person}{Lennart
  Bamberg}, \bibinfo{person}{Sai Surya~Kiran Pentapati},
  \bibinfo{person}{Kyungwook Chang}, \bibinfo{person}{Francky Catthoor},
  \bibinfo{person}{Dragomir Milojevic}, \bibinfo{person}{Manu Komalan},
  \bibinfo{person}{Brian Cline}, \bibinfo{person}{Saurabh Sinha},
  \bibinfo{person}{Xiaoqing Xu}, \bibinfo{person}{Alberto Garcia-Ortiz}, {and}
  \bibinfo{person}{Sung~Kyu Lim}.} \bibinfo{year}{2021}\natexlab{}.
\newblock \showarticletitle{High-Performance Logic-on-Memory Monolithic 3-D IC
  Designs for Arm Cortex-A Processors}.
\newblock \bibinfo{journal}{\emph{IEEE Transactions on Very Large Scale
  Integration (VLSI) Systems}} \bibinfo{volume}{29}, \bibinfo{number}{6}
  (\bibinfo{year}{2021}), \bibinfo{pages}{1152--1163}.
\newblock
\href{https://doi.org/10.1109/tvlsi.2021.3073070}{doi:\nolinkurl{10.1109/tvlsi.2021.3073070}}


\bibitem[Zhu et~al\mbox{.}(2013a)]%
        {lim3d-3dic13}
\bibfield{author}{\bibinfo{person}{Qiuling Zhu}, \bibinfo{person}{Berkin Akin},
  \bibinfo{person}{H.~Ekin Sumbul}, \bibinfo{person}{Fazle Sadi},
  \bibinfo{person}{James~C. Hoe}, \bibinfo{person}{Larry Pileggi}, {and}
  \bibinfo{person}{Franz Franchetti}.} \bibinfo{year}{2013}\natexlab{a}.
\newblock \showarticletitle{A 3D-Stacked Logic-in-Memory Accelerator for
  Application-Specific Data Intensive Computing}. In
  \bibinfo{booktitle}{\emph{Proceedings of the 2013 IEEE International 3D
  Systems Integration Conference (3DIC)}}. \bibinfo{pages}{1--7}.
\newblock
\href{https://doi.org/10.1109/3dic.2013.6702348}{doi:\nolinkurl{10.1109/3dic.2013.6702348}}


\bibitem[Zhu et~al\mbox{.}(2013b)]%
        {spgemm3d-hpec13}
\bibfield{author}{\bibinfo{person}{Qiuling Zhu}, \bibinfo{person}{Tobias Graf},
  \bibinfo{person}{H.~Ekin Sumbul}, \bibinfo{person}{Larry Pileggi}, {and}
  \bibinfo{person}{Franz Franchetti}.} \bibinfo{year}{2013}\natexlab{b}.
\newblock \showarticletitle{Accelerating Sparse Matrix-Matrix Multiplication
  with 3D-Stacked Logic-in-Memory Hardware}. In
  \bibinfo{booktitle}{\emph{Proceedings of the 2013 IEEE High Performance
  Extreme Computing Conference (HPEC)}}. \bibinfo{pages}{1--6}.
\newblock
\href{https://doi.org/10.1109/hpec.2013.6670336}{doi:\nolinkurl{10.1109/hpec.2013.6670336}}


\bibitem[Zhuo et~al\mbox{.}(2019)]%
        {graphq-micro19}
\bibfield{author}{\bibinfo{person}{Youwei Zhuo}, \bibinfo{person}{Chao Wang},
  \bibinfo{person}{Mingxing Zhang}, \bibinfo{person}{Rui Wang},
  \bibinfo{person}{Dimin Niu}, \bibinfo{person}{Yanzhi Wang}, {and}
  \bibinfo{person}{Xuehai Qian}.} \bibinfo{year}{2019}\natexlab{}.
\newblock \showarticletitle{GraphQ: Scalable PIM-Based Graph Processing}. In
  \bibinfo{booktitle}{\emph{Proceedings of the 52nd Annual IEEE/ACM
  International Symposium on Microarchitecture (MICRO)}}.
  \bibinfo{pages}{712--725}.
\newblock
\href{https://doi.org/10.1145/3352460.3358256}{doi:\nolinkurl{10.1145/3352460.3358256}}


\end{thebibliography}

\end{document}